\documentclass[onecolumn,amsmath,amssymb,superscriptaddress,longbibliography]{revtex4-2}

\usepackage[utf8]{inputenc}
\usepackage[dvipsnames]{xcolor}
\usepackage{amsfonts}
\usepackage{amsmath}
\usepackage{bbold}
\usepackage{amssymb}
\usepackage{amsthm}
\usepackage{dsfont}
\usepackage{graphicx}
\usepackage{braket}
\usepackage{bm}
\usepackage{booktabs}
\usepackage{array}
\usepackage{tikz}
\usepackage{pgfplots}
\pgfplotsset{compat=1.17}
\usetikzlibrary{calc,decorations.pathreplacing,positioning,arrows.meta}
\usetikzlibrary{external}
\usepackage{makecell}
\usepackage{multirow}
\usepackage{enumitem}

\newtheorem{theorem}{Theorem}
\newtheorem{definition}{Definition}
\newtheorem{lemma}{Lemma}

\newtheorem{corollary}{Corollary}

\newcommand{\hc}{\text{H.c.}}

\newcommand{\Nrm}{\mathcal{N}}
\newcommand{\PR}{{\rm P}_{\mathrm{R}}}
\newcommand{\PL}{{\rm P}_{\mathrm{L}}}
\newcommand{\PRchain}{{\rm P}_{\mathrm{R},\mathrm{1D}}}
\newcommand{\PLchain}{{\rm P}_{\mathrm{L},\mathrm{1D}}}
\newcommand{\PRlat}{{\rm P}_{\mathrm{R},\mathrm{2D}}}
\newcommand{\PLlat}{{\rm P}_{\mathrm{L},\mathrm{2D}}}
\newcommand{\SEL}{\mathrm{SELECT}}
\newcommand{\CL}{\mathrm{CL}}
\newcommand{\CRy}{\mathrm{C}R_y}
\newcommand{\RBS}{\mathrm{RBS}}
\newcommand{\Dk}[2]{D^{#1}_{#2}}
\newcommand{\Tl}{\mathcal{T}}
\newcommand{\up}{{\uparrow}}
\newcommand{\dn}{{\downarrow}}
\newcommand{\sgn}{\operatorname{sgn}}

\newcommand{\N}{N}
\newcommand{\Dl}{\mathcal{D}_{\CL}}
\newcommand{\Bodd}{\mathcal{B}_{\rm odd}^{\rm 1D}}
\newcommand{\BoddLat}{\mathcal{B}_{\rm odd}^{\rm 2D}}
\newcommand{\ApadLat}{\mathcal{A}_{\rm pad}^{\rm 2D}}
\newcommand{\DR}{\mathcal{D}_{R}}
\newcommand{\Apad}{\mathcal{A}_{\rm pad}}
\newcommand{\Boddk}{\mathcal{B}_{\rm odd}}
\newcommand{\Umn}{\mathcal{U}_{mn}}
\newcommand{\CR}{\mathcal{C}_{R}}

\newcommand{\ApadChain}{\mathcal{A}_{\rm pad}^{\rm 1D}}

\DeclareRobustCommand{\patcells}[1]{\tikz[baseline=-0.7ex]{%
  \foreach \k in {0,...,7} \fill[cellE, rounded corners=0.5pt] ({\k*0.2},-0.08) rectangle ++(0.165,0.165);
  \foreach \k in {#1} \fill[ink!65, rounded corners=0.5pt] ({\k*0.2},-0.08) rectangle ++(0.165,0.165);}}
\DeclareRobustCommand{\cellmark}[1]{\tikz[baseline=-0.7ex]\fill[#1, rounded corners=0.5pt] (0,-0.08) rectangle ++(0.165,0.165);}
\DeclareRobustCommand{\cellY}{\tikz[baseline=-0.7ex]{\fill[cX, rounded corners=0.5pt] (0,0.015) rectangle ++(0.165,0.165); \fill[cZ, rounded corners=0.5pt] (0,-0.175) rectangle ++(0.165,0.165);}}

\definecolor{softcream}{RGB}{243,233,203}
\definecolor{cX}{HTML}{2A78D6}
\definecolor{cZ}{HTML}{EB6834}
\definecolor{cG}{HTML}{2F9E6E}
\definecolor{cP}{HTML}{8A5CC7}
\definecolor{ink}{HTML}{222221}
\definecolor{wire}{HTML}{55554F}
\definecolor{soft}{HTML}{9C9C97}
\definecolor{faint}{HTML}{D6D6D2}
\definecolor{cellE}{HTML}{E9E9E5}
\definecolor{boxg}{HTML}{C9C9C5}
\tikzset{
  wire/.style={draw=wire, line width=0.5pt},
  gbox/.style={draw=ink, line width=0.5pt, fill=white, inner sep=1.8pt, minimum height=0.38cm, font=\footnotesize},
  obox/.style={draw=ink, line width=0.5pt, fill=boxg, inner sep=2pt},
  sq/.style={draw=ink, fill=white, line width=0.5pt, inner sep=0pt, minimum size=4.4pt},
  lbl/.style={font=\footnotesize, text=ink},
  small/.style={font=\scriptsize, text=ink!70},
  tiny/.style={font=\tiny, text=soft},
  sep/.style={draw=faint, line width=0.5pt, dash pattern=on 2pt off 2pt},
  site/.style={circle, fill=soft, inner sep=0pt, minimum size=3.2pt},
  bond/.style={draw=faint, line width=0.8pt},
}
\newcommand{\cnot}[4][ink]{\draw[#1, line width=0.55pt] (#2,#3) -- (#2,#4); \fill[#1] (#2,#3) circle (1.6pt);
  \draw[#1, line width=0.5pt, fill=white] (#2,#4) circle (3.2pt); \draw[#1, line width=0.5pt] ($(#2,#4)+(-3.2pt,0)$) -- ($(#2,#4)+(3.2pt,0)$); \draw[#1, line width=0.5pt] ($(#2,#4)+(0,-3.2pt)$) -- ($(#2,#4)+(0,3.2pt)$);}
\newcommand{\cz}[4][ink]{\draw[#1, line width=0.55pt] (#2,#3) -- (#2,#4); \fill[#1] (#2,#3) circle (1.6pt); \fill[#1] (#2,#4) circle (1.6pt);}
\newcommand{\cbox}[4]{\draw[ink, line width=0.55pt] (#1,#2) -- (#1,#3); \fill[ink] (#1,#2) circle (1.6pt); \node[gbox] at (#1,#3) {#4};}
\newcommand{\glink}[3]{\draw[ink, line width=0.55pt] (#1,#2) -- (#1,#3); \node[sq] at (#1,#2) {}; \node[sq] at (#1,#3) {};}

\newcommand{\cells}[6]{\foreach \k in {0,...,\numexpr#3-1\relax} {\fill[cellE, rounded corners=0.6pt] ($(#1,#2)+(\k*#6,0)$) rectangle ++(#6*0.84,#6*0.84);}
  \edef\tmplist{#4}\foreach \k in \tmplist {\ifnum\k>-1 \fill[#5, rounded corners=0.6pt] ($(#1,#2)+(\k*#6,0)$) rectangle ++(#6*0.84,#6*0.84);\fi}}
\tikzset{
  node0/.style={circle, fill=cellE, draw=boxg, line width=0.45pt, inner sep=0pt},
  nodeX/.style={circle, fill=cX, draw=cX!75!black, line width=0.45pt, inner sep=0pt, text=white},
  nodeZ/.style={circle, fill=cZ!12, draw=cZ, line width=1.3pt, inner sep=0pt, text=cZ!70!black},
  nodeXZ/.style={circle, fill=cX, draw=cZ, line width=1.3pt, inner sep=0pt, text=white},
}

\tikzset{
  g0/.style={circle, fill=boxg, inner sep=0pt, minimum size=2.8pt},
  gX/.style={circle, fill=cX, inner sep=0pt, minimum size=5.2pt},
  gZ/.style={circle, fill=white, draw=cZ, line width=1.05pt, inner sep=0pt, minimum size=5.4pt},
  gY/.style={circle, fill=cX, draw=cZ, line width=1.05pt, inner sep=0pt, minimum size=5.8pt},
  gZZ/.style={circle, fill=white, draw=cZ, line width=0.55pt, double=white, double distance=0.75pt, inner sep=0pt, minimum size=6.4pt},
  gbond/.style={draw=cX, line width=1.4pt},
}
\newcommand{\gchain}[2]{\tikz[baseline=-0.6ex, x=0.26cm, y=0.26cm]{%
  \draw[faint, line width=0.9pt] (-0.5,0) -- (3.5,0);
  \ifnum#2>-1 \draw[gbond] (#2,0) -- (#2+1,0);\fi
  \foreach \i in {0,...,3} \node[g0] at (\i,0) {};
  \foreach \i/\s in {#1} \node[\s] at (\i,0) {};}}
\newcommand{\glat}[2]{\tikz[baseline=-0.4ex, x=0.26cm, y=0.25cm]{%
  \foreach \r in {0.5,-0.5} \draw[faint, line width=0.9pt] (0,\r) -- (3,\r);
  \foreach \c in {0,...,3} \draw[faint, line width=0.9pt] (\c,0.5) -- (\c,-0.5);
  \ifx#2h\draw[gbond] (1,0.5) -- (2,0.5);\fi
  \ifx#2v\draw[gbond] (1,0.5) -- (1,-0.5);\fi
  \foreach \c in {0,...,3} \foreach \r in {0.5,-0.5} \node[g0] at (\c,\r) {};
  \foreach \c/\r/\s in {#1} \node[\s] at (\c,0.5-\r) {};}}
\DeclareRobustCommand{\gmark}[1]{\tikz[baseline=-0.6ex]{\node[#1] at (0,0) {};}}

\DeclareRobustCommand{\plaq}{\tikz[baseline=-0.6ex, x=0.2cm, y=0.2cm]{%
  \draw[boxg, line width=0.8pt] (0,-0.5) rectangle (1,0.5);
  \foreach \x/\y in {0/-0.5,1/-0.5,0/0.5,1/0.5} \node[g0, fill=soft] at (\x,\y) {};}}

\newcommand{\chainat}[6]{\begin{scope}[shift={(#1,#2)}, x=#6cm]
  \draw[faint, line width=0.9pt] (-0.45,0) -- ({#3-1+0.45},0);
  \ifnum#5>-1 \draw[gbond] (#5,0) -- (#5+1,0);\fi
  \foreach \i in {1,...,#3} \node[g0] at (\i-1,0) {};
  \edef\tmpmarks{#4}\foreach \i/\s in \tmpmarks \node[\s] at (\i,0) {};
  \end{scope}}
\newcommand{\sblock}[6]{%
  \foreach \lab/\mk/\col [count=\r from 0] in {#4} {%
    \cells{#1}{#2-\r*0.24}{6}{\mk}{\col}{0.24}
    \node[font=\scriptsize, text=ink!80, anchor=east, inner sep=1pt] at (#1-0.03,#2-\r*0.24+0.1) {$\lab$};}
  \chainat{#1+0.1}{#2-#3*0.24+0.05}{6}{#5}{#6}{0.24}}
\newcommand{\sarrow}[4]{\draw[ink!80, line width=0.5pt, -{Stealth[length=3.2pt]}] (#1,#3) -- (#2,#3);
  \node[font=\scriptsize, text=ink!80, anchor=south, inner sep=1.5pt] at ({(#1+#2)/2},#3) {#4};}
\newcommand{\latat}[7]{\begin{scope}[shift={(#1,#2)}, x=#7cm, y=#7cm]
  \foreach \r in {1,...,#3} \draw[faint, line width=0.9pt] (0,1-\r) -- (#4-1,1-\r);
  \foreach \c in {1,...,#4} \draw[faint, line width=0.9pt] (\c-1,0) -- (\c-1,1-#3);
  \edef\tmpbonds{#6}\foreach \bt/\bc/\br in \tmpbonds {%
    \if h\bt \draw[gbond] (\bc,-\br) -- (\bc+1,-\br);\fi
    \if v\bt \draw[gbond] (\bc,-\br) -- (\bc,-\br-1);\fi}
  \foreach \r in {1,...,#3} \foreach \c in {1,...,#4} \node[g0] at (\c-1,1-\r) {};
  \edef\tmpmarks{#5}\foreach \c/\r/\s in \tmpmarks \node[\s] at (\c,-\r) {};
  \end{scope}}
\newcommand{\lblock}[6]{%
  \foreach \lab/\mk/\col/\nc [count=\r from 0] in {#4} {%
    \cells{#1}{#2-\r*0.22}{\nc}{\mk}{\col}{0.16}
    \node[font=\scriptsize, text=ink!80, anchor=east, inner sep=1pt] at (#1-0.03,#2-\r*0.22+0.067) {$\lab$};}
  \latat{#1+0.572}{#2-#3*0.22+0.02}{3}{4}{#5}{#6}{0.25}}

\usepackage[colorlinks,urlcolor=blue,citecolor=blue,linkcolor=blue]{hyperref}
\usepackage[capitalise,nameinlink]{cleveref}
\crefname{section}{Sec.}{Secs.}
\crefname{table}{Tab.}{Tabs.}
\crefname{figure}{Fig.}{Figs.}
\crefname{definition}{Def.}{Defs.}
\crefname{lemma}{Lem.}{Lems.}
\crefname{theorem}{Thm.}{Thms.}
\crefname{proposition}{Prop.}{Props.}
\crefname{corollary}{Cor.}{Cors.}
\crefname{appendix}{App.}{Apps.}
\newcounter{subfigure}

\makeatletter
\renewcommand{\p@subfigure}{\number\numexpr\value{figure}+1\relax}
\makeatother

\crefname{subfigure}{Fig.}{Figs.}
\Crefname{subfigure}{Fig.}{Figs.}
\newcommand{\subfiglabel}[2]{\setcounter{subfigure}{\numexpr#1-1\relax}\refstepcounter{subfigure}\label{#2}}

\DeclareRobustCommand{\sgnmark}{\tikz[baseline=-0.6ex]\node[circle, draw=ink, line width=0.45pt, inner sep=0pt, minimum size=6.2pt, font=\tiny] {$-$};}
\DeclareRobustCommand{\stepbox}[2]{\tikz[baseline=-0.65ex]\node[font=\scriptsize, fill=#1!16, text=#1!62!black, rounded corners=1.5pt, inner sep=1.6pt, minimum width=0.34cm] {#2};}

\begin{document}

\title{Explicit Logarithmic-Depth Block Encodings of the Fermi--Hubbard Model}

\author{Filippo Della Chiara}
\email{filippo.dellachiara@kuleuven.be}
\affiliation{These authors contributed equally to this work.}
\affiliation{Department of Computer Science, KU Leuven, University of Leuven, 3001 Leuven, Belgium}

\author{Yizhi Shen}
\email{pkwawang@berkeley.edu}
\affiliation{These authors contributed equally to this work.}
\affiliation{Applied Mathematics and Computational Research Division,
            Lawrence Berkeley National Laboratory,
            Berkeley, CA 94720, USA}
\author{Martina Nibbi}
\email{martina.nibbi@tum.de}
\affiliation{Technical University of Munich, School of Computation, Information and Technology, Boltzmannstra{\ss}e 3, 85748 Garching, Germany}
\author{Roel~Van~Beeumen}
\email{rvanbeeumen@lbl.gov}
\affiliation{Department of Computer Science, KU Leuven, University of Leuven, 3001 Leuven, Belgium}
\affiliation{Applied Mathematics and Computational Research Division,
            Lawrence Berkeley National Laboratory,
            Berkeley, CA 94720, USA}

\begin{abstract}
Block encodings are fundamental building blocks of quantum algorithms and often dominate their implementation cost. We construct explicit block encodings of the Fermi--Hubbard model on open chains and rectangular lattices within the Fast One-Qubit Controlled Select LCU (FOQCS-LCU) framework. By encoding Pauli operators directly rather than their term indices, we reduce the SELECT oracle to two Clifford layers and exploit the structure of the fermionic Hamiltonian for efficient ancilla state preparation. Assuming all-to-all connectivity and parallel execution of disjoint gates, our block encodings for an $\N$-site model achieve $O(\log\N)$ depth on $O(\N)$ qubits, reducing the space-time volume per query from $\Theta(\N^2)$ for conventional unary-iteration LCU constructions to $O(\N\log\N)$ while retaining comparable normalization factors. The circuits require $O(\N)$ CNOT gates and $O(\N)$ T gates, excluding the synthesis cost of only 8 arbitrary single-qubit rotations, independent of the system size. We give explicit, non-asymptotic resource counts and demonstrate how the modular construction extends to inhomogeneous couplings, long-range hopping, and nearest-neighbor density interactions. Our results demonstrate a systematic approach to exploiting the structure of fermionic Hamiltonians to construct efficient block encodings.
\end{abstract}

\maketitle

\section{Introduction}\label{sec:intro}

Many quantum algorithms rely on a block encoding of the Hamiltonian $H$, a larger unitary whose top-left block is $H/\Nrm$ for some normalization factor $\Nrm\geq\lVert H\rVert$~\cite{LowChuang2019}. Block encodings are central to qubitization, quantum signal processing, quantum singular value transformation, and resource-efficient variants of quantum phase estimation~\cite{LowChuang2017,Gilyen2019,Martyn2021,Babbush2018,Lee2021,MotlaghWiebe2024,Babbush2023}. While the complexity of these algorithms is often expressed in terms of the number of queries to a block encoding, their practical efficiency critically depends on the quantum resources required to implement each query.

Among the most prominent applications of these algorithms is the simulation of strongly correlated fermionic systems. A paradigmatic example is the Fermi--Hubbard model, which describes electrons hopping between lattice sites and interacting when two electrons of opposite spin occupy the same site~\cite{Hubbard1963}. Large regions of its two-dimensional phase diagram remain unresolved~\cite{LeBlanc2015,Arovas2022,Qin2022}, making it a natural target for quantum simulation~\cite{Wecker2015,Kivlichan2020,Clinton2021,Campbell2022,Stanisic2022}. Although the Hamiltonian can be represented using only two qubits per lattice site, its efficient block encoding remains challenging. In particular, under the Jordan--Wigner transformation~\cite{JordanWigner1928}, fermionic hopping terms map to Pauli strings of varying positions and lengths, complicating their coherent selection.

A range of approaches to constructing block encodings have been proposed, some of which tailor their circuits to specific structure of the target matrix ~\cite{Camps2022,Camps2024,Sunderhauf2024,Nibbi2024,Schillo2026}. A common approach is the linear combination of unitaries (LCU)~\cite{ChildsWiebe2012}, which expresses the Hamiltonian as a weighted sum of unitaries. Each unitary is assigned an index, typically encoded in binary in an ancillary register, and a SELECT oracle decodes this index to apply the corresponding unitary. In the context of Fermi--Hubbard model, existing constructions draw on unary iteration~\cite{Babbush2018}, SWAP-UP oracles~\cite{Wan2021}, and sparse oracles~\cite{Liu2025}, alongside more general approaches for second-quantized Hamiltonians~\cite{Liu2025pairing,Simon2025,Loaiza2025}. For $\N$ system sites, unary iteration has circuit depth $\Theta(\N)$ and uses $\Theta(\N)$ qubits in total, leading to a space-time volume of $\Theta(\N^2)$ per query~\cite{Babbush2018}. The SWAP-UP and sparse oracles route qubits through swaps controlled by the binary index and reduce the T-depth to $O(\log\N)$~\cite{Wan2021,Liu2025}. In the direct SWAP-UP schedule, distributing these controls across the swaps gives a Clifford depth of $O(\log^2\N)$~\cite{Wan2021}.

Instead of optimizing the decoding of term indices, the recently introduced FOQCS-LCU framework~\cite{FOQCS2025} eliminates this decoding altogether by encoding the Pauli operators directly. Each system qubit is paired with two ancilla qubits that independently control local Pauli operations, reducing the SELECT oracle to two parallel layers of CNOT and CZ gates, irrespective of the number, support, or length of the Pauli strings. The complexity of the block encoding is thus shifted from the SELECT oracle to ancilla state preparation, which for spin Hamiltonians can be implemented efficiently via Dicke state preparation circuits~\cite{FOQCS2025}. Extending this framework to fermionic Hamiltonians requires new state preparation strategies that efficiently capture the nonlocal structure of fermionic strings.

\begin{figure*}
\centering
\newcommand{\mzero}[1]{%
  \draw[ink, line width=0.5pt, fill=white] (5.0,#1-0.15) rectangle (5.42,#1+0.15);
  \draw[ink, line width=0.45pt] (5.07,#1-0.08) arc (160:20:0.15);
  \draw[ink, line width=0.45pt] (5.21,#1-0.09) -- (5.33,#1+0.11);
  \draw[ink, line width=0.4pt] (5.42,#1+0.028) -- (5.72,#1+0.028); \draw[ink, line width=0.4pt] (5.42,#1-0.028) -- (5.72,#1-0.028);
  \node[font=\small, anchor=west, inner sep=1pt] at (5.73,#1) {$0$};}
\newcommand{\becirc}[3]{%
  \ifnum#3=1
    \draw[wire] (0.08,0.46) -- (5.0,0.46);
    \node[font=\footnotesize, text=ink!80, anchor=east] at (-0.5,0.46) {$A$};
    \node[font=\small, anchor=east] at (0.04,0.46) {$|0\rangle$};
  \fi
  \foreach \y/\l in {0/{X_{\up}},-0.46/{X_{\dn}},-0.92/{Z_{\up}},-1.38/{Z_{\dn}}} {
    \draw[wire] (0.08,\y) -- (5.0,\y);
    \node[font=\footnotesize, text=ink!80, anchor=east] at (-0.5,\y) {$\l$};
    \node[font=\small, anchor=east] at (0.04,\y) {$|0\rangle$};
    \draw[wire] (0.18,\y-0.08) -- (0.30,\y+0.08); \node[font=\scriptsize, text=ink!80, anchor=south west, inner sep=1pt] at (0.28,\y+0.02) {$#1$};}
  \foreach \y/\l in {-2.12/{\up},-2.58/{\dn}} {
    \draw[wire] (0.08,\y) -- (5.12,\y);
    \node[font=\footnotesize, text=ink!80, anchor=east] at (0.04,\y) {$\l$};
    \draw[wire] (0.18,\y-0.08) -- (0.30,\y+0.08); \node[font=\scriptsize, text=ink!80, anchor=south west, inner sep=1pt] at (0.28,\y+0.02) {$#1$};}
  \draw[ink, line width=0.45pt] (-0.24,-2.02) -- (-0.3,-2.02) -- (-0.3,-2.68) -- (-0.24,-2.68);
  \node[font=\small, anchor=east] at (-0.34,-2.35) {$|\psi\rangle$};
  \draw[ink, line width=0.5pt, dash pattern=on 2.2pt off 1.8pt] (1.71,0.24) rectangle (3.74,-2.8);
  \node[font=\footnotesize] at (2.725,-3.06) {SELECT};
  \cnot{2.02}{0}{-2.12}
  \cnot{2.44}{-0.46}{-2.58}
  \cz{2.96}{-0.92}{-2.12}
  \cz{3.38}{-1.38}{-2.58}
  \ifnum#3=1
    \node[obox, minimum width=0.74cm, minimum height=2.18cm] at (1.2,-0.46) {$\PR$};
    \node[obox, minimum width=0.74cm, minimum height=2.18cm] at (4.36,-0.46) {$\PL^{\dagger}$};
  \else
    \node[obox, minimum width=0.74cm, minimum height=1.72cm] at (1.2,-0.69) {$\PR$};
    \node[obox, minimum width=0.74cm, minimum height=1.72cm] at (4.36,-0.69) {$\PL^{\dagger}$};
  \fi
  \foreach \y in {0,-0.46,-0.92,-1.38} {\mzero{\y}}
  \ifnum#3=1 \mzero{0.46}\fi
  \draw[decorate, decoration={brace, amplitude=3pt}, ink] (5.2,-2.0) -- (5.2,-2.7);
  \node[font=\small, anchor=west] at (5.3,-2.35) {$\dfrac{#2|\psi\rangle}{\|#2|\psi\rangle\|}$};}
\newcommand{\gcells}[7]{%
  \foreach \k in {0,...,\numexpr#3-1\relax} {\pgfmathsetmacro{\xx}{#1+\k*#6+int(\k/#7)*0.08}%
    \fill[cellE, rounded corners=0.6pt] (\xx,#2) rectangle ++(#6*0.84,#6*0.84);}
  \edef\tmplist{#4}\foreach \k in \tmplist {\ifnum\k>-1 \pgfmathsetmacro{\xx}{#1+\k*#6+int(\k/#7)*0.08}%
    \fill[#5, rounded corners=0.6pt] (\xx,#2) rectangle ++(#6*0.84,#6*0.84);\fi}}
\newcommand{\stencil}[8]{%
  \node[lbl] at ({(#1*#2+int((#1-1)/#3)*0.08)/2},0.34) {$#4$};
  \gcells{0}{-0.2}{#1}{#5}{cX}{#2}{#3}
  \gcells{0}{-0.2-#2}{#1}{#6}{cX}{#2}{#3}
  \gcells{0}{-0.2-2*#2}{#1}{#7}{cZ}{#2}{#3}
  \gcells{0}{-0.2-3*#2}{#1}{#8}{cZ}{#2}{#3}}
\newcommand{\sizebrace}[4]{%
  \draw[decorate, decoration={brace, amplitude=3pt}, ink, line width=0.45pt] #1 -- #2 node[midway, lbl, anchor=#4, inner sep=5pt] {$#3$};}
\begin{tikzpicture}[x=1cm,y=1cm]
\begin{scope}
  \becirc{n}{H_{\rm 1D}}{0}
  \node[lbl] at (2.7,-3.5) {(a) 1D Hubbard model};
\end{scope}
\begin{scope}[shift={(8,-1.4)}]
  \def\d{0.82}
  \draw[faint, line width=1pt] (0,0) -- (3*\d,0);
  \draw[cX, line width=2pt] (\d,0) -- (2*\d,0);
  \foreach \i in {0,...,3}
    \node[node0, minimum size=0.42cm, font=\scriptsize, text=ink!60] at (\i*\d,0) {\i};
  \foreach \s in {1,2} \node[nodeX, minimum size=0.42cm, font=\scriptsize\bfseries] at (\s*\d,0) {\s};
  \node[lbl] at (1.5*\d,-0.62) {$\textcolor{cX}{X_{1}}\,\textcolor{cX}{X_{2}}$};
  \sizebrace{(-0.21,0.36)}{(3*\d+0.21,0.36)}{n}{south}
  \node[lbl] at (1.5*\d,-2.1) {(b)};
\end{scope}
\begin{scope}[shift={(12.05,0.06)}]
  \def\c{0.3}
  \foreach \col/\row/\title/\xu/\xd/\zu/\zd in {
      0/0/{X_{1\up}X_{2\up}}/{1,2}/{-1}/{-1}/{-1},
      1/0/{Y_{2\up}Y_{3\up}}/{2,3}/{-1}/{2,3}/{-1},
      0/1/{Z_{2\dn}}/{-1}/{-1}/{-1}/{2},
      1/1/{Z_{2\up}Z_{2\dn}}/{-1}/{-1}/{2}/{2}} {
    \begin{scope}[shift={(\col*1.7,-\row*1.85)}]
      \stencil{4}{\c}{100}{\title}{\xu}{\xd}{\zu}{\zd}
    \end{scope}}
  \foreach \r in {0,1} \foreach \k/\l in {0/{X_{\up}},1/{X_{\dn}},2/{Z_{\up}},3/{Z_{\dn}}} {
    \node[font=\scriptsize, text=ink!80, anchor=east] at (-0.03,-0.2+0.42*\c-\k*\c-\r*1.85) {$\l$};}
  \foreach \col in {0,1} \foreach \k in {0,...,3} {\node[font=\tiny, text=ink!55] at (\col*1.7+0.126+\k*\c,-3.22) {\k};}
  \node[lbl] at (1.45,-3.56) {(c)};
\end{scope}
\begin{scope}[shift={(0,-4.65)}]
  \becirc{mn}{H_{\rm 2D}}{1}
  \node[lbl] at (2.7,-3.5) {(d) 2D Hubbard model};
\end{scope}
\begin{scope}[shift={(8.0,-4.75)}]
  \def\d{0.82}
  \foreach \j in {0,1,2} \foreach \i in {0,1,2} \draw[faint, line width=1pt] (\i*\d,-\j*\d) -- (\i*\d+\d,-\j*\d);
  \foreach \j in {0,1} \foreach \i in {0,...,3} \draw[faint, line width=1pt] (\i*\d,-\j*\d) -- (\i*\d,-\j*\d-\d);
  \draw[cX, line width=2pt] (\d,0) -- (\d,-\d);
  \foreach \i in {0,...,3} \foreach \j in {0,1,2} {\pgfmathtruncatemacro{\s}{\i+4*\j}
    \node[node0, minimum size=0.42cm, font=\scriptsize, text=ink!60] at (\i*\d,-\j*\d) {\s};}
  \foreach \s/\i/\j in {1/1/0,5/1/1} \node[nodeX, minimum size=0.42cm, font=\scriptsize\bfseries] at (\i*\d,-\j*\d) {\s};
  \foreach \s/\i/\j in {2/2/0,3/3/0,4/0/1} \node[nodeZ, minimum size=0.42cm, font=\scriptsize\bfseries] at (\i*\d,-\j*\d) {\s};
  \sizebrace{(-0.21,0.36)}{(3*\d+0.21,0.36)}{n}{south}
  \sizebrace{(-0.36,-2*\d-0.21)}{(-0.36,0.21)}{m}{east}
  \node[lbl] at (1.5*\d,-2.3) {$\textcolor{cX}{X_{1}}\,\textcolor{cZ!85!black}{Z_{2}Z_{3}Z_{4}}\,\textcolor{cX}{X_{5}}$};
  \node[lbl] at (1.5*\d,-3.4) {(e)};
\end{scope}
\begin{scope}[shift={(12.05,-4.43)}]
  \def\c{0.3}
  \foreach \row/\title/\xu/\zu in {
      0/{X_{1\up}Z_{2\up}Z_{3\up}Z_{4\up}X_{5\up}}/{1,5}/{2,3,4},
      1/{Y_{1\up}Z_{2\up}Z_{3\up}Z_{4\up}Y_{5\up}}/{1,5}/{1,2,3,4,5}} {
    \begin{scope}[shift={(0,-\row*1.85)}]
      \stencil{12}{\c}{100}{\title}{\xu}{-1}{\zu}{-1}
    \end{scope}}
  \foreach \r in {0,1} \foreach \k/\l in {0/{X_{\up}},1/{X_{\dn}},2/{Z_{\up}},3/{Z_{\dn}}} {
    \node[font=\scriptsize, text=ink!80, anchor=east] at (-0.03,-0.2+0.42*\c-\k*\c-\r*1.85) {$\l$};}
  \foreach \k in {0,...,11} {\pgfmathsetmacro{\xx}{0.126+\k*\c}
    \node[font=\tiny, text=ink!55] at (\xx,-3.22) {\k};}
  \node[lbl] at (1.76,-3.72) {(f)};
\end{scope}
\end{tikzpicture}
\caption{FOQCS-LCU block encodings for the Fermi--Hubbard chain (top) and lattice (bottom). (a)~FOQCS-LCU circuit for the chain model on $n$ sites. 
(b)~Chain of $n$ sites, shown for $n=4$, with the $XX$ stencil on bond $(1,2)$.
(c)~Examples of stencils for an $n=4$ chain. Blue cells denote $X$ marks and orange cells $Z$ marks.
(d)~FOQCS-LCU circuit for the 2D Hubbard model on $m \times n$ sites. An extra coin qubit $A$, untouched by SELECT, chooses between $XX$ and $YY$ hopping. 
(e)~Row-major numbering of an $m \times n$ lattice, shown for $m=3$ rows and $n=4$ columns, with the $XX$ stencil on bond $(1,5)$. The bond is intervened by Jordan--Wigner $Z$ marks (orange).
(f)~Examples of stencils for an $m=3$, $n=4$ lattice.
}
\label{fig:overview}
\newcounter{overviewpanel}
\renewcommand{\theoverviewpanel}{\thefigure(\alph{overviewpanel})}
\crefalias{overviewpanel}{figure}

\refstepcounter{overviewpanel}\label{fig:overview_a}
\refstepcounter{overviewpanel}\label{fig:overview_b}
\refstepcounter{overviewpanel}\label{fig:overview_c}
\refstepcounter{overviewpanel}\label{fig:overview_d}
\refstepcounter{overviewpanel}\label{fig:overview_e}
\refstepcounter{overviewpanel}\label{fig:overview_f}
\end{figure*}
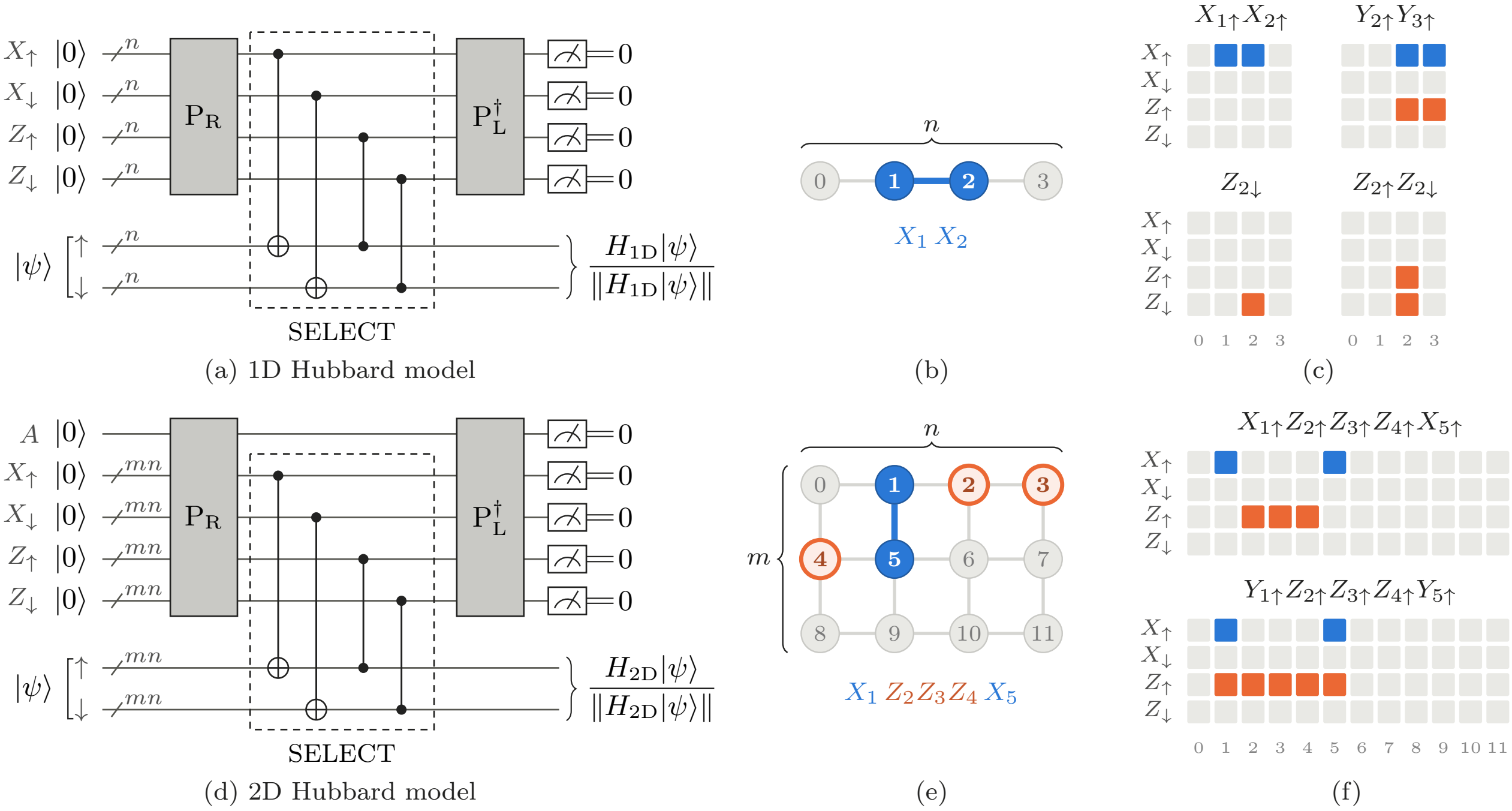

In this paper, we develop explicit FOQCS-LCU block encodings of the Fermi--Hubbard model on open chains and rectangular lattices. By exploiting the structure of the underlying lattice and corresponding Jordan--Wigner strings, we substantially reduce the circuit complexity while maintaining normalization factors comparable to those of existing constructions. Specifically, we establish the following results for an $\N$-site Fermi--Hubbard model.
\begin{enumerate}[leftmargin=2em,topsep=1ex,itemsep=1ex,parsep=0ex]
\item \textbf{Circuit complexity:}
Our block encodings achieve $O(\log\N)$ depth on $O(\N)$ qubits, yielding a space-time volume of $O(\N\log\N)$ per query, compared with $\Theta(\N^2)$ for binary LCU implementations based on unary iteration.
\item \textbf{Gate complexity:}
Our implementations are explicitly decomposed into one- and two-qubit gates, requiring only 8 arbitrary single-qubit rotations, independent of the system size, alongside $O(\N)$ CNOTs and $O(\N)$ T gates.
\item \textbf{Modularity:}
Our circuit construction reuses modular building blocks that can be optimized independently and adapted to Hamiltonians with inhomogeneous and long-range couplings.
\end{enumerate}
The logarithmic-depth constructions assume all-to-all qubit connectivity and parallel execution of two-qubit gates acting on disjoint qubit pairs, capabilities supported to varying degrees by trapped-ion and reconfigurable neutral-atom architectures~\cite{Ransford2026,Evered2023}. Under linear nearest-neighbor connectivity, information can propagate by at most one qubit per circuit layer, imposing a depth lower bound of $\Omega(\N)$ on our constructions. The sequential circuit implementations provided in \cref{app:circuits} attain this bound up to constant factors. \Cref{fig:overview} summarizes the circuits of the Fermi--Hubbard block encodings and shows representative stencils on chains and lattices.

The paper is organized as follows. \Cref{sec:background} recalls block encodings and the Fermi--Hubbard model. \Cref{sec:prelim} introduces the notation, reviews the FOQCS-LCU formalism, and describes the key circuit primitives. \Cref{sec:1d,sec:2d} construct logarithmic-depth PREPARE circuits for chains and lattices, respectively. \Cref{sec:resources} derives explicit resource estimates and compares them with previous block encodings. \Cref{sec:general} extends the construction to inhomogeneous and long-range couplings, and \cref{sec:discussion} concludes.

\section{Background}\label{sec:background}

\subsection{Block encodings}\label{subsec:lcu}
Block encodings embed a non-unitary operator, such as a Hamiltonian, into a block of a larger unitary, and are the standard input to general-purpose algorithms such as Quantum Singular Value Transformation (QSVT)~\cite{Gilyen2019}. They are often treated as black-box oracles, but the actual cost of the higher-level algorithm depends on their implementation, making explicit constructions essential. We first recall the formal definition:
\begin{definition}[Block encoding]\label{def:be}
An $(a+n_q)$-qubit unitary $U_H$ is an $(\Nrm,a)$-block encoding of an $n_q$-qubit operator $H$ if
\begin{align}
(\bra{0^a}\otimes I)\,U_H\,(\ket{0^a}\otimes I)
=
\frac{H}{\Nrm}.
\end{align}
\end{definition}
One of the most widely used techniques to construct a block encoding is the linear combination of unitaries (LCU) method~\cite{ChildsWiebe2012}, which starts from a decomposition of the Hamiltonian into Pauli strings, $H = \sum_k \alpha_k P_k$. The block encoding is then given by
$U_H = ({\rm PREPARE}^\dagger\otimes I)\,\SEL\,({\rm PREPARE} \otimes I)$,
where PREPARE and SELECT act respectively as
\begin{align}
    {\rm PREPARE} \ket{0}=\sum_k \sqrt{ \frac{\lvert \alpha_k \rvert}{\sum_{\ell} \lvert \alpha_\ell \rvert} }  \ket{k},
    \qquad
    \SEL = \sum_k \ket{k}\bra{k}\otimes e^{i {\rm arg}(\alpha_k) } P_k.
\end{align}
This yields an $(\Nrm, a)$-block encoding of $H$ with $\Nrm = \sum_k \lvert \alpha_k \rvert$ and $a = \lceil \log_2 K \rceil$ ancilla qubits, where $K$ is the number of Pauli terms.
Here, PREPARE loads the normalized coefficients into the amplitudes of the ancilla register, and SELECT applies the Pauli string $P_k$ to the system when the ancilla is in the state $\ket{k}$. The normalization $\Nrm$ is thus the $\ell_1$-norm of the Pauli coefficients.
For many-body Hamiltonians, the number of Pauli terms typically grows polynomially with the system size. In standard LCU, each term is labeled by a binary index $k$, and SELECT must read all bits of this index to determine which $P_k$ to apply, which requires multi-controlled operations. This step dominates the circuit depth.

FOQCS-LCU~\cite{FOQCS2025} takes a different approach: instead of labeling each Pauli string with a binary index, it stores the string directly in its check-matrix representation. This allows for a fully parallel SELECT operation that has constant depth, at the price of a larger ancilla register. Since the number of ancilla qubits grows still linearly with the number of system qubits, the overall asymptotic qubit scaling remains unchanged.
The work in~\cite{FOQCS2025} also proposes a compact ancilla state-preparation protocol that systematically exploits the structure of the encoded Hamiltonian, and applies it to one-dimensional spin models. The framework has since been extended to block encodings of matrix polynomials including their controlled counterparts~\cite{foqcs_lcu_poly}, with negligible
overhead for adding the control.
Here, we develop explicit and practical FOQCS-LCU block encodings for the one- and two-dimensional Fermi--Hubbard models, presenting our construction in a self-contained way.

\subsection{Fermi--Hubbard Hamiltonians in the qubit basis}\label{subsec:model}

Assuming open boundaries, we consider the second-quantized Fermi--Hubbard Hamiltonian:
\begin{align}
    H = -t \sum_{\langle i,j \rangle} \sum_{\sigma}
    \bigl(c^\dagger_{i\sigma}c_{j,\sigma} + \hc \bigr)
    +
    V \sum_{i} n_{i\up}n_{i\dn},
    \label{eq:FH}
\end{align}
where $\langle i, j \rangle$ denotes a pair of neighboring sites, $t$ is the hopping amplitude, and $V$ is the on-site interaction strength. Each pair $(i,\sigma)$ with $\sigma\in \{\up,\dn \}$ defines a spin orbital. The fermionic operator $c^\dagger_{i\sigma}$ ($c_{i\sigma}$) creates (annihilates) an electron in that spin orbital, and
$n_{i\sigma}=c^\dagger_{i\sigma}c_{i\sigma}$ measures the occupation number. We refer to each hopping term $c^\dagger_{i\sigma}c_{j\sigma}+c^\dagger_{j\sigma}c_{i\sigma}$ or, more loosely, its site pair $\langle i ,j \rangle$ as a \emph{bond} throughout.

For a 1D chain of $n$ sites, we order the $N = 2n$ spin orbitals with $n$ spin-up orbitals ($\sigma = \up$) followed by $n$ spin-down orbitals ($\sigma = \dn$).
Under this ordering, the Jordan--Wigner transformation~\cite{JordanWigner1928} maps the fermionic annihilation operators to
\begin{align}
c_{i\up} \mapsto
\frac{X_{i\up}+iY_{i\up}}{2}
\prod_{j=0}^{i-1} Z_{j\up}, \qquad
c_{i\dn}
\mapsto
\frac{X_{i\dn}+iY_{i\dn}}{2}
\left(\prod_{j=0}^{n-1} Z_{j\up}\right)
\left(\prod_{j=0}^{i-1} Z_{j\dn}\right).
\end{align}
Since the creation and annihilation operators within a bond $\langle i, i+1\rangle$ are always adjacent in this ordering, there is no intervening $Z$-string among them.
This yields the qubit Hamiltonian:
\begin{equation}
    H_{\rm 1D} =
    -\frac{t}{2}\sum_{i=0}^{n-2}\sum_{\sigma}
    \bigl( X_{i\sigma}X_{i+1,\sigma} +  Y_{i\sigma}Y_{i+1,\sigma}
    \bigr)
    -\frac{V}{4}\sum_{i=0}^{n-1}
    \bigl( Z_{i\up} + Z_{i\dn} - Z_{i\up}Z_{i\dn} \bigr)
    +
    \frac{nV}{4} I.
\label{eq:H1d}
\end{equation}
The last term only shifts all energies by a constant, which does not affect the eigenstates, so we omit it from here on.

For a 2D lattice of $m$ rows and $n$ columns, there are $mn$ sites and $N=2mn$ spin orbitals. We adopt the row-major ordering $ i = rn + c$ for a site in row $r$ and column $c$ as shown in \cref{fig:overview_e}. Horizontal neighbors remain adjacent, whereas vertical neighbors are $n$ sites apart. Hence, a vertical bond carries a Jordan--Wigner $Z$-string connecting the two endpoints, $Z^{(i, i+n)} = Z_{i+1} Z_{i+2}\cdots Z_{i+n-1}$. The Hamiltonian then becomes
\begin{equation}
    H_{\rm 2D} =    -\frac{t}{2}\sum_{\sigma}\sum_{\langle i,j\rangle}
    \bigl(
X_{i\sigma}Z^{(i,j)}_{\sigma}X_{j\sigma} +Y_{i\sigma}Z^{(i,j)}_{\sigma}Y_{j\sigma}
    \bigr)
    -\frac{V}{4}\sum_{i=0}^{mn-1}
    \bigl(
        Z_{i\up}
        +
        Z_{i\dn}
        -
        Z_{i\up}Z_{i\dn}
    \bigr) .
\label{eq:H2d}
\end{equation}
Notice that the lattice has a total of $N_b = m(n-1)+n(m-1) = 2mn-m-n$ bonds and, in our notation, $Z^{(i,i+1)}=I$.


\section{Preliminaries}\label{sec:prelim}

\subsection{Notation guide: marks, patterns, and stencils}\label{subsec:notation}

\tikzexternaldisable
\begin{table}[tb]
\centering\small
\setlength{\tabcolsep}{4pt}
\renewcommand{\arraystretch}{1.3}
\def\desc#1{\parbox[t]{0.62\textwidth}{\leftskip=0pt\rightskip=0pt\parfillskip=0pt plus 1fil\strut#1\strut}}
\begin{tabular}{@{}l l l@{}}
\toprule
\multicolumn{3}{@{}l}{\textit{Registers, marks, and stencils}}\\
\midrule
$X_\sigma$, $Z_\sigma$ & & \desc{Ancilla registers for spin $\sigma\in\{\up,\dn\}$, each with $\N$ ancillas. \\
Ancillas $X_{i,\sigma}$ and $Z_{i,\sigma}$ are paired with system qubit $q_{i\sigma}$.}\\
$X$-mark & \cellmark{cX}\;\;\gmark{gX} & \desc{$\ket{1}$ on $X_{i,\sigma}$.}\\
$Z$-mark & \cellmark{cZ}\;\;\gmark{gZ} & \desc{$\ket{1}$ on $Z_{i,\sigma}$.}\\
both marks & \cellY\;\;\gmark{gY} & \desc{$\ket{1}$ on $X_{i,\sigma}$ and $Z_{i,\sigma}$.}\\
$A$ & & \desc{Coin ancilla that labels $XX$ or $YY$ hopping, lattice only (\cref{subsec:coin}).}\\
stencil & & \desc{A complete pattern of marks across all registers, encoding one Pauli term.}\\
\midrule
\multicolumn{3}{@{}l}{\textit{Patterns in one register, drawn for $\N=8$ and $i=2$, with $n=4$ columns on the lattice (dark cells are marks)}}\\
\midrule
$\ket{e_i}$ & \patcells{2} & \desc{Single mark on site $i$; a Dicke state is a superposition of these patterns (\cref{subsec:primitives}).}\\
$\ket{p_i}$ & \patcells{2,3} & \desc{Pair of marks on sites $i$ and $i+1$ (\cref{subsec:primitives}).}\\
$\ket{t_i}$ & \patcells{2,3,4,5,6,7} & \desc{Tail of marks on sites $i,\ldots,\N-1$ (\cref{subsec:primitives}).}\\
$\ket{f_i}$ & \patcells{0,1,2} & \desc{Front of marks on sites $0,\ldots,i$ (\cref{subsec:primitives}).}\\
$\ket{h_i}$ & \patcells{2,3} & \desc{Horizontal bond, marks on sites $i$ and $i+1$; lattice only (\cref{subsec:sitebond}).}\\
$\ket{v_i}$ & \patcells{2,6} & \desc{Vertical bond, marks on sites $i$ and $i+n$; lattice only (\cref{subsec:sitebond}).}\\
$\ket{r_i}$ & \patcells{3,4,5} & \desc{Jordan--Wigner $Z$-string, marks on sites $i+1,\ldots,i+n-1$; lattice only (\cref{subsec:ropes}).}\\
$\ket{x \oplus y}$ & & \desc{Marks of patterns $x$ and $y$ combined by bit-wise addition.}\\
\midrule
\multicolumn{3}{@{}l}{\textit{Stencils of the Hubbard terms (registers not listed hold no marks)}}\\
\midrule
$X_{i\sigma}X_{i+1,\sigma}$ & & \desc{$\ket{p_i}_{X_\sigma}$}\\
$Y_{i\sigma}Y_{i+1,\sigma}$ & & \desc{$\ket{p_i}_{X_\sigma}\ket{p_i}_{Z_\sigma}$}\\
$X_{i\sigma}Z^{(i,i+n)}_\sigma X_{i+n,\sigma}$ & & \desc{$\ket{v_i}_{X_\sigma}\ket{r_i}_{Z_\sigma}$}\\
$Y_{i\sigma}Z^{(i,i+n)}_\sigma Y_{i+n,\sigma}$ & & \desc{$\ket{v_i}_{X_\sigma}\ket{v_i\oplus r_i}_{Z_\sigma}$}\\
$Z_{i\sigma}$ & & \desc{$\ket{e_i}_{Z_\sigma}$}\\
$Z_{i\up}Z_{i\dn}$ & & \desc{$\ket{e_i}_{Z_\up}\ket{e_i}_{Z_\dn}$}\\
\bottomrule
\end{tabular}
\caption{Notation glossary. The first group identifies the ancilla registers, marks, and stencils. Squares indicate mark registers as in \cref{fig:overview_b} or~\labelcref{fig:overview_d} and circles indicate lattice sites as in \cref{fig:overview_e}. The second group lists the basic mark patterns. The third group gives the stencils of different Hubbard terms. Horizontal hopping on the two-dimensional lattice has the same patterns as hopping on the one-dimensional chain, with $\ket{p_i}$ denoted $\ket{h_i}$ to distinguish bond orientation.}
\label{tab:notation}
\end{table}
\tikzexternalenable

We now introduce 
the notation used throughout the paper, summarized in \cref{tab:notation}. We also include the graphical notation that will be used in the next sections to represent the FOQCS-LCU circuits.
\begin{itemize}
\item \textbf{Number of sites}: in both one- and two-dimensional geometries, we define $\N$ as the number of sites. Specifically, $\N=n$ on a chain and $\N=mn$ on an $m\times n$ lattice, as visualized in \cref{fig:overview_b,fig:overview_e}.
\item \textbf{System qubits}: every spin orbital, labeled by its site $i\in\{0,\ldots,\N-1\}$ and spin $\sigma\in\{\up,\dn\}$, maps to a system qubit $q_{i\sigma}$, for a total of $2\N$ system qubits.
\item \textbf{Ancilla registers}: block encodings require ancillas. We organize them into four registers, $X_\up$, $X_\dn$, $Z_\up$, and $Z_\dn$, which separate the $X$ and $Z$ contributions for each spin. Each is composed of $\N$ qubits, as shown in \cref{fig:overview_a,fig:overview_d}. The ancillas $X_{i,\sigma}$ and $Z_{i,\sigma}$ are paired with the system qubit $q_{i\sigma}$.
\item \textbf{Marks}: an ancilla in the state $\ket{1}$ carries a \emph{mark}. An $X$-mark on $X_{i,\sigma}$ corresponds to a Pauli $X$ acting on $q_{i\sigma}$, and a $Z$-mark on $Z_{i,\sigma}$ corresponds to a Pauli $Z$. When both marks are present on the same ancilla, the resulting operator is $XZ=-iY$, \emph{i.e.}, a Pauli $Y$ up to a phase.
\item \textbf{Patterns}: within each ancilla register, several mark patterns recur throughout our constructions. We reserve $\ket{e_i}$ for a single mark, $\ket{p_i}$ an adjacent pair of marks, $\ket{t_i}$ a tail of marks, and $\ket{f_i}$ a front of marks. A subscript indicates the register holding a pattern, as in $\ket{p_i}_{X_\sigma}$.
\item \textbf{Stencils}: we refer to a computational-basis state of the four ancilla registers as a \emph{stencil}, representing a complete pattern of marks encoding a single Pauli string, as shown in \cref{fig:overview_c,fig:overview_f}.
\end{itemize}

\subsection{FOQCS-LCU block encoding for Fermi--Hubbard}

FOQCS-LCU~\cite{FOQCS2025} block-encodes a linear combination of Pauli strings using a constant-depth SELECT oracle. Its basic idea is to represent each Pauli string directly through its check-matrix representation~\cite{AaronsonGottesman2004}, rather than assigning it a binary index. In this representation, any Pauli string on $n_q$ qubits can be written, up to a phase, as
\begin{equation}
P = \bigotimes_{j=0}^{n_q-1} X_j^{x_j} Z_j^{z_j}, \qquad x, z \in \{0,1\}^{n_q},
    \label{eq:check_matrix}
\end{equation}
where $x_j = 1$ indicates that an $X$ acts on qubit $j$, and $z_j = 1$ that a $Z$ acts on it. Each single-qubit Pauli is therefore identified by two bits: $I \leftrightarrow (0,0)$, $X \leftrightarrow (1,0)$, $Z \leftrightarrow (0,1)$, and $Y \leftrightarrow (1,1)$, where the last correspondence follows from $XZ = -iY$. FOQCS-LCU stores the $x$ and $z$ bitstrings in two ancilla registers, an $X$ register and a $Z$ register, with one ancilla of each type paired with every system qubit.

The Hamiltonians in \cref{eq:H1d,eq:H2d} are already expressed in the Pauli basis and can therefore be encoded directly using this construction. Compared with the spin Hamiltonians considered in \cite{FOQCS2025}, we further split each ancilla register into two registers, one for each spin direction. For the chain, the $2n$ system qubits are thus paired with $4n$ ancillas, forming four $n$-qubit registers: $X_\up$, $X_\dn$, $Z_\up$, and $Z_\dn$. For the $m \times n$ lattice, each register contains $mn$ qubits, and one additional coin ancilla brings the total to $4mn+1$ ancillas, in addition to the $2mn$ system qubits. In both geometries, these registers suffice for a PREPARE of logarithmic depth (\cref{sec:1d,sec:2d}), and SELECT consists of two parallel layers of CNOTs and CZs, with no T gates required. The resulting circuits are summarized in \cref{fig:overview_a,fig:overview_d}.

An important feature of FOQCS-LCU is that SELECT is independent of the Hamiltonian: its structure depends only on the number of system qubits, not on which Pauli strings appear or their coefficients. All Hamiltonian-dependent information is instead encoded in the state preparation. To this end, we define two distinct preparation oracles, $\PR$ and $\PL$:
\begin{align}
\PR \ket{0^{a}} &= \sum_k e^{i\arg(\alpha_k)}
\sqrt{\frac{\lvert \alpha_k \rvert}{\Nrm}}\,
\ket{\mathrm{stencil}_k}, & \PL \ket{0^{a}} &= \sum_k \sqrt{\frac{\lvert \alpha_k \rvert}{\Nrm}}\,
\ket{\mathrm{stencil}_k},
\label{eq:stencil_prepare}
\end{align}
where $a$ is the number of ancillas, $\ket{\mathrm{stencil}_k}$ encodes the Pauli string $P_k$, and $\Nrm = \sum_k \lvert \alpha_k \rvert$. The main goal of this paper is to construct these oracles efficiently, with circuit depth growing only logarithmically with the number of sites.

Finally, FOQCS-LCU retains the same normalization factor as standard LCU \cite{ChildsWiebe2012}. Assuming uniform hopping amplitudes $t$ and interaction strengths $V$, the normalization factors for the one- and two-dimensional systems are
\begin{align}
    \Nrm_{\rm 1} &=
    2(n-1) \lvert t \rvert + \frac{3}{4} n \lvert V \rvert,
    &
    \Nrm_{\rm 2} &=
    2N_b \lvert t \rvert + \frac{3}{4} mn \lvert V \rvert,
    \label{eq:norms}
\end{align}
where $N_b = 2mn-m-n$ is the number of bonds in the $m \times n$ lattice.

\subsection{Circuit primitives in logarithmic depth}\label{subsec:primitives}

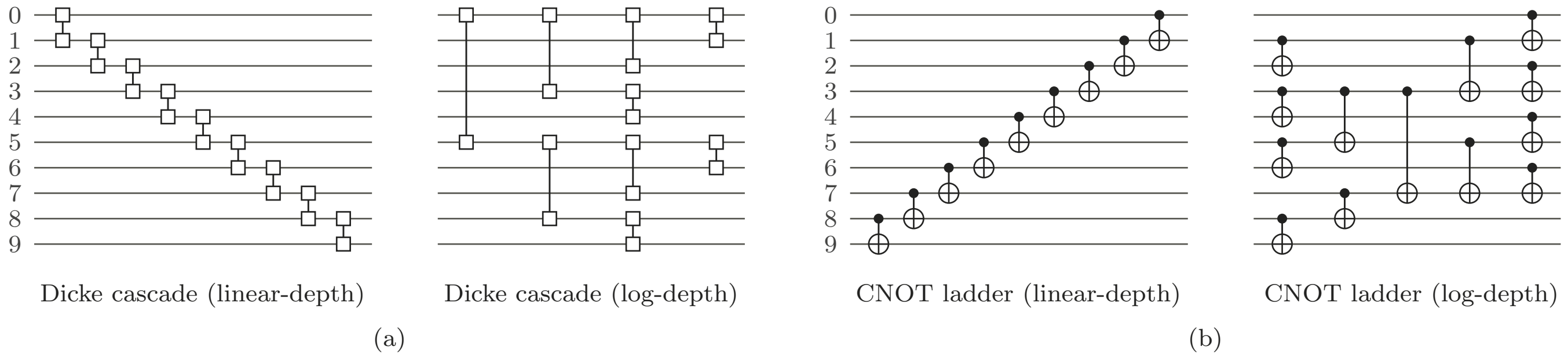
\begin{figure*}[t]
\centering
\resizebox{\textwidth}{!}{%
\begin{tikzpicture}[x=1cm,y=1cm]
\begin{scope}[y=0.29cm]
  \foreach \q in {0,...,9} {\draw[wire] (0,-\q) -- (3.85,-\q); \node[font=\footnotesize, text=ink!85, anchor=east] at (-0.03,-\q) {$\q$};}
  \foreach \q in {0,...,8} {\pgfmathtruncatemacro{\t}{\q+1} \glink{0.325+\q*0.4}{-\q}{-\t}}
  \node[lbl] at (1.92,-11.0) {Dicke cascade (linear-depth)};
  \begin{scope}[shift={(4.6,0)}]
    \foreach \q in {0,...,9} \draw[wire] (0,-\q) -- (3.5,-\q);
    \glink{0.325}{0}{-5}
    \glink{1.275}{0}{-3} \glink{1.275}{-5}{-8}
    \glink{2.225}{0}{-2} \glink{2.225}{-3}{-4} \glink{2.225}{-5}{-7} \glink{2.225}{-8}{-9}
    \glink{3.175}{0}{-1} \glink{3.175}{-5}{-6}
    \node[lbl] at (1.75,-11.0) {Dicke cascade (log-depth)};
  \end{scope}
  \node[lbl] at (4.05,-12.75) {\subfiglabel{1}{fig:logdepth_a}(a)};
\end{scope}
\begin{scope}[shift={(9.3,0)}, y=0.29cm]
  \foreach \q in {0,...,9} {\draw[wire] (0,-\q) -- (3.85,-\q); \node[font=\footnotesize, text=ink!85, anchor=east] at (-0.03,-\q) {$\q$};}
  \foreach \c [count=\x from 1] in {8,7,6,5,4,3,2,1,0} {\pgfmathtruncatemacro{\t}{\c+1} \cnot{\x*0.4-0.075}{-\c}{-\t}}
  \node[lbl] at (1.92,-11.0) {CNOT ladder (linear-depth)};
  \begin{scope}[shift={(4.6,0)}]
    \foreach \q in {0,...,9} \draw[wire] (0,-\q) -- (3.5,-\q);
    \foreach \l/\c/\t in {1/8/9,1/1/2,1/3/4,1/5/6, 2/7/8,2/3/5, 3/3/7, 4/1/3,4/5/7, 5/0/1,5/2/3,5/4/5,5/6/7} {\cnot{\l*0.7125-0.3875}{-\c}{-\t}}
    \node[lbl] at (1.8,-11.0) {CNOT ladder (log-depth)};
  \end{scope}
  \node[lbl] at (4.05,-12.75) {\subfiglabel{2}{fig:logdepth_b}(b)};
\end{scope}
\end{tikzpicture}}
\caption{Logarithmic-depth modules shown next to their linear-depth counterparts. (a)~Uniform Dicke state $\ket{D_1^{10}}$ on $10$ qubits. A linear cascade of $\RBS$ or $\Gamma$ gates passes an excitation down the qubit register one qubit at a time (depth 9), while a binary-tree Dicke implementation splits the excitation between halves of the register at successive tree levels (depth 4). (b)~Stride-1 CNOT ladder $CL_1$ on $10$ qubits. A linear ladder applies the CNOTs one at a time (depth 9). By contrast, a divide-and-conquer ladder implementation groups non-overlapping CNOTs into parallel layers and repeats recursively on the CNOTs left (depth 5). 
}
\label{fig:logdepth}
\end{figure*}

The $\PR$ and $\PL$ oracles constructed in the following sections draw repeatedly on a core set of circuit primitives, which we collect here: (\emph{i}) beam splitters, which split an excitation between two qubits; (\emph{ii}) Dicke states, which create the initial superpositions of stencil locations; and (\emph{iii}) CNOT ladders, which reshape them into the patterns of our Hubbard stencils. Both Dicke-state preparation and CNOT ladders are naturally written as staircases of gates, which have linear depth. For each of them, we also summarize a recursive implementation of logarithmic depth that requires no additional qubits, and \cref{fig:logdepth} compares these circuits with their sequential counterparts. Since the recursive constructions double the interaction range at each level, they assume all-to-all qubit connectivity, which enables log-depth parallelization.

\subsubsection{Beam splitter}
We need a gate that coherently splits a single mark, that is, a single excitation, between two qubits. A natural choice is the reconfigurable beam splitter (RBS)~\cite{Campos1989} on qubits $(i,j)$,
\begin{align}
\RBS(\theta) =
\begin{bmatrix}
1 & 0 & 0 & 0\\
0 & \cos{(\theta/2)} & \sin{(\theta/2)} & 0\\
0 & -\sin{(\theta/2)} & \cos{(\theta/2)} & 0\\
0 & 0 & 0 & 1
\end{bmatrix}
 =
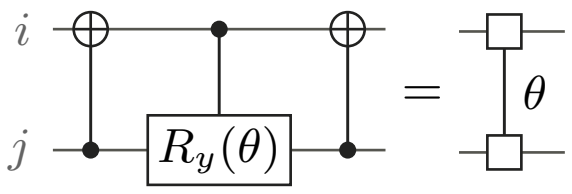
\begin{tikzpicture}[x=1cm, y=1cm, baseline={([yshift=-0.6ex]current bounding box.center)}]
  \draw[wire] (0,0) -- (2.2,0);
  \draw[wire] (0,-0.8) -- (2.2,-0.8);
  \node[font=\small, text=ink!70, anchor=east] at (-0.02,0) {$i$};
  \node[font=\small, text=ink!70, anchor=east] at (-0.02,-0.8) {$j$};
  \cnot{0.25}{-0.8}{0}
  \draw[ink, line width=0.55pt] (1.1,0) -- (1.1,-0.8); \fill[ink] (1.1,0) circle (1.6pt);
  \node[gbox, font=\small, minimum height=0.46cm] at (1.1,-0.8) {$R_y(\theta)$};
  \cnot{1.95}{-0.8}{0}
\end{tikzpicture}
=
\begin{tikzpicture}[x=1cm, y=1cm, baseline={([yshift=-0.6ex]current bounding box.center)}]
  \draw[wire] (0,0) -- (0.7,0);
  \draw[wire] (0,-0.8) -- (0.7,-0.8);
  \draw[ink, line width=0.55pt] (0.3,0) -- (0.3,-0.8);
  \node[sq, minimum size=6.4pt] at (0.3,0) {}; \node[sq, minimum size=6.4pt] at (0.3,-0.8) {};
  \node[font=\small, anchor=west, inner sep=1pt] at (0.38,-0.4) {$\theta$};
\end{tikzpicture}~,
\label{eq:rbs}
\end{align}
written in the $(i,j)$ computational basis. The RBS leaves $\ket{00}$ and $\ket{11}$ unchanged and rotates
$\mathrm{span}\{\ket{01},\ket{10}\}$ by angle $\theta/2$. It is compatible with two-qubit operations available across practical quantum devices. On trapped-ion
processors, it can be compiled into native M{\o}lmer-S{\o}rensen
interactions~\cite{Johri2021}, whereas superconducting transmons support
analogous iSWAP-type exchange gates~\cite{Wei2024}.

In our circuits, qubit $j$ always starts in $\ket{0}$. Consequently, the first CNOT of the RBS, controlled by $j$, then acts trivially and can be dropped, which gives the gate
\begin{align}
\Gamma(\theta) =
\begin{bmatrix}
1 & 0 & 0 & 0\\
0 & 0 & \sin(\theta/2) & \cos(\theta/2)\\
0 & 0 & \cos(\theta/2) & -\sin(\theta/2)\\
0 & 1 & 0 & 0
\end{bmatrix} 
= 
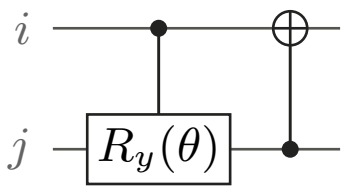
\begin{tikzpicture}[x=1cm, y=1cm, baseline={([yshift=-0.6ex]current bounding box.center)}]
  \draw[wire] (-0.15,0) -- (1.75,0);
  \draw[wire] (-0.15,-0.8) -- (1.75,-0.8);
  \node[font=\small, text=ink!70, anchor=east] at (-0.17,0) {$i$};
  \node[font=\small, text=ink!70, anchor=east] at (-0.17,-0.8) {$j$};
  \draw[ink, line width=0.55pt] (0.55,0) -- (0.55,-0.8); \fill[ink] (0.55,0) circle (1.6pt);
  \node[gbox, font=\small, minimum height=0.46cm] at (0.55,-0.8) {$R_y(\theta)$};
  \cnot{1.42}{-0.8}{0}
\end{tikzpicture}~.
\label{eq:Gamma_mat}
\end{align}

\begin{lemma}[$\Gamma$ implements a beam splitter]\label{lem:rbs}
When qubit $j$ is initialized in $\ket{0}$, $\Gamma(\theta)$ is equivalent to $\RBS(\theta)$:
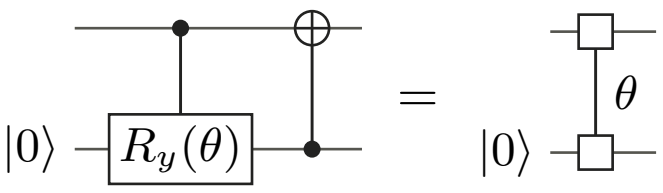
\begin{align}
\begin{tikzpicture}[x=1cm, y=1cm, baseline={([yshift=-0.6ex]current bounding box.center)}]
  \draw[wire] (-0.15,0) -- (1.75,0);
  \draw[wire] (-0.15,-0.8) -- (1.75,-0.8);
  \node[font=\small, anchor=east, inner sep=1pt] at (-0.21,-0.8) {$\ket{0}$};
  \draw[ink, line width=0.55pt] (0.55,0) -- (0.55,-0.8); \fill[ink] (0.55,0) circle (1.6pt);
  \node[gbox, font=\small, minimum height=0.46cm] at (0.55,-0.8) {$R_y(\theta)$};
  \cnot{1.42}{-0.8}{0}
\end{tikzpicture}
~=~
\begin{tikzpicture}[x=1cm, y=1cm, baseline={([yshift=-0.6ex]current bounding box.center)}]
  \draw[wire] (0,0) -- (0.7,0);
  \draw[wire] (0,-0.8) -- (0.7,-0.8);
  \node[font=\small, anchor=east, inner sep=1pt] at (-0.06,-0.8) {$\ket{0}$};
  \draw[ink, line width=0.55pt] (0.3,0) -- (0.3,-0.8);
  \node[sq, minimum size=6.4pt] at (0.3,0) {}; \node[sq, minimum size=6.4pt] at (0.3,-0.8) {};
  \node[font=\small, anchor=west, inner sep=1pt] at (0.38,-0.4) {$\theta$};
\end{tikzpicture}~.
\label{eq:gamma_rbs}
\end{align}
\end{lemma}
\begin{proof}
Both map $\ket{00} \mapsto \ket{00}$ and $\ket{10} \mapsto \cos{(\theta/2)}\ket{10} + \sin{(\theta/2)}\ket{01}$.
Moreover, the first CNOT of \cref{eq:rbs} is controlled by $j$, which is in $\ket{0}$, so it acts as the identity.
\end{proof}

Furthermore, when the target qubit of a $\CRy(\theta)$ gate is $\ket{0}$, we can implement it with a single CNOT.

\begin{lemma}[Controlled rotation on restricted inputs]\label{lem:cheap}
Suppose that the target qubit is in $\ket{0}$ whenever the control qubit is in
$\ket{1}$. On this input subspace,
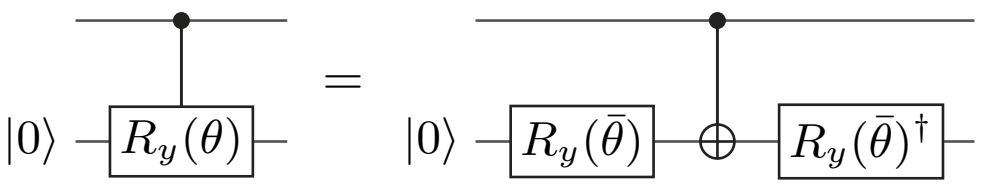
\begin{align}
\begin{tikzpicture}[x=1cm, y=1cm, baseline={([yshift=-0.6ex]0,-0.4)}]
\draw[wire] (-0.15,0) -- (1.25,0);
\draw[wire] (-0.15,-0.8) -- (1.25,-0.8);
\node[font=\small, anchor=east, inner sep=1pt] at (-0.21,-0.8) {$\ket{0}$};
\draw[ink, line width=0.55pt] (0.55,0) -- (0.55,-0.8); \fill[ink] (0.55,0) circle (1.6pt);
\node[gbox, font=\small, minimum height=0.46cm] at (0.55,-0.8) {$R_y(\theta)$};
\end{tikzpicture}
~=~
\begin{tikzpicture}[x=1cm, y=1cm, baseline={([yshift=-0.6ex]0,-0.4)}]
\draw[wire] (0,0) -- (3.3,0);
\draw[wire] (0,-0.8) -- (3.3,-0.8);
\node[font=\small, anchor=east, inner sep=1pt] at (-0.06,-0.8) {$\ket{0}$};
\node[gbox, font=\small, minimum height=0.46cm] at (0.705,-0.8) {$R_y(\bar{\theta})$};
\cnot{1.6}{0}{-0.8}
\node[gbox, font=\small, minimum height=0.46cm] at (2.550,-0.8) {$R_y(\bar{\theta})^{\dagger}$};
\end{tikzpicture}~~,
\qquad
\bar{\theta}=\frac{\pi-\theta}{2}.
\label{eq:cheap_cry}
\end{align}
\end{lemma}

\begin{proof}
In the control-$\ket{0}$ branch, the two rotations cancel. In the control-$\ket{1}$ branch, the target is $\ket{0}$ and
\begin{align}
R_y(\bar{\theta})^{\dagger} X R_y(\bar{\theta})\ket{0}
= R_y(-2\bar{\theta})\ket{1}
= \cos(\theta/2) \ket{0} + \sin(\theta/2) \ket{1},
\end{align}
matching the action of $\CRy(\theta)$.
\end{proof}

The same input condition holds for every other controlled rotation in our circuits, so \cref{lem:cheap} applies to all of them.
Therefore, a $\Gamma(\theta)$ gate costs two CNOTs and two rotations by $\bar\theta = (\pi-\theta)/2$. These rotations are exact in Clifford + T when $\bar\theta$ is
a multiple of $\pi/4$, in particular for $\theta = \pm\pi/2$.  In the Dicke-state preparation below, either gate can split a mark: we draw and count our circuits with $\Gamma(\theta)$, which is cheaper in Clifford + T, while $\RBS(\theta)$ suits devices with native exchange interactions.

\subsubsection{Dicke states}
Let $\ket{e_i} = \ket{0\cdots010\cdots0}$ be the state of an $k$-qubit register with a single mark on qubit $i$. A single-excitation Dicke state~\cite{Dicke1954} is a superposition of these states,
\begin{align}
\ket{\Dk{k}{1}(w)} = \sum_{i=0}^{k-1} w_i\ket{e_i}, \qquad \sum_{i=0}^{k-1} w_i^2 = 1,
\label{eq:weighted_dicke}
\end{align}
with real amplitudes $w_i$. In our constructions, these amplitudes encode the couplings of the Hamiltonian.

The simplest way to prepare \cref{eq:weighted_dicke} is a staircase of beam-splitter rotations acting on $\ket{e_0}$ ~\cite{Bartschi2019}:

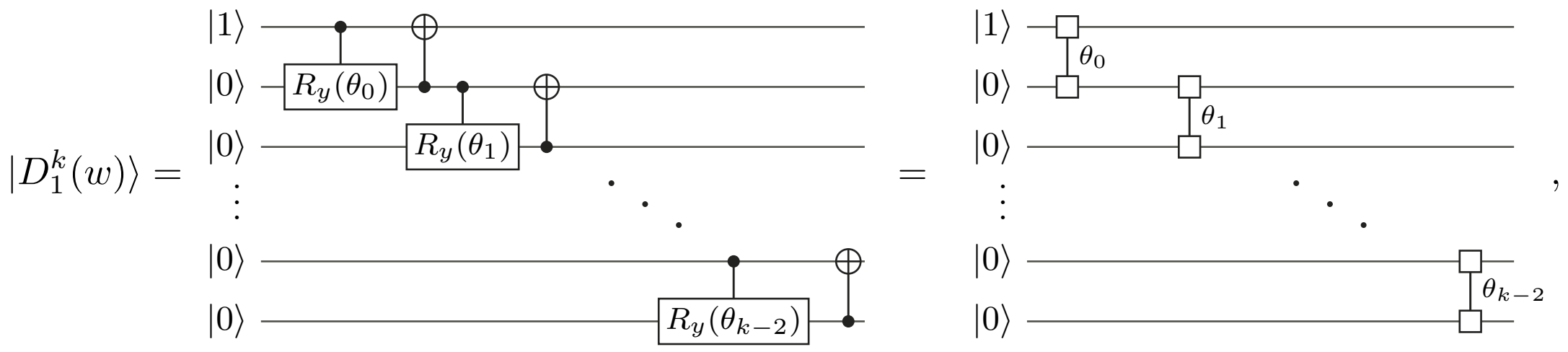
\begin{align}
\ket{\Dk{k}{1}(w)}
=
\begin{tikzpicture}[x=1cm, y=1cm, baseline={([yshift=-0.6ex]current bounding box.center)}]
\foreach \y/\k in {0/1, -0.55/0, -1.1/0, -2.15/0, -2.7/0} {
\draw[wire] (0.05,\y) -- (5.587,\y);
\node[font=\small, anchor=east] at (0.05,\y) {$\ket{\k}$};}
\node[font=\small, inner sep=0pt] at (-0.17,-1.5) {$\vdots$};
\draw[ink, line width=0.55pt] (0.78,0) -- (0.78,-0.55); \fill[ink] (0.78,0) circle (1.6pt);
\node[gbox] at (0.78,-0.55) {$R_y(\theta_0)$};
\cnot{1.55}{-0.55}{0}
\draw[ink, line width=0.55pt] (1.9,-0.55) -- (1.9,-1.1); \fill[ink] (1.9,-0.55) circle (1.6pt);
\node[gbox] at (1.9,-1.1) {$R_y(\theta_1)$};
\cnot{2.67}{-1.1}{-0.55}
\draw[ink, line width=0.55pt] (4.385,-2.15) -- (4.385,-2.7); \fill[ink] (4.385,-2.15) circle (1.6pt);
\node[gbox] at (4.385,-2.7) {$R_y(\theta_{k-2})$};
\cnot{5.437}{-2.7}{-2.15}
\fill[ink] (3.264,-1.433) circle (0.75pt); \fill[ink] (3.573,-1.625) circle (0.75pt); \fill[ink] (3.882,-1.817) circle (0.75pt);
\end{tikzpicture}
\;\;=\;\;
\begin{tikzpicture}[x=1cm, y=1cm, baseline={([yshift=-0.6ex]current bounding box.center)}]
\foreach \y/\k in {0/1, -0.55/0, -1.1/0, -2.15/0, -2.7/0} {
\draw[wire] (0.05,\y) -- (4.516,\y);
\node[font=\small, anchor=east] at (0.05,\y) {$\ket{\k}$};}
\node[font=\small, inner sep=0pt] at (-0.17,-1.5) {$\vdots$};
\draw[ink, line width=0.55pt] (0.42,0) -- (0.42,-0.55);
\node[sq, minimum size=5.6pt] at (0.42,0) {}; \node[sq, minimum size=5.6pt] at (0.42,-0.55) {};
\node[font=\scriptsize, anchor=west, inner sep=1pt] at (0.48,-0.275) {$\theta_0$};
\draw[ink, line width=0.55pt] (1.54,-0.55) -- (1.54,-1.1);
\node[sq, minimum size=5.6pt] at (1.54,-0.55) {}; \node[sq, minimum size=5.6pt] at (1.54,-1.1) {};
\node[font=\scriptsize, anchor=west, inner sep=1pt] at (1.6,-0.825) {$\theta_1$};
\draw[ink, line width=0.55pt] (4.116,-2.15) -- (4.116,-2.7);
\node[sq, minimum size=5.6pt] at (4.116,-2.15) {}; \node[sq, minimum size=5.6pt] at (4.116,-2.7) {};
\node[font=\scriptsize, anchor=west, inner sep=1pt] at (4.176,-2.425) {$\theta_{k-2}$};
\fill[ink] (2.519,-1.433) circle (0.75pt); \fill[ink] (2.828,-1.625) circle (0.75pt); \fill[ink] (3.137,-1.817) circle (0.75pt);
\end{tikzpicture},
\label{eq:dicke_cascade}
\end{align}
with
\begin{align}
\cos \left( \theta_j/2 \right)
=
\frac{w_j}
{\sqrt{\sum_{\ell=j}^{k - 1} w_\ell^2}},
\qquad
j=0, \ldots, k - 2.
\label{eq:dicke_angles}
\end{align}
At each step, the rotation fixes the amplitude $w_j$ on $\ket{e_j}$ and passes the remaining amplitude to $\ket{e_{j+1}}$. Because each rotation must wait for the previous one, the cascade has depth $O(k)$.
 
The depth can be reduced by arranging the same rotations as a binary tree~\cite{Johri2021,Bartschi2022}. At each level, the tree divides the amplitude between two disjoint blocks of qubits, so that all gates at a given level can run in parallel. This compresses the depth to $O(\log k)$ without extra ancillas.
 
\begin{lemma}[Beam-splitter tree]\label{lem:tree}
Let $w \in \mathbb{R}^{k}$ be a real unit vector. For any block $\mathcal{B}$ of qubits, define its weight score
\begin{align}
s(\mathcal{B}) =
\begin{cases}
w_i & \mathcal{B} =\{i\}, \\[3pt]
\displaystyle \left( \sum\nolimits_{i \in \mathcal{B}} w_i^2 \right)^{1/2} & {\rm otherwise}.
\end{cases}
\end{align}
Divide the register into a left block $\mathcal{B}_L$ of $\lceil k/2\rceil$ qubits and a right block $\mathcal{B}_R$ of $\lfloor k/2\rfloor$ qubits. Apply $\Gamma(\phi)$, or equivalently $\RBS(\phi)$, to the first qubit of $\mathcal{B}_L$ and the first qubit of $\mathcal{B}_R$, with splitting angle
\begin{align}
\cos(\phi/2)
=
\frac{s(\mathcal{B}_L)}{\sqrt{s(\mathcal{B}_L)^2+s(\mathcal{B}_R)^2}},
\qquad
\sin(\phi/2)
=
\frac{s(\mathcal{B}_R)}{\sqrt{s(\mathcal{B}_L)^2+s(\mathcal{B}_R)^2}},
\label{eq:treeangle}
\end{align}
and recursively apply the same construction within $\mathcal{B}_L$ and $\mathcal{B}_R$. The resulting tree contains $k-1$ gates arranged in $\lceil\log_2 k\rceil$ layers, and maps $\ket{e_0}$ to $\sum_{i=0}^{k -1 } w_i\ket{e_i}$ and $\ket{0^{k}}$ to $\ket{0^{k}}$.
\end{lemma}
 
\begin{proof}
Suppose the amplitude entering a block $\mathcal{B}_L \cup \mathcal{B}_R$ is $\sqrt{s(\mathcal{B}_L)^2+s(\mathcal{B}_R)^2}$ and sits on the first qubit of $\mathcal{B}_L$. By \cref{eq:treeangle}, the gate leaves amplitude $s(\mathcal{B}_L)$ on the first qubit of $\mathcal{B}_L$ and transfers amplitude $s(\mathcal{B}_R)$ to the first qubit of $\mathcal{B}_R$, which is initially in $\ket{0}$. Repeating this recursively splits the amplitude within each block. Since disjoint blocks are handled in parallel, after $\lceil\log_2 k \rceil$ levels every qubit $i$ carries the target amplitude $w_i$. The scores of non-singleton blocks are nonnegative, so the signs of the $w_i$ enter only at the leaves. Finally, $\RBS(\phi) \ket{00} = \ket{00}$, so the state $\ket{0^{k}}$ is left invariant.
\end{proof}
 
For a balanced Dicke state, the splitting angle depends only on the sizes of the two child blocks,
\begin{align}
    \cos(\phi/2) = \sqrt{\frac{\lvert \mathcal{B}_L \rvert}{\lvert \mathcal{B}_L \rvert + \lvert \mathcal{B}_R \rvert}}.
\end{align}
If $k$ is a power of two, every split is even, with $\phi=\pi/2$. Since the target qubit of each $\Gamma$ starts in $\ket{0}$, its controlled-$R_y$ can be implemented with a single CNOT and two single-qubit $R_y$ rotations, so each $\Gamma$ uses two CNOTs. For $\phi=\pi/2$, these two rotations are $R_y(\pm\pi/4)$, which cost one T gate each, so no arbitrary rotation needs to be synthesized. The tree therefore uses $2(k-1)$ CNOTs and $2(k-1)$ T gates, with CNOT depth and T-depth both equal to $2\lceil\log_2 k \rceil$, and requires no ancillas.

\subsubsection{CNOT ladders}
\label{subsec:ladders}

While a Dicke state places a single mark across a register, our Hubbard bond stencils also entail pairs of neighboring marks and contiguous strings of marks. CNOT ladders turn the first into the second. On an $k$-qubit register, we use the stride-1 ladder $CL_1$ and its three variants:
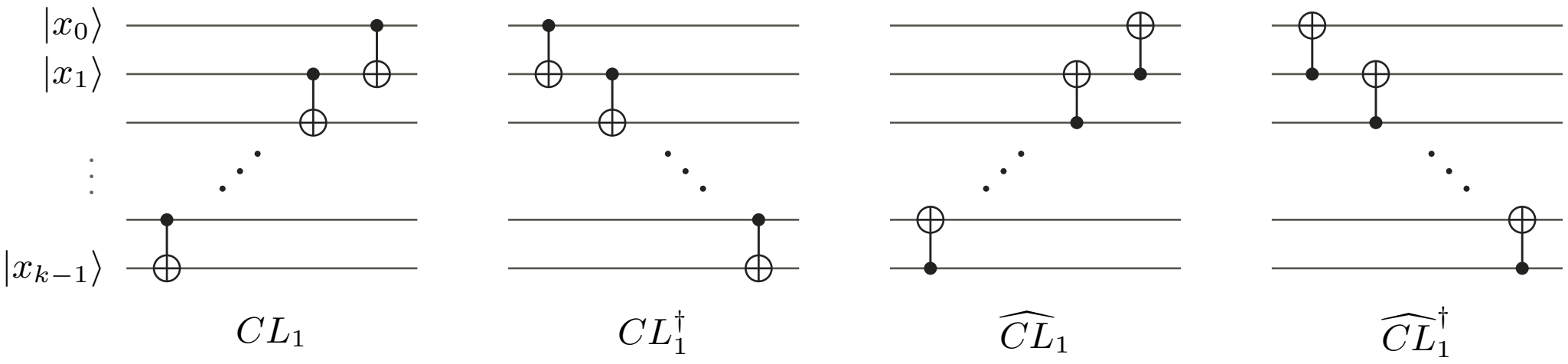
\begin{align}
\begin{tikzpicture}[x=1cm, y=1cm, baseline={([yshift=-0.6ex]current bounding box.center)}]
  \node[font=\small, anchor=east] at (-0.06,0) {$\ket{x_{0}}$};
  \node[font=\small, anchor=east] at (-0.06,-0.42) {$\ket{x_{1}}$};
  \node[font=\small, anchor=east] at (-0.06,-2.1) {$\ket{x_{k -1}}$};
  \node[font=\footnotesize, text=ink!70, inner sep=0pt] at (-0.3,-1.2) {$\vdots$};
  \foreach \y in {0,-0.42,-0.84,-1.68,-2.1} \draw[wire] (0,\y) -- (2.515,\y);
  \cnot{0.35}{-1.68}{-2.1}
  \cnot{1.615}{-0.42}{-0.84}
  \cnot{2.165}{0}{-0.42}
  \fill[ink] (1.134,-1.109) circle (0.75pt); \fill[ink] (0.982,-1.26) circle (0.75pt); \fill[ink] (0.831,-1.411) circle (0.75pt);
  \node[font=\small] at (1.258,-2.65) {$CL_1$};
  \foreach \y in {0,-0.42,-0.84,-1.68,-2.1} \draw[wire] (3.3,\y) -- (5.815,\y);
  \cnot{3.65}{0}{-0.42}
  \cnot{4.2}{-0.42}{-0.84}
  \cnot{5.465}{-1.68}{-2.1}
  \fill[ink] (4.681,-1.109) circle (0.75pt); \fill[ink] (4.833,-1.26) circle (0.75pt); \fill[ink] (4.984,-1.411) circle (0.75pt);
  \node[font=\small] at (4.558,-2.65) {$CL_1^\dagger$};
  \foreach \y in {0,-0.42,-0.84,-1.68,-2.1} \draw[wire] (6.6,\y) -- (9.115,\y);
  \cnot{6.95}{-2.1}{-1.68}
  \cnot{8.215}{-0.84}{-0.42}
  \cnot{8.765}{-0.42}{0}
  \fill[ink] (7.734,-1.109) circle (0.75pt); \fill[ink] (7.582,-1.26) circle (0.75pt); \fill[ink] (7.431,-1.411) circle (0.75pt);
  \node[font=\small] at (7.858,-2.65) {$\widehat{CL}_1$};
  \foreach \y in {0,-0.42,-0.84,-1.68,-2.1} \draw[wire] (9.9,\y) -- (12.415,\y);
  \cnot{10.25}{-0.42}{0}
  \cnot{10.8}{-0.84}{-0.42}
  \cnot{12.065}{-2.1}{-1.68}
  \fill[ink] (11.281,-1.109) circle (0.75pt); \fill[ink] (11.433,-1.26) circle (0.75pt); \fill[ink] (11.584,-1.411) circle (0.75pt);
  \node[font=\small] at (11.158,-2.65) {$\widehat{CL}_1^\dagger$};
\end{tikzpicture}
\label{eq:CL1}
\end{align}
Here, $CL_1^\dagger$ applies the gates of $CL_1$ in reverse order, $\widehat{CL}_1$ swaps their controls and targets, and $\widehat{CL}_1^\dagger$ does both. With $k-1$ CNOTs, $CL_1$ replaces each bit by its sum modulo 2 with the preceding bit,
\begin{align}
    (x_0, x_1, \ldots, x_{k-1})
    \mapsto
    (x_0,\,
    x_0 \oplus x_1,\,
    x_1 \oplus x_2,\,
    \ldots,\,
    x_{k-2} \oplus x_{k-1}).
    \label{eq:CL1_map}
\end{align}
Applied to a single mark $\ket{e_i}$, the ladders give the patterns our stencils are built from, shown here for $k = 8$ and $i = 3$:
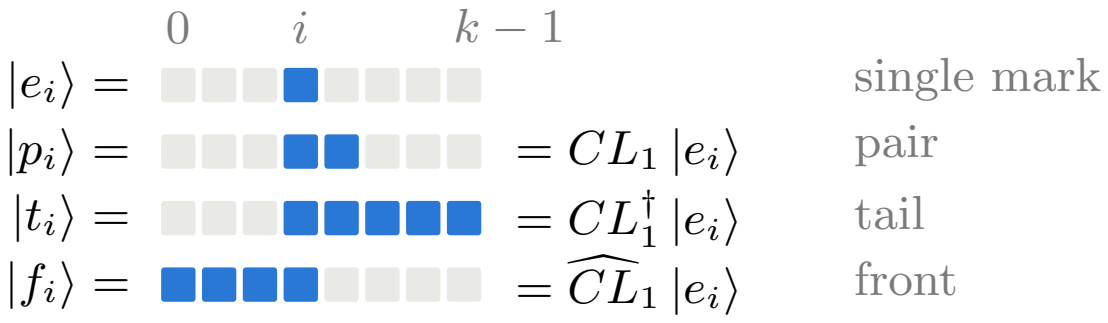
\begin{align}
\begin{tikzpicture}[x=1cm, y=1cm, baseline={([yshift=-0.6ex]current bounding box.center)}]
  \foreach \k in {0,...,7} \fill[cellE, rounded corners=0.6pt] ({\k*0.27},-0.113) rectangle ++(0.227,0.227);
  \foreach \k in {3} \fill[cX, rounded corners=0.6pt] ({\k*0.27},-0.113) rectangle ++(0.227,0.227);
  \node[font=\small, anchor=east] at (-0.08,0) {$\ket{e_i}=$};
  \node[font=\small, text=ink!60, anchor=west] at (4.46,0.04) {single mark};
  \foreach \k in {0,...,7} \fill[cellE, rounded corners=0.6pt] ({\k*0.27},-0.553) rectangle ++(0.227,0.227);
  \foreach \k in {3,4} \fill[cX, rounded corners=0.6pt] ({\k*0.27},-0.553) rectangle ++(0.227,0.227);
  \node[font=\small, anchor=east] at (-0.08,-0.44) {$\ket{p_i}=$};
  \node[font=\small, anchor=west] at (2.22,-0.44) {$= CL_1 \ket{e_i}$};
  \node[font=\small, text=ink!60, anchor=west] at (4.46,-0.40) {pair};
  \foreach \k in {0,...,7} \fill[cellE, rounded corners=0.6pt] ({\k*0.27},-0.993) rectangle ++(0.227,0.227);
  \foreach \k in {3,4,5,6,7} \fill[cX, rounded corners=0.6pt] ({\k*0.27},-0.993) rectangle ++(0.227,0.227);
  \node[font=\small, anchor=east] at (-0.08,-0.88) {$\ket{t_i}=$};
  \node[font=\small, anchor=west] at (2.22,-0.88) {$= CL_1^{\dagger} \ket{e_i}$};
  \node[font=\small, text=ink!60, anchor=west] at (4.46,-0.84) {tail};
  \foreach \k in {0,...,7} \fill[cellE, rounded corners=0.6pt] ({\k*0.27},-1.433) rectangle ++(0.227,0.227);
  \foreach \k in {0,1,2,3} \fill[cX, rounded corners=0.6pt] ({\k*0.27},-1.433) rectangle ++(0.227,0.227);
  \node[font=\small, anchor=east] at (-0.08,-1.32) {$\ket{f_i}=$};
  \node[font=\small, anchor=west] at (2.22,-1.32) {$= \widehat{CL}_1 \ket{e_i}$};
  \node[font=\small, text=ink!60, anchor=west] at (4.46,-1.28) {front};
  \node[font=\small, text=ink!60] at (0.113,0.383) {$0$};
  \node[font=\small, text=ink!60] at (0.923,0.383) {$i$};
  \node[font=\small, text=ink!60] at (2.303,0.383) {$k-1$};
\end{tikzpicture}
\label{eq:patterns}
\end{align}
The pair $\ket{p_i}$ marks sites $i$ and $i+1$, the tail $\ket{t_i}$ marks sites $i$ to $k-1$, and the front $\ket{f_i}$ marks sites $0$ to $i$.

As written in \cref{eq:CL1}, each ladder is sequential and has depth $k-1$. We reduce this depth with the recursive scheme presented in~\cite{Remaud2025}, which performs disjoint CNOTs in parallel and progressively shrinks the remaining problem.
 
\begin{lemma}[{\citep[][Algorithm~1 and Lemma~2]{Remaud2025}}]\label{lem:ladder}
The map of \cref{eq:CL1_map} can be implemented in depth
\begin{align}
    \Dl(k)=\lfloor\log_2 k \rfloor+\lfloor\log_2(2k/3)\rfloor\le2\lfloor\log_2 k\rfloor,
    \label{eq:CNOTdepth}
\end{align}
using $2k - 2 -\Dl(k)$ CNOTs.
\end{lemma}
 
\begin{proof}
See \citep[][Algorithm~1 and Lemma~2]{Remaud2025}.
\end{proof}

The construction is recursive: a ladder on about half of the qubits, preceded and followed by one layer of parallel CNOTs, produces the full ladder. It uses no additional qubits, and each level of the recursion halves the number of qubits at the cost of two CNOT layers, which gives the logarithmic depth. For $k=10$, the depth drops from 9 to 5, as shown in \cref{fig:logdepth_b}, and \cref{app:ladders} works through a minimal example. The same construction applies to all the ladder variants in \cref{eq:CL1}.
 
\begin{lemma}[Ladder variants]\label{lem:variants}
If a CNOT circuit induces the bit map $\mathbb{M}$, the same gates in reverse order realize $\mathbb{M}^{-1}$, and the same gates with control and target swapped realize $\mathbb{M}^{-\mathsf T}$. Hence all four ladders of \cref{eq:CL1} have the depths of \cref{lem:ladder}, and a ladder of range $\ell$, whose CNOTs connect qubits $j-\ell$ and $j$, has depth $\Dl(\lceil k/\ell\rceil)$.
\end{lemma}

\begin{proof}
A CNOT circuit on $k$ qubits acts linearly on computational-basis states,
\begin{align}
    \ket{x}\mapsto\ket{\mathbb{M}x}, \qquad x\in\{0,1\}^{k},
\end{align}
where all arithmetic is modulo $2$. A single CNOT from control $i$ to target $j$ updates only the target bit, $x_j \mapsto x_i \oplus x_j$. Its bit map is thus $\mathbb{M}_{(j,i)} = I + E_{(j,i)}$, where $E_{(j,i)}$ has a single $1$ in row $j$ and column $i$. Each CNOT is its own inverse, so $\mathbb{M}_{(j,i)}^{-1} = \mathbb{M}_{(j,i)}$, and swapping control and target gives the transpose, $\mathbb{M}_{(i,j)} = \mathbb{M}_{(j,i)}^{\mathsf T}$.
 
Now consider a circuit whose CNOTs, with bit maps $\mathbb{M}_{(j_1,i_1)}, \ldots, \mathbb{M}_{(j_r,i_r)}$, are applied in order. Its bit map is $\mathbb{M}=\mathbb{M}_{(j_r,i_r)} \cdots \mathbb{M}_{(j_1,i_1)}$. Running these gates in reverse order gives $\mathbb{M}_{(j_1,i_1)} \cdots \mathbb{M}_{(j_r,i_r)} = \mathbb{M}^{-1}$, and swapping control and target of every CNOT gives $\mathbb{M}_{(i_r, j_r)} \cdots \mathbb{M}_{(i_1, j_1)} = \mathbb{M}^{-\mathsf T}$. Neither operation changes the number of CNOTs or the circuit depth. Applied to the construction of \cref{lem:ladder} for $CL_1$, these transformations yield log-depth circuits for $CL_1^\dagger$ and $\widehat{CL}_1$, and, when combined, for $\widehat{CL}_1^\dagger$. Finally, a ladder of range $\ell$ separates into the $\ell$ independent chains $(0,\ell,2\ell,\ldots)$, $(1,1+\ell,1+2\ell,\ldots)$, \ldots, $(\ell-1,2\ell-1,\ldots)$.
\end{proof}

The constructions in \cref{lem:ladder,lem:variants} are unitary and require no auxiliary qubits: unitarity enables coherent inversion needed in $\PL^\dagger$, and the absence of auxiliary qubits preserves the total qubit count.


\section{Logarithmic-depth construction for the 1D Fermi--Hubbard model}\label{sec:1d}

\begin{table}[b]
\centering\small
\newcommand{\tabhead}[1]{\begin{tabular}[b]{@{}c@{}}#1\end{tabular}}
\setlength{\tabcolsep}{3pt}
\renewcommand{\arraystretch}{1.38}
\begin{tabular}{@{}lcl@{\hspace{4pt}}cc@{}}
\toprule
Family of Hamiltonian terms & \multicolumn{2}{l}{Pauli strings} & \tabhead{ 
Pauli string count} & \tabhead{Total $\ell_1$-weight}\\
\midrule
\multirow{2}{*}[-1pt]{1D hopping $c^\dagger_{i\sigma}c_{i+1,\sigma} + c^{\dagger}_{i+1,\sigma}c_{i\sigma}$} & \gchain{1/gX,2/gX}{1} & $X_{i\sigma}X_{i+1,\sigma}$ & \multirow{2}{*}[-1pt]{$4(n-1)$} & \multirow{2}{*}[-1pt]{$2(n-1) \lvert t \rvert$}\\
 & \gchain{1/gY,2/gY}{1} & $Y_{i\sigma}Y_{i+1,\sigma}$ & & \\
\addlinespace[2pt]
\multirow{2}{*}[-1pt]{1D on-site interaction $c^\dagger_{i\sigma}c_{i\sigma}$} & \gchain{1/gZ}{-1} & $Z_{i\sigma}$ & \multirow{2}{*}[-1pt]{$3n$} & \multirow{2}{*}[-1pt]{$\tfrac34 n \lvert V \rvert $}\\
 & \gchain{1/gZZ}{-1} & $Z_{i\up}Z_{i\dn}$ & & \\
 \bottomrule
\end{tabular}
\caption{1D Hubbard model under Jordan--Wigner transformation. Graphically, \gmark{gX}, \gmark{gZ}, and \gmark{gY} denote $X$, $Z$, and $Y$ operators, respectively, while \gmark{gZZ} denotes $Z$ on both spin-up and spin-down electrons at the same site. Each thick line indicates a hopping bond, and $\bar{\sigma}$ labels the spin opposite to $\sigma$.}
\label{tab:terms_1D}
\end{table}

We now construct the $\PR$ and $\PL$\ oracles for the one-dimensional Fermi--Hubbard model. The Hamiltonian terms, together with their stencil representation, count and normalization weight are summarized in \cref{tab:terms_1D}. Because $\PR$ and $\PL$ prepare ancilla states that differ only in the signs of their amplitudes, we describe $\PR$ alone. Our construction has a decision-tree structure, whose branches end at the stencils of individual Pauli terms. Each decision chooses between Hamiltonian contributions (for example the hopping or on-site interaction terms), writes the relevant ancilla patterns in superposition, and assigns the ancilla branch amplitudes according to their relative weights. CNOT ladders reshape these ancilla patterns where needed.

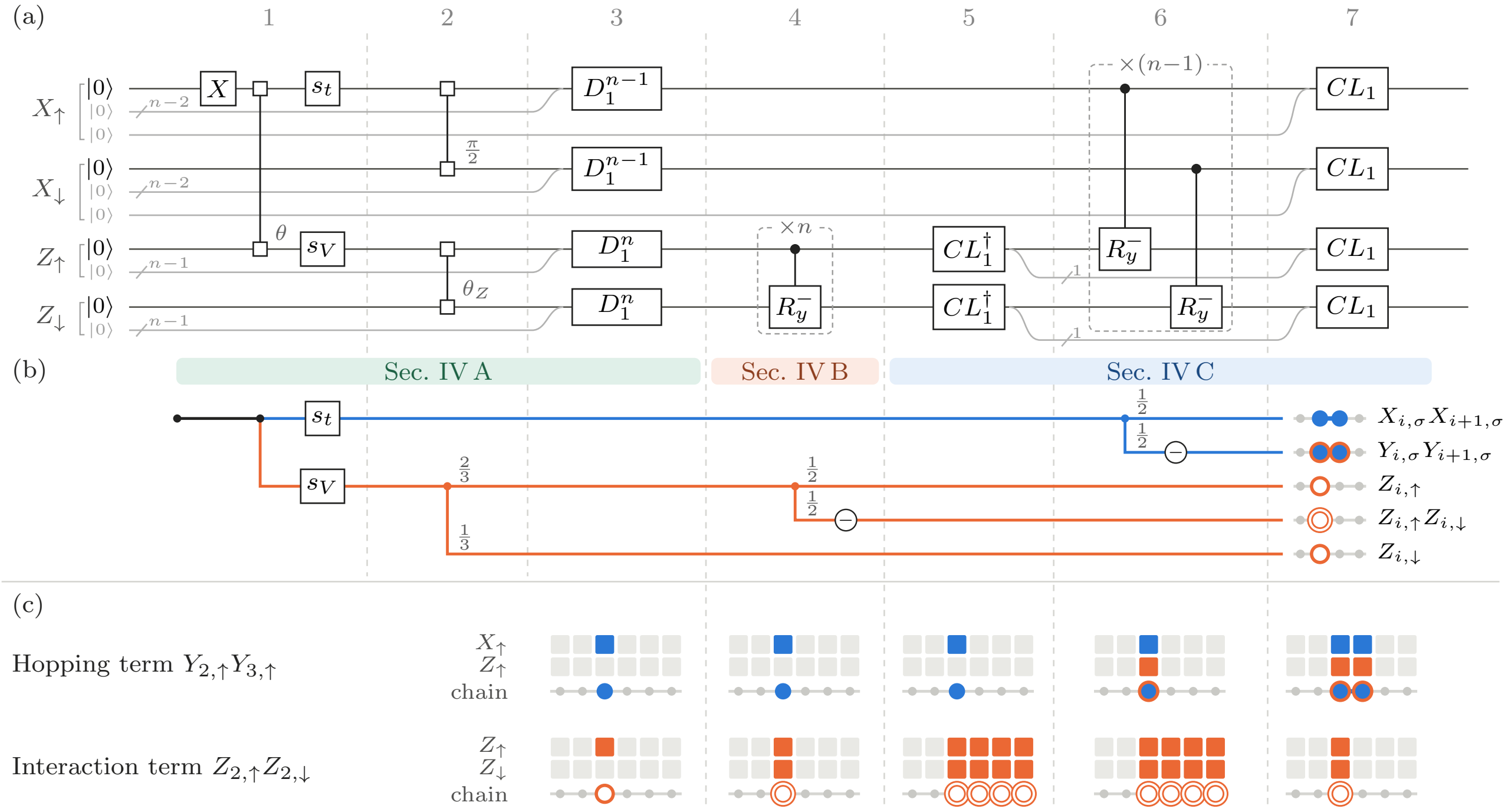
\begin{figure*}[t]
\centering
\begin{tikzpicture}[x=1cm,y=1cm]
\foreach \x in {2.75,4.55} \draw[sep] (\x,0.62) -- (\x,-5.47);
\foreach \x in {6.55,8.55,10.45,12.85} \draw[sep] (\x,0.62) -- (\x,-8.05);
\foreach \c/\s in {1.65/1, 3.65/2, 5.55/3, 7.55/4, 9.5/5, 11.65/6, 13.8/7}
\node[font=\footnotesize, text=ink!55] at (\c,0.8) {\s};
\foreach \y/\m/\e/\l in {0/-0.26/-0.52/{X_{\up}}, -0.9/-1.16/-1.42/{X_{\dn}}} {
  \draw[wire] (0.08,\y) -- (15.1,\y);
  \draw[wire, ink!35] (0.08,\m) -- (4.6,\m) to[out=0,in=180] (4.95,\y);
  \draw[wire, ink!35] (0.08,\e) -- (12.95,\e) to[out=0,in=180] (13.32,\y);
  \node[font=\footnotesize, text=ink!80, anchor=east] at (-0.5,\m) {$\l$};
  \draw[ink!45, line width=0.4pt] (-0.42,\y+0.05) -- (-0.47,\y+0.05) -- (-0.47,\e-0.05) -- (-0.42,\e-0.05);
  \node[font=\scriptsize, anchor=east] at (0.04,\y) {$|0\rangle$};
  \node[font=\tiny, text=ink!45, anchor=east] at (0.04,\m) {$|0\rangle$};
  \node[font=\tiny, text=ink!45, anchor=east] at (0.04,\e) {$|0\rangle$};
  \draw[wire, ink!35] (0.16,\m-0.07) -- (0.28,\m+0.07); \node[font=\tiny, text=ink!50, anchor=south west, inner sep=0.5pt] at (0.27,\m) {$n{-}2$};}
\foreach \y/\m/\l in {-1.8/-2.06/{Z_{\up}}, -2.45/-2.71/{Z_{\dn}}} {
  \draw[wire] (0.08,\y) -- (15.1,\y);
  \draw[wire, ink!35] (0.08,\m) -- (4.6,\m) to[out=0,in=180] (4.95,\y);
  \node[font=\footnotesize, text=ink!80, anchor=east] at (-0.5,\y-0.13) {$\l$};
  \draw[ink!45, line width=0.4pt] (-0.42,\y+0.05) -- (-0.47,\y+0.05) -- (-0.47,\m-0.05) -- (-0.42,\m-0.05);
  \node[font=\scriptsize, anchor=east] at (0.04,\y) {$|0\rangle$};
  \node[font=\tiny, text=ink!45, anchor=east] at (0.04,\m) {$|0\rangle$};
  \draw[wire, ink!35] (0.16,\m-0.07) -- (0.28,\m+0.07); \node[font=\tiny, text=ink!50, anchor=south west, inner sep=0.5pt] at (0.27,\m) {$n{-}1$};}
\foreach \y/\w in {-1.8/-2.12, -2.45/-2.82} {\draw[wire, ink!35] (9.95,\y) to[out=0,in=180] (10.3,\w) -- (12.95,\w) to[out=0,in=180] (13.32,\y);
  \draw[wire, ink!35] (10.54,\w-0.07) -- (10.66,\w+0.07); \node[font=\tiny, text=ink!50, anchor=south west, inner sep=0.5pt] at (10.63,\w) {$1$};}
\node[gbox] at (1.08,0) {$X$};
\glink{1.55}{0}{-1.8} \node[small, anchor=west] at (1.6,-1.61) {$\theta$};
\node[gbox] at (2.25,0) {$s_t$}; \node[gbox] at (2.25,-1.8) {$s_V$};
\glink{3.65}{0}{-0.9} \node[small, anchor=west] at (3.7,-0.71) {$\tfrac{\pi}{2}$};
\glink{3.65}{-1.8}{-2.45} \node[small, anchor=west] at (3.7,-2.25) {$\theta_Z$};
\foreach \y/\l in {0/{D^{n-1}_1},-0.9/{D^{n-1}_1},-1.8/{D^{n}_1},-2.45/{D^{n}_1}} \node[gbox, minimum width=1.0cm] at (5.55,\y) {$\l$};
\cbox{7.55}{-1.8}{-2.45}{$R_y^{-}$}
\draw[ink!45, line width=0.45pt, dash pattern=on 1.6pt off 1.2pt, rounded corners=2pt] (7.13,-1.56) rectangle (7.97,-2.75);
\node[font=\scriptsize, text=ink!70, fill=white, inner sep=1pt] at (7.55,-1.56) {$\times n$};
\foreach \y in {-1.8,-2.45} \node[gbox, minimum width=0.8cm, minimum height=0.47cm] at (9.5,\y) {$CL_1^{\dagger}$};
\cbox{11.25}{0}{-1.8}{$R_y^{-}$}
\cbox{12.05}{-0.9}{-2.45}{$R_y^{-}$}
\draw[ink!45, line width=0.45pt, dash pattern=on 1.6pt off 1.2pt, rounded corners=2pt] (10.85,0.27) rectangle (12.45,-2.72);
\node[font=\scriptsize, text=ink!70, fill=white, inner sep=1pt] at (11.65,0.27) {$\times(n{-}1)$};
\foreach \y in {0,-0.9,-1.8,-2.45} \node[gbox, minimum width=0.8cm, minimum height=0.47cm] at (13.8,\y) {$CL_1$};
\node[lbl, anchor=west] at (-1.35,0.8) {\subfiglabel{1}{fig:chain_a}(a)};
\begin{scope}[yshift=-0.75cm]
\fill[cG!15, rounded corners=2pt] (0.61,-2.57) rectangle (6.49,-2.27);
\node[font=\footnotesize, text=cG!62!black, inner sep=0pt] at (3.55,-2.42) {\cref*{subsec:steps123}};
\fill[cZ!14, rounded corners=2pt] (6.61,-2.57) rectangle (8.49,-2.27);
\node[font=\footnotesize, text=cZ!60!black, inner sep=0pt] at (7.55,-2.42) {\cref*{subsec:step4}};
\fill[cX!12, rounded corners=2pt] (8.61,-2.57) rectangle (14.69,-2.27);
\node[font=\footnotesize, text=cX!60!black, inner sep=0pt] at (11.65,-2.42) {\cref*{subsec:shield}};
\draw[ink, line width=0.9pt] (0.62,-2.95) -- (1.55,-2.95);
\fill[ink] (0.62,-2.95) circle (1.3pt);
\draw[draw=cX, line width=0.9pt] (1.55,-2.95) -- (13.02,-2.95);
\draw[draw=cZ, line width=0.9pt] (1.55,-2.95) -- (1.55,-3.71) -- (13.02,-3.71);
\fill[ink] (1.55,-2.95) circle (1.3pt);
\node[gbox] at (2.25,-2.95) {$s_t$};
\node[gbox] at (2.25,-3.71) {$s_V$};
\draw[draw=cZ, line width=0.9pt] (3.65,-3.71) -- (3.65,-4.47) -- (13.02,-4.47);
\fill[cZ] (3.65,-3.71) circle (1.3pt);
\node[font=\tiny, text=ink!75, inner sep=1pt, anchor=south west] at (3.7,-3.7) {$\tfrac23$};
\node[font=\tiny, text=ink!75, inner sep=1pt, anchor=south west] at (3.7,-4.46) {$\tfrac13$};
\draw[draw=cZ, line width=0.9pt] (7.55,-3.71) -- (7.55,-4.09) -- (13.02,-4.09);
\fill[cZ] (7.55,-3.71) circle (1.3pt);
\node[font=\tiny, text=ink!75, inner sep=1pt, anchor=south west] at (7.6,-3.7) {$\tfrac12$};
\node[font=\tiny, text=ink!75, inner sep=1pt, anchor=south west] at (7.6,-4.08) {$\tfrac12$};
\node[circle, draw=ink, fill=white, line width=0.45pt, inner sep=0pt, minimum size=6.2pt, font=\tiny] at (8.12,-4.09) {$-$};
\draw[draw=cX, line width=0.9pt] (11.25,-2.95) -- (11.25,-3.33) -- (13.02,-3.33);
\fill[cX] (11.25,-2.95) circle (1.3pt);
\node[font=\tiny, text=ink!75, inner sep=1pt, anchor=south west] at (11.3,-2.94) {$\tfrac12$};
\node[font=\tiny, text=ink!75, inner sep=1pt, anchor=south west] at (11.3,-3.32) {$\tfrac12$};
\node[circle, draw=ink, fill=white, line width=0.45pt, inner sep=0pt, minimum size=6.2pt, font=\tiny] at (11.82,-3.33) {$-$};
\begin{scope}[shift={(13.217,-2.95)}, x=0.22cm]
\draw[faint, line width=0.9pt] (-0.35,0) -- (3.35,0);
\draw[gbond] (1,0) -- (2,0);
\foreach \i in {0,...,3} \node[g0] at (\i,0) {};
\foreach \i/\s in {1/gX,2/gX} \node[\s] at (\i,0) {};
\end{scope}
\node[font=\scriptsize, anchor=west, inner sep=1pt] at (14.034,-2.95) {$X_{i,\sigma}X_{i+1,\sigma}$};
\begin{scope}[shift={(13.217,-3.33)}, x=0.22cm]
\draw[faint, line width=0.9pt] (-0.35,0) -- (3.35,0);
\draw[gbond] (1,0) -- (2,0);
\foreach \i in {0,...,3} \node[g0] at (\i,0) {};
\foreach \i/\s in {1/gY,2/gY} \node[\s] at (\i,0) {};
\end{scope}
\node[font=\scriptsize, anchor=west, inner sep=1pt] at (14.034,-3.33) {$Y_{i,\sigma}Y_{i+1,\sigma}$};
\begin{scope}[shift={(13.217,-3.71)}, x=0.22cm]
\draw[faint, line width=0.9pt] (-0.35,0) -- (3.35,0);
\foreach \i in {0,...,3} \node[g0] at (\i,0) {};
\foreach \i/\s in {1/gZ} \node[\s] at (\i,0) {};
\end{scope}
\node[font=\scriptsize, anchor=west, inner sep=1pt] at (14.034,-3.71) {$Z_{i,\up}$};
\begin{scope}[shift={(13.217,-4.09)}, x=0.22cm]
\draw[faint, line width=0.9pt] (-0.35,0) -- (3.35,0);
\foreach \i in {0,...,3} \node[g0] at (\i,0) {};
\foreach \i/\s in {1/gZZ} \node[\s] at (\i,0) {};
\end{scope}
\node[font=\scriptsize, anchor=west, inner sep=1pt] at (14.034,-4.09) {$Z_{i,\up}Z_{i,\dn}$};
\begin{scope}[shift={(13.217,-4.47)}, x=0.22cm]
\draw[faint, line width=0.9pt] (-0.35,0) -- (3.35,0);
\foreach \i in {0,...,3} \node[g0] at (\i,0) {};
\foreach \i/\s in {1/gZ} \node[\s] at (\i,0) {};
\end{scope}
\node[font=\scriptsize, anchor=west, inner sep=1pt] at (14.034,-4.47) {$Z_{i,\dn}$};
\draw[faint, line width=0.5pt] (-1.35,-4.78) -- (15.45,-4.78);

\node[lbl, anchor=west] at (-1.35,-2.42) {\subfiglabel{2}{fig:chain_b}(b)};
\node[lbl, anchor=west] at (-1.35,-5.05) {\subfiglabel{3}{fig:chain_c}(c)};
\begin{scope}[yshift=-2.37cm]
\node[lbl, anchor=west] at (-1.35,-3.37) {Hopping term $Y_{2,\up}Y_{3,\up}$};
\node[lbl, anchor=west] at (-1.35,-4.52) {Interaction term $Z_{2,\up}Z_{2,\dn}$};
\def\c{0.25}
\foreach \xm/\hx/\hz/\ra/\rb/\gh/\gb/\gi in {%
  5.55/{2}/{-1}/{2}/{-1}/{2/gX}/{-1}/{2/gZ},
  7.55/{2}/{-1}/{2}/{2}/{2/gX}/{-1}/{2/gZZ},
  9.5/{2}/{-1}/{2,3,4,5}/{2,3,4,5}/{2/gX}/{-1}/{2/gZZ,3/gZZ,4/gZZ,5/gZZ},
  11.65/{2}/{2}/{2,3,4,5}/{2,3,4,5}/{2/gY}/{-1}/{2/gZZ,3/gZZ,4/gZZ,5/gZZ},
  13.8/{2,3}/{2,3}/{2}/{2}/{2/gY,3/gY}/{2}/{2/gZZ}} {
\begin{scope}[shift={(\xm-0.74,0)}]
  \cells{0}{-3.22}{6}{\hx}{cX}{\c}
  \cells{0}{-3.22-\c}{6}{\hz}{cZ}{\c}
  \chainat{0.105}{-3.64}{6}{\gh}{\gb}{\c}
  \cells{0}{-4.37}{6}{\ra}{cZ}{\c}
  \cells{0}{-4.37-\c}{6}{\rb}{cZ}{\c}
  \chainat{0.105}{-4.79}{6}{\gi}{-1}{\c}
\end{scope}}
\foreach \y/\l in {-3.12/{X_{\up}},-3.37/{Z_{\up}},-4.27/{Z_{\up}},-4.52/{Z_{\dn}}} \node[font=\scriptsize, text=ink!80, anchor=east] at (4.45,\y) {$\l$};
\foreach \y in {-3.64,-4.79} \node[font=\scriptsize, text=ink!80, anchor=east] at (4.45,\y) {chain};
\end{scope}
\end{scope}
\end{tikzpicture}
\caption{Hubbard-chain $\PR$ oracle. (a)~Circuit diagram on ancilla registers, with Steps 1--7 numbered on top. Steps 1 and 2 act only on the first qubit of each register. The other qubits join at the Dicke trees of Step 3, except the last qubit of $X_\sigma$, from which no bond starts and which joins only at the ladder of Step 7. The last qubit of each $Z_\sigma$ register, on which no $R_y^{-}$ of Step 6 acts, is drawn apart between the ladders of Steps 5 and 7. Squares joined by a vertical line are $\Gamma$ or RBS rotations, see \cref{lem:rbs}, $D_1$ gates are the single-excitation Dicke preparations of \cref{eq:dicke_cascade}, $CL_1$ and $CL_1^\dagger$ are the stride-1 CNOT ladders of \cref{eq:CL1}, $s_t$ and $s_V$ are phase gates assigning the overall signs of the hopping and interaction branches, and $R_y^{-}=R_y(-\pi/2)$. A dashed box denotes the same gate applied in parallel to each of the indicated number of qubits. (b)~Decision tree aligned with the sections describing each stage. Each split point appears below the gate that creates it, with labels showing the weight fractions of the two outgoing branches. 
Step 1 balances the amplitude between the hopping and interaction stencils based on their cumulative weights.
For clarity, the tree omits the spin choice for hopping in Step 2, and the site or bond choice in Step 3. 
Each leaf encodes a distinct type of Hubbard stencils, carrying weight $\lvert t \rvert /2 \Nrm_1$ for hopping or $\lvert V \rvert/4\Nrm_1$ for interaction.
(c)~ Evolution of representative stencils within Steps 3--7 for an $n = 6$ chain.
}
\label{fig:chain}
\end{figure*}

We keep the convention that ancilla $i$ of the $X_\sigma$ register stores the $X$-mark for system qubit $q_{i,\sigma}$, and the same for $Z_\sigma$. In this section, bond $i$ connects sites $i$ and $i+1$. 
\Cref{fig:chain} shows the $\PR$ circuit for a chain of $n$ sites, its decision tree, and the ancilla mark patterns after each step.
The first stages decide whether a branch carries a hopping or an interaction term, then choose its spin, and finally place a single mark on one bond or one site, with the amplitude of the corresponding coefficient (\cref{subsec:steps123}). The interaction stencils are built next (\cref{subsec:step4}), followed by the hopping stencils (\cref{subsec:shield}). We describe every step by its action on the mark patterns of \cref{tab:notation}. Finally, in \cref{subsec:correct1d} we show that the whole $\PR$ circuit runs in depth $O(\log n)$, by using the primitives described in \cref{subsec:primitives}.

\tikzexternaldisable
\tikzexternalenable

\subsection{Choosing the term type and position}\label{subsec:steps123}

The Pauli operators within the one-dimensional Fermi--Hubbard Hamiltonian in \cref{eq:H1d} can be split into five distinct \emph{types}: two bonds, namely $X_{i\sigma}X_{i+1,\sigma}$ and $Y_{i\sigma}Y_{i+1,\sigma}$, and three on-site interactions, namely $Z_{i\uparrow}$, $Z_{i\downarrow}$ and $Z_{i\up}Z_{i\dn}$, as summarized in \cref{tab:terms_1D}.
In this section, we discuss the first three steps in \cref{fig:chain}, which sort the Hamiltonian terms by type and set their spin and site/bond choice. 

Step 1 separates hopping from on-site interaction in two distinct branches. Upon flipping the ancilla $X_{0,\up}$, we apply $\Gamma(\theta)$ to $(X_{0,\up}$, $Z_{0,\up})$ with an angle:
\begin{align}
    \theta =
    2\arccos\sqrt{\frac{2(n-1)\lvert t \rvert}{\Nrm_1}}.
    \label{eq:theta1}
\end{align}

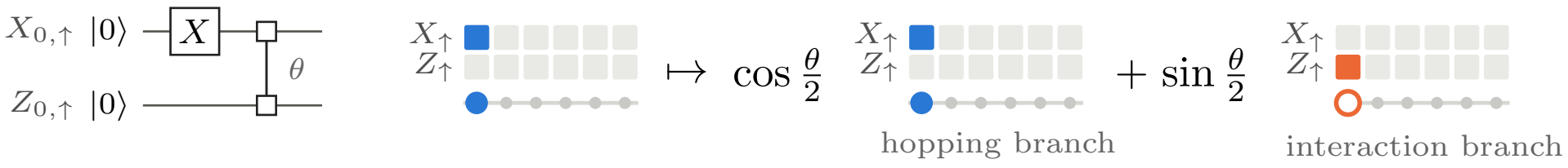
\begin{align*}
\begin{tikzpicture}[x=1cm, y=1cm, baseline={([yshift=-0.6ex]current bounding box.center)}]
  \foreach \y/\l in {0.3/{X_{0,\up}},-0.3/{Z_{0,\up}}} {\draw[wire] (0,\y) -- (1.45,\y);
    \node[font=\scriptsize, anchor=east] at (0.02,\y) {$\ket{0}$}; \node[font=\scriptsize, text=ink!80, anchor=east] at (-0.42,\y) {$\l$};}
  \node[gbox] at (0.42,0.3) {$X$};
  \glink{1.0}{0.3}{-0.3} \node[small, anchor=west] at (1.05,0) {$\theta$};
  \sblock{2.6}{0.15}{2}{X_{\up}/0/cX, Z_{\up}/-1/cZ}{0/gX}{-1}
  \node at (4.4,-0.05) {$\mapsto$};
  \node at (5.15,-0.05) {$\cos\tfrac{\theta}{2}$};
  \sblock{6.2}{0.15}{2}{X_{\up}/0/cX, Z_{\up}/-1/cZ}{0/gX}{-1}
  \node at (8.0,-0.05) {$+$};
  \node at (8.6,-0.05) {$\sin\tfrac{\theta}{2}$};
  \sblock{9.65}{0.15}{2}{X_{\up}/-1/cX, Z_{\up}/0/cZ}{0/gZ}{-1}
  \node[small] at (6.92,-0.62) {hopping branch};
  \node[small] at (10.37,-0.62) {interaction branch};
\end{tikzpicture}
\end{align*}

This corresponds to splitting the excitation, initially only present in $X_{0,\up}$, to $Z_{0,\up}$ as well.
The excitation on $X_{0,\up}$ activates the hopping branch, while that on
$Z_{0,\up}$ activates the interaction branch. Their squared amplitudes equal the
respective $\ell_1$-weights,
$2(n-1)\lvert t \rvert/\Nrm_1$ and $3n\lvert V \rvert/(4\Nrm_1)$. The phase gates
$s_t=\mathrm{diag}(1,-\sgn t)$ on $X_{0,\up}$ and
$s_V=\mathrm{diag}(1,-\sgn V)$ on $Z_{0,\up}$ attach the correct signs.
These are the only rotations that depend on $t$ and $V$.

Step 2 starts resolving the spin within each branch. Within the hopping branch, $\Gamma(\pi/2)$ on $(X_{0,\up}$, $X_{0,\dn})$ splits the weight equally
between $\sigma = \up$ and $\sigma = \dn$. Among the three interaction terms, two contain (and start with) the $\sigma=\up$ operator $Z_{i \up}$. Hence, we apply
$\Gamma(\theta_Z)$ to $(Z_{0,\up}, Z_{0,\dn})$ with an angle:
\begin{align}
    \theta_Z=2\arccos\sqrt{\frac{2}{3}},
\end{align}
so that the $Z_\up$ register receives weight $2/3$ and $Z_{i \dn}$ receives the remaining weight $1/3$.
The further splitting between the terms $Z_{i \up}$ and $Z_{i \up}Z_{i \dn}$ will be resolved at Step 4.

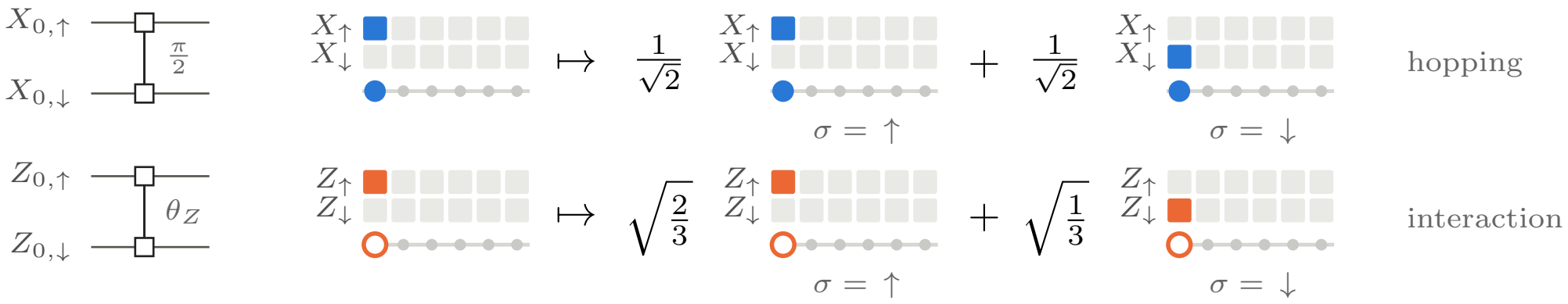
\begin{align*}
\begin{tikzpicture}[x=1cm, y=1cm, baseline={([yshift=-0.6ex]current bounding box.center)}]
  \foreach \y/\l in {0.3/{X_{0,\up}},-0.3/{X_{0,\dn}}} {\draw[wire] (0,\y) -- (1.0,\y);
    \node[font=\scriptsize, text=ink!80, anchor=east] at (-0.03,\y) {$\l$};}
  \glink{0.45}{0.3}{-0.3} \node[small, anchor=west] at (0.5,0) {$\tfrac{\pi}{2}$};
  \sblock{2.3}{0.15}{2}{X_{\up}/0/cX, X_{\dn}/-1/cX}{0/gX}{-1}
  \node at (4.1,-0.05) {$\mapsto$};
  \node at (4.8,-0.05) {$\tfrac{1}{\sqrt{2}}$};
  \sblock{5.75}{0.15}{2}{X_{\up}/0/cX, X_{\dn}/-1/cX}{0/gX}{-1}
  \node at (7.55,-0.05) {$+$};
  \node at (8.15,-0.05) {$\tfrac{1}{\sqrt{2}}$};
  \sblock{9.1}{0.15}{2}{X_{\up}/-1/cX, X_{\dn}/0/cX}{0/gX}{-1}
  \node[small] at (6.47,-0.62) {$\sigma=\,\up$};
  \node[small] at (9.82,-0.62) {$\sigma=\,\dn$};
  \node[small, anchor=west] at (11.0,-0.05) {hopping};
  \begin{scope}[yshift=-1.3cm]
  \foreach \y/\l in {0.3/{Z_{0,\up}},-0.3/{Z_{0,\dn}}} {\draw[wire] (0,\y) -- (1.0,\y);
    \node[font=\scriptsize, text=ink!80, anchor=east] at (-0.03,\y) {$\l$};}
  \glink{0.45}{0.3}{-0.3} \node[small, anchor=west] at (0.5,0) {$\theta_Z$};
  \sblock{2.3}{0.15}{2}{Z_{\up}/0/cZ, Z_{\dn}/-1/cZ}{0/gZ}{-1}
  \node at (4.1,-0.05) {$\mapsto$};
  \node at (4.8,-0.05) {$\sqrt{\tfrac{2}{3}}$};
  \sblock{5.75}{0.15}{2}{Z_{\up}/0/cZ, Z_{\dn}/-1/cZ}{0/gZ}{-1}
  \node at (7.55,-0.05) {$+$};
  \node at (8.15,-0.05) {$\sqrt{\tfrac{1}{3}}$};
  \sblock{9.1}{0.15}{2}{Z_{\up}/-1/cZ, Z_{\dn}/0/cZ}{0/gZ}{-1}
  \node[small] at (6.47,-0.62) {$\sigma=\,\up$};
  \node[small] at (9.82,-0.62) {$\sigma=\,\dn$};
  \node[small, anchor=west] at (11.0,-0.05) {interaction};
  \end{scope}
\end{tikzpicture}
\end{align*}

Step 3 further resolves the site or bond. For each spin $\sigma \in \{\up, \dn\}$, single-excitation Dicke states spread the $X_\sigma$-mark uniformly over the $(n-1)$ bonds and the $Z_\sigma$-mark uniformly over the $n$ sites, with all four preparations performed in parallel. Up to the phases from $s_t$ and $s_V$, the resulting ancilla state is
\begin{align}
    \sqrt{\frac{\lvert t \rvert}{\Nrm_1}}
    \sum_{i=0}^{n-2}
    \left( \ket{e_i}_{X_\up} + \ket{e_i}_{X_\dn} \right)
    +
    \sqrt{\frac{\lvert V \rvert}{2\Nrm_1}}
    \sum_{i=0}^{n-1}\ket{e_i}_{Z_\up}
    +
    \sqrt{\frac{\lvert V \rvert}{4\Nrm_1}}
    \sum_{i=0}^{n-1}\ket{e_i}_{Z_\dn}.
\label{eq:Phi3}
\end{align}
At this stage, each hopping branch identifies a spin and a bond, and each interaction branch identifies a site.

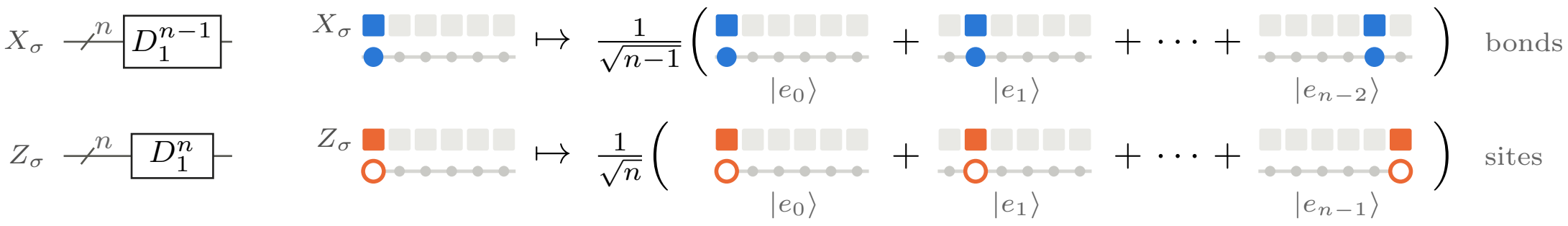
\begin{align*}
\begin{tikzpicture}[x=1cm, y=1cm, baseline={([yshift=-0.6ex]current bounding box.center)}]
  \foreach \yy/\R/\D in {0/X/{D^{n-1}_1}, -1.05/Z/{D^{n}_1}} {
  \begin{scope}[yshift=\yy cm]
    \draw[wire] (0,0) -- (1.55,0);
    \node[font=\scriptsize, text=ink!80, anchor=east] at (-0.03,0) {$\R_\sigma$};
    \draw[wire] (0.16,-0.075) -- (0.28,0.075); \node[small, anchor=south west, inner sep=1pt] at (0.24,0.03) {$n$};
    \node[gbox, minimum width=0.75cm] at (1.0,0) {$\D$};
  \end{scope}}
  \sblock{2.75}{0.05}{1}{X_\sigma/0/cX}{0/gX}{-1}
  \node at (4.5,0) {$\mapsto$};
  \node[anchor=west] at (4.75,0) {$\tfrac{1}{\sqrt{n-1}}\Big($};
  \sblock{6.0}{0.05}{1}{/0/cX}{0/gX}{-1}
  \node at (7.75,0) {$+$};
  \sblock{8.05}{0.05}{1}{/1/cX}{1/gX}{-1}
  \node at (10.25,0) {$+\,\cdots\,+$};
  \sblock{11.0}{0.05}{1}{/4/cX}{4/gX}{-1}
  \node at (12.7,0) {$\Big)$};
  \foreach \x/\l in {6.72/{0}, 8.77/{1}, 11.72/{n-2}} \node[small] at (\x,-0.45) {$\ket{e_{\l}}$};
  \node[small, anchor=west] at (12.95,0) {bonds};
  \begin{scope}[yshift=-1.05cm]
  \sblock{2.75}{0.05}{1}{Z_\sigma/0/cZ}{0/gZ}{-1}
  \node at (4.5,0) {$\mapsto$};
  \node[anchor=west] at (4.75,0) {$\tfrac{1}{\sqrt{n}}\Big($};
  \sblock{6.0}{0.05}{1}{/0/cZ}{0/gZ}{-1}
  \node at (7.75,0) {$+$};
  \sblock{8.05}{0.05}{1}{/1/cZ}{1/gZ}{-1}
  \node at (10.25,0) {$+\,\cdots\,+$};
  \sblock{11.0}{0.05}{1}{/5/cZ}{5/gZ}{-1}
  \node at (12.7,0) {$\Big)$};
  \foreach \x/\l in {6.72/{0}, 8.77/{1}, 11.72/{n-1}} \node[small] at (\x,-0.45) {$\ket{e_{\l}}$};
  \node[small, anchor=west] at (12.95,0) {sites};
  \end{scope}
\end{tikzpicture}
\end{align*}

\subsection{Completing the on-site interaction stencils}\label{subsec:step4}

In \cref{eq:Phi3}, the $Z_\dn$ register already encodes the superposition of single-$Z_\dn$ stencils over all $n$ sites. The $Z_\up$ register, on the other hand, requires an additional update because a mark at site $i$ must split into the $Z_{i\up}$ and $Z_{i\up} Z_{i\dn}$ stencils.
Step 4 performs this split by acting $\CRy(-\pi/2)$ on the ancilla pair $(Z_{i,\up}, Z_{i,\dn})$ for every $i$, which maps
\begin{align}
    \ket{e_i}_{Z_\up}
    \;\mapsto\;
    \frac{1}{\sqrt{2}}
    \left(
    \ket{e_i}_{Z_\up}
    -
    \ket{e_i}_{Z_\up}\ket{e_i}_{Z_\dn}
    \right),
\end{align}
so that all three interaction stencils enter the ancilla state with amplitude $\sqrt{\lvert V \rvert/(4\Nrm_1)}$, up to a phase.

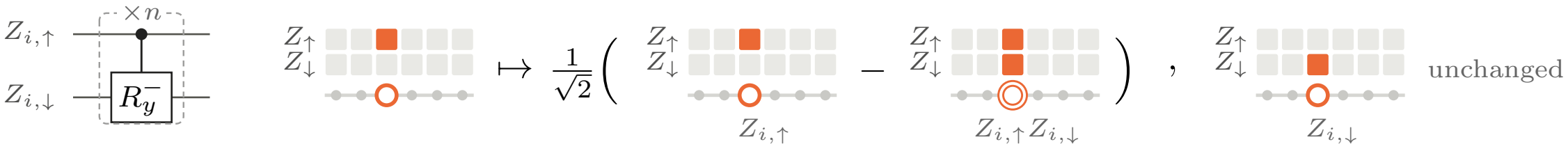
\begin{align*}
\begin{tikzpicture}[x=1cm, y=1cm, baseline={([yshift=-0.6ex]current bounding box.center)}]
  \foreach \y/\l in {0.3/{Z_{i,\up}},-0.3/{Z_{i,\dn}}} {\draw[wire] (0,\y) -- (1.3,\y);
    \node[font=\scriptsize, text=ink!80, anchor=east] at (-0.03,\y) {$\l$};}
  \cbox{0.65}{0.3}{-0.3}{$R_y^{-}$}
  \draw[ink!45, line width=0.45pt, dash pattern=on 1.6pt off 1.2pt, rounded corners=2pt] (0.25,0.5) rectangle (1.05,-0.55);
  \node[font=\scriptsize, text=ink!70, fill=white, inner sep=1pt] at (0.65,0.5) {$\times n$};
  \sblock{2.4}{0.15}{2}{Z_{\up}/2/cZ, Z_{\dn}/-1/cZ}{2/gZ}{-1}
  \node at (4.2,-0.05) {$\mapsto$};
  \node at (4.85,-0.05) {$\tfrac{1}{\sqrt{2}}\Big($};
  \sblock{5.85}{0.15}{2}{Z_{\up}/2/cZ, Z_{\dn}/-1/cZ}{2/gZ}{-1}
  \node at (7.6,-0.05) {$-$};
  \sblock{8.35}{0.15}{2}{Z_{\up}/2/cZ, Z_{\dn}/2/cZ}{2/gZZ}{-1}
  \node at (10.0,-0.05) {$\Big)$};
  \node[small] at (6.57,-0.62) {$Z_{i,\up}$};
  \node[small] at (9.07,-0.62) {$Z_{i,\up}Z_{i,\dn}$};
  \node at (10.45,-0.05) {$,$};
  \sblock{11.25}{0.15}{2}{Z_{\up}/-1/cZ, Z_{\dn}/2/cZ}{2/gZ}{-1}
  \node[small] at (11.97,-0.62) {$Z_{i,\dn}$};
  \node[small, anchor=west] at (12.75,-0.05) {unchanged};
\end{tikzpicture}
\end{align*}

We note that for the $\PL$ oracle, we use $\CRy(+\pi/2)$ rotation instead, which reverses the relative sign. As each Pauli coefficient is the product of its $\PR$ and $\PL$ amplitudes, the minus sign appears once and yields the negative
coefficient of the $Z_{i\up} Z_{i\dn}$ terms in \cref{eq:H1d}.

\subsection{Completing the nearest-neighbor hopping stencils}\label{subsec:shield}

After Step 3, each hopping branch carries a single mark $\ket{e_i}$ on an
$X_\sigma$ register, while a hopping stencil needs marks on the two adjacent
sites $i$ and $i+1$. The CNOT ladder $CL_1$ turns a single mark into such a
pair, $\ket{e_i}\mapsto\ket{p_i}$, and Steps 5 to 7 use it to complete the
hopping stencils.

Step 5 applies the inverse ladder $CL_1^\dagger$ to the $Z_\sigma$
registers. On an interaction branch it turns the mark $\ket{e_i}$ into the tail
$\ket{t_i}$; on a hopping branch the $Z_\sigma$ registers are still empty, and
nothing changes:

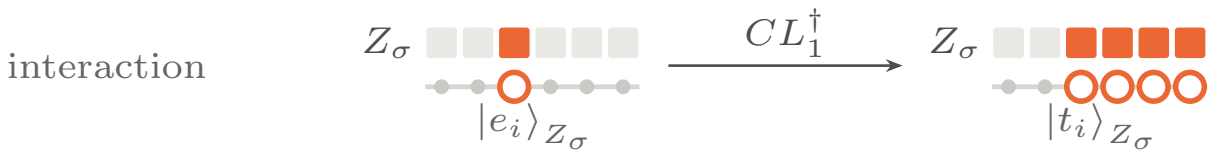
\begin{align*}
\begin{tikzpicture}[x=1cm, y=1cm, baseline={([yshift=-0.6ex]current bounding box.center)}]
  \node[small, anchor=west] at (-0.9,0) {interaction};
  \sblock{2.0}{0.05}{1}{Z_\sigma/2/cZ}{2/gZ}{-1}
  \sarrow{3.6}{5.15}{0}{$CL_1^\dagger$}
  \sblock{5.75}{0.05}{1}{Z_\sigma/{2,3,4,5}/cZ}{2/gZ,3/gZ,4/gZ,5/gZ}{-1}
  \foreach \x/\l in {2.72/{e_i}, 6.47/{t_i}} \node[small] at (\x,-0.4) {$\ket{\l}_{Z_\sigma}$};
\end{tikzpicture}
\end{align*}

The ladder of Step 7 must also act on the $Z_\sigma$ registers to complete the
$YY$ stencils. Since $CL_1CL_1^\dagger=I$, it will turn each tail back into a
single mark instead of spreading the interaction mark into a pair.

Step 6 applies $\CRy(-\pi/2)$ to every ancilla pair
$(X_{i,\sigma}, Z_{i,\sigma})$. This divides each hopping mark equally between an
$X$-only pattern and an $XZ$ pattern, that is, a $Y$. An interaction tail has
no $X$-mark and is left unchanged:

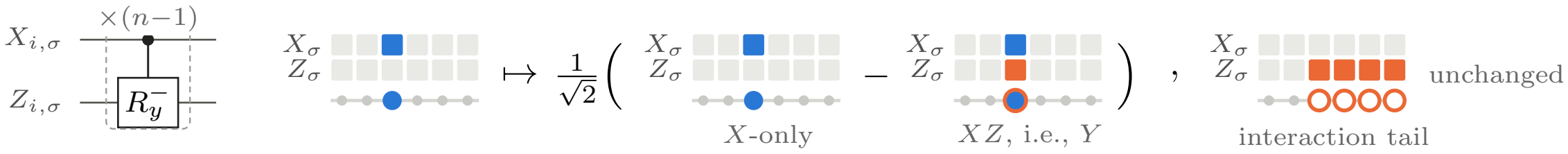
\begin{align*}
\begin{tikzpicture}[x=1cm, y=1cm, baseline={([yshift=-0.6ex]current bounding box.center)}]
  \foreach \y/\l in {0.3/{X_{i,\sigma}},-0.3/{Z_{i,\sigma}}} {\draw[wire] (0,\y) -- (1.3,\y);
    \node[font=\scriptsize, text=ink!80, anchor=east] at (-0.03,\y) {$\l$};}
  \cbox{0.65}{0.3}{-0.3}{$R_y^{-}$}
  \draw[ink!45, line width=0.45pt, dash pattern=on 1.6pt off 1.2pt, rounded corners=2pt] (0.25,0.5) rectangle (1.05,-0.55);
  \node[font=\scriptsize, text=ink!70, fill=white, inner sep=1pt] at (0.65,0.5) {$\times(n{-}1)$};
  \sblock{2.4}{0.15}{2}{X_\sigma/2/cX, Z_\sigma/-1/cZ}{2/gX}{-1}
  \node at (4.2,-0.05) {$\mapsto$};
  \node at (4.85,-0.05) {$\tfrac{1}{\sqrt{2}}\Big($};
  \sblock{5.85}{0.15}{2}{X_\sigma/2/cX, Z_\sigma/-1/cZ}{2/gX}{-1}
  \node at (7.6,-0.05) {$-$};
  \sblock{8.35}{0.15}{2}{X_\sigma/2/cX, Z_\sigma/2/cZ}{2/gY}{-1}
  \node at (10.0,-0.05) {$\Big)$};
  \node[small] at (6.57,-0.62) {$X$-only};
  \node[small] at (9.07,-0.62) {$XZ$, i.e., $Y$};
  \node at (10.45,-0.05) {$,$};
  \sblock{11.25}{0.15}{2}{X_\sigma/-1/cX, Z_\sigma/{2,3,4,5}/cZ}{2/gZ,3/gZ,4/gZ,5/gZ}{-1}
  \node[small] at (11.97,-0.62) {interaction tail};
  \node[small, anchor=west] at (12.75,-0.05) {unchanged};
\end{tikzpicture}
\end{align*}

Step 7 applies the $CL_1$ ladders to all registers. On the hopping
branches they turn every single mark into an adjacent pair, which gives the
$X_iX_{i+1}$ and $Y_iY_{i+1}$ stencils. On the interaction branches they turn
each tail back into its single mark:
\begin{align*}
\begin{tikzpicture}[x=1cm, y=1cm, baseline={([yshift=-0.6ex]current bounding box.center)}]
  \node[small, anchor=west] at (-0.9,-0.05) {hopping};
  \sblock{2.0}{0.15}{2}{X_\sigma/2/cX, Z_\sigma/-1/cZ}{2/gX}{-1}
  \node at (3.72,-0.05) {$-$};
  \sblock{4.45}{0.15}{2}{X_\sigma/2/cX, Z_\sigma/2/cZ}{2/gY}{-1}
  \sarrow{6.05}{7.2}{-0.05}{$CL_1$}
  \sblock{7.75}{0.15}{2}{X_\sigma/{2,3}/cX, Z_\sigma/-1/cZ}{2/gX,3/gX}{2}
  \node at (9.47,-0.05) {$-$};
  \sblock{10.2}{0.15}{2}{X_\sigma/{2,3}/cX, Z_\sigma/{2,3}/cZ}{2/gY,3/gY}{2}
  \foreach \x/\l in {2.72/{X_{i\sigma}}, 5.17/{X_{i\sigma}Z_{i\sigma}}, 8.47/{X_{i\sigma}X_{i+1,\sigma}}, 10.92/{Y_{i\sigma}Y_{i+1,\sigma}}} \node[small] at (\x,-0.62) {$\l$};
  \begin{scope}[yshift=-1.2cm]
  \node[small, anchor=west] at (-0.9,0) {interaction};
  \sblock{2.0}{0.05}{1}{Z_\sigma/{2,3,4,5}/cZ}{2/gZ,3/gZ,4/gZ,5/gZ}{-1}
  \sarrow{3.6}{7.2}{0}{$CL_1$}
  \sblock{7.75}{0.05}{1}{Z_\sigma/2/cZ}{2/gZ}{-1}
  \foreach \x/\l in {2.72/{t_i}, 8.47/{e_i}} \node[small] at (\x,-0.4) {$\ket{\l}_{Z_\sigma}$};
  \end{scope}
\end{tikzpicture}
\end{align*}

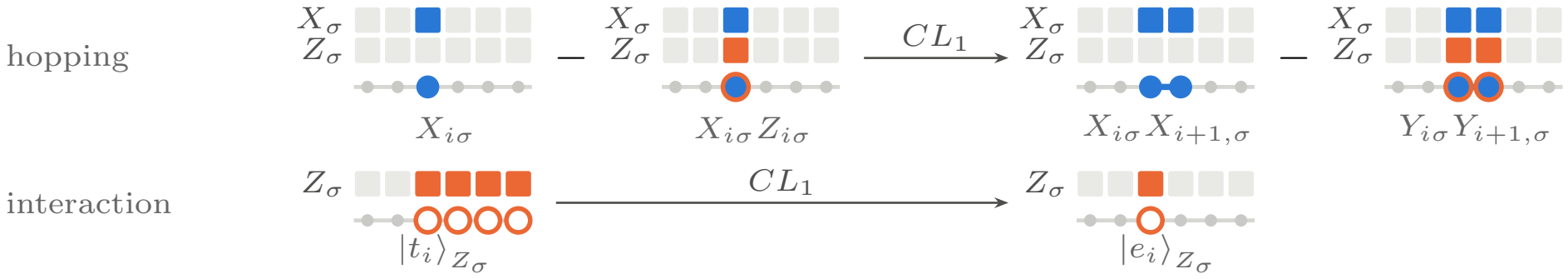
\cref{fig:chain_c} follows a $Y_i Y_{i+1}$ hopping term and a
$Z_{i\up}Z_{i\dn}$ interaction term through these steps. The order of the
steps matters: $CL_1^\dagger$ must act before Step 6 writes the hopping
$Z$-marks into the $Z_\sigma$ registers, otherwise it would turn those marks
into tails too.

\subsection{Correctness and depth scaling}\label{subsec:correct1d}

With our $\PR$ and $\PL$ fully assembled, we verify that it reproduces the Pauli coefficients of the chain Hamiltonian.

\begin{theorem}[Chain]\label{thm:1d} Consider the $n$-site 1D Hubbard model with Hamiltonian $H_{\rm 1D}$ defined in \cref{eq:H1d}.
Let $\PRchain$ be the ancilla-preparation circuit in \cref{fig:chain_a}, and $\PLchain$ be its companion circuit which drops the sign gates and reverses the $\CRy$ angles from Steps 4 and 6. Then
\begin{align}
\begin{split}
    \PRchain \ket{0^{4n}} = {}&
    -\sgn t \cdot \sqrt{\frac{\lvert t \rvert}{2\Nrm_1}}
    \sum_{i=0}^{n-2}\sum_{\sigma}
    \Bigl( \underset{\gchain{1/gX,2/gX}{1}}{\ket{p_i}_{X_\sigma}} - \underset{\gchain{1/gY,2/gY}{1}}{\ket{p_i}_{X_\sigma}\ket{p_i}_{Z_\sigma}}
    \Bigr) \\[4pt]
    & -\sgn V \cdot \sqrt{\frac{\lvert V \rvert}{4\Nrm_1}}
    \sum_{i=0}^{n-1}
    \Bigl( \underset{\gchain{1/gZ}{-1}}{\ket{e_i}_{Z_\up}} -\underset{\gchain{1/gZZ}{-1}}{\ket{e_i}_{Z_\up}\ket{e_i}_{Z_\dn}} + \underset{\gchain{1/gZ}{-1}}{\ket{e_i}_{Z_\dn}}
    \Bigr).
\end{split}
\label{eq:final1d}
\end{align}
Moreover, the FOQCS-LCU circuit $(\PLchain^\dagger \otimes I)\,\SEL_{\rm FOQCS}\,(\PRchain \otimes I)$ is an $(\Nrm_1,4n)$ block encoding of $H_{\rm 1D} -\frac{nV}{4}I$. 
\end{theorem}
\begin{proof}
See \cref{app:proofs}.
\end{proof}
Every basis state in \cref{eq:final1d} represents the stencil of one Pauli term $P_k$, whose squared amplitude is $\lvert \alpha_k \rvert/\Nrm_1$. For the hopping terms, both $\PRchain$ and $\PLchain$ contribute
$\sqrt{\lvert t \rvert/(2\Nrm_1)}$. The sign gate $s_t$ imposes the phase $-\sgn t$, yielding the Hamiltonian coefficient $-t/(2\Nrm_1)$. We note that for $Y_iY_{i+1}$, the $XZ$ stencil carries an extra minus sign canceled under SELECT through $(X_i Z_i)(X_{i+1} Z_{i+1})=-Y_i Y_{i+1}$. The interaction stencils recover their coefficients analogously.

Since $\PR$ and $\PL$ consist of either constant-depth operations or logarithmic-depth primitives in \cref{subsec:primitives}, it can be compiled efficiently for the one-dimensional nearest-neighbor Hubbard model. 

\begin{corollary}[Logarithmic-depth $\PR$ for the chain]\label{cor:logdepth}
With all-to-all qubit connectivity, the $\PRchain$ oracle for a chain of $n$ sites has $O(n)$ CNOT count and $O(\log n)$ CNOT depth.
\end{corollary}

\begin{proof}
We directly adopt the Dicke tree of \cref{lem:tree} in Step 3 of \cref{subsec:steps123}, and the divide-and-conquer CNOT ladders of \cref{lem:ladder,lem:variants} in Steps 5 and 7 of \cref{subsec:shield}. 
\end{proof}
With the depth-two SELECT, the full block encoding acts on $6n$ qubits ($4n$ ancillas and $2n$ system qubits) in depth $O(\log n)$, incurring a space-time volume $O(n\log n)$ per query. We derive the exact CNOT count and depth in \cref{subsec:counts1d}. For completeness, we give a linear-depth implementation of the same block encoding under nearest-neighbor qubit connectivity in
\cref{app:circuits}.


\section{Logarithmic-depth construction for the 2D Fermi--Hubbard model}\label{sec:2d}

\begin{table}[b]
\centering\small
\newcommand{\tabhead}[1]{\begin{tabular}[b]{@{}c@{}}#1\end{tabular}}
\setlength{\tabcolsep}{3pt}
\renewcommand{\arraystretch}{1.38}
\begin{tabular}{@{}lcl@{\hspace{4pt}}cc@{}}
\toprule
Family of Hamiltonian terms & \multicolumn{2}{l}{Pauli strings} & \tabhead{ 
Pauli string count} & \tabhead{Total $\ell_1$-weight}\\
\midrule
\multirow{4}{*}[-5pt]{2D hopping $c^\dagger_{i\sigma}c_{j\sigma}+c^{\dagger}_{j\sigma}c_{i\sigma}$} & \glat{1/0/gX,2/0/gX}{h} & $X_{i\sigma}X_{i+1,\sigma}$ & \multirow{4}{*}[-5pt]{$4N_b$} & \multirow{4}{*}[-5pt]{$2N_b \lvert t \rvert$}\\[2pt]
 & \glat{1/0/gY,2/0/gY}{h} & $Y_{i\sigma}Y_{i+1,\sigma}$ & & \\[2pt]
 & \glat{1/0/gX,1/1/gX,2/0/gZ,3/0/gZ,0/1/gZ}{v} & $X_{i\sigma}Z^{(i,i+n)}_{\sigma}X_{i+n,\sigma}$ & & \\[2pt]
 & \glat{1/0/gY,1/1/gY,2/0/gZ,3/0/gZ,0/1/gZ}{v} & $Y_{i\sigma}Z^{(i,i+n)}_{\sigma}Y_{i+n,\sigma}$ & & \\[2pt]
\addlinespace[2pt]
\multirow{2}{*}[-2.5pt]{2D on-site interaction $c^\dagger_{i\sigma}c_{i\sigma}$} & \glat{1/0/gZ}{x} & $Z_{i\sigma}$ & \multirow{2}{*}[-2.5pt]{$3mn$} & \multirow{2}{*}[-2.5pt]{$\tfrac34 mn \lvert V \rvert$}\\[2pt]
 & \glat{1/0/gZZ}{x} & $Z_{i\sigma}Z_{i\bar\sigma}$ & & \\[2pt]
\bottomrule
\end{tabular}
\caption{2D Hubbard model under Jordan--Wigner transformation.  Graphically, \gmark{gX}, \gmark{gZ}, and \gmark{gY} denote $X$, $Z$, and $Y$ operators, respectively, while \gmark{gZZ} denotes $Z$ on both spin-up and spin-down electrons at the same site. Each thick line indicates a hopping bond. $\bar{\sigma}$ labels the spin opposite to $\sigma$, and $N_b = 2mn-m-n$ counts the number of nearest-neighbor bonds on the $m\times n$ lattice.}
\label{tab:terms_2D}
\end{table}

This section constructs the $\PR$ and $\PL$ oracles for the two-dimensional Hubbard model. The Hamiltonian terms, together with their stencil representation, count and normalization weight are summarized in \cref{tab:terms_2D}. Moving from a chain to an $m \times n$ lattice mainly changes the hopping sector. The horizontal bonds keep the nearest-neighbor chain stencils. However, the vertical bonds connect sites which are $n$ positions apart in the Jordan--Wigner order, so that their stencils carry a $Z$-string on the $n-1$ sites in between. The lattice construction utilizes four $mn$-qubit mark registers and one coin ancilla $A$, for $4mn+1$ ancillas in
total, see \cref{fig:overview_d}. As for the chain, we reach logarithmic depth.

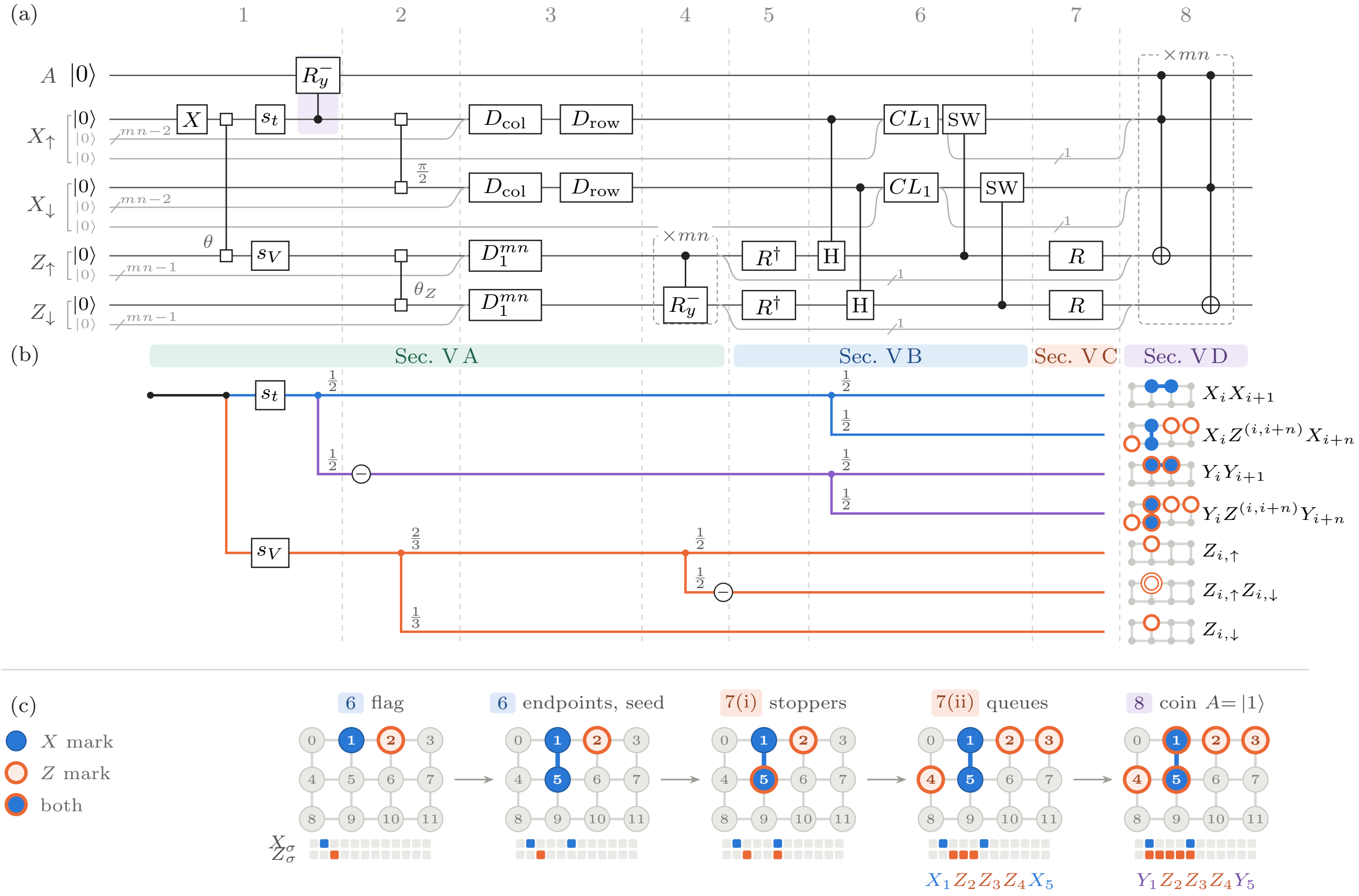
\begin{figure*}[t]
\centering
\begin{tikzpicture}[x=1cm,y=1cm]
  \foreach \x in {3.15,4.7,7.1,8.25,9.3,12.25,13.4} \draw[sep] (\x,0.62) -- (\x,-7.54);
  \foreach \c/\s in {1.85/1, 3.925/2, 5.9/3, 7.675/4, 8.775/5, 10.775/6, 12.825/7, 14.275/8}
    \node[font=\footnotesize, text=ink!55] at (\c,0.8) {\s};
  \fill[cP!13, rounded corners=2pt] (2.56,0.27) rectangle (3.1,-0.78);
  \draw[wire] (0.08,0) -- (15.15,0);
  \node[font=\footnotesize, text=ink!80, anchor=east] at (-0.5,0) {$A$};
  \node[font=\small, anchor=east] at (0.04,0) {$|0\rangle$};
  \foreach \y/\m/\e/\l in {-0.58/-0.84/-1.1/{X_{\up}}, -1.48/-1.74/-2.0/{X_{\dn}}} {
    \draw[wire] (0.08,\y) -- (15.15,\y);
    \draw[wire, ink!35] (0.08,\m) -- (4.5,\m) to[out=0,in=180] (4.8,\y);
    \draw[wire, ink!35] (0.08,\e) -- (10.05,\e) to[out=0,in=180] (10.32,\y);
    \draw[wire, ink!35] (11.0,\y) to[out=0,in=180] (11.27,\e) -- (13.33,\e) to[out=0,in=180] (13.6,\y);
    \draw[wire, ink!35] (12.54,\e-0.07) -- (12.66,\e+0.07); \node[font=\tiny, text=ink!50, anchor=south west, inner sep=0.5pt] at (12.63,\e) {$1$};
    \node[font=\footnotesize, text=ink!80, anchor=east] at (-0.5,\m) {$\l$};
    \draw[ink!45, line width=0.4pt] (-0.42,\y+0.05) -- (-0.47,\y+0.05) -- (-0.47,\e-0.05) -- (-0.42,\e-0.05);
    \node[font=\scriptsize, anchor=east] at (0.04,\y) {$|0\rangle$};
    \node[font=\tiny, text=ink!45, anchor=east] at (0.04,\m) {$|0\rangle$};
    \node[font=\tiny, text=ink!45, anchor=east] at (0.04,\e) {$|0\rangle$};
    \draw[wire, ink!35] (0.1,\m-0.07) -- (0.22,\m+0.07); \node[font=\tiny, text=ink!50, anchor=south west, inner sep=0.5pt] at (0.19,\m) {$mn{-}2$};}
  \foreach \y/\m/\l in {-2.38/-2.64/{Z_{\up}}, -3.03/-3.29/{Z_{\dn}}} {
    \draw[wire] (0.08,\y) -- (15.15,\y);
    \draw[wire, ink!35] (0.08,\m) -- (4.5,\m) to[out=0,in=180] (4.8,\y);
    \node[font=\footnotesize, text=ink!80, anchor=east] at (-0.5,\y-0.13) {$\l$};
    \draw[ink!45, line width=0.4pt] (-0.42,\y+0.05) -- (-0.47,\y+0.05) -- (-0.47,\m-0.05) -- (-0.42,\m-0.05);
    \node[font=\scriptsize, anchor=east] at (0.04,\y) {$|0\rangle$};
    \node[font=\tiny, text=ink!45, anchor=east] at (0.04,\m) {$|0\rangle$};
    \draw[wire, ink!35] (0.16,\m-0.07) -- (0.28,\m+0.07); \node[font=\tiny, text=ink!50, anchor=south west, inner sep=0.5pt] at (0.27,\m) {$mn{-}1$};
    \draw[wire, ink!35] (8.12,\y) to[out=0,in=180] (8.4,\y-0.32) -- (13.33,\y-0.32) to[out=0,in=180] (13.6,\y);
    \draw[wire, ink!35] (10.34,\y-0.32-0.07) -- (10.46,\y-0.32+0.07); \node[font=\tiny, text=ink!50, anchor=south west, inner sep=0.5pt] at (10.43,\y-0.32) {$1$};}
  \node[gbox] at (1.17,-0.58) {$X$};
  \glink{1.62}{-0.58}{-2.38} \node[small, anchor=east] at (1.57,-2.19) {$\theta$};
  \node[gbox] at (2.2,-0.58) {$s_t$}; \node[gbox] at (2.2,-2.38) {$s_V$};
  \cbox{2.83}{-0.58}{0}{$R_y^{-}$}
  \glink{3.925}{-0.58}{-1.48} \node[small, anchor=west] at (3.975,-1.29) {$\tfrac{\pi}{2}$};
  \glink{3.925}{-2.38}{-3.03} \node[small, anchor=west] at (3.975,-2.83) {$\theta_Z$};
  \node[gbox, minimum width=0.95cm] at (5.3,-0.58) {$D_{\mathrm{col}}$};
  \node[gbox, minimum width=0.95cm] at (6.5,-0.58) {$D_{\mathrm{row}}$};
  \node[gbox, minimum width=0.95cm] at (5.3,-1.48) {$D_{\mathrm{col}}$};
  \node[gbox, minimum width=0.95cm] at (6.5,-1.48) {$D_{\mathrm{row}}$};
  \node[gbox, minimum width=0.95cm] at (5.3,-2.38) {$D^{mn}_1$};
  \node[gbox, minimum width=0.95cm] at (5.3,-3.03) {$D^{mn}_1$};
  \draw[ink!45, line width=0.45pt, dash pattern=on 1.6pt off 1.2pt, rounded corners=2pt] (7.255,-2.12) rectangle (8.095,-3.28);
  \cbox{7.675}{-2.38}{-3.03}{$R_y^{-}$}
  \node[font=\scriptsize, text=ink!70, fill=white, inner sep=1pt] at (7.675,-2.12) {$\times mn$};
  \node[gbox, minimum width=0.7cm] at (8.775,-2.38) {$R^{\dagger}$};
  \node[gbox, minimum width=0.7cm] at (8.775,-3.03) {$R^{\dagger}$};
  \cbox{9.6}{-0.58}{-2.38}{$\rm H$}
  \cbox{9.98}{-1.48}{-3.03}{$\rm H$}
  \node[gbox, minimum width=0.62cm] at (10.65,-0.58) {$CL_1$};
  \node[gbox, minimum width=0.62cm] at (10.65,-1.48) {$CL_1$};
  \cbox{11.35}{-2.38}{-0.58}{\scriptsize SW}
  \cbox{11.85}{-3.03}{-1.48}{\scriptsize SW}
  \node[gbox, minimum width=0.7cm] at (12.825,-2.38) {$R$};
  \node[gbox, minimum width=0.7cm] at (12.825,-3.03) {$R$};
  \draw[ink!45, line width=0.45pt, dash pattern=on 1.6pt off 1.2pt, rounded corners=2pt] (13.65,0.27) rectangle (14.9,-3.28);
  \cnot{13.95}{0}{-2.38} \fill[ink] (13.95,-0.58) circle (1.6pt);
  \cnot{14.6}{0}{-3.03} \fill[ink] (14.6,-1.48) circle (1.6pt);
  \node[font=\scriptsize, text=ink!70, fill=white, inner sep=1pt] at (14.275,0.27) {$\times mn$};
  \node[lbl, anchor=west] at (-1.35,0.8) {\subfiglabel{1}{fig:lattice_a}(a)};
  \begin{scope}[yshift=-0.72cm]
  \fill[cG!14, rounded corners=2pt] (0.61,-3.13) rectangle (8.19,-2.83);
  \node[font=\footnotesize, text=cG!62!black, inner sep=0pt] at (4.4,-2.98) {\cref*{subsec:bonds}};
  \fill[cX!14, rounded corners=2pt] (8.31,-3.13) rectangle (12.19,-2.83);
  \node[font=\footnotesize, text=cX!62!black, inner sep=0pt] at (10.25,-2.98) {\cref*{subsec:sitebond}};
  \fill[cZ!14, rounded corners=2pt] (12.31,-3.13) rectangle (13.34,-2.83);
  \node[font=\footnotesize, text=cZ!62!black, inner sep=0pt] at (12.825,-2.98) {\cref*{subsec:ropes}};
  \fill[cP!14, rounded corners=2pt] (13.46,-3.13) rectangle (15.09,-2.83);
  \node[font=\footnotesize, text=cP!62!black, inner sep=0pt] at (14.275,-2.98) {\cref*{subsec:coin}};
  \draw[ink, line width=0.9pt] (0.62,-3.5) -- (1.62,-3.5);
  \fill[ink] (0.62,-3.5) circle (1.3pt);
  \draw[draw=cX, line width=0.9pt] (1.62,-3.5) -- (13.2,-3.5);
  \draw[draw=cZ, line width=0.9pt] (1.62,-3.5) -- (1.62,-5.58) -- (13.2,-5.58);
  \fill[ink] (1.62,-3.5) circle (1.3pt);
  \node[gbox] at (2.2,-3.5) {$s_t$};
  \node[gbox] at (2.2,-5.58) {$s_V$};
  \draw[draw=cP, line width=0.9pt] (2.83,-3.5) -- (2.83,-4.54) -- (13.2,-4.54);
  \fill[cP] (2.83,-3.5) circle (1.3pt);
  \fill[cX] (2.83,-3.5) circle (1.3pt);
  \node[font=\tiny, text=ink!75, inner sep=1pt, anchor=south west] at (2.88,-3.49) {$\tfrac12$};
  \node[font=\tiny, text=ink!75, inner sep=1pt, anchor=south west] at (2.88,-4.53) {$\tfrac12$};
  \node[circle, draw=ink, fill=white, line width=0.45pt, inner sep=0pt, minimum size=6.2pt, font=\tiny] at (3.4,-4.54) {$-$};
  \draw[draw=cZ, line width=0.9pt] (3.925,-5.58) -- (3.925,-6.62) -- (13.2,-6.62);
  \fill[cZ] (3.925,-5.58) circle (1.3pt);
  \node[font=\tiny, text=ink!75, inner sep=1pt, anchor=south west] at (3.975,-5.57) {$\tfrac23$};
  \node[font=\tiny, text=ink!75, inner sep=1pt, anchor=south west] at (3.975,-6.61) {$\tfrac13$};
  \draw[draw=cZ, line width=0.9pt] (7.675,-5.58) -- (7.675,-6.1) -- (13.2,-6.1);
  \fill[cZ] (7.675,-5.58) circle (1.3pt);
  \node[font=\tiny, text=ink!75, inner sep=1pt, anchor=south west] at (7.725,-5.57) {$\tfrac12$};
  \node[font=\tiny, text=ink!75, inner sep=1pt, anchor=south west] at (7.725,-6.09) {$\tfrac12$};
  \node[circle, draw=ink, fill=white, line width=0.45pt, inner sep=0pt, minimum size=6.2pt, font=\tiny] at (8.175,-6.1) {$-$};
  \draw[draw=cX, line width=0.9pt] (9.6,-3.5) -- (9.6,-4.02) -- (13.2,-4.02);
  \fill[cX] (9.6,-3.5) circle (1.3pt);
  \node[font=\tiny, text=ink!75, inner sep=1pt, anchor=south west] at (9.65,-3.49) {$\tfrac12$};
  \node[font=\tiny, text=ink!75, inner sep=1pt, anchor=south west] at (9.65,-4.01) {$\tfrac12$};
  \draw[draw=cP, line width=0.9pt] (9.6,-4.54) -- (9.6,-5.06) -- (13.2,-5.06);
  \fill[cP] (9.6,-4.54) circle (1.3pt);
  \node[font=\tiny, text=ink!75, inner sep=1pt, anchor=south west] at (9.65,-4.53) {$\tfrac12$};
  \node[font=\tiny, text=ink!75, inner sep=1pt, anchor=south west] at (9.65,-5.05) {$\tfrac12$};
  \begin{scope}[shift={(13.56,-3.5)}, x=0.26cm, y=0.24cm]
    \foreach \r in {0.5,-0.5} \draw[faint, line width=0.9pt] (0,\r) -- (3,\r);
    \foreach \c in {0,...,3} \draw[faint, line width=0.9pt] (\c,0.5) -- (\c,-0.5);
    \draw[gbond] (1,0.5) -- (2,0.5);
    \foreach \c in {0,...,3} \foreach \r in {0.5,-0.5} \node[g0] at (\c,\r) {};
    \foreach \c/\r/\s in {1/0/gX,2/0/gX} \node[\s] at (\c,0.5-\r) {};
  \end{scope}
  \node[font=\scriptsize, anchor=west, inner sep=1pt] at (14.44,-3.5) {$X_iX_{i+1}$};
  \begin{scope}[shift={(13.56,-4.02)}, x=0.26cm, y=0.24cm]
    \foreach \r in {0.5,-0.5} \draw[faint, line width=0.9pt] (0,\r) -- (3,\r);
    \foreach \c in {0,...,3} \draw[faint, line width=0.9pt] (\c,0.5) -- (\c,-0.5);
    \draw[gbond] (1,0.5) -- (1,-0.5);
    \foreach \c in {0,...,3} \foreach \r in {0.5,-0.5} \node[g0] at (\c,\r) {};
    \foreach \c/\r/\s in {1/0/gX,1/1/gX,2/0/gZ,3/0/gZ,0/1/gZ} \node[\s] at (\c,0.5-\r) {};
  \end{scope}
  \node[font=\scriptsize, anchor=west, inner sep=1pt] at (14.44,-4.02) {$X_iZ^{(i,i+n)}X_{i+n}$};
  \begin{scope}[shift={(13.56,-4.54)}, x=0.26cm, y=0.24cm]
    \foreach \r in {0.5,-0.5} \draw[faint, line width=0.9pt] (0,\r) -- (3,\r);
    \foreach \c in {0,...,3} \draw[faint, line width=0.9pt] (\c,0.5) -- (\c,-0.5);
    \draw[gbond] (1,0.5) -- (2,0.5);
    \foreach \c in {0,...,3} \foreach \r in {0.5,-0.5} \node[g0] at (\c,\r) {};
    \foreach \c/\r/\s in {1/0/gY,2/0/gY} \node[\s] at (\c,0.5-\r) {};
  \end{scope}
  \node[font=\scriptsize, anchor=west, inner sep=1pt] at (14.44,-4.54) {$Y_iY_{i+1}$};
  \begin{scope}[shift={(13.56,-5.06)}, x=0.26cm, y=0.24cm]
    \foreach \r in {0.5,-0.5} \draw[faint, line width=0.9pt] (0,\r) -- (3,\r);
    \foreach \c in {0,...,3} \draw[faint, line width=0.9pt] (\c,0.5) -- (\c,-0.5);
    \draw[gbond] (1,0.5) -- (1,-0.5);
    \foreach \c in {0,...,3} \foreach \r in {0.5,-0.5} \node[g0] at (\c,\r) {};
    \foreach \c/\r/\s in {1/0/gY,1/1/gY,2/0/gZ,3/0/gZ,0/1/gZ} \node[\s] at (\c,0.5-\r) {};
  \end{scope}
  \node[font=\scriptsize, anchor=west, inner sep=1pt] at (14.44,-5.06) {$Y_iZ^{(i,i+n)}Y_{i+n}$};
  \begin{scope}[shift={(13.56,-5.58)}, x=0.26cm, y=0.24cm]
    \foreach \r in {0.5,-0.5} \draw[faint, line width=0.9pt] (0,\r) -- (3,\r);
    \foreach \c in {0,...,3} \draw[faint, line width=0.9pt] (\c,0.5) -- (\c,-0.5);
    \foreach \c in {0,...,3} \foreach \r in {0.5,-0.5} \node[g0] at (\c,\r) {};
    \foreach \c/\r/\s in {1/0/gZ} \node[\s] at (\c,0.5-\r) {};
  \end{scope}
  \node[font=\scriptsize, anchor=west, inner sep=1pt] at (14.44,-5.58) {$Z_{i,\up}$};
  \begin{scope}[shift={(13.56,-6.1)}, x=0.26cm, y=0.24cm]
    \foreach \r in {0.5,-0.5} \draw[faint, line width=0.9pt] (0,\r) -- (3,\r);
    \foreach \c in {0,...,3} \draw[faint, line width=0.9pt] (\c,0.5) -- (\c,-0.5);
    \foreach \c in {0,...,3} \foreach \r in {0.5,-0.5} \node[g0] at (\c,\r) {};
    \foreach \c/\r/\s in {1/0/gZZ} \node[\s] at (\c,0.5-\r) {};
  \end{scope}
  \node[font=\scriptsize, anchor=west, inner sep=1pt] at (14.44,-6.1) {$Z_{i,\up}Z_{i,\dn}$};
  \begin{scope}[shift={(13.56,-6.62)}, x=0.26cm, y=0.24cm]
    \foreach \r in {0.5,-0.5} \draw[faint, line width=0.9pt] (0,\r) -- (3,\r);
    \foreach \c in {0,...,3} \draw[faint, line width=0.9pt] (\c,0.5) -- (\c,-0.5);
    \foreach \c in {0,...,3} \foreach \r in {0.5,-0.5} \node[g0] at (\c,\r) {};
    \foreach \c/\r/\s in {1/0/gZ} \node[\s] at (\c,0.5-\r) {};
  \end{scope}
  \node[font=\scriptsize, anchor=west, inner sep=1pt] at (14.44,-6.62) {$Z_{i,\dn}$};
  \draw[faint, line width=0.5pt] (-1.35,-7.12) -- (15.9,-7.12);
  \begin{scope}[shift={(0,-7.96)}]
  \def\d{0.52}
  \newcommand{\lat}[1][1]{
    \foreach \j in {0,1,2} \foreach \i in {0,1,2} \draw[faint, line width=0.9pt] (\i*\d,-\j*\d) -- (\i*\d+\d,-\j*\d);
    \foreach \j in {0,1} \foreach \i in {0,...,3} \draw[faint, line width=0.9pt] (\i*\d,-\j*\d) -- (\i*\d,-\j*\d-\d);
    \ifnum#1=1 \draw[cX, line width=1.7pt] (\d,0) -- (\d,-\d);\fi
    \foreach \i in {0,...,3} \foreach \j in {0,1,2} {\pgfmathtruncatemacro{\s}{\i+4*\j} \node[node0, minimum size=0.33cm, font=\tiny, text=ink!60] at (\i*\d,-\j*\d) {\s};}}
  \newcommand{\mk}[4]{\node[#1, minimum size=0.33cm, font=\tiny\bfseries] at (#2*\d,-#3*\d) {#4};}
  \begin{scope}[shift={(2.75,-0.09)}]
    \lat[0]
    \foreach \st/\a/\b/\s in {nodeX/1/0/1,nodeZ/2/0/2} {\mk{\st}{\a}{\b}{\s}}
    \cells{-0.03}{-1.42}{12}{1}{cX}{0.135}
    \cells{-0.03}{-1.57}{12}{2}{cZ}{0.135}
  \end{scope}
  \node[font=\scriptsize, text=ink!80, inner sep=1pt] at (3.53,0.4) {\stepbox{cX}{6}\,\,flag};
  \draw[-{Stealth[length=4pt]}, soft, line width=0.6pt] (4.63,-0.61) -- (5.15,-0.61);
  \begin{scope}[shift={(5.47,-0.09)}]
    \lat
    \foreach \st/\a/\b/\s in {nodeX/1/0/1,nodeX/1/1/5,nodeZ/2/0/2} {\mk{\st}{\a}{\b}{\s}}
    \cells{-0.03}{-1.42}{12}{1,5}{cX}{0.135}
    \cells{-0.03}{-1.57}{12}{2}{cZ}{0.135}
  \end{scope}
  \node[font=\scriptsize, text=ink!80, inner sep=1pt] at (6.25,0.4) {\stepbox{cX}{6}\,\,endpoints, seed};
  \draw[-{Stealth[length=4pt]}, soft, line width=0.6pt] (7.35,-0.61) -- (7.87,-0.61);
  \begin{scope}[shift={(8.19,-0.09)}]
    \lat
    \foreach \st/\a/\b/\s in {nodeX/1/0/1,nodeXZ/1/1/5,nodeZ/2/0/2} {\mk{\st}{\a}{\b}{\s}}
    \cells{-0.03}{-1.42}{12}{1,5}{cX}{0.135}
    \cells{-0.03}{-1.57}{12}{2,5}{cZ}{0.135}
  \end{scope}
  \node[font=\scriptsize, text=ink!80, inner sep=1pt] at (8.97,0.4) {\stepbox{cZ}{7(i)}\,\,stoppers};
  \draw[-{Stealth[length=4pt]}, soft, line width=0.6pt] (10.07,-0.61) -- (10.59,-0.61);
  \begin{scope}[shift={(10.91,-0.09)}]
    \lat
    \foreach \st/\a/\b/\s in {nodeX/1/0/1,nodeX/1/1/5,nodeZ/2/0/2,nodeZ/3/0/3,nodeZ/0/1/4} {\mk{\st}{\a}{\b}{\s}}
    \cells{-0.03}{-1.42}{12}{1,5}{cX}{0.135}
    \cells{-0.03}{-1.57}{12}{2,3,4}{cZ}{0.135}
  \end{scope}
  \node[font=\scriptsize, text=ink!80, inner sep=1pt] at (11.69,0.4) {\stepbox{cZ}{7(ii)}\,\,queues};
  \node[font=\scriptsize] at (11.69,-1.95) {$\textcolor{cX}{X_1}\textcolor{cZ!85!black}{Z_2Z_3Z_4}\textcolor{cX}{X_5}$};
  \draw[-{Stealth[length=4pt]}, soft, line width=0.6pt] (12.79,-0.61) -- (13.31,-0.61);
  \begin{scope}[shift={(13.63,-0.09)}]
    \lat
    \foreach \st/\a/\b/\s in {nodeXZ/1/0/1,nodeXZ/1/1/5,nodeZ/2/0/2,nodeZ/3/0/3,nodeZ/0/1/4} {\mk{\st}{\a}{\b}{\s}}
    \cells{-0.03}{-1.42}{12}{1,5}{cX}{0.135}
    \cells{-0.03}{-1.57}{12}{1,2,3,4,5}{cZ}{0.135}
  \end{scope}
  \node[font=\scriptsize, text=ink!80, inner sep=1pt] at (14.41,0.4) {\stepbox{cP}{8}\,\,coin $A{=}\ket{1}$};
  \node[font=\scriptsize] at (14.41,-1.95) {$\textcolor{cP!85!black}{Y_1}\textcolor{cZ!85!black}{Z_2Z_3Z_4}\textcolor{cP!85!black}{Y_5}$};
  \node[nodeX, minimum size=0.26cm] at (-1.15,-0.1) {}; \node[small, anchor=west] at (-0.95,-0.1) {$X$ mark};
  \node[nodeZ, minimum size=0.26cm] at (-1.15,-0.52) {}; \node[small, anchor=west] at (-0.95,-0.52) {$Z$ mark};
  \node[nodeXZ, minimum size=0.26cm] at (-1.15,-0.94) {}; \node[small, anchor=west] at (-0.95,-0.94) {both};
  \foreach \y/\l in {-1.454/{X_\sigma},-1.604/{Z_\sigma}} \node[font=\scriptsize, text=ink!80, anchor=east] at (2.68,\y) {$\l$};
  \end{scope}
  \node[lbl, anchor=west] at (-1.35,-2.98) {\subfiglabel{2}{fig:lattice_b}(b)};
  \node[lbl, anchor=west] at (-1.35,-7.61) {\subfiglabel{3}{fig:lattice_c}(c)};
  \end{scope}
\end{tikzpicture}
\caption{Hubbard-lattice $\PR$ oracle. (a)~Circuit on the ancilla registers. Step 1 loads the coin $A$ (shaded). Steps 1 and 2 act only on the first qubit of each register. The other qubits join at the Dicke trees of Step 3, except the corner qubit of $X_\sigma$, from which no bond starts and which joins only at the ladder of Step 6. Neither the corner qubit of $X_\sigma$ nor the last qubit of $Z_\sigma$ takes part in the Fredkin gates, and the last qubit of $Z_\sigma$ is not acted on by $R^\dagger$, the controlled Hadamards or $R$, so these qubits are drawn apart until Step 8. $D_{\mathrm{col}}$ and $D_{\mathrm{row}}$ (Step 3) are Dicke cascades down the first column and across the rows. Step 5 applies $R^\dagger$ to the $Z_\sigma$ registers. Step 6 turns a site mark into the two endpoints of a bond: $(m-1)(n-1)$ controlled Hadamards from $X_{i,\sigma}$ write a flag on $Z_{i+1,\sigma}$ (CNOTs on the last column), the ladder $CL_1$ completes the horizontal bonds, and $n(m-1)$ Fredkin gates (SW), controlled by $Z_{i+1,\sigma}$, swap $X_{i+1,\sigma}$ and $X_{i+n,\sigma}$ on the vertical branch. $R$ (Step 7) writes the Jordan–Wigner strings. In Step 8 the coin chooses between $XX$ and $YY$. (b)~Decision tree; each leaf is a stencil type with weight $\lvert t \rvert/(2\Nrm_2)$ (hopping) or $\lvert V \rvert/(4\Nrm_2)$ (interaction), and the $A = \ket{1}$ branches are purple. (c)~A vertical-bond hopping stencil on a $3\times4$ lattice, with the $X_\sigma$ and $Z_\sigma$ registers below each snapshot. Step 6 writes the flag on $Z_2$ and moves the second endpoint to $X_5$; the flag stays as the seed of the $Z$-string. Step 7 adds stoppers at the end of the string, fills it and clears the stoppers, and Step 8 turns $XX$ into $YY$ on the $A = \ket{1}$ branch. $\PL$ has the same circuit without sign gates and with the $-\pi/2$ rotations of Steps 1 and 4 reversed; its tree has no minus signs (\sgnmark).
}
\label{fig:lattice}
\end{figure*}

For a 2D Hubbard lattice of $mn$ sites, \cref{fig:lattice} brings these pieces together in a compact design, showing the circuit layout, decision tree, and ancilla mark patterns after each stage.
The hopping stencils are built in four stages. First, a Dicke tree places the hopping mark on a site $i$ with amplitude proportional to $\sqrt{b_i}$, where $b_i$ is the number of bonds that start at $i$, so that every bond ends up with the same weight (\cref{subsec:bonds}). We introduce a coin ancilla to distinguish $XX$ from $YY$ hopping (\cref{subsec:coin}). We then promote site marks to bond endpoints, leaving a seed for the Jordan--Wigner string of each vertical bond (\cref{subsec:sitebond}), and grow the seeds into strings (\cref{subsec:ropes}).  Finally, in \cref{subsec:correct2d} we show that the whole $\PR$ circuit runs in depth $O(\log mn)$, by using the primitives described in \cref{subsec:primitives}.

\tikzexternaldisable
\tikzexternalenable

\subsection{Weighting sites by bond count}\label{subsec:bonds}

Step 1 sets the total hopping weight by applying $\Gamma(\theta)$ with
\begin{align}
    \theta = 2\arccos\sqrt{\frac{2N_b \lvert t \rvert}{\Nrm_2}}.
    \label{eq:theta2}
\end{align}
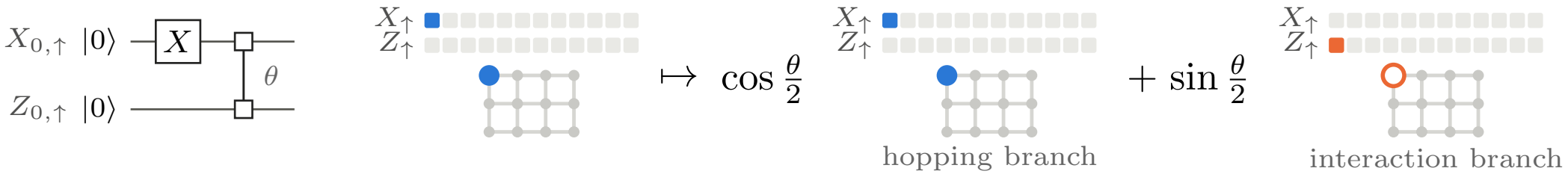
\begin{align*}
\begin{tikzpicture}[x=1cm, y=1cm, baseline={([yshift=-0.6ex]current bounding box.center)}]
  \foreach \y/\l in {0.13/{X_{0,\up}},-0.47/{Z_{0,\up}}} {\draw[wire] (0,\y) -- (1.45,\y);
    \node[font=\scriptsize, anchor=east] at (0.02,\y) {$\ket{0}$}; \node[font=\scriptsize, text=ink!80, anchor=east] at (-0.42,\y) {$\l$};}
  \node[gbox] at (0.42,0.13) {$X$};
  \glink{1.0}{0.13}{-0.47} \node[small, anchor=west] at (1.05,-0.17) {$\theta$};
  \lblock{2.6}{0.25}{2}{X_{\up}/0/cX/12, Z_{\up}/-1/cZ/12}{0/0/gX}{n/0/0}
  \node at (4.85,-0.2) {$\mapsto$};
  \node at (5.6,-0.2) {$\cos\tfrac{\theta}{2}$};
  \lblock{6.65}{0.25}{2}{X_{\up}/0/cX/12, Z_{\up}/-1/cZ/12}{0/0/gX}{n/0/0}
  \node at (8.95,-0.2) {$+$};
  \node at (9.55,-0.2) {$\sin\tfrac{\theta}{2}$};
  \lblock{10.6}{0.25}{2}{X_{\up}/-1/cX/12, Z_{\up}/0/cZ/12}{0/0/gZ}{n/0/0}
  \node[small] at (7.6,-0.9) {hopping branch};
  \node[small] at (11.55,-0.9) {interaction branch};
\end{tikzpicture}
\end{align*}
This step also prepares the coin ancilla $A$, which later divides between $XX$
and $YY$ hopping terms. Conditioned on the hopping mark on $X_{0,\up}$, it rotates the
coin to
\begin{align}
    R_y (-\pi/2) \ket{0}_{A} = \frac{1}{\sqrt{2}} \left( \ket{0}_{A} - \ket{1}_{A} \right),
    \label{eq:coin_rot}
\end{align}
where $\ket{0}_A$ indexes the $XX$ branch and $\ket{1}_A$ the $YY$ branch:
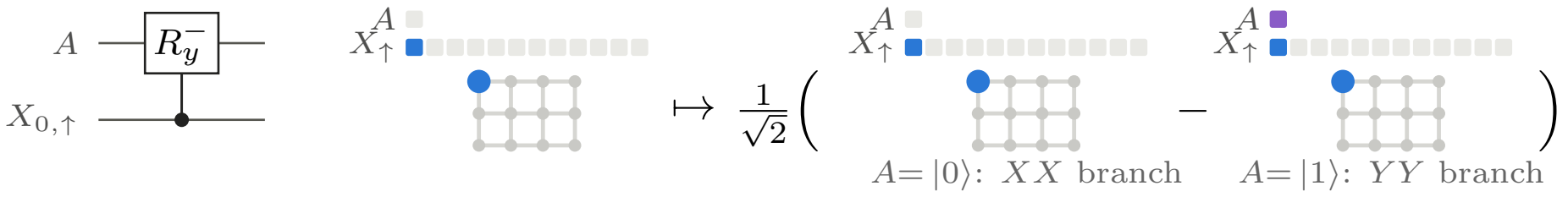
\begin{align*}
\begin{tikzpicture}[x=1cm, y=1cm, baseline={([yshift=-0.6ex]current bounding box.center)}]
  \foreach \y/\l in {0.13/{A},-0.47/{X_{0,\up}}} {\draw[wire] (0,\y) -- (1.3,\y);
    \node[font=\scriptsize, text=ink!80, anchor=east] at (-0.03,\y) {$\l$};}
  \cbox{0.65}{-0.47}{0.13}{$R_y^{-}$}
  \lblock{2.4}{0.25}{2}{A/-1/cP/1, X_{\up}/0/cX/12}{0/0/gX}{n/0/0}
  \node at (4.65,-0.4) {$\mapsto$};
  \node at (5.3,-0.4) {$\tfrac{1}{\sqrt{2}}\Big($};
  \lblock{6.3}{0.25}{2}{A/-1/cP/1, X_{\up}/0/cX/12}{0/0/gX}{n/0/0}
  \node at (8.55,-0.4) {$-$};
  \lblock{9.15}{0.25}{2}{A/0/cP/1, X_{\up}/0/cX/12}{0/0/gX}{n/0/0}
  \node at (11.35,-0.4) {$\Big)$};
  \node[small] at (7.25,-0.9) {$A{=}\ket{0}$: $XX$ branch};
  \node[small] at (10.1,-0.9) {$A{=}\ket{1}$: $YY$ branch};
\end{tikzpicture}
\end{align*}
The coin is then left untouched until Step 8, which uses it to turn the $XX$
stencils into $YY$ stencils once the bond endpoints and the Jordan--Wigner
strings are in place.

Step 2 proceeds exactly as in the chain construction of
\cref{subsec:steps123}: the hopping weight is split $1{:}1$ between the
$X_\up$ and $X_\dn$ registers, and the interaction weight $2{:}1$ between the
$Z_\up$ and $Z_\dn$ registers.

In Step 3, uniform Dicke trees spread the interaction marks over all
$mn$ sites of the $Z_\up$ and $Z_\dn$ registers. In parallel, the hopping
marks are spread over the sites of the $X_\sigma$ registers, but with an
amplitude that depends on the site. Unlike on a chain,
a lattice site can be the endpoint of both horizontal and vertical bonds. To
avoid counting a bond twice, we assign each horizontal bond to its left
endpoint and each vertical bond to its upper endpoint. A site then has two
bonds assigned to it, one to its right and one below it, unless it lies on the
last row or the last column. A site on the last row or column has one bond,
and the bottom-right site has none. We call $b_i$ the bond count of site $i$. For site $i$ in row $r$ and column
$c$,
\begin{equation}
    b_i = \begin{cases}
        1 & \text{if } c<n-1 \\
        0 & \text{otherwise}
    \end{cases} ~+~
    \begin{cases}
        1 & \text{if } r<m-1 \\
        0 & \text{otherwise}
    \end{cases}.
    \label{eq:bondcount}
\end{equation}
Every row except the last contributes $2n-1$ bonds and the last contributes
$n-1$, so $\sum_i b_i=N_b$, the total bond count defined in
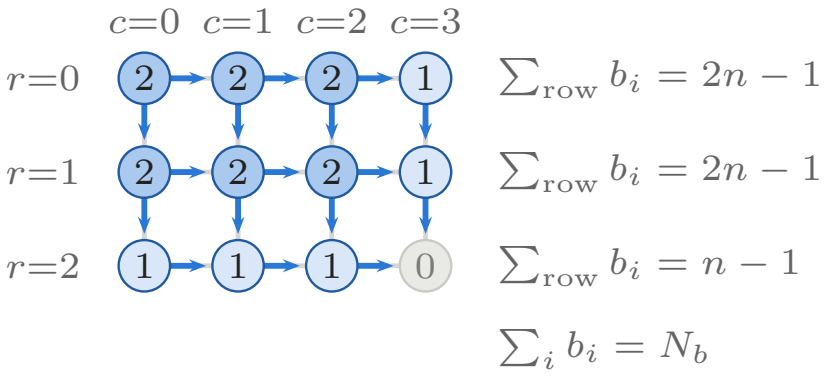
\cref{subsec:model}.
\begin{align*}
\begin{tikzpicture}[x=1cm, y=1cm, baseline={([yshift=-0.6ex]current bounding box.center)}]
  \def\d{0.62}
  \foreach \r in {0,1,2} \draw[faint, line width=0.9pt] (0,-\r*\d) -- (3*\d,-\r*\d);
  \foreach \c in {0,...,3} \draw[faint, line width=0.9pt] (\c*\d,0) -- (\c*\d,-2*\d);
  \foreach \c in {0,1,2} \foreach \r in {0,1,2} \draw[cX, line width=1.1pt, -{Stealth[length=3.2pt]}] (\c*\d,-\r*\d) -- (\c*\d+0.66*\d,-\r*\d);
  \foreach \c in {0,...,3} \foreach \r in {0,1} \draw[cX, line width=1.1pt, -{Stealth[length=3.2pt]}] (\c*\d,-\r*\d) -- (\c*\d,-\r*\d-0.66*\d);
  \foreach \c/\r/\b/\f in {0/0/2/40,1/0/2/40,2/0/2/40,3/0/1/18, 0/1/2/40,1/1/2/40,2/1/2/40,3/1/1/18, 0/2/1/18,1/2/1/18,2/2/1/18}
    \node[circle, fill=cX!\f, draw=cX!75!black, line width=0.45pt, inner sep=0pt, minimum size=0.34cm, font=\scriptsize, text=ink] at (\c*\d,-\r*\d) {$\b$};
  \node[node0, minimum size=0.34cm, font=\scriptsize, text=ink!60] at (3*\d,-2*\d) {$0$};
  \foreach \r/\l in {0/{2n-1},1/{2n-1},2/{n-1}} \node[small, anchor=west] at (3*\d+0.35,-\r*\d) {$\textstyle\sum_{\text{row}} b_i = \l$};
  \foreach \c in {0,...,3} \node[small] at (\c*\d,0.38) {$c{=}\c$};
  \foreach \r in {0,1,2} \node[small, anchor=east] at (-0.3,-\r*\d) {$r{=}\r$};
  \node[small, anchor=west] at (3*\d+0.35,-2*\d-0.55) {$\textstyle\sum_i b_i = N_b$};
\end{tikzpicture}
\end{align*}
Each bond must carry the same weight, so Step 3 gives site $i$ an
amplitude proportional to $\sqrt{b_i}$.

Step 3 distributes the hopping weight among the rows, with amplitudes
proportional to $\sqrt{2n-1}$ for the first $(m-1)$ rows and $\sqrt{n-1}$ for
the last. Step 4 then distributes each row amplitude across its sites
according to $\sqrt{b_i}$, with all $m$ row cascades implemented in parallel:
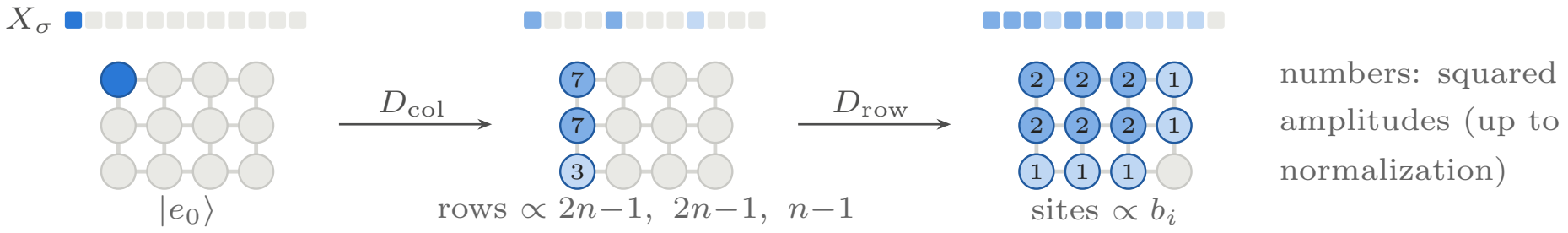
\begin{align*}
\begin{tikzpicture}[x=1cm, y=1cm, baseline={([yshift=-0.6ex]current bounding box.center)}]
  \def\d{0.36}
  \foreach \xx/\ws in {0/{0/0//100}, 3.6/{0/0/7/60,0/1/7/60,0/2/3/28}, 7.2/{0/0/2/60,1/0/2/60,2/0/2/60,3/0/1/30,0/1/2/60,1/1/2/60,2/1/2/60,3/1/1/30,0/2/1/30,1/2/1/30,2/2/1/30}} {
  \begin{scope}[shift={(\xx,0)}]
    \foreach \k in {0,...,11} \fill[cellE, rounded corners=0.6pt] ({\k*0.16},0.25) rectangle ++(0.134,0.134);
    \foreach \c in {0,1,2} \draw[faint, line width=0.9pt] (0.42,-0.15-\c*\d) -- (0.42+3*\d,-0.15-\c*\d);
    \foreach \c in {0,...,3} \draw[faint, line width=0.9pt] (0.42+\c*\d,-0.15) -- (0.42+\c*\d,-0.15-2*\d);
    \foreach \c in {0,...,3} \foreach \r in {0,1,2} \node[node0, minimum size=0.27cm] at (0.42+\c*\d,-0.15-\r*\d) {};
    \foreach \c/\r/\w/\f in \ws {
      \pgfmathtruncatemacro{\k}{\c+4*\r}
      \fill[cX!\f, rounded corners=0.6pt] ({\k*0.16},0.25) rectangle ++(0.134,0.134);
      \node[circle, fill=cX!\f, draw=cX!75!black, line width=0.45pt, inner sep=0pt, minimum size=0.27cm, font=\tiny, text=ink] at (0.42+\c*\d,-0.15-\r*\d) {$\w$};}
  \end{scope}}
  \node[font=\scriptsize, text=ink!80, anchor=east, inner sep=1pt] at (-0.03,0.317) {$X_\sigma$};
  \sarrow{2.15}{3.35}{-0.5}{$D_{\mathrm{col}}$\,}
  \sarrow{5.75}{6.95}{-0.5}{$D_{\mathrm{row}}$\,}
  \node[small] at (0.96,-1.18) {$\ket{e_0}$};
  \node[small] at (4.56,-1.18) {rows $\propto 2n{-}1,\ 2n{-}1,\ n{-}1$};
  \node[small] at (8.16,-1.18) {sites $\propto b_i$};
  \node[font=\scriptsize, text=ink!70, anchor=west, align=left] at (9.4,-0.5) {numbers: squared\\amplitudes (up to\\normalization)};
\end{tikzpicture}
\end{align*}
After Step 3 the ancillas are in the state
\begin{align}
    \sqrt{\frac{\lvert t \rvert}{\Nrm_2}}
    \sum_{i=0}^{mn-1}\sqrt{\frac{b_i}{2}}
    \left(
    \ket{e_i}_{X_\up}+\ket{e_i}_{X_\dn}
    \right)\left( \ket{0}_{A} - \ket{1}_{A} \right)+
    \sqrt{\frac{\lvert V \rvert}{2\Nrm_2}}
    \sum_{i=0}^{mn-1}\ket{e_i}_{Z_\up}\ket{0}_A
    +
    \sqrt{\frac{\lvert V \rvert}{4\Nrm_2}}
    \sum_{i=0}^{mn-1}\ket{e_i}_{Z_\dn}\ket{0}_A,
\label{eq:Phi4_2d}
\end{align}
where the hopping amplitude at site $i$ scales as $\sqrt{b_i}$, while the
interaction amplitudes remain uniform over the lattice. Step 4 completes the
interaction stencils via the chain construction of \cref{subsec:step4} for
all $mn$ sites.

\subsection{Converting site marks to bond stencils}\label{subsec:sitebond}

After Steps 3--4, each hopping branch carries a single $X_\sigma$-mark, and the
hopping part of the ancilla state is
\begin{align}
    \sqrt{\frac{\lvert t \rvert}{\Nrm_2}}
    \sum_{i=0}^{mn-1}\sqrt{\frac{b_i}{2}}
    \left(\ket{e_i}_{X_\up}+\ket{e_i}_{X_\dn}\right)
    \left(\ket{0}_{A}-\ket{1}_{A}\right)
    \qquad
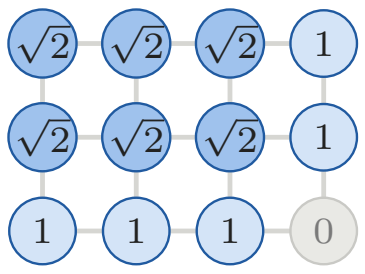
\begin{tikzpicture}[x=1cm, y=1cm, baseline={([yshift=-0.6ex]current bounding box.center)}]
  \def\d{0.62}
  \foreach \r in {0,1,2} \draw[faint, line width=0.9pt] (0,-\r*\d) -- (3*\d,-\r*\d);
  \foreach \c in {0,...,3} \draw[faint, line width=0.9pt] (\c*\d,0) -- (\c*\d,-2*\d);
  \foreach \c/\r/\b/\f in {0/0/{\sqrt2}/45,1/0/{\sqrt2}/45,2/0/{\sqrt2}/45,3/0/1/20, 0/1/{\sqrt2}/45,1/1/{\sqrt2}/45,2/1/{\sqrt2}/45,3/1/1/20, 0/2/1/20,1/2/1/20,2/2/1/20}
    \node[circle, fill=cX!\f, draw=cX!75!black, line width=0.45pt, inner sep=0pt, minimum size=0.44cm, font=\scriptsize, text=ink] at (\c*\d,-\r*\d) {$\b$};
  \node[node0, minimum size=0.44cm, font=\scriptsize, text=ink!60] at (3*\d,-2*\d) {$0$};
\end{tikzpicture}
    \label{eq:hoprecap}
\end{align}
where the picture shows, for a $3\times4$ lattice, the relative amplitude
$\sqrt{b_i}$ of the mark on each site.

Steps 5 and 6 replace each site mark with the bond stencil(s) assigned to that
site: $\ket{h_i} = \ket{e_i \oplus e_{i+1}}$ for a horizontal bond $(i,i+1)$
and/or $\ket{v_i} = \ket{e_i \oplus e_{i+n}}$ for a vertical bond $(i,i+n)$.
For every vertical bond, Step 6 also leaves a seed mark on $Z_{i+1,\sigma}$,
which Step 7 grows into the Jordan--Wigner string with a CNOT circuit $R$
(\cref{subsec:ropes}). Since $R$ also acts on the interaction branches, Step 5
first applies the inverse circuit $R^\dagger$ to the $Z_\sigma$ registers.
With $R=CL_1^\dagger CL_{n-1}$, $R^\dagger=CL_{n-1}^\dagger CL_1$ runs
first $CL_1$, then $CL_{n-1}^\dagger$. On an interaction branch they spread the
mark $\ket{e_i}$ over several sites; on a hopping branch the $Z_\sigma$
registers are still empty, and nothing changes:
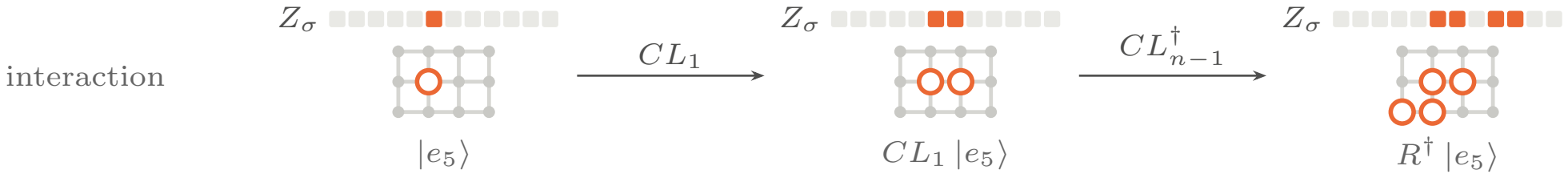
\begin{align*}
\begin{tikzpicture}[x=1cm, y=1cm, baseline={([yshift=-0.6ex]current bounding box.center)}]
  \node[small, anchor=west] at (-1.2,-0.3) {interaction};
  \lblock{1.6}{0.1}{1}{Z_\sigma/5/cZ/12}{1/1/gZ}{n/0/0}
  \sarrow{3.65}{5.2}{-0.3}{$CL_1$}
  \lblock{5.75}{0.1}{1}{Z_\sigma/{5,6}/cZ/12}{1/1/gZ,2/1/gZ}{n/0/0}
  \sarrow{7.8}{9.35}{-0.3}{$CL_{n-1}^\dagger$}
  \lblock{9.9}{0.1}{1}{Z_\sigma/{5,6,8,9}/cZ/12}{1/1/gZ,2/1/gZ,0/2/gZ,1/2/gZ}{n/0/0}
  \foreach \x/\l in {2.55/{\ket{e_5}}, 6.7/{CL_1\ket{e_5}}, 10.85/{R^\dagger\ket{e_5}}} \node[small] at (\x,-0.95) {$\l$};
\end{tikzpicture}
\end{align*}
$CL_1$ adds a mark on the next site, and $CL_{n-1}^\dagger$ copies both marks
$n-1$ sites further. Since $RR^\dagger=I$, Step 7 will turn
$R^\dagger\ket{e_i}$ back into $\ket{e_i}$, as in the chain construction.

Step 6 turns each site mark into the stencils of the bonds that start at that site. An interior site $i$ starts two bonds, a horizontal one to $i+1$ and a vertical one to $i+n$, so its mark $\ket{e_i}$ must become an equal superposition of the horizontal stencil $\ket{h_i}$ and the vertical stencil $\ket{v_i}$. The step uses three layers of gates, which act on site $i$ as

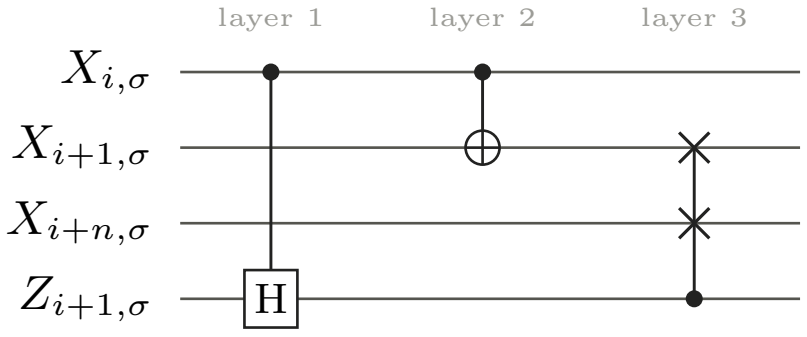
\begin{align}
\begin{tikzpicture}[x=1cm, y=1cm, baseline={([yshift=-0.6ex]0,-0.75)}]
  \foreach \y/\l in {0/{X_{i,\sigma}},-0.5/{X_{i+1,\sigma}},-1.0/{X_{i+n,\sigma}},-1.5/{Z_{i+1,\sigma}}} {
    \draw[wire] (0,\y) -- (4.1,\y);
    \node[font=\small, anchor=east] at (-0.05,\y) {$\l$};}
  \cbox{0.6}{0}{-1.5}{$\rm H$}
  \cnot{2.0}{0}{-0.5}
  \draw[ink, line width=0.55pt] (3.4,-1.5) -- (3.4,-0.5);
  \fill[ink] (3.4,-1.5) circle (1.6pt);
  \foreach \y in {-0.5,-1.0} {\draw[ink, line width=0.6pt] (3.3,\y-0.1) -- (3.5,\y+0.1); \draw[ink, line width=0.6pt] (3.3,\y+0.1) -- (3.5,\y-0.1);}
  \node[tiny] at (0.6,0.35) {layer 1};
  \node[tiny] at (2.0,0.35) {layer 2};
  \node[tiny] at (3.4,0.35) {layer 3};
\end{tikzpicture}~~,
\label{eq:site7}
\end{align}
where the CNOT belongs to the ladder $CL_1$.

The first layer chooses the direction of the bond. A controlled Hadamard from $X_{i,\sigma}$ splits the amplitude equally between the two directions and, on the vertical branch, writes a flag on $Z_{i+1,\sigma}$. The factor $1/\sqrt{2}$ cancels the $\sqrt{2}$ weight of interior sites from Step 3 in \cref{eq:Phi4_2d}, so that all bond amplitudes become equal. In the last column only the vertical bond exists, and a CNOT sets the flag instead. In the last row only the horizontal bond exists, and no gate is needed.

The second layer applies the ladder $CL_1$ to the whole $X_\sigma$ register, which adds a mark next to the existing one, $\ket{e_i}\mapsto\ket{e_i\oplus e_{i+1}}$. This completes all horizontal stencils $\ket{h_i}$ at once.

The third layer moves the second mark of the vertical bonds. A Fredkin gate, that is a controlled SWAP, controlled by the flag $Z_{i+1,\sigma}$ swaps $X_{i+1,\sigma}$ and $X_{i+n,\sigma}$ and turns $\ket{e_i\oplus e_{i+1}}$ into $\ket{v_i}$. On the horizontal branch the flag is $0$ and nothing changes. The flag stays on $Z_{i+1,\sigma}$ and becomes the seed of the Jordan--Wigner string in Step 7. For site $i=1$ of a $3\times4$ lattice, the two branches evolve as
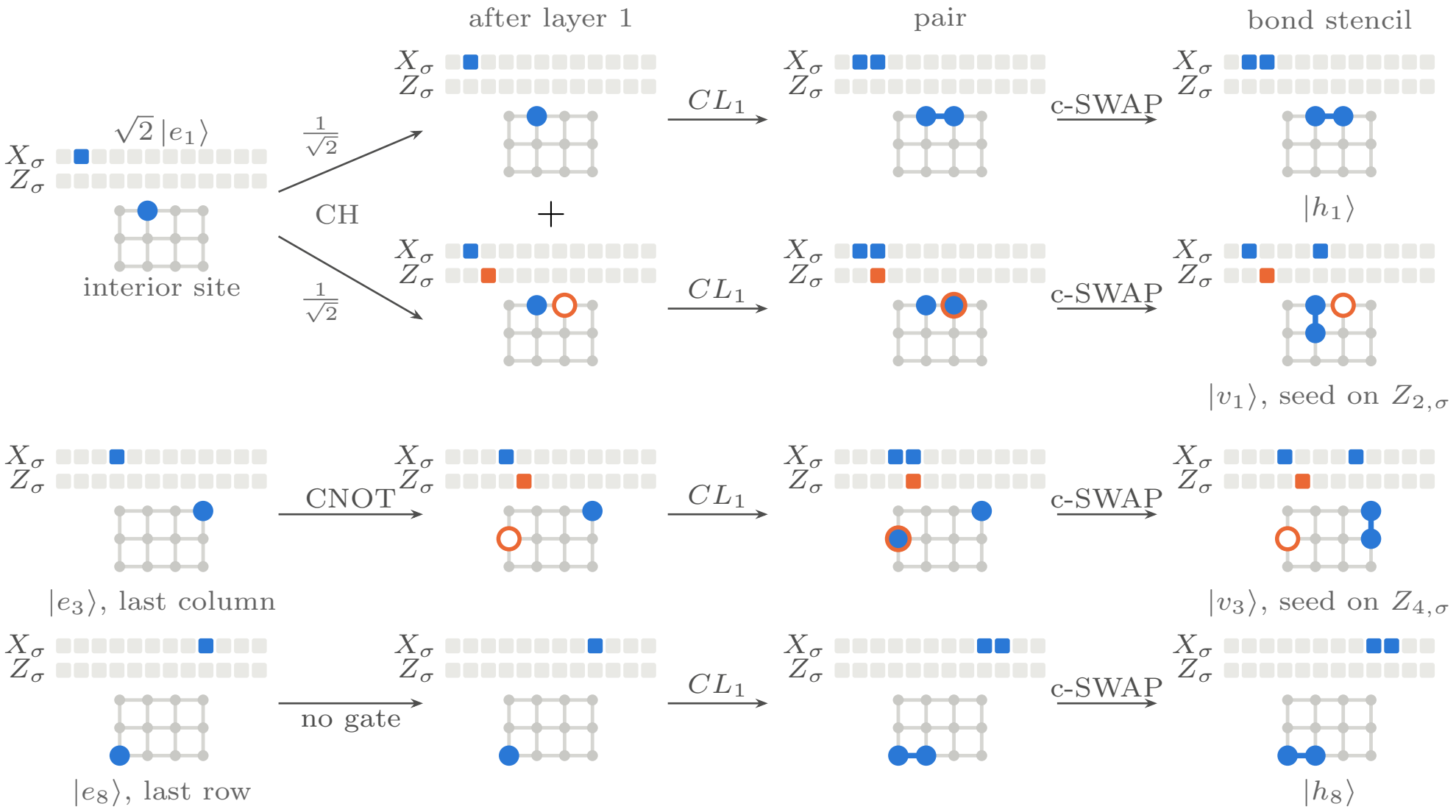
\begin{align}
\begin{tikzpicture}[x=1cm, y=1cm, baseline={([yshift=-0.6ex]current bounding box.center)}]
  \lblock{0}{-0.75}{2}{X_\sigma/1/cX/12, Z_\sigma/-1/cZ/12}{1/0/gX}{n/0/0}
  \node[small] at (0.95,-0.45) {$\sqrt2\ket{e_1}$};
  \node[small] at (0.95,-1.85) {interior site};
  \draw[ink!80, line width=0.5pt, -{Stealth[length=3.2pt]}] (2.0,-1.0) -- (3.3,-0.45);
  \draw[ink!80, line width=0.5pt, -{Stealth[length=3.2pt]}] (2.0,-1.4) -- (3.3,-2.15);
  \node[small, anchor=south east, inner sep=1pt] at (2.62,-0.72) {$\tfrac{1}{\sqrt2}$};
  \node[small, anchor=north east, inner sep=1pt] at (2.62,-1.78) {$\tfrac{1}{\sqrt2}$};
  \node[small, anchor=west] at (2.2,-1.2) {CH};
  \begin{scope}[yshift=0cm]
  \lblock{3.5}{0.1}{2}{X_\sigma/1/cX/12, Z_\sigma/-1/cZ/12}{1/0/gX}{n/0/0}
  \sarrow{5.5}{6.4}{-0.35}{$CL_1$}
  \lblock{7.0}{0.1}{2}{X_\sigma/{1,2}/cX/12, Z_\sigma/-1/cZ/12}{1/0/gX,2/0/gX}{h/1/0}
  \sarrow{9.0}{9.9}{-0.35}{c-SWAP}
  \lblock{10.5}{0.1}{2}{X_\sigma/{1,2}/cX/12, Z_\sigma/-1/cZ/12}{1/0/gX,2/0/gX}{h/1/0}
  \node[small] at (11.45,-1.15) {$\ket{h_1}$};
  \end{scope}
  \node at (4.45,-1.2) {$+$};
  \begin{scope}[yshift=-1.7cm]
  \lblock{3.5}{0.1}{2}{X_\sigma/1/cX/12, Z_\sigma/2/cZ/12}{1/0/gX,2/0/gZ}{n/0/0}
  \sarrow{5.5}{6.4}{-0.35}{$CL_1$}
  \lblock{7.0}{0.1}{2}{X_\sigma/{1,2}/cX/12, Z_\sigma/2/cZ/12}{1/0/gX,2/0/gY}{n/0/0}
  \sarrow{9.0}{9.9}{-0.35}{c-SWAP}
  \lblock{10.5}{0.1}{2}{X_\sigma/{1,5}/cX/12, Z_\sigma/2/cZ/12}{1/0/gX,1/1/gX,2/0/gZ}{v/1/0}
  \node[small] at (11.45,-1.15) {$\ket{v_1}$, seed on $Z_{2,\sigma}$};
  \end{scope}
  \foreach \x/\l in {4.45/{after layer 1}, 7.95/{pair}, 11.45/{bond stencil}} \node[small] at (\x,0.55) {\l};
  \begin{scope}[yshift=-3.55cm]
  \lblock{0}{0.1}{2}{X_\sigma/3/cX/12, Z_\sigma/-1/cZ/12}{3/0/gX}{n/0/0}
  \node[small] at (0.95,-1.15) {$\ket{e_3}$, last column};
  \sarrow{2.0}{3.3}{-0.35}{CNOT}
  \lblock{3.5}{0.1}{2}{X_\sigma/3/cX/12, Z_\sigma/4/cZ/12}{3/0/gX,0/1/gZ}{n/0/0}
  \sarrow{5.5}{6.4}{-0.35}{$CL_1$}
  \lblock{7.0}{0.1}{2}{X_\sigma/{3,4}/cX/12, Z_\sigma/4/cZ/12}{3/0/gX,0/1/gY}{n/0/0}
  \sarrow{9.0}{9.9}{-0.35}{c-SWAP}
  \lblock{10.5}{0.1}{2}{X_\sigma/{3,7}/cX/12, Z_\sigma/4/cZ/12}{3/0/gX,3/1/gX,0/1/gZ}{v/3/0}
  \node[small] at (11.45,-1.15) {$\ket{v_3}$, seed on $Z_{4,\sigma}$};
  \end{scope}
  \begin{scope}[yshift=-5.25cm]
  \lblock{0}{0.1}{2}{X_\sigma/8/cX/12, Z_\sigma/-1/cZ/12}{0/2/gX}{n/0/0}
  \node[small] at (0.95,-1.15) {$\ket{e_8}$, last row};
  \sarrow{2.0}{3.3}{-0.35}{}\node[font=\scriptsize, text=ink!80, anchor=north, inner sep=1.5pt] at (2.65,-0.35) {no gate};
  \lblock{3.5}{0.1}{2}{X_\sigma/8/cX/12, Z_\sigma/-1/cZ/12}{0/2/gX}{n/0/0}
  \sarrow{5.5}{6.4}{-0.35}{$CL_1$}
  \lblock{7.0}{0.1}{2}{X_\sigma/{8,9}/cX/12, Z_\sigma/-1/cZ/12}{0/2/gX,1/2/gX}{h/0/2}
  \sarrow{9.0}{9.9}{-0.35}{c-SWAP}
  \lblock{10.5}{0.1}{2}{X_\sigma/{8,9}/cX/12, Z_\sigma/-1/cZ/12}{0/2/gX,1/2/gX}{h/0/2}
  \node[small] at (11.45,-1.15) {$\ket{h_8}$};
  \end{scope}
\end{tikzpicture}
\label{eq:step7run}
\end{align}

None of these gates affects the branches where it should not act. On a hopping branch the $Z_\sigma$ registers are still empty after Step 5, and on an interaction branch the $X_\sigma$ registers are empty. An interaction branch may carry a flag from $R^\dagger\ket{e_j}$, but swapping two empty qubits has no effect.

The controlled Hadamards act on disjoint pairs $(X_{i,\sigma},Z_{i+1,\sigma})$ and fit in a single layer. The flags are written once by the first layer and the Fredkin gates leave $Z_\sigma$ unchanged, so at most one Fredkin gate acts nontrivially on each branch. The Fredkin gate of site $k$ shares a qubit only with those of sites $k\pm(n-1)$, through $X_{k+1,\sigma}$ or $X_{k+n,\sigma}$. Alternating along these chains of sites, all $n(m-1)$ Fredkin gates for a given spin $\sigma$ fit in two layers, as explained in \cref{subsec:depth2d}.

\subsection{Writing the Jordan--Wigner strings}\label{subsec:ropes}

After Step 6, each hopping branch carries the two endpoint marks of its bond,
and each vertical bond $(i,i+n)$ also carries a seed mark on $Z_{i+1,\sigma}$.
Horizontal bonds are complete at this stage, but vertical bonds still need
Jordan--Wigner $Z$-strings on the sites in between, $i+1,\ldots,i+n-1$ as shown in \cref{fig:lattice_c}.

Step 7 expands each seed into its string with two CNOT sweeps. Step 7(i)
places \emph{stoppers}, which mark where each string should end, and Step 7(ii)
runs the \emph{queues}, which carry the seed through the intervening sites
until it reaches the stopper. The two sweeps are a stride-$(n-1)$ ladder and a
stride-1 inverse ladder on the $Z_{\sigma}$ registers, respectively:
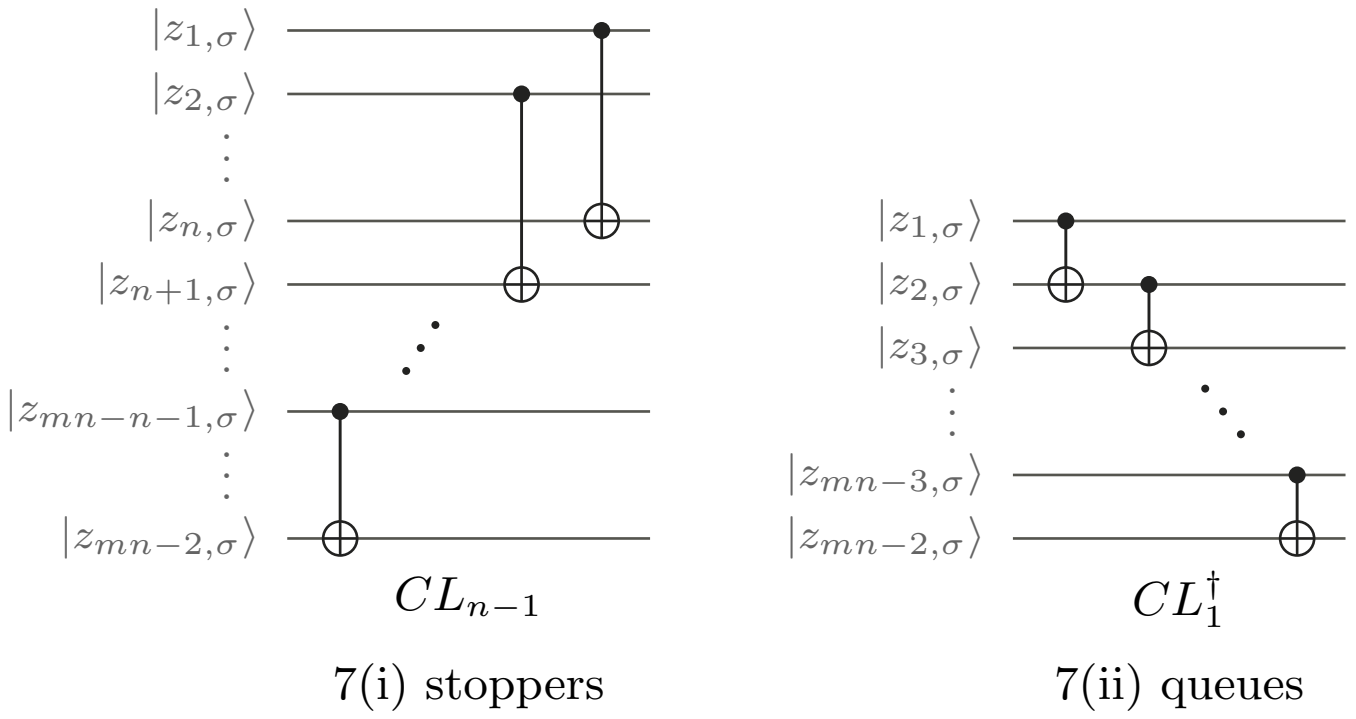
\begin{align}
\begin{tikzpicture}[x=1cm, y=1cm, baseline={([yshift=-0.6ex]current bounding box.center)}]
\draw[wire] (0,0) -- (2.4,0); \node[font=\footnotesize, text=ink!70, anchor=east] at (-0.06,0) {$\ket{z_{1,\sigma}}$};
\draw[wire] (0,-0.42) -- (2.4,-0.42); \node[font=\footnotesize, text=ink!70, anchor=east] at (-0.06,-0.42) {$\ket{z_{2,\sigma}}$};
\draw[wire] (0,-1.26) -- (2.4,-1.26); \node[font=\footnotesize, text=ink!70, anchor=east] at (-0.06,-1.26) {$\ket{z_{n,\sigma}}$};
\draw[wire] (0,-1.68) -- (2.4,-1.68); \node[font=\footnotesize, text=ink!70, anchor=east] at (-0.06,-1.68) {$\ket{z_{n+1,\sigma}}$};
\draw[wire] (0,-2.52) -- (2.4,-2.52); \node[font=\footnotesize, text=ink!70, anchor=east] at (-0.06,-2.52) {$\ket{z_{mn-n-1,\sigma}}$};
\draw[wire] (0,-3.36) -- (2.4,-3.36); \node[font=\footnotesize, text=ink!70, anchor=east] at (-0.06,-3.36) {$\ket{z_{mn-2,\sigma}}$};
\node[font=\footnotesize, text=ink!70, inner sep=0pt] at (-0.4,-0.74) {$\vdots$};
\node[font=\footnotesize, text=ink!70, inner sep=0pt] at (-0.4,-2) {$\vdots$};
\node[font=\footnotesize, text=ink!70, inner sep=0pt] at (-0.4,-2.84) {$\vdots$};
\cnot{0.35}{-2.52}{-3.36}
\cnot{1.55}{-0.42}{-1.68}
\cnot{2.08}{0}{-1.26}
\fill[ink] (0.787,-2.252) circle (0.75pt); \fill[ink] (0.883,-2.1) circle (0.75pt); \fill[ink] (0.98,-1.948) circle (0.75pt);
\node[font=\small] at (1.2,-3.76) {$CL_{n-1}$};
\node[font=\small] at (1.2,-4.34) {7(i) stoppers};~~~~~
\begin{scope}[xshift=1.2cm]
\draw[wire] (3.6,-1.26) -- (5.8,-1.26); \node[font=\footnotesize, text=ink!70, anchor=east] at (3.54,-1.26) {$\ket{z_{1,\sigma}}$};
\draw[wire] (3.6,-1.68) -- (5.8,-1.68); \node[font=\footnotesize, text=ink!70, anchor=east] at (3.54,-1.68) {$\ket{z_{2,\sigma}}$};
\draw[wire] (3.6,-2.1) -- (5.8,-2.1); \node[font=\footnotesize, text=ink!70, anchor=east] at (3.54,-2.1) {$\ket{z_{3,\sigma}}$};
\draw[wire] (3.6,-2.94) -- (5.8,-2.94); \node[font=\footnotesize, text=ink!70, anchor=east] at (3.54,-2.94) {$\ket{z_{mn-3,\sigma}}$};
\draw[wire] (3.6,-3.36) -- (5.8,-3.36); \node[font=\footnotesize, text=ink!70, anchor=east] at (3.54,-3.36) {$\ket{z_{mn-2,\sigma}}$};
\node[font=\footnotesize, text=ink!70, inner sep=0pt] at (3.2,-2.42) {$\vdots$};
\cnot{3.95}{-1.26}{-1.68}
\cnot{4.5}{-1.68}{-2.1}
\cnot{5.48}{-2.94}{-3.36}
\fill[ink] (4.872,-2.369) circle (0.75pt); \fill[ink] (4.99,-2.52) circle (0.75pt); \fill[ink] (5.108,-2.671) circle (0.75pt);
\node[font=\small, text=black] at (4.7,-3.76) {$CL_1^\dagger$};
\node[font=\small] at (4.7,-4.34) {7(ii) queues};
\end{scope}
\end{tikzpicture}
\label{eq:sweeps}
\end{align}
where sites $i=0$ and $i=mn-1$ are excluded because no string reaches them.
For $(m,n) = (3,4)$ and $i=1$, the two sweeps evolve the seed as follows:
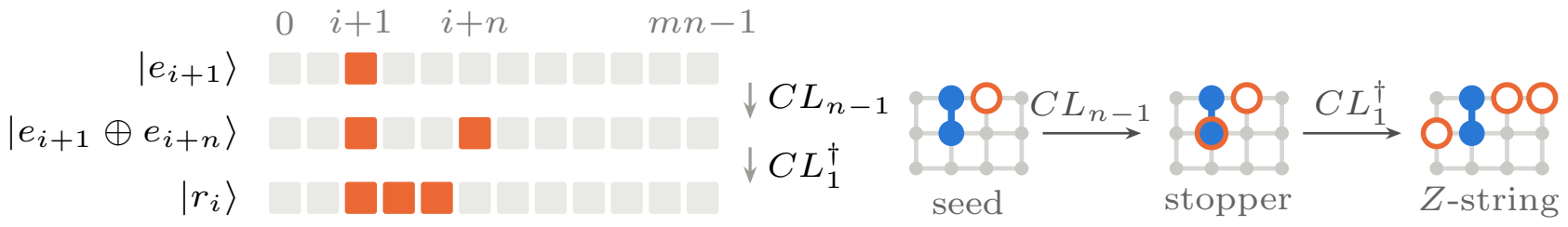
\begin{align}
\begin{tikzpicture}[x=1cm, y=1cm, baseline={([yshift=-0.6ex]current bounding box.center)}]
  \foreach \k in {0,...,11} \fill[cellE, rounded corners=0.6pt] ({\k*0.27},-0.113) rectangle ++(0.227,0.227);
  \foreach \k in {2} \fill[cZ, rounded corners=0.6pt] ({\k*0.27},-0.113) rectangle ++(0.227,0.227);
  \node[font=\scriptsize, anchor=east] at (-0.08,0) {$\ket{e_{i+1}}$};
  \foreach \k in {0,...,11} \fill[cellE, rounded corners=0.6pt] ({\k*0.27},-0.573) rectangle ++(0.227,0.227);
  \foreach \k in {2,5} \fill[cZ, rounded corners=0.6pt] ({\k*0.27},-0.573) rectangle ++(0.227,0.227);
  \node[font=\scriptsize, anchor=east] at (-0.08,-0.46) {$\ket{e_{i+1}\oplus e_{i+n}}$};
  \foreach \k in {0,...,11} \fill[cellE, rounded corners=0.6pt] ({\k*0.27},-1.033) rectangle ++(0.227,0.227);
  \foreach \k in {2,3,4} \fill[cZ, rounded corners=0.6pt] ({\k*0.27},-1.033) rectangle ++(0.227,0.227);
  \node[font=\scriptsize, anchor=east] at (-0.08,-0.92) {$\ket{r_i}$};
  \draw[-{Stealth[length=3.5pt]}, soft, line width=0.6pt] (3.42,-0.1) -- (3.42,-0.36);
  \node[font=\scriptsize, anchor=west, inner sep=1pt] at (3.5,-0.23) {$CL_{n-1}$};
  \draw[-{Stealth[length=3.5pt]}, soft, line width=0.6pt] (3.42,-0.56) -- (3.42,-0.82);
  \node[font=\scriptsize, anchor=west, inner sep=1pt] at (3.5,-0.69) {$CL_1^\dagger$};
  \node[font=\scriptsize, text=ink!60] at (0.113,0.323) {$0$};
  \node[font=\scriptsize, text=ink!60] at (0.653,0.323) {$i{+}1$};
  \node[font=\scriptsize, text=ink!60] at (1.463,0.323) {$i{+}n$};
  \node[font=\scriptsize, text=ink!60] at (3.083,0.323) {$mn{-}1$};
  \latat{4.6}{-0.21}{3}{4}{1/0/gX,1/1/gX,2/0/gZ}{v/1/0}{0.25}
  \sarrow{5.5}{6.2}{-0.46}{$CL_{n-1}$}
  \latat{6.45}{-0.21}{3}{4}{1/0/gX,1/1/gY,2/0/gZ}{v/1/0}{0.25}
  \sarrow{7.35}{8.05}{-0.46}{$CL_1^\dagger$}
  \latat{8.3}{-0.21}{3}{4}{1/0/gX,1/1/gX,2/0/gZ,3/0/gZ,0/1/gZ}{v/1/0}{0.25}
  \foreach \x/\l in {4.97/seed, 6.82/stopper, 8.67/$Z$-string} \node[small] at (\x,-0.95) {\l};
\end{tikzpicture}
\label{eq:seedrun}
\end{align}
where $\ket{r_i} = \ket{\oplus_{j=i+1}^{i+n-1} e_j}$ marks the sites
$i+1,\ldots,i+n-1$ between the two endpoints, which carry the $Z$-string.
The lemma below states the construction.

\begin{lemma}[Strings]
\label{lem:rope}
Let $R = CL_1^{\dagger} CL_{n-1}$, where $CL_{n-1}$ places a stopper and $CL_1^{\dagger}$ fills the string between the seed and the stopper. For each vertical bond $(i,i+n)$,
\begin{align}
    R\ket{e_{i+1}}=\ket{r_i},
\end{align}
where $\ket{r_i}$ has marks on sites $i+1,\ldots,i+n-1$. The circuit $R$ consumes $(2mn-n-4)$ CNOTs.
\end{lemma}

\begin{proof}
For the bond $(i,i+n)$, the stopper controlled by $Z_{i+1,\sigma}$ adds a second $Z$-mark at $(i+n)$. Since the $CL_{n-1}$ in \cref{eq:sweeps} run from larger to smaller site indices, newly inserted marks cannot trigger later stoppers. The queues then compute the running parity
\begin{align}
    x_j\mapsto x_1\oplus\cdots\oplus x_j,
    \qquad 1\le j\le mn-2.
\end{align}
Starting from marks at $(i+1)$ and $(i+n)$, the parity survives on sites $i+1,\ldots,i+n-1$, producing $\ket{r_i}$.

For the last vertical bond $i=mn-n-1$, no stopper is necessary. The queue runs from the seed to site $i=mn-2$. The construction uses $(mn-n-1)$ stopper CNOTs and $(mn-3)$ queue CNOTs, yielding $(2mn-n-4)$ in total.
\end{proof}

The Jordan--Wigner strings are thus built entirely from CNOTs. The stopper
offset of $(n-1)$ is essential: an offset of $n$ would extend the parity to the
lower endpoint $(i+n)$, adding a $Z$-mark there and changing its $X$ into $Y$.
On the interaction branches, the two sweeps of $R$ undo those of Step 5 in
reverse order: $CL_{n-1}$ removes the copies $n-1$ sites further, and
$CL_1^\dagger$ removes the mark on the next site, returning each mark to a
single site:
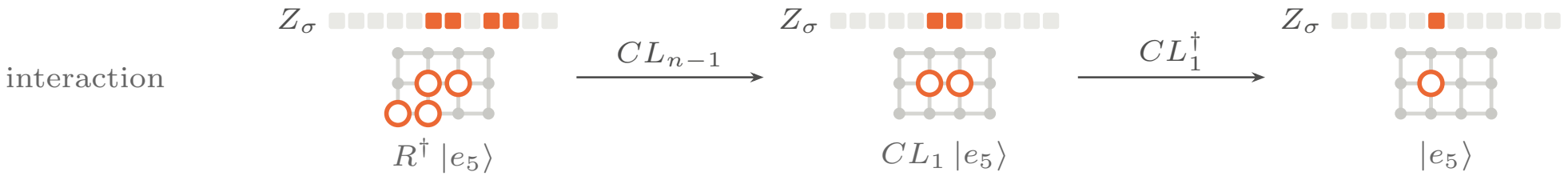
\begin{align*}
\begin{tikzpicture}[x=1cm, y=1cm, baseline={([yshift=-0.6ex]current bounding box.center)}]
  \node[small, anchor=west] at (-1.2,-0.3) {interaction};
  \lblock{1.6}{0.1}{1}{Z_\sigma/{5,6,8,9}/cZ/12}{1/1/gZ,2/1/gZ,0/2/gZ,1/2/gZ}{n/0/0}
  \sarrow{3.65}{5.2}{-0.3}{$CL_{n-1}$}
  \lblock{5.75}{0.1}{1}{Z_\sigma/{5,6}/cZ/12}{1/1/gZ,2/1/gZ}{n/0/0}
  \sarrow{7.8}{9.35}{-0.3}{$CL_1^\dagger$}
  \lblock{9.9}{0.1}{1}{Z_\sigma/5/cZ/12}{1/1/gZ}{n/0/0}
  \foreach \x/\l in {2.55/{R^\dagger\ket{e_5}}, 6.7/{CL_1\ket{e_5}}, 10.85/{\ket{e_5}}} \node[small] at (\x,-0.95) {$\l$};
\end{tikzpicture}
\end{align*}
\subsection{From $XX$ to $YY$ hopping}\label{subsec:coin}

After Step 7, each hopping branch holds a complete $XX$ stencil. We have placed $X$-marks at both bond endpoints and, for vertical bonds, the Jordan--Wigner $Z$-string between them. Step 8 converts the $\ket{1}_A$ branches into $YY$ stencils, using the coin prepared in Step 1. Since a $Y$-mark is an $X$-mark together with a
$Z$-mark on the same qubit, it suffices to add a $Z$-mark on each endpoint.
Step 8 thereby updates every $Z_{i,\sigma}$ ancilla with a Toffoli gate
controlled by the coin $A$ and by $X_{i,\sigma}$. The $X_\sigma$-marks sit only on
the bond endpoints, so the Toffolis act only there, and the $Z$-string between
the endpoints is left unchanged:
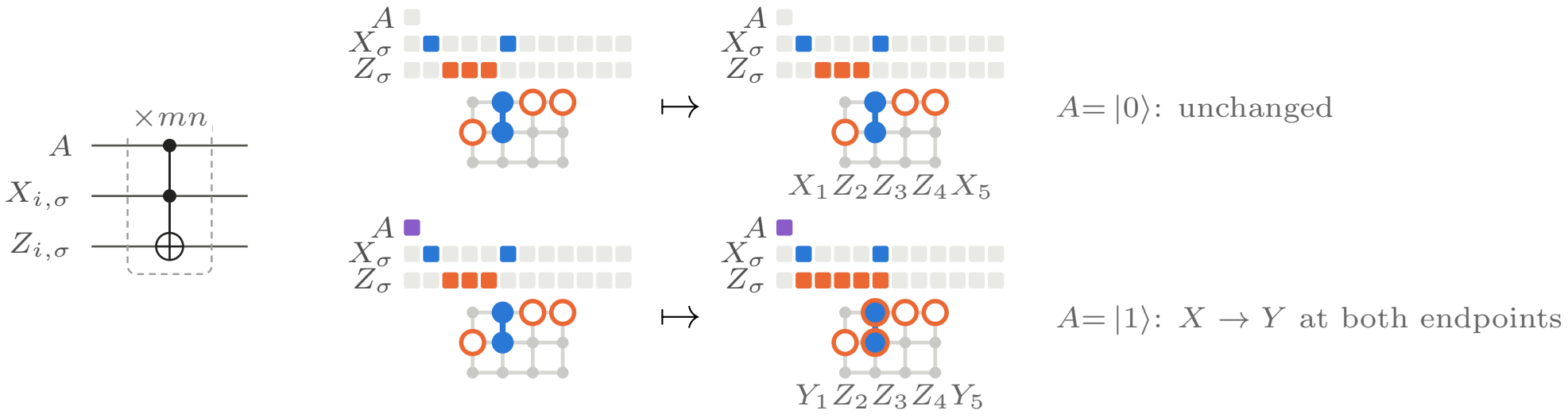
\begin{align*}
\begin{tikzpicture}[x=1cm, y=1cm, baseline={([yshift=-0.6ex]current bounding box.center)}]
  \begin{scope}[yshift=-1.12cm]
  \foreach \y/\l in {0.42/{A},0/{X_{i,\sigma}},-0.42/{Z_{i,\sigma}}} {\draw[wire] (0,\y) -- (1.3,\y);
    \node[font=\scriptsize, text=ink!80, anchor=east] at (-0.03,\y) {$\l$};}
  \cnot{0.65}{0.42}{-0.42} \fill[ink] (0.65,0) circle (1.6pt);
  \draw[ink!45, line width=0.45pt, dash pattern=on 1.6pt off 1.2pt, rounded corners=2pt] (0.3,0.65) rectangle (1.0,-0.65);
  \node[font=\scriptsize, text=ink!70, fill=white, inner sep=1pt] at (0.65,0.65) {$\times mn$};
  \end{scope}
  \lblock{2.6}{0.3}{3}{A/-1/cP/1, X_\sigma/{1,5}/cX/12, Z_\sigma/{2,3,4}/cZ/12}{1/0/gX,1/1/gX,2/0/gZ,3/0/gZ,0/1/gZ}{v/1/0}
  \node at (4.9,-0.4) {$\mapsto$};
  \lblock{5.7}{0.3}{3}{A/-1/cP/1, X_\sigma/{1,5}/cX/12, Z_\sigma/{2,3,4}/cZ/12}{1/0/gX,1/1/gX,2/0/gZ,3/0/gZ,0/1/gZ}{v/1/0}
  \node[small] at (6.65,-1.04) {$X_1Z_2Z_3Z_4X_5$};
  \node[font=\scriptsize, text=ink!70, anchor=west] at (7.9,-0.4) {$A{=}\ket{0}$: unchanged};
  \begin{scope}[yshift=-1.75cm]
  \lblock{2.6}{0.3}{3}{A/0/cP/1, X_\sigma/{1,5}/cX/12, Z_\sigma/{2,3,4}/cZ/12}{1/0/gX,1/1/gX,2/0/gZ,3/0/gZ,0/1/gZ}{v/1/0}
  \node at (4.9,-0.4) {$\mapsto$};
  \lblock{5.7}{0.3}{3}{A/0/cP/1, X_\sigma/{1,5}/cX/12, Z_\sigma/{1,2,3,4,5}/cZ/12}{1/0/gY,1/1/gY,2/0/gZ,3/0/gZ,0/1/gZ}{v/1/0}
  \node[small] at (6.65,-1.04) {$Y_1Z_2Z_3Z_4Y_5$};
  \node[font=\scriptsize, text=ink!70, anchor=west] at (7.9,-0.4) {$A{=}\ket{1}$: $X\to Y$ at both endpoints};
  \end{scope}
\end{tikzpicture}
\end{align*}
The $\ket{0}_A$ branch keeps the $XX$ stencil, here $X_1Z_2Z_3Z_4X_5$, and the
$\ket{1}_A$ branch becomes the $YY$ stencil $Y_1Z_2Z_3Z_4Y_5$.

Step 7 builds the Jordan--Wigner strings by spreading marks in the $Z_\sigma$ registers, so we add the $Z$-marks for the $YY$ terms afterward so they stay at the bond endpoints. On a chain, hopping endpoints are adjacent in the Jordan--Wigner order, so the endpoint marks alone supply the $Z$ component of each $YY$ stencil.

The coin rotation of \cref{eq:coin_rot} is the key difference between $\PR$
and $\PL$: $\PL$ rotates $A$ by the opposite angle, which reverses the sign of
the $YY$ branch relative to the $XX$ branch.

\subsection{Correctness and depth scaling}\label{subsec:correct2d}

With our refined $\PR$, we now verify that it indeed provides the correct amplitudes and relative signs to all Pauli stencils in the lattice Hamiltonian.

\begin{theorem}[Lattice]\label{thm:2d}
Consider the $mn$-site 2D Hubbard model with Hamiltonian $H_{\rm 2D}$ defined in \cref{eq:H2d}. Let $\PRlat$ be the ancilla-preparation circuit in \cref{fig:lattice_a}, and $\PLlat$ be its companion circuit that drops the sign gates and reverses the $\CRy$ angles from Steps 1 and 4. Then, 
\begin{align}
\begin{split}
    \PRlat \ket{0^{4mn+1}}={}& -\sgn t \cdot \sqrt{\frac{\lvert t \rvert}{2\Nrm_2}}\sum_{\sigma,\beta}\ket{s_\beta}_{X_\sigma}
    \Bigl( \underset{\glat{1/0/gX,2/0/gX}{h},\;\glat{1/0/gX,1/1/gX,2/0/gZ,3/0/gZ,0/1/gZ}{v}}{\ket{r_\beta}_{Z_\sigma} \ket{0}_A} - \underset{\glat{1/0/gY,2/0/gY}{h},\;\glat{1/0/gY,1/1/gY,2/0/gZ,3/0/gZ,0/1/gZ}{v}}{\ket{r_\beta \oplus s_\beta}_{Z_\sigma} \ket{1}_A} \Bigr)\\[4pt]
    &-\sgn V \cdot \sqrt{\frac{\lvert V \rvert}{4\Nrm_2}}\sum_{i} \Bigl( \underset{\glat{1/0/gZ}{x}}{\ket{e_i}_{Z_\up}}-\underset{\glat{1/0/gZZ}{x}}{\ket{e_i}_{Z_\up}\ket{e_i}_{Z_\dn}} + \underset{\glat{1/0/gZ}{x}}{\ket{e_i}_{Z_\dn}} \Bigr) \ket{0}_A,
\end{split}
\label{eq:final2d}
\end{align}
where $\beta$ runs over all bonds, $\ket{s_\beta}$ is $\ket{h_i} = \ket{e_i \oplus e_{i+1}}$ or $\ket{v_i} = \ket{e_i \oplus e_{i+n}}$, and $\ket{r_\beta}$ is the parity string for a vertical bond and is empty for a horizontal bond. Moreover, the FOQCS-LCU circuit $(\PLlat^\dagger\otimes I)\,\SEL_{\rm FOQCS}\,(\PRlat \otimes I)$ is an $(\Nrm_2,4nm+1)$-block encoding of $H_{\rm 2D}$.
\end{theorem}
\begin{proof}
See \cref{app:proofs}.
\end{proof}
The hopping amplitudes follow from \cref{eq:bondcount}. A site $i$ initially carries a weight proportional to $b_i$. An interior site allocates this weight equally between its horizontal and vertical bonds. Spin and coin choices collectively assign every hopping stencil the same amplitude magnitude, $\sqrt{\lvert t \rvert/(2\Nrm_2)}$. The interaction amplitudes, meanwhile, mirror the chain case.

For the lattice, we also compile every step of $\PRlat$ with the logarithmic-depth primitives of \cref{subsec:primitives}. The coin Toffolis of Step~8 all share the control $A$; \cref{subsec:depth2d} shows how to compile this operation in logarithmic depth. Every step then has constant or logarithmic depth.

\begin{corollary}[Logarithmic-depth $\PR$ for the lattice]\label{cor:depth2d}
With all-to-all qubit connectivity, the $\PRlat$ oracle for an $m\times n$ lattice of $mn$ sites has $O(mn)$ CNOT count and $O(\log(mn))$ CNOT depth.
\end{corollary}

\begin{proof}
We use the Dicke trees in Step 3 of \cref{subsec:bonds} and the shallow CNOT ladders in Steps~5--7 of \cref{subsec:sitebond,subsec:ropes}. In particular, the parallel bond update in Step 6 of \cref{subsec:sitebond} preserves logarithmic depth. In Step 8, we optimize the compilation by scheduling the Toffolis in two layers, as is described in \cref{subsec:depth2d}. 
\end{proof}

With the depth-two SELECT, the full block encoding acts on $6mn+1$ qubits ($4mn+1$ ancillas and $2mn$ system qubits) in depth $O(\log(mn))$, a space-time volume $O(mn\log(mn))$ per query. The lattice circuit thereby reaches the logarithmic depth of the chain circuit without any ancilla beyond the four mark registers and the coin. We derive the exact CNOT count and depth of in~\cref{subsec:counts2d}. For completeness, we also give a linear-depth circuit implementation under nearest-neighbor qubit connectivity in
\cref{app:circuits}.


\section{Resource estimates}\label{sec:resources}

We now turn from the circuit constructions to end-to-end costs. All gate counts and depths refer to the full block encoding,
$(\PL^\dagger \otimes I)\; \SEL \;(\PR \otimes I)$.
Three features stand out. First, SELECT is Clifford, so the entire non-Clifford cost arises from $\PR$ and $\PL$, for which we provide non-asymptotic expressions. Second,
with Dicke trees and recursive CNOT ladders, the CNOT depth grows only
logarithmically with system size, both for the chain and for the lattice. Third, at most logarithmically many padding ancillas per register allow each Dicke tree to split its amplitude evenly. Consequently, every rotation of the Dicke trees is exact in Clifford + T, and only the eight rotations of Steps~1 and~2 require synthesis per query, independent of system size.

In \cref{subsec:costmodel}, we define the resource metrics and specify the cost of circuit primitives, including padded Dicke trees. In \cref{subsec:counts1d,subsec:counts2d}, we derive the gate counts and depths for the Hubbard chain and lattice respectively, with all Dicke trees padded. \Cref{subsec:compare} compares FOQCS-LCU with other block-encoding approaches. \Cref{tab:counting} collects the counting functions that appear in these estimates. \Cref{app:unpadded} gives the costs without padding and further details.

\begin{table*}[t]
\centering\footnotesize\setlength{\tabcolsep}{6pt}
\renewcommand{\arraystretch}{1.25}
\begin{tabular}{@{}llll@{}}
\toprule
Notation & Meaning & Formula & Ref.\\
\midrule
$\Apad(k)$ & padding ancillas of a register of $k$ ancillas & \begin{tabular}[t]{@{}l@{}}\# of $1$ in the binary expansion of $2^{\lceil\log_2 k\rceil}-k$\end{tabular} & \cref{eq:apad}\\
$\Dl(k)$ & CNOT depth of a ladder on $k$ qubits & $\lfloor\log_2k\rfloor+\lfloor\log_2(2k/3)\rfloor$ & \cref{lem:ladder}\\
\midrule
$\ApadChain$ & padding ancillas of one spin, chain & $\Apad(n-1)+\Apad(n)$ & \cref{subsec:counts1d}\\
\midrule
$\Umn$ & units of the padded hopping tree & $mn-\lfloor(m+n)/2\rfloor$ & \cref{eq:Umn}\\
$\ApadLat$ & padding ancillas of one spin, lattice & $\Apad(\Umn)+[(m+n)\ \text{odd}]+\Apad(mn)$ & \cref{subsec:counts2d}\\
$\CR$ & CNOTs of the recursive string circuit $R$ & \begin{tabular}[t]{@{}l@{}}$4mn-2n-8-\Dl(mn-2)-\sum_{j=1}^{n-1}\Dl\bigl(\lceil\frac{mn-1-j}{n-1}\rceil\bigr)$\end{tabular} & \cref{subsec:counts2d}\\
$\DR$ & CNOT depth of $R$ & $\Dl\bigl(\lceil\frac{mn-2}{n-1}\rceil\bigr)+\Dl(mn-2)$ & \cref{subsec:counts2d}\\
\bottomrule
\end{tabular}
\caption{Counting functions used in the resource estimates. The first block is general, the second refers to the chain and the third to the lattice. The counts without padding are defined in \cref{app:unpadded}.}
\label{tab:counting}
\end{table*}

\subsection{Resource metrics, padding, and gate identities}\label{subsec:costmodel}

We report explicit CNOT counts, CNOT depths, and T counts, along with the T-depth scalings. Since $\PR$, $\PL$ and
SELECT are executed sequentially, their circuit depths add. We count every CZ as a CNOT, and
treat single-qubit Cliffords as free.

The non-Clifford gates in our constructions are $R_y$ rotations and Toffolis. We distinguish rotations by their synthesis cost. A rotation by an odd multiple of $\pi/4$ remains
\emph{exact} and consumes one T gate. Any other rotation is \emph{inexact} and
must be synthesized to a precision $\varepsilon$, which takes approximately
$\eta = 3\log_2(1/\varepsilon)$ T gates~\cite{RossSelinger2016}. All counts
below track exact T gates and inexact rotations separately, and combine them into an overall T count at the end. \Cref{tab:primitives} shows the gate counts of each circuit primitive.

\begin{table}[b]
\centering\footnotesize\setlength{\tabcolsep}{8pt}
\begin{tabular}{@{}lccc@{}}
\toprule
Primitive & CNOTs & Exact T gates & Inexact rotations\\
\midrule
$R_y(\theta)$, $\theta \in \frac{\pi}{4}\mathbb{Z}$ & 0 & 1 & 0\\
$R_y(\theta)$, general & 0 & 0 & 1\\
$\Gamma(\pm\pi/2)$ & 2 & 2 & 0\\
$\Gamma(\theta)$, general & 2 & 0 & 2\\
Padded Dicke tree over $k$ ancillas & $2[k+\Apad(k)-1]$ & $2[k+\Apad(k)-1]$ & 0\\
$\CRy(\pm\pi/2)$ (\cref{lem:cheap}) & 1 & 2 & 0\\
Controlled Hadamard & 1 & 2 & 0\\
Toffoli & 6 & 7 & 0\\
Margolus gate (\cref{eq:margolus}) & 3 & 4 & 0\\
Fredkin gate (with Margolus) & 5 & 4 & 0\\
\bottomrule
\end{tabular}
\caption{Cost of the circuit primitives. The $\CRy(\pm\pi/2)$ count assumes the inputs of \cref{lem:cheap}, which hold for our circuits. A padded Dicke tree has CNOT depth $2\lceil\log_2 k\rceil$. Each inexact rotation is synthesized with roughly $\eta = 3\log_2(1/\varepsilon)$ T gates.}
\label{tab:primitives}
\end{table}

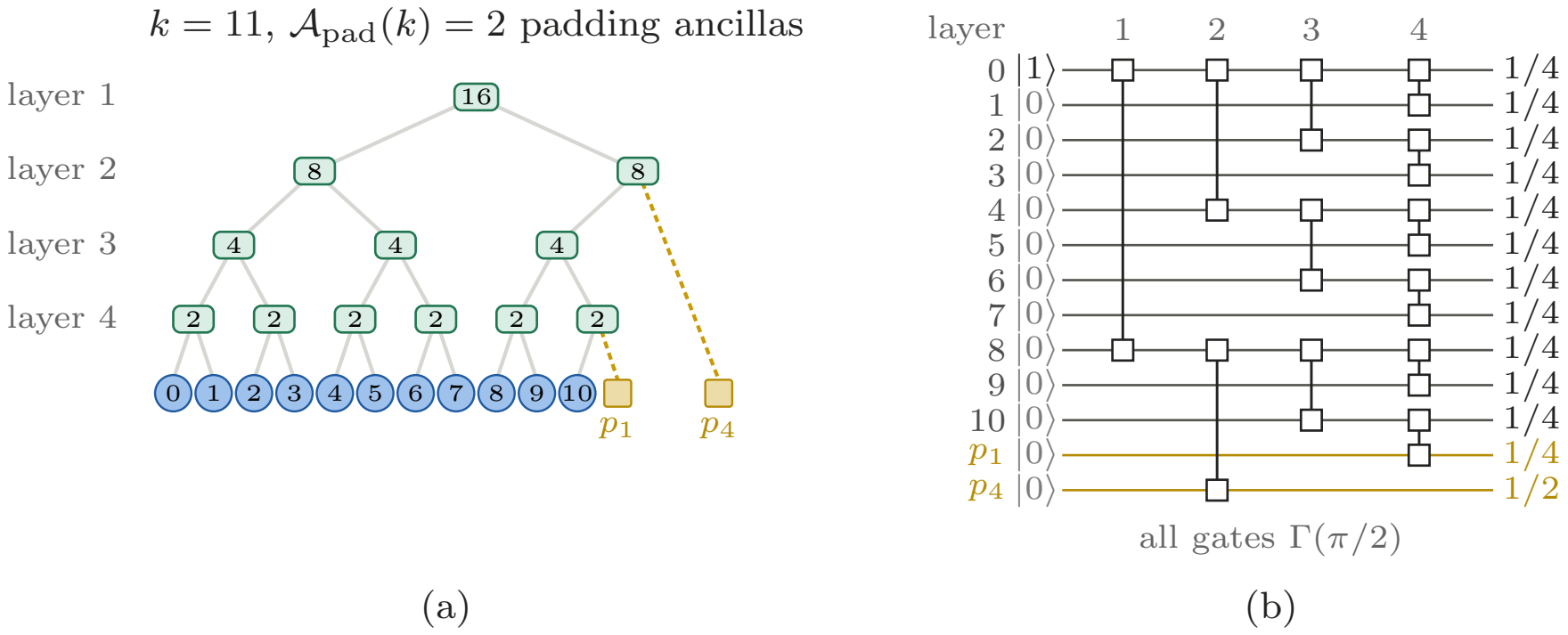
\begin{figure*}[t]
\centering
\definecolor{cPad}{HTML}{C99A06}
\begin{tikzpicture}[x=1cm, y=1cm,
    tex/.style={rounded corners=1.5pt, fill=cG!18, draw=cG!75!black, line width=0.5pt, inner sep=1.2pt, minimum width=0.3cm, font=\tiny},
    pad/.style={rounded corners=0.6pt, fill=cPad!35, draw=cPad!90!black, line width=0.45pt}]
  \draw[faint, line width=0.8pt] (2.250,0.000) -- (1.050,-0.550);
  \draw[faint, line width=0.8pt] (2.250,0.000) -- (3.450,-0.550);
  \draw[faint, line width=0.8pt] (1.050,-0.550) -- (0.450,-1.100);
  \draw[faint, line width=0.8pt] (1.050,-0.550) -- (1.650,-1.100);
  \draw[faint, line width=0.8pt] (0.450,-1.100) -- (0.150,-1.650);
  \draw[faint, line width=0.8pt] (0.450,-1.100) -- (0.750,-1.650);
  \draw[faint, line width=0.8pt] (0.150,-1.650) -- (0.000,-2.100);
  \draw[faint, line width=0.8pt] (0.150,-1.650) -- (0.300,-2.100);
  \draw[faint, line width=0.8pt] (0.750,-1.650) -- (0.600,-2.100);
  \draw[faint, line width=0.8pt] (0.750,-1.650) -- (0.900,-2.100);
  \draw[faint, line width=0.8pt] (1.650,-1.100) -- (1.350,-1.650);
  \draw[faint, line width=0.8pt] (1.650,-1.100) -- (1.950,-1.650);
  \draw[faint, line width=0.8pt] (1.350,-1.650) -- (1.200,-2.100);
  \draw[faint, line width=0.8pt] (1.350,-1.650) -- (1.500,-2.100);
  \draw[faint, line width=0.8pt] (1.950,-1.650) -- (1.800,-2.100);
  \draw[faint, line width=0.8pt] (1.950,-1.650) -- (2.100,-2.100);
  \draw[faint, line width=0.8pt] (3.450,-0.550) -- (2.850,-1.100);
  \draw[faint, line width=0.8pt, dash pattern=on 1.5pt off 1pt, draw=cPad] (3.450,-0.550) -- (4.050,-2.100);
  \draw[faint, line width=0.8pt] (2.850,-1.100) -- (2.550,-1.650);
  \draw[faint, line width=0.8pt] (2.850,-1.100) -- (3.150,-1.650);
  \draw[faint, line width=0.8pt] (2.550,-1.650) -- (2.400,-2.100);
  \draw[faint, line width=0.8pt] (2.550,-1.650) -- (2.700,-2.100);
  \draw[faint, line width=0.8pt] (3.150,-1.650) -- (3.000,-2.100);
  \draw[faint, line width=0.8pt, dash pattern=on 1.5pt off 1pt, draw=cPad] (3.150,-1.650) -- (3.300,-2.100);
  \node[tex] at (2.250,0.000) {16};
  \node[tex] at (1.050,-0.550) {8};
  \node[tex] at (0.450,-1.100) {4};
  \node[tex] at (0.150,-1.650) {2};
  \node[tex] at (0.750,-1.650) {2};
  \node[tex] at (1.650,-1.100) {4};
  \node[tex] at (1.350,-1.650) {2};
  \node[tex] at (1.950,-1.650) {2};
  \node[tex] at (3.450,-0.550) {8};
  \node[tex] at (2.850,-1.100) {4};
  \node[tex] at (2.550,-1.650) {2};
  \node[tex] at (3.150,-1.650) {2};
  \node[circle, fill=cX!45, draw=cX!75!black, line width=0.45pt, inner sep=0pt, minimum size=0.27cm, font=\fontsize{4.5}{5}\selectfont] at (0.000,-2.200) {0};
  \node[circle, fill=cX!45, draw=cX!75!black, line width=0.45pt, inner sep=0pt, minimum size=0.27cm, font=\fontsize{4.5}{5}\selectfont] at (0.300,-2.200) {1};
  \node[circle, fill=cX!45, draw=cX!75!black, line width=0.45pt, inner sep=0pt, minimum size=0.27cm, font=\fontsize{4.5}{5}\selectfont] at (0.600,-2.200) {2};
  \node[circle, fill=cX!45, draw=cX!75!black, line width=0.45pt, inner sep=0pt, minimum size=0.27cm, font=\fontsize{4.5}{5}\selectfont] at (0.900,-2.200) {3};
  \node[circle, fill=cX!45, draw=cX!75!black, line width=0.45pt, inner sep=0pt, minimum size=0.27cm, font=\fontsize{4.5}{5}\selectfont] at (1.200,-2.200) {4};
  \node[circle, fill=cX!45, draw=cX!75!black, line width=0.45pt, inner sep=0pt, minimum size=0.27cm, font=\fontsize{4.5}{5}\selectfont] at (1.500,-2.200) {5};
  \node[circle, fill=cX!45, draw=cX!75!black, line width=0.45pt, inner sep=0pt, minimum size=0.27cm, font=\fontsize{4.5}{5}\selectfont] at (1.800,-2.200) {6};
  \node[circle, fill=cX!45, draw=cX!75!black, line width=0.45pt, inner sep=0pt, minimum size=0.27cm, font=\fontsize{4.5}{5}\selectfont] at (2.100,-2.200) {7};
  \node[circle, fill=cX!45, draw=cX!75!black, line width=0.45pt, inner sep=0pt, minimum size=0.27cm, font=\fontsize{4.5}{5}\selectfont] at (2.400,-2.200) {8};
  \node[circle, fill=cX!45, draw=cX!75!black, line width=0.45pt, inner sep=0pt, minimum size=0.27cm, font=\fontsize{4.5}{5}\selectfont] at (2.700,-2.200) {9};
  \node[circle, fill=cX!45, draw=cX!75!black, line width=0.45pt, inner sep=0pt, minimum size=0.27cm, font=\fontsize{4.5}{5}\selectfont] at (3.000,-2.200) {10};
  \draw[pad] (3.950,-2.300) rectangle ++(0.2,0.2);
  \node[font=\scriptsize, text=cPad!90!black] at (4.050,-2.460) {$p_4$};
  \draw[pad] (3.200,-2.300) rectangle ++(0.2,0.2);
  \node[font=\scriptsize, text=cPad!90!black] at (3.300,-2.460) {$p_1$};
  \node[small, anchor=east] at (-0.3,0) {layer 1};
  \node[small, anchor=east] at (-0.3,-0.55) {layer 2};
  \node[small, anchor=east] at (-0.3,-1.1) {layer 3};
  \node[small, anchor=east] at (-0.3,-1.65) {layer 4};
  \node[lbl, anchor=south] at (2.25,0.25) {$k=11$, $\Apad(k)=2$ padding ancillas};
   \node[lbl] at (2.025,-3.8) {\subfiglabel{1}{fig:padk11_a}(a)};
  \begin{scope}[shift={(6.6,0)}]
    \draw[wire] (0,0.20) -- (3.2,0.20);
    \node[font=\scriptsize, text=ink!80, anchor=east] at (-0.3,0.20) {$0$};
    \node[font=\scriptsize, text=ink, anchor=east, inner sep=1pt] at (0.02,0.20) {$\ket{1}$};
    \draw[wire] (0,-0.06) -- (3.2,-0.06);
    \node[font=\scriptsize, text=ink!80, anchor=east] at (-0.3,-0.06) {$1$};
    \node[font=\scriptsize, text=ink!60, anchor=east, inner sep=1pt] at (0.02,-0.06) {$\ket{0}$};
    \draw[wire] (0,-0.32) -- (3.2,-0.32);
    \node[font=\scriptsize, text=ink!80, anchor=east] at (-0.3,-0.32) {$2$};
    \node[font=\scriptsize, text=ink!60, anchor=east, inner sep=1pt] at (0.02,-0.32) {$\ket{0}$};
    \draw[wire] (0,-0.58) -- (3.2,-0.58);
    \node[font=\scriptsize, text=ink!80, anchor=east] at (-0.3,-0.58) {$3$};
    \node[font=\scriptsize, text=ink!60, anchor=east, inner sep=1pt] at (0.02,-0.58) {$\ket{0}$};
    \draw[wire] (0,-0.84) -- (3.2,-0.84);
    \node[font=\scriptsize, text=ink!80, anchor=east] at (-0.3,-0.84) {$4$};
    \node[font=\scriptsize, text=ink!60, anchor=east, inner sep=1pt] at (0.02,-0.84) {$\ket{0}$};
    \draw[wire] (0,-1.10) -- (3.2,-1.10);
    \node[font=\scriptsize, text=ink!80, anchor=east] at (-0.3,-1.10) {$5$};
    \node[font=\scriptsize, text=ink!60, anchor=east, inner sep=1pt] at (0.02,-1.10) {$\ket{0}$};
    \draw[wire] (0,-1.36) -- (3.2,-1.36);
    \node[font=\scriptsize, text=ink!80, anchor=east] at (-0.3,-1.36) {$6$};
    \node[font=\scriptsize, text=ink!60, anchor=east, inner sep=1pt] at (0.02,-1.36) {$\ket{0}$};
    \draw[wire] (0,-1.62) -- (3.2,-1.62);
    \node[font=\scriptsize, text=ink!80, anchor=east] at (-0.3,-1.62) {$7$};
    \node[font=\scriptsize, text=ink!60, anchor=east, inner sep=1pt] at (0.02,-1.62) {$\ket{0}$};
    \draw[wire] (0,-1.88) -- (3.2,-1.88);
    \node[font=\scriptsize, text=ink!80, anchor=east] at (-0.3,-1.88) {$8$};
    \node[font=\scriptsize, text=ink!60, anchor=east, inner sep=1pt] at (0.02,-1.88) {$\ket{0}$};
    \draw[wire] (0,-2.14) -- (3.2,-2.14);
    \node[font=\scriptsize, text=ink!80, anchor=east] at (-0.3,-2.14) {$9$};
    \node[font=\scriptsize, text=ink!60, anchor=east, inner sep=1pt] at (0.02,-2.14) {$\ket{0}$};
    \draw[wire] (0,-2.40) -- (3.2,-2.40);
    \node[font=\scriptsize, text=ink!80, anchor=east] at (-0.3,-2.40) {$10$};
    \node[font=\scriptsize, text=ink!60, anchor=east, inner sep=1pt] at (0.02,-2.40) {$\ket{0}$};
    \draw[wire, cPad!90!black] (0,-2.66) -- (3.2,-2.66);
    \node[font=\scriptsize, text=cPad!90!black, anchor=east] at (-0.3,-2.66) {$p_1$};
    \node[font=\scriptsize, text=ink!60, anchor=east, inner sep=1pt] at (0.02,-2.66) {$\ket{0}$};
    \draw[wire, cPad!90!black] (0,-2.92) -- (3.2,-2.92);
    \node[font=\scriptsize, text=cPad!90!black, anchor=east] at (-0.3,-2.92) {$p_4$};
    \node[font=\scriptsize, text=ink!60, anchor=east, inner sep=1pt] at (0.02,-2.92) {$\ket{0}$};
    \glink{0.45}{0.20}{-1.88}
    \glink{1.15}{0.20}{-0.84}
    \glink{1.15}{-1.88}{-2.92}
    \glink{1.85}{0.20}{-0.32}
    \glink{1.85}{-0.84}{-1.36}
    \glink{1.85}{-1.88}{-2.40}
    \glink{2.65}{0.20}{-0.06}
    \glink{2.65}{-0.32}{-0.58}
    \glink{2.65}{-0.84}{-1.10}
    \glink{2.65}{-1.36}{-1.62}
    \glink{2.65}{-1.88}{-2.14}
    \glink{2.65}{-2.40}{-2.66}
    \node[small] at (0.45,0.5) {1};
    \node[small] at (1.15,0.5) {2};
    \node[small] at (1.85,0.5) {3};
    \node[small] at (2.65,0.5) {4};
    \node[small, anchor=east] at (-0.3,0.5) {layer};
    \node[font=\scriptsize, text=ink, anchor=west, inner sep=1pt] at (3.23,0.20) {$1/4$};
    \node[font=\scriptsize, text=ink, anchor=west, inner sep=1pt] at (3.23,-0.06) {$1/4$};
    \node[font=\scriptsize, text=ink, anchor=west, inner sep=1pt] at (3.23,-0.32) {$1/4$};
    \node[font=\scriptsize, text=ink, anchor=west, inner sep=1pt] at (3.23,-0.58) {$1/4$};
    \node[font=\scriptsize, text=ink, anchor=west, inner sep=1pt] at (3.23,-0.84) {$1/4$};
    \node[font=\scriptsize, text=ink, anchor=west, inner sep=1pt] at (3.23,-1.10) {$1/4$};
    \node[font=\scriptsize, text=ink, anchor=west, inner sep=1pt] at (3.23,-1.36) {$1/4$};
    \node[font=\scriptsize, text=ink, anchor=west, inner sep=1pt] at (3.23,-1.62) {$1/4$};
    \node[font=\scriptsize, text=ink, anchor=west, inner sep=1pt] at (3.23,-1.88) {$1/4$};
    \node[font=\scriptsize, text=ink, anchor=west, inner sep=1pt] at (3.23,-2.14) {$1/4$};
    \node[font=\scriptsize, text=ink, anchor=west, inner sep=1pt] at (3.23,-2.40) {$1/4$};
    \node[font=\scriptsize, text=cPad!90!black, anchor=west, inner sep=1pt] at (3.23,-2.66) {$1/4$};
    \node[font=\scriptsize, text=cPad!90!black, anchor=west, inner sep=1pt] at (3.23,-2.92) {$1/2$};
    \node[small, anchor=north] at (1.55,-3.05) {all gates $\Gamma(\pi/2)$};
  \end{scope}
 \node[lbl] at (8.15,-3.8) {\subfiglabel{2}{fig:padk11_b}(b)};
\end{tikzpicture}
\vspace{-2ex}
\caption{Padded Dicke tree on $k=11$ ancillas. (a)~The tree acts as if the register held $16$ ancillas. Each box shows the number of leaves. The five missing leaves form one block of four and another block of one. We replace each block with a single padding ancilla (yellow) that receives its weight. As a consequence $\Apad(11)=2$ and every split is equal. (b)~The corresponding circuit: $k+\Apad(k)-1=12$ equal-split gates in $\lceil\log_2 k\rceil=4$ layers. Each of the $11$ ancillas carries amplitude $1/4$; the padding ancillas $p_1$ and $p_4$ carry amplitudes $1/4$ and $1/2$. SELECT does not act on the padding ancillas.}
\label{fig:padk11}
\end{figure*}

In particular, the non-Clifford cost of $\PR$ is dominated by the Dicke states of \cref{lem:tree}, prepared by trees of $\Gamma$ gates in $\lceil\log_2 k\rceil$ layers (recall $k$ is the number of Dicke qubits). By \cref{lem:cheap}, each $\Gamma$ gate costs two CNOTs and two rotations, which are exact only for an equal split, $\Gamma(\pm\pi/2)$. All splits are equal when $k$ is a power of two. For other $k$ values, we \emph{pad the register} as illustrated in \cref{fig:padk11} for $k=11$. The tree acts as on $2^{\lceil\log_2 k\rceil}$ leaves, of which the first $k$ are the ancillas of the register. The $2^{\lceil\log_2 k\rceil}-k$ missing leaves form whole blocks of the tree, one of size $2^j$ for every binary digit $j$ equal to one in $2^{\lceil\log_2 k\rceil}-k$. We replace each block by a single padding ancilla, which receives the amplitude of all its leaves, while no gate acts inside the block. A register of $k$ ancillas thus needs
\begin{equation}
    \Apad(k)=\text{number of ones in the binary expansion of } 2^{\lceil\log_2 k\rceil}-k < 
    \lceil \log_2 k \rceil.
    \label{eq:apad}
\end{equation}
Every remaining split compares two blocks of the same size, so the padded tree uses $k+\Apad(k)-1$ $\Gamma(\pm\pi/2)$ gates, all exact, in $\lceil\log_2 k\rceil$ layers. SELECT does not act on the padding ancillas, so on their branches the block encoding applies the identity, with the weight of the missing leaves. Padding therefore adds a known multiple of the identity to the encoded Hamiltonian, which leaves its eigenvectors unchanged and shifts all eigenvalues by the same amount. Since fewer than $k$ leaves are missing, padding also raises the normalization by less than a factor of two.

Toffoli gates appear only in the lattice constructions. A Toffoli costs six CNOTs
and seven T gates~\cite{Gosset2014}. Where its relative phases do not matter,
it can be replaced by the simpler Margolus gate~\cite{Barenco1995,Maslov2016}, as discussed in the context of FOQCS-LCU in \cite{FOQCS2025}:
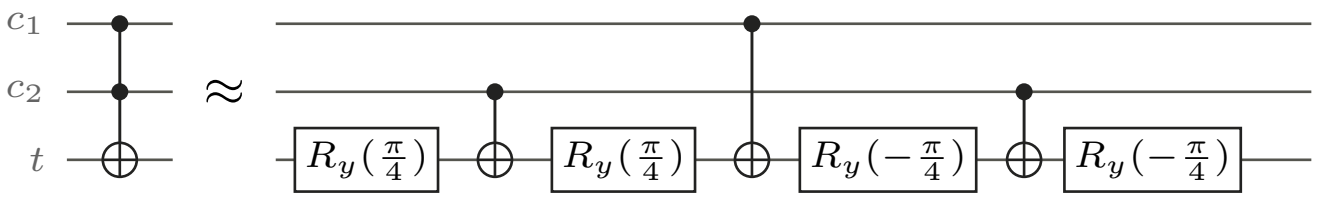
\begin{align}
\begin{tikzpicture}[x=1cm, y=1cm, baseline={([yshift=-0.6ex]0,-0.45)}]
\draw[wire] (0,0) -- (0.7,0);
\draw[wire] (0,-0.45) -- (0.7,-0.45);
\draw[wire] (0,-0.9) -- (0.7,-0.9);
\node[font=\scriptsize, text=ink!70, anchor=east] at (-0.02,0) {$c_1$};
\node[font=\scriptsize, text=ink!70, anchor=east] at (-0.02,-0.45) {$c_2$};
\node[font=\scriptsize, text=ink!70, anchor=east] at (-0.02,-0.9) {$t$};
\cnot{0.35}{0}{-0.9} \fill[ink] (0.35,-0.45) circle (1.6pt);
\end{tikzpicture}
\;\approx\;
\begin{tikzpicture}[x=1cm, y=1cm, baseline={([yshift=-0.6ex]0,-0.45)}]
\draw[wire] (0,0) -- (6.85,0);
\draw[wire] (0,-0.45) -- (6.85,-0.45);
\draw[wire] (0,-0.9) -- (6.85,-0.9);
\node[gbox, font=\scriptsize, minimum height=0.42cm] at (0.6,-0.9) {$R_y(\frac{\pi}{4})$};
\cnot{1.45}{-0.45}{-0.9}
\node[gbox, font=\scriptsize, minimum height=0.42cm] at (2.3,-0.9) {$R_y(\frac{\pi}{4})$};
\cnot{3.15}{0}{-0.9}
\node[gbox, font=\scriptsize, minimum height=0.42cm] at (4.05,-0.9) {$R_y(-\frac{\pi}{4})$};
\cnot{4.95}{-0.45}{-0.9}
\node[gbox, font=\scriptsize, minimum height=0.42cm] at (5.8,-0.9) {$R_y(-\frac{\pi}{4})$};
\end{tikzpicture}\;,
\label{eq:margolus}
\end{align}
which costs three CNOTs and four exact rotations, that is, four T gates. The
Margolus gate acts as a Toffoli on every computational basis state except
$\ket{c_1c_2t}=\ket{101}$, which it maps to $-\ket{101}$. It is exact on
any input with no support on $\ket{101}$. In our lattice circuits, each
Toffoli meets this condition for an appropriate choice of $c_1$. We use the Margolus gate throughout. A Fredkin gate, a Toffoli between two CNOTs, then costs five CNOTs and four T gates.

\subsection{The chain}\label{subsec:counts1d}

\begin{table}[b]
\centering\footnotesize\setlength{\tabcolsep}{4pt}
\renewcommand{\arraystretch}{1.15}
\begin{tabular}{@{}llcccc@{}}
\toprule
Step & Gates & CNOTs & CNOT depth & Exact T gates & Inexact rotations\\
\midrule
1 & $\Gamma(\theta)$ & $2$ & $2$ & $0$ & $2$\\
2 & $\Gamma(\pi/2)$, $\Gamma(\theta_Z)$ & $4$ & $2$ & $2$ & $2$\\
3 & four padded Dicke trees & $8n-12+4\ApadChain$ & $2\lceil\log_2 n\rceil$ & $8n-12+4\ApadChain$ & $0$\\
4 & $n\times\CRy(-\pi/2)$ & $n$ & $1$ & $2n$ & $0$\\
5 & $2\times CL_1^\dagger$ & $4n-4-2\Dl(n)$ & $\Dl(n)$ & $0$ & $0$\\
6 & $2(n-1)\times\CRy(-\pi/2)$ & $2n-2$ & $1$ & $4n-4$ & $0$\\
7 & $4\times CL_1$ & $8n-8-4\Dl(n)$ & $\Dl(n)$ & $0$ & $0$\\
\midrule
\multicolumn{2}{@{}l}{$\PRchain$ (and $\PLchain$)} & $23n-20+4\ApadChain-6\Dl(n)$ & $2\lceil\log_2 n\rceil+2\Dl(n)+6$ & $14n-14+4\ApadChain$ & $4$\\
\multicolumn{2}{@{}l}{SELECT: $2n$ CNOTs, $2n$ CZs} & $4n$ & $2$ & $0$ & $0$\\
\midrule
\multicolumn{2}{@{}l}{Block encoding} & $50n-40+8\ApadChain-12\Dl(n)$ & $4\lceil\log_2 n\rceil+4\Dl(n)+14$ & $28n-28+8\ApadChain$ & $8$\\
\multicolumn{2}{@{}l}{\textbf{Upper bound}} & \boldmath$\le 50n-8\lceil\log_2 n\rceil-20$ & \boldmath$\le 12\lceil\log_2 n\rceil+14$ & \boldmath$\le 28n+16\lceil\log_2 n\rceil-44$ & \boldmath$8$\\
\bottomrule
\end{tabular}
\caption{Gate counts and CNOT depth of the padded chain circuit, step by step. Last row lists upper bounds. The phase gates $s_t$ and $s_V$ from Step 1 are Clifford. The functions $\ApadChain$ and $\Dl$ are defined in \cref{tab:counting}.}
\label{tab:steps1d}
\end{table}

\Cref{tab:steps1d} lists the gates in each step of the logarithmic-depth circuit $\PRchain$, which combines the Dicke trees of \cref{lem:tree} padded as in \cref{subsec:costmodel} and the CNOT ladders of \cref{lem:ladder}. The companion circuit $\PLchain$ uses the same gates with some angles reversed and has the same cost, while SELECT consists of one CNOT layer and one CZ layer. For each spin, the $X_\sigma$ register receives $\Apad(n-1)$ padding ancillas and the $Z_\sigma$ register $\Apad(n)$, in total $\ApadChain=\Apad(n-1)+\Apad(n)$. The trees then act as on $\bar n_b = 2^{\lceil\log_2(n-1)\rceil}$ bonds and $\bar n_s = 2^{\lceil\log_2 n\rceil}$ sites, and only the eight rotations of Steps~1 and~2 are inexact (four in $\PR$ and four in $\PL$). With padding, the bond tree acts on $2^{\lceil\log_2(n-1)\rceil}$ leaves instead of $n-1$, and the site tree on $2^{\lceil\log_2 n\rceil}$ leaves instead of $n$. Each missing leaf carries the same weight as a real one, but its branch acts as the identity on the system. The circuit therefore block-encodes $H_{\rm 1D}+\Tilde{\lambda}_{\rm 1D}I$ with normalization $\Tilde{\Nrm}_1$, where
\begin{align}
    \Tilde{\Nrm}_1 &= 2\cdot 2^{\lceil\log_2(n-1)\rceil}\, \lvert t\rvert + \frac{3}{4}\, 2^{\lceil\log_2 n\rceil}\, \lvert V \rvert,\nonumber\\
    \Tilde{\lambda}_{\rm 1D} &= -2\bigl(2^{\lceil\log_2(n-1)\rceil} - n + 1\bigr)\, t - \frac{3}{4}\bigl(2^{\lceil\log_2 n\rceil} - n\bigr)\, V.
    \label{eq:padded}
\end{align}
In the Step~1 angle formula in \cref{eq:theta1}, $2^{\lceil\log_2(n-1)\rceil}$ and $\Tilde{\Nrm}_1$ replace $n-1$ and $\Nrm_1$, respectively. Since $2^{\lceil\log_2 k\rceil} < 2k$, we have $\Tilde{\Nrm}_1<2\Nrm_1$. The circuit uses $4n+2\ApadChain$ ancillas, that is, at most $4n+4\lceil\log_2 n\rceil-4$. The last row of \cref{tab:steps1d} reports the resource upper bounds, which follow from $\Apad(k)\le\lceil\log_2 k\rceil-1$ and $2\lceil\log_2 k\rceil-3\le\Dl(k)\le2\lceil\log_2 k\rceil$.

\subsection{The lattice}\label{subsec:counts2d}

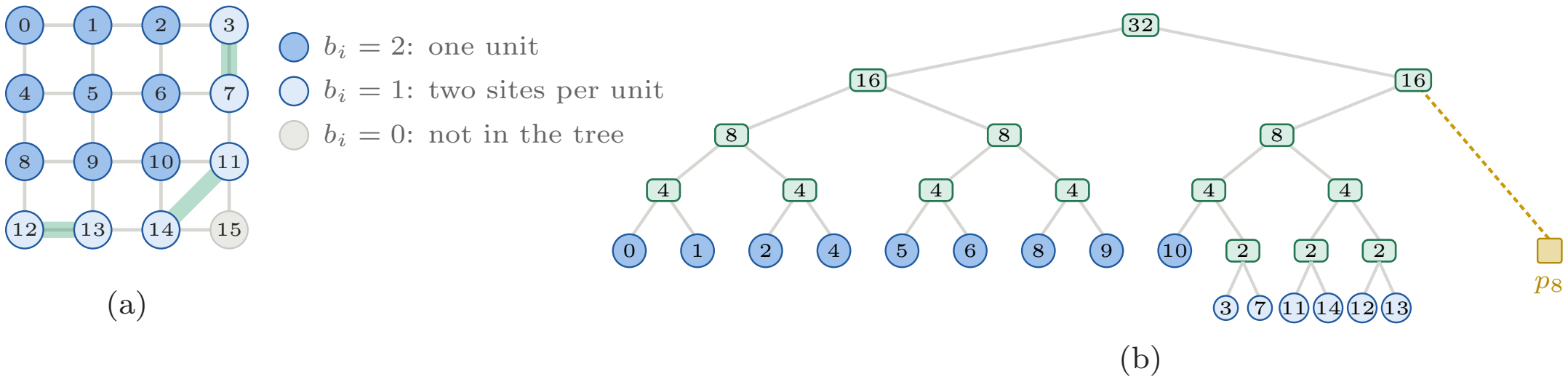
\begin{figure}
\centering
\definecolor{cPad}{HTML}{C99A06}
\begin{tikzpicture}[x=1cm, y=1cm,
    tex/.style={rounded corners=1.5pt, fill=cG!18, draw=cG!75!black, line width=0.5pt, inner sep=1.2pt, minimum width=0.3cm, font=\tiny}]
  \begin{scope}
  \draw[faint, line width=0.9pt] (0,0.00) -- (1.86,0.00);
  \draw[faint, line width=0.9pt] (0,-0.62) -- (1.86,-0.62);
  \draw[faint, line width=0.9pt] (0,-1.24) -- (1.86,-1.24);
  \draw[faint, line width=0.9pt] (0,-1.86) -- (1.86,-1.86);
  \draw[faint, line width=0.9pt] (0.00,0) -- (0.00,-1.86);
  \draw[faint, line width=0.9pt] (0.62,0) -- (0.62,-1.86);
  \draw[faint, line width=0.9pt] (1.24,0) -- (1.24,-1.86);
  \draw[faint, line width=0.9pt] (1.86,0) -- (1.86,-1.86);
  \draw[cG, line width=4.2pt, opacity=0.35, line cap=round] (1.86,0.00) -- (1.86,-0.62);
  \draw[cG, line width=4.2pt, opacity=0.35, line cap=round] (0.00,-1.86) -- (0.62,-1.86);
  \draw[cG, line width=4.2pt, opacity=0.35, line cap=round] (1.86,-1.24) -- (1.24,-1.86);
  \node[circle, fill=cX!45, draw=cX!75!black, line width=0.45pt, inner sep=0pt, minimum size=0.34cm, font=\tiny, text=ink] at (0.00,0.00) {0};
  \node[circle, fill=cX!45, draw=cX!75!black, line width=0.45pt, inner sep=0pt, minimum size=0.34cm, font=\tiny, text=ink] at (0.62,0.00) {1};
  \node[circle, fill=cX!45, draw=cX!75!black, line width=0.45pt, inner sep=0pt, minimum size=0.34cm, font=\tiny, text=ink] at (1.24,0.00) {2};
  \node[circle, fill=cX!15, draw=cX!75!black, line width=0.45pt, inner sep=0pt, minimum size=0.34cm, font=\tiny, text=ink] at (1.86,0.00) {3};
  \node[circle, fill=cX!45, draw=cX!75!black, line width=0.45pt, inner sep=0pt, minimum size=0.34cm, font=\tiny, text=ink] at (0.00,-0.62) {4};
  \node[circle, fill=cX!45, draw=cX!75!black, line width=0.45pt, inner sep=0pt, minimum size=0.34cm, font=\tiny, text=ink] at (0.62,-0.62) {5};
  \node[circle, fill=cX!45, draw=cX!75!black, line width=0.45pt, inner sep=0pt, minimum size=0.34cm, font=\tiny, text=ink] at (1.24,-0.62) {6};
  \node[circle, fill=cX!15, draw=cX!75!black, line width=0.45pt, inner sep=0pt, minimum size=0.34cm, font=\tiny, text=ink] at (1.86,-0.62) {7};
  \node[circle, fill=cX!45, draw=cX!75!black, line width=0.45pt, inner sep=0pt, minimum size=0.34cm, font=\tiny, text=ink] at (0.00,-1.24) {8};
  \node[circle, fill=cX!45, draw=cX!75!black, line width=0.45pt, inner sep=0pt, minimum size=0.34cm, font=\tiny, text=ink] at (0.62,-1.24) {9};
  \node[circle, fill=cX!45, draw=cX!75!black, line width=0.45pt, inner sep=0pt, minimum size=0.34cm, font=\tiny, text=ink] at (1.24,-1.24) {10};
  \node[circle, fill=cX!15, draw=cX!75!black, line width=0.45pt, inner sep=0pt, minimum size=0.34cm, font=\tiny, text=ink] at (1.86,-1.24) {11};
  \node[circle, fill=cX!15, draw=cX!75!black, line width=0.45pt, inner sep=0pt, minimum size=0.34cm, font=\tiny, text=ink] at (0.00,-1.86) {12};
  \node[circle, fill=cX!15, draw=cX!75!black, line width=0.45pt, inner sep=0pt, minimum size=0.34cm, font=\tiny, text=ink] at (0.62,-1.86) {13};
  \node[circle, fill=cX!15, draw=cX!75!black, line width=0.45pt, inner sep=0pt, minimum size=0.34cm, font=\tiny, text=ink] at (1.24,-1.86) {14};
  \node[node0, line width=0.45pt, inner sep=0pt, minimum size=0.34cm, font=\tiny, text=ink] at (1.86,-1.86) {15};
  \node[circle, fill=cX!45, draw=cX!75!black, line width=0.45pt, inner sep=0pt, minimum size=0.26cm] at (2.45,-0.2) {}; \node[small, anchor=west] at (2.6,-0.2) {$b_i=2$: one unit};
  \node[circle, fill=cX!15, draw=cX!75!black, line width=0.45pt, inner sep=0pt, minimum size=0.26cm] at (2.45,-0.6) {}; \node[small, anchor=west] at (2.6,-0.6) {$b_i=1$: two sites per unit};
  \node[node0, minimum size=0.26cm] at (2.45,-1.0) {}; \node[small, anchor=west] at (2.6,-1.0) {$b_i=0$: not in the tree};
  \node[lbl] at (0.93,-2.55) {\subfiglabel{1}{fig:padlattice_a}(a)};
  \end{scope}
  \draw[faint, line width=0.8pt] (10.150,0.000) -- (7.670,-0.500);
  \draw[faint, line width=0.8pt] (7.670,-0.500) -- (6.430,-1.000);
  \draw[faint, line width=0.8pt] (6.430,-1.000) -- (5.810,-1.500);
  \draw[faint, line width=0.8pt] (5.810,-1.500) -- (5.500,-1.950);
  \node[circle, fill=cX!45, draw=cX!75!black, line width=0.45pt, inner sep=0pt, minimum size=0.3cm, font=\tiny] at (5.500,-2.050) {0};
  \draw[faint, line width=0.8pt] (5.810,-1.500) -- (6.120,-1.950);
  \node[circle, fill=cX!45, draw=cX!75!black, line width=0.45pt, inner sep=0pt, minimum size=0.3cm, font=\tiny] at (6.120,-2.050) {1};
  \node[tex] at (5.810,-1.500) {4};
  \draw[faint, line width=0.8pt] (6.430,-1.000) -- (7.050,-1.500);
  \draw[faint, line width=0.8pt] (7.050,-1.500) -- (6.740,-1.950);
  \node[circle, fill=cX!45, draw=cX!75!black, line width=0.45pt, inner sep=0pt, minimum size=0.3cm, font=\tiny] at (6.740,-2.050) {2};
  \draw[faint, line width=0.8pt] (7.050,-1.500) -- (7.360,-1.950);
  \node[circle, fill=cX!45, draw=cX!75!black, line width=0.45pt, inner sep=0pt, minimum size=0.3cm, font=\tiny] at (7.360,-2.050) {4};
  \node[tex] at (7.050,-1.500) {4};
  \node[tex] at (6.430,-1.000) {8};
  \draw[faint, line width=0.8pt] (7.670,-0.500) -- (8.910,-1.000);
  \draw[faint, line width=0.8pt] (8.910,-1.000) -- (8.290,-1.500);
  \draw[faint, line width=0.8pt] (8.290,-1.500) -- (7.980,-1.950);
  \node[circle, fill=cX!45, draw=cX!75!black, line width=0.45pt, inner sep=0pt, minimum size=0.3cm, font=\tiny] at (7.980,-2.050) {5};
  \draw[faint, line width=0.8pt] (8.290,-1.500) -- (8.600,-1.950);
  \node[circle, fill=cX!45, draw=cX!75!black, line width=0.45pt, inner sep=0pt, minimum size=0.3cm, font=\tiny] at (8.600,-2.050) {6};
  \node[tex] at (8.290,-1.500) {4};
  \draw[faint, line width=0.8pt] (8.910,-1.000) -- (9.530,-1.500);
  \draw[faint, line width=0.8pt] (9.530,-1.500) -- (9.220,-1.950);
  \node[circle, fill=cX!45, draw=cX!75!black, line width=0.45pt, inner sep=0pt, minimum size=0.3cm, font=\tiny] at (9.220,-2.050) {8};
  \draw[faint, line width=0.8pt] (9.530,-1.500) -- (9.840,-1.950);
  \node[circle, fill=cX!45, draw=cX!75!black, line width=0.45pt, inner sep=0pt, minimum size=0.3cm, font=\tiny] at (9.840,-2.050) {9};
  \node[tex] at (9.530,-1.500) {4};
  \node[tex] at (8.910,-1.000) {8};
  \node[tex] at (7.670,-0.500) {16};
  \draw[faint, line width=0.8pt] (10.150,0.000) -- (12.630,-0.500);
  \draw[faint, line width=0.8pt] (12.630,-0.500) -- (11.390,-1.000);
  \draw[faint, line width=0.8pt] (11.390,-1.000) -- (10.770,-1.500);
  \draw[faint, line width=0.8pt] (10.770,-1.500) -- (10.460,-1.950);
  \node[circle, fill=cX!45, draw=cX!75!black, line width=0.45pt, inner sep=0pt, minimum size=0.3cm, font=\tiny] at (10.460,-2.050) {10};
  \draw[faint, line width=0.8pt] (10.770,-1.500) -- (11.080,-1.950);
  \node[tex] (pp9) at (11.080,-2.050) {2};
  \draw[faint, line width=0.8pt] (11.080,-2.150) -- (10.925,-2.490);
  \node[circle, fill=cX!15, draw=cX!75!black, line width=0.45pt, inner sep=0pt, minimum size=0.22cm, font=\fontsize{4.5}{5}\selectfont] at (10.925,-2.570) {3};
  \draw[faint, line width=0.8pt] (11.080,-2.150) -- (11.235,-2.490);
  \node[circle, fill=cX!15, draw=cX!75!black, line width=0.45pt, inner sep=0pt, minimum size=0.22cm, font=\fontsize{4.5}{5}\selectfont] at (11.235,-2.570) {7};
  \node[tex] at (10.770,-1.500) {4};
  \draw[faint, line width=0.8pt] (11.390,-1.000) -- (12.010,-1.500);
  \draw[faint, line width=0.8pt] (12.010,-1.500) -- (11.700,-1.950);
  \node[tex] (pp10) at (11.700,-2.050) {2};
  \draw[faint, line width=0.8pt] (11.700,-2.150) -- (11.545,-2.490);
  \node[circle, fill=cX!15, draw=cX!75!black, line width=0.45pt, inner sep=0pt, minimum size=0.22cm, font=\fontsize{4.5}{5}\selectfont] at (11.545,-2.570) {11};
  \draw[faint, line width=0.8pt] (11.700,-2.150) -- (11.855,-2.490);
  \node[circle, fill=cX!15, draw=cX!75!black, line width=0.45pt, inner sep=0pt, minimum size=0.22cm, font=\fontsize{4.5}{5}\selectfont] at (11.855,-2.570) {14};
  \draw[faint, line width=0.8pt] (12.010,-1.500) -- (12.320,-1.950);
  \node[tex] (pp11) at (12.320,-2.050) {2};
  \draw[faint, line width=0.8pt] (12.320,-2.150) -- (12.165,-2.490);
  \node[circle, fill=cX!15, draw=cX!75!black, line width=0.45pt, inner sep=0pt, minimum size=0.22cm, font=\fontsize{4.5}{5}\selectfont] at (12.165,-2.570) {12};
  \draw[faint, line width=0.8pt] (12.320,-2.150) -- (12.475,-2.490);
  \node[circle, fill=cX!15, draw=cX!75!black, line width=0.45pt, inner sep=0pt, minimum size=0.22cm, font=\fontsize{4.5}{5}\selectfont] at (12.475,-2.570) {13};
  \node[tex] at (12.010,-1.500) {4};
  \node[tex] at (11.390,-1.000) {8};
  \draw[faint, line width=0.8pt, dash pattern=on 1.5pt off 1pt, draw=cPad] (12.630,-0.500) -- (13.870,-1.950);
  \draw[rounded corners=0.6pt, fill=cPad!35, draw=cPad!90!black, line width=0.45pt] (13.760,-2.160) rectangle ++(0.22,0.22);
  \node[font=\scriptsize, text=cPad!90!black] at (13.870,-2.360) {$p_8$};
  \node[tex] at (12.630,-0.500) {16};
  \node[tex] at (10.150,0.000) {32};
  \node[lbl] at (10.150,-3.05) {\subfiglabel{2}{fig:padlattice_b}(b)};
\end{tikzpicture}
\vspace{-2ex}
\caption{Padded hopping tree for a $4\times4$ lattice. (a)~Interior sites carry two bonds, and each forms one unit. Sites on the last row or column carry one bond, and they are paired into units in any order; here $(3,7)$, $(11,14)$ and $(12,13)$, shaded. Every unit carries two bonds. (b)~A uniform tree over the $12$ units acts as on $16$ leaves. The missing block of four units is replaced by a single padding ancilla $p_8$ (yellow), and each pair unit splits into its two sites with one more $\Gamma(\pi/2)$. Numbers give the bond weight below each split, so every split is equal and exact, and each site ends with amplitude proportional to $\sqrt{b_i}$.}
\label{fig:padlattice}
\end{figure}

On an $m\times n$ lattice with $mn$ sites and $N_b=2mn-m-n$ bonds, we compile the circuit of \cref{fig:lattice_a} using padded Dicke trees. The $Z_\sigma$ trees are uniform over the $mn$ sites and entail $\Apad(mn)$ padding ancillas per tree. The $X_\sigma$ trees assign each site a squared amplitude proportional to its bond count $b_i\in\{0,1,2\}$ as explained in \cref{eq:bondcount}. Hence, we first group the sites by their bond count, as shown in \cref{fig:padlattice}. An interior site carries two bonds and forms one \emph{unit} by itself. The $m+n-2$ sites on the last row or column carry one bond each, and we pair them, in any order, into units of two sites; if their number is odd, the last one is paired with a padding ancilla. The bottom-right site carries no bond and is left out. Each unit accounts for two bonds. The lattice thus has $(m-1)(n-1)$ interior units and $\lceil(m+n-2)/2\rceil$ pairs, in total
\begin{align}\label{eq:Umn}
    \Umn=mn-\lfloor(m+n)/2\rfloor
\end{align}
units, as listed in \cref{tab:counting}. Step 3 prepares a uniform Dicke state over the units with a padded tree, and one more $\Gamma(\pi/2)$ splits each pair, so that every site receives amplitude proportional to $\sqrt{b_i}$, as in \cref{eq:Phi4_2d}. Each spin $\sigma \in \{\up,\dn\}$ is thus allocated $\ApadLat\le 2\lceil\log_2(mn)\rceil-1$ fresh padding ancillas.

All Toffolis are implemented as the Margolus gates of \cref{eq:margolus}, which leave the block encoding unchanged, as shown for FOQCS-LCU in \cite{FOQCS2025}. In $\PRlat$, every gate from the first Margolus gate in Step~6 up to SELECT permutes computational basis states, so the Margolus gates only attach a sign $\pm1$ to each basis state. $\PLlat$ contains the same gates and attaches the same signs, which therefore cancel in the block encoding.

\Cref{tab:steps2dsite} lists the gates of $\PR$, following the steps of \cref{fig:lattice_a}. Steps~5 and~7 employ the recursive form of $R$, as shown in \cref{eq:sweeps}. Its stopper ladder $CL_{n-1}$ acts on $mn-2$ qubits and, by \cref{lem:variants}, splits into $n-1$ independent chains with at most $\lceil(mn-2)/(n-1)\rceil$ qubits each. Its fill $CL_1^\dagger$ is a single ladder on $mn-2$ qubits. Altogether, $R$ costs $\CR$ CNOTs in depth $\DR$, as listed in \cref{tab:counting}. In Step~6, the controlled Hadamards and the CNOTs of the last column form a single layer, the ladder $CL_1$ acts on all $mn$ qubits of each $X_\sigma$ register, and the $2n(m-1)$ Fredkin gates run in two layers of CNOT depth 5. In Step~8, a tree of CNOTs gives each Toffoli its own copy of the coin, as in \cref{eq:sched10b}, with $4mn$ CNOTs in $3\lceil\log_2(mn)\rceil+3$ layers around two layers of Margolus gates. The Dicke trees of Step~3 run in parallel on the $X_\sigma$ and $Z_\sigma$ registers, and the extra layer of pair splits runs while Steps~4 and~5 act on the $Z_\sigma$ registers. All other steps act sequentially.

\begin{table}[tbh!]
\centering\footnotesize\setlength{\tabcolsep}{3pt}
\renewcommand{\arraystretch}{1.2}
\begin{tabular}{@{}llcccc@{}}
\toprule
Step & Gates & CNOTs & CNOT depth & Exact T gates & Inexact rotations\\
\midrule
1 & $\Gamma(\theta)$, coin $\CRy(-\pi/2)$ & $3$ & $3$ & $2$ & $2$\\
2 & $\Gamma(\pi/2)$, $\Gamma(\theta_Z)$ & $4$ & $2$ & $2$ & $2$\\
3 & \makecell[l]{padded Dicke trees} & \makecell{$8mn-12+4\ApadLat$} & $2\lceil\log_2(mn)\rceil$ & \makecell{$8mn-12+4\ApadLat$} & $0$\\
4 & $mn\times\CRy(-\pi/2)$ & $mn$ & $1$ & $2mn$ & $0$\\
5 & $2\times R^\dagger$ & $2\CR$ & $\DR$ & $0$ & $0$\\
6 & \makecell[l]{$2(m-1)(n-1)$ CH,\\$2(m-1)$ CNOTs, $2\times CL_1$,\\$2n(m-1)$ Fredkin} & \makecell{$16mn-12n$\\$-4-2\Dl(mn)$} & $\Dl(mn)+11$ & \makecell{$4(m-1)(n-1)$\\$+8n(m-1)$} & $0$\\
7 & $2\times R$ & $2\CR$ & $\DR$ & $0$ & $0$\\
8 & \makecell[l]{$2mn$ Margolus} & $10mn$ & $3\lceil\log_2(mn)\rceil+9$ & $8mn$ & $0$\\
\midrule
\multicolumn{2}{@{}l}{$\PRlat$ (and $\PLlat$)} & \makecell{$35mn-12n-9+4\ApadLat$\\$-2\Dl(mn)+4\CR$} & \makecell{$26+5\lceil\log_2(mn)\rceil$\\$+\Dl(mn)+2\DR$} & \makecell{$30mn-12n-4m$\\$-4+4\ApadLat$} & $4$\\
\multicolumn{2}{@{}l}{SELECT: $2mn$ CNOTs, $2mn$ CZs} & $4mn$ & $2$ & $0$ & $0$\\
\midrule
\multicolumn{2}{@{}l}{Block encoding} & \makecell{$74mn-24n-18+8\ApadLat$\\$-4\Dl(mn)+8\CR$} & \makecell{$54+10\lceil\log_2(mn)\rceil$\\$+2\Dl(mn)+4\DR$} & \makecell{$60mn-24n-8m$\\$-8+8\ApadLat$} & $8$\\
\multicolumn{2}{@{}l}{\textbf{Upper bound}} & \boldmath\makecell{$\le 106mn-40n$\\$+16\lceil\log_2(mn)\rceil-90$} & \boldmath$\le 30\lceil\log_2(mn)\rceil+54$ & \boldmath\makecell{$\le 60mn-24n-8m$\\$+16\lceil\log_2(mn)\rceil-16$} & \boldmath$8$\\
\bottomrule
\end{tabular}
\caption{Gate counts and CNOT depth of the padded lattice circuit, step by step. Last row lists upper bounds. Each Toffoli is implemented as a Margolus gate and each Fredkin gate as a Margolus gate between two CNOTs. The functions $\ApadLat$, $\Dl$, $\CR$, and $\DR$ are defined in \cref{tab:counting}.}
\label{tab:steps2dsite}
\end{table}

The padding branches carry no $X$-mark, so SELECT applies the identity on them. On the hopping side, these branches cancel because of the coin. The coin acts only on sites with an $X$-mark, so on a padding branch both coin values give the same Pauli string, the identity. $\PRlat$ prepares the coin in $\ket{-}$ and $\PLlat$ in $\ket{+}$, see \cref{eq:coin_rot}, so the two contributions come with opposite signs and add up to $\braket{+|-}=0$. Only the padding ancillas of the $Z_\sigma$ registers therefore shift the encoded Hamiltonian. The hopping and site trees act as on $2^{\lceil\log_2\Umn\rceil}$ units and $2^{\lceil\log_2(mn)\rceil}$ sites, and the circuit block-encodes $H_{\rm 2D}+\Tilde{\lambda}_{\rm 2D}I$ with
\begin{align}
    \Tilde{\Nrm}_2 &= 4\cdot2^{\lceil\log_2\Umn\rceil} \lvert t \rvert + \frac{3}{4}\, 2^{\lceil\log_2(mn)\rceil} \lvert V\rvert, \nonumber \\
    \Tilde{\lambda}_{\rm 2D} &= -\frac{3}{4}\bigl(2^{\lceil\log_2(mn)\rceil}- mn\bigr)\, V.
    \label{eq:padded2d}
\end{align}

In the angle of Step~1, see \cref{eq:theta2}, $2\cdot2^{\lceil\log_2\Umn\rceil}$ and $\Tilde{\Nrm}_2$ replace $N_b$ and $\Nrm_2$. Since $2^{\lceil\log_2\Umn\rceil}\le N_b$ and $2^{\lceil\log_2(mn)\rceil}<2mn$, we have $\Tilde{\Nrm}_2<2\Nrm_2$. On a square lattice whose side is a power of two, both trees are already complete, $2^{\lceil\log_2\Umn\rceil}=2^{\lceil\log_2(mn)\rceil}=mn$, so that $\Tilde{\lambda}_{\rm 2D}=0$ and $\ApadLat=1$.

The circuit uses $4mn+1+2\ApadLat\le 4mn+4\lceil\log_2(mn)\rceil-1$ ancillas. The last row of \cref{tab:steps2dsite} gives upper bounds on the resources. They follow from $\ApadLat\le2\lceil\log_2(mn)\rceil-1$ and $\Dl(k)\le2\lceil\log_2 k\rceil$, applied to $\Dl(mn)$ and to both ladders in $\DR$, dropping the negative term in $\Dl(mn)$ and using $\CR\le 4mn-2n-8$.

All counts assume all-to-all connectivity, since the trees and recursive
ladders couple increasingly distant qubits. Under this assumption, the lattice
circuit runs in depth $O(\log(mn))$ on $O(mn)$ qubits, leading to a space-time volume of $O(mn\log(mn))$.

\subsection{Comparison with other block encodings}\label{subsec:compare}

We compare FOQCS-LCU with three block encodings of the Hubbard model in the literature: the
unary iteration of Babbush \emph{et al.}~\cite{Babbush2018}, the SWAP-UP SELECT
of Wan~\cite{Wan2021}, and the sparse oracle of Liu
\emph{et al.}~\cite{Liu2025}. To compare these methods on equal terms, we
count every circuit as a unitary on all-to-all hardware, without mid-circuit
measurement or classical feedforward.
\Cref{tab:compare} lists the results.

Unary iteration and SWAP-UP SELECT both label each Pauli term by a binary address stored in $O(\log \N)$ ancillas. As the standard Hubbard model contains three distinct coefficients, $\PR$ has only $O(\log(\N/\epsilon_{\rm BE}))$ T gates for a target block-encoding error $\epsilon_{\rm BE}$, and the cost lies in SELECT for decoding the binary address. Babbush \emph{et al.}~\cite{Babbush2018} developed the unary iteration scheme, which runs through the spin orbitals one at a time and at each step computes the logical AND of a control qubit with one address qubit. The circuit scans the $2\N$ spin orbitals twice to apply the Majorana operators, including their Jordan--Wigner strings, and then scans the $\N$ sites once to apply the $Z$ operators. SELECT takes $20\N+O(\log \N)$ T gates when each AND is uncomputed via mid-circuit measurement and classical feedforward. Coherent uncomputation adds four T gates per AND, which raises the leading T count to $40\N$. This sequential scans give $\Theta(\N)$ T-depth
and circuit depth.

Wan's SWAP-UP circuit~\cite{Wan2021} achieves logarithmic depth with no extra routing ancillas. A SWAP-UP operation, a binary tree of controlled-SWAP gates driven by the address
qubits, moves the selected spin orbital to a fixed position, where a Pauli
operator is applied before the operation is undone. The Jordan--Wigner string
between two spin orbitals $p$ and $q$ is obtained by applying $Z_p$ and $Z_q$
between two CNOT ladders. The controlled-SWAP gates feature a Toffoli gate that is
correct up to signs, and the signs cancel because the operation is undone
around a diagonal operator, the same argument that justifies the Margolus gate
in our circuits. For the Hubbard model, SELECT takes $128\N$ T gates
in T-depth $64\lceil\log_2 (2\N)\rceil$. Distributing the shared control at each tree level takes $O(\log \N)$ Clifford layers, leading to a total Clifford depth of $O(\log^2 \N)$ across $O(\log \N)$ tree levels.

Liu \emph{et al.}~\cite{Liu2025} work directly in the occupation-number basis,
without expanding the Hamiltonian into Pauli strings. A column oracle flips the
occupation bits of each term, checks that the term acts on the given
configuration, and computes the fermionic sign with SWAP-UP operations and CNOT
ladders. An amplitude oracle loads the coefficients through data lookup and direct
sampling. The construction uses $O(\N)$ qubits and has T-depth
$O(\log \N)$. The Clifford depth of the full circuit is not stated; its
SWAP-UP sub-circuit has an
$O(\log^2\N)$ upper bound on Clifford depth~\cite{Wan2021}, as for
SWAP-UP SELECT. Only asymptotic costs are reported. Ref.~\cite{Liu2025} states, however, that a SWAP-UP operation costs $16\N$ T gates, and the hopping terms require eight SWAP-UP operations to handle their occupation bits. These eight operations alone thus consume $128\N$ T gates. The construction applies to general
second-quantized Hamiltonians, and restricted to a fixed number $N_e$ of
particles it lowers the normalization from $O(\N)$ to $O(\N_e)$.

FOQCS-LCU has no address to decode. Each Pauli term is a pattern of marks on
the ancillas, so SELECT reduces to two transversal Clifford layers and the Jordan–Wigner $Z$-strings are written in $\PR$ via recursive CNOT ladders.
The coefficients enter only through the Dicke-tree angles. On an $m\times n$ lattice, the padded block encoding uses fewer than $60\N$ exact T gates and eight synthesized rotations, in CNOT depth $O(\log \N)$.

Among unitary circuits, FOQCS-LCU uses about $1.5$ times as many T gates
as unary iteration, $60\N$ against $40\N$, while its depth increases
logarithmically instead of linearly. Compared with the SWAP-UP constructions,
which also reach logarithmic T-depth, it uses about two times fewer T gates
and has Clifford depth $O(\log \N)$ instead of $O(\log^2 \N)$.
Both gains come from writing each Pauli term directly into the ancillas, which
costs qubits: $6\N+O(\log\N)$, against $2\N+O(\log \N)$ for
unary iteration and SWAP-UP SELECT.

The normalizations are close. Reference~\cite{Babbush2018} uses periodic
boundaries and keeps the identity contribution of $n_{i\up}n_{i\dn}$, which
yields $\Nrm=4\N\lvert t\rvert+\N\lvert V\rvert$. On a square lattice whose side is a power of two, our compilation has the same hopping part and a smaller interaction part,
$\Tilde\Nrm=4\N\lvert t\rvert+\tfrac34\N\lvert V\rvert$. With a fixed
particle number $N_e\ll \N$, the sparse oracle of \cite{Liu2025}
reaches the smaller normalization $O(N_e)$.

These properties also make FOQCS-LCU attractive for early fault-tolerant computation, whose nonvanishing logical error rates limit how many logical layers a circuit can sustain before failure~\cite{Katabarwa2024}. First, early fault-tolerant algorithms favor short circuits repeated as needed. A low depth is particularly valuable in surface-code memories, where all logical qubits accrue errors every code cycle regardless of their activity~\cite{Acharya2025}. The failure probability of the logical circuit scales with its full space-time volume~\cite{Litinski2019,GidneyEkera2021}. Since a query uses a volume $O(\N\log \N)$, down from $\Theta(\N^2)$ for unary iteration, FOQCS-LCU allows more queries within the same error budget, or the same workload at a smaller code distance. Its gate structure gives a second advantage. With the Margolus gates decomposed as CNOTs and $R_y(\pm\pi/4)$
rotations, all non-Clifford operations are single-qubit rotations. This gate
set matches partially fault-tolerant architectures that protect Clifford gates
and inject rotations without magic-state distillation~\cite{Akahoshi2024}.
There, arbitrary-angle rotations cost about as much as $\pi/4$ rotations, so padding is no longer needed, and the unpadded trees of \cref{app:unpadded}, with fewer rotations and a smaller normalization, become the efficient choice. A third benefit comes from the entirely unitary implementation. FOQCS-LCU uses neither mid-circuit measurements nor outcome-dependent gates, avoiding feedforward latency and keeping each query a fixed circuit. Unary iteration, by comparison, stores at each step whether two control qubits are both $\ket{1}$ in a fresh ancilla.
This costs four T gates only if the ancilla is erased by measurement and classically controlled correction~\cite{Gidney2018,Babbush2018}, and eight T gates if erased unitarily. Unary iteration remains attractive when logical qubits are scarce.

\begin{table}
\centering\footnotesize\setlength{\tabcolsep}{4pt}
\renewcommand{\arraystretch}{1.3}
\begin{tabular}{@{}lcccc@{}}
\toprule
 & \makecell{Unary\\iteration~\cite{Babbush2018}} & \makecell{SWAP-UP\\SELECT~\cite{Wan2021}} & \makecell{Sparse\\oracle~\cite{Liu2025}} & \makecell{FOQCS-LCU}\\
\midrule
Qubits & $2\N+O(\log \N)$ & $2\N+O(\log \N)$ & $2N + \Theta(\log N)$ & $6\N+3$\\
Total T gates & $40\N+O(\log\tfrac{\N}{\epsilon_{\rm BE}})$ & $128\N+O(\log\tfrac{\N}{\epsilon_{\rm BE}})$ & $\geq 128\N +O(\log\tfrac{1}{\epsilon_{\rm BE}})$ & $60\N-32\sqrt{\N}+O(\log\tfrac{1}{\epsilon_{\rm BE}})$\\
Synthesized rotations & $O(1)$ & $O(1)$ & -- & $8$\\
T-depth & $\Theta(\N)$ & $O(\log \N)$ & $O(\log \N)$ & $O(\log \N)$\\
Clifford depth & $\Theta(\N)$ & $O(\log^2 \N)$ & $O(\log^2 \N)$~\footnote{The sparse-oracle entry reflects the current Clifford-depth bound for ancilla-free SWAP-UP~\cite{Wan2021}.} & $O(\log \N)$\\
Normalization & $4\N\lvert t\rvert+\N\lvert V\rvert$ & $4\N\lvert t\rvert+\N\lvert V\rvert$ & $O(\N)$
& $4\N\lvert t\rvert+\tfrac34\N\lvert V\rvert$\\
\bottomrule
\end{tabular}
\caption{Block-encoding resources for $\N$-site Hubbard model. Costs are per query under all-to-all qubit connectivity. Qubit counts include the $2\N$ system qubits. The unary-iteration and SWAP-UP columns both
use the PREPARE of Ref.~\cite{Babbush2018}. The counts of Refs.~\cite{Babbush2018,Wan2021} include an overhead of controlling SELECT and those of Ref.~\cite{Babbush2018} assume periodic boundaries. Removing the control saves one AND each time the unary-iteration sub-circuit runs, 
and open boundaries change only PREPARE, by $O(\log \N)$ T gates. For the sparse oracle, the T count covers only the eight SWAP-UP operations as reported in Ref.~\cite{Liu2025}, while the Clifford depth is set primarily by the SWAP-UP implementation. The FOQCS-LCU column is for an $n\times n$ lattice, so that $\N=n^2$ and $\sqrt{\N}=n$, with $n$ a power of two; on an arbitrary $m\times n$ lattice, it uses $6\N+O(\log\N)$ qubits and fewer than $60\N$ exact T gates.}
\label{tab:compare}
\end{table}


\section{Beyond uniform nearest-neighbor couplings}\label{sec:general}

The same stencil-based construction applies beyond the uniform nearest-neighbor Hubbard model, and we consider three generalizations. \Cref{subsec:inhom} lets the hopping and interaction strengths vary from bond to bond and from site to site, where the amplitudes prepared by $\PR$ change. \Cref{subsec:longrange} adds hopping between distant sites, which requires new endpoint and string stencils, and shows how the circuit simplifies when the hopping depends only on the displacement between the two sites. \Cref{subsec:extended} adds a nearest-neighbor density repulsion, which requires new interaction stencils.

\subsection{Signed and inhomogeneous couplings}\label{subsec:inhom}

We first notice that at fixed hopping magnitude $\lvert t\rvert$, Clifford gates in $\PR$ can adjust the hopping signs bond by bond. For a chain, a $Z$ gate on the ancilla $X_{i,\sigma}$ flips the sign of bond $(i,i+1)$. For a rectangular lattice, a $Z$ gate on $X_{i,\sigma}$ sets a common sign for both outgoing bonds $(i,i+1)$ and $(i,i+n)$. A CZ gate between $X_{i,\sigma}$ and the direction flag $Z_{i+1,\sigma}$ flips the vertical sign wherever it differs from the horizontal sign. Hence, every bond can independently have hopping $+t$ or $-t$, with at most two additional Clifford layers and no extra qubits or T gates. 

A fermion circling an elementary square, \plaq{}, acquires a phase of $\pi$ if an odd number of its four bonds have negative hopping, and zero otherwise. On a rectangular lattice, any pattern of these phases can be realized by keeping horizontal hopping positive and choosing the vertical signs alone. A single CZ layer therefore suffices. Setting every square to $\pi$ gives the uniform $\pi$-flux Hubbard model, which at half filling undergoes an interaction-driven transition from a Dirac semimetal to an antiferromagnetic insulator~\cite{ParisenToldin2015,Otsuka2016}.

We next allow the nearest-neighbor hopping and interaction strengths to vary across the chain or lattice. Uniform Dicke states are then replaced by unbalanced Dicke states that feature amplitudes set by the coupling strengths. For bond-dependent hopping $t_i$ and site-dependent interaction $V_i$, the Dicke amplitudes become $\sqrt{\lvert t_i\rvert /\sum_j \lvert t_j \rvert}$ on bonds and $\sqrt{\lvert V_i \rvert / \sum_j \lvert V_j \rvert}$ on sites. \Cref{lem:tree} prepares these weighted states at the same depth. The coupling signs are placed on the tree leaves in $\PR$, subsuming the sign gates of Step 1 in \cref{sec:1d,sec:2d}. Each internal tree node now receives its own synthesized rotation, which maintains $O(\log \N)$ depth but increases the T count to $O(\N \log(1/\varepsilon))$. 

For arbitrary couplings, the nearest-neighbor Hubbard chain has T resources $\Tl_{\rm exact}=12n-4$ and $\Tl_{\rm inexact}=16n-16$. The nearest-neighbor Hubbard lattice has T resources $\Tl_{\rm exact}=36mn-16n+8$ and $\Tl_{\rm inexact}=8(3mn-m-n-1)$. The controlled Hadamard of Step 7 becomes a controlled rotation. The rotation angle sets the ratio of the horizontal and vertical hopping strengths, including their relative sign. The count of synthesized rotations is $O(\N)$, and padding alone no longer removes them. For uniform couplings, padding renders all Dicke rotations exact. When the couplings vary, same-size subtrees can have unequal weights, giving different rotation angles. On the other hand, if the couplings take $O(1)$ distinct values, equal-weight Pauli terms can be grouped into padded uniform subtrees, leaving $O(1)$ inexact rotations.

\subsection{Long-range hopping}\label{subsec:longrange}

We next consider hopping beyond nearest neighbors. Let $\mathcal{E}$ denote the
set of hopping pairs $(i,j)$, with $i<j$ in the Jordan--Wigner ordering. In general, $\mathcal{E}$ can contain all $\N(\N-1)/2$ pairs,
or be restricted by the hopping range. On a chain with hopping range $\Delta_{\max}$,
\begin{align}
    \mathcal{E} = \left \{ (i,j)\!: 1 \leq j-i \leq \Delta_{\max} \right \},
    \label{eq:Del_max}
\end{align}
so that $\Delta_{\max}=1$ recovers nearest-neighbor hopping and
$\Delta_{\max}=n-1$ includes hopping between every pair of sites. On a lattice, $\mathcal{E}$ can similarly be defined by a distance
cutoff in two dimensions.

A pair $(i,j)$ thus maps to the Jordan--Wigner strings
$X_i Z_{i+1}\cdots Z_{j-1} X_j$ and $Y_i Z_{i+1}\cdots Z_{j-1} Y_j$, with
a $Z$ on every site that lies between $i$ and $j$.
Note that the physical distance between
sites need not coincide with their separation in the Jordan--Wigner
ordering: on a row-major lattice, horizontal and vertical nearest neighbors
are separated by one and $n$ positions, respectively.

Only the preparation of hopping stencils changes. SELECT remains unchanged, and the interaction stencils follow the
nearest-neighbor case. To accommodate variable hopping separations, we introduce an additional
register $X_{\sigma}$ for each spin $\sigma$ to mark the left endpoint $i$,
while $X_\sigma$ marks the right endpoint $j$. $\PR$ then generates the hopping stencils in
four stages.

\begin{enumerate}
\item 
For each hopping pair $(i,j)\in\mathcal{E}$, we place a mark at site $i$
in $X'^\uparrow$ and a mark at site $j$ in $X_\uparrow$. The corresponding
amplitude is proportional to $\sqrt{|t_{ij}|}$, with phase factor
$-\sgn(t_{ij})$ in $\PR$. The hopping range and couplings enters this initial stage.

\item An ancilla $A'$ in an equal superposition flags
the spin. On its $\ket{1}$ branch, a Toffoli and a CNOT per site transfer marks from $X'_\uparrow$ and $X_\uparrow$ to $X'_\dn$ and $X_\dn$.
\item CNOTs from $X_{k,\sigma}$ to $Z_{k+1,\sigma}$
put a $Z$-mark just after the left endpoint, and CNOTs from $X_{k,\sigma}$ to
$Z_{k,\sigma}$ put a $Z$-mark on the right endpoint. A CNOT ladder then computes the running parity in
$Z_\sigma$,
which
turns these two $Z$-marks into a $Z$-string on sites $i+1,\ldots,j-1$. 
As in our previous lattice construction, the ladder serves as the queue, with
its inverse applied beforehand to shield the interaction stencils.
When $j=i+1$, the two marks land on the same qubit and cancel, leaving no intervening $Z$-marks.
\item CNOTs from $X_{k,\sigma}$ to $X_{k,\sigma}$ copy the
left endpoint mark into $X_\sigma$. The coin $A$ then adds a $Z$-mark at both
endpoints, which turns $XX$ into $YY$.
\end{enumerate}

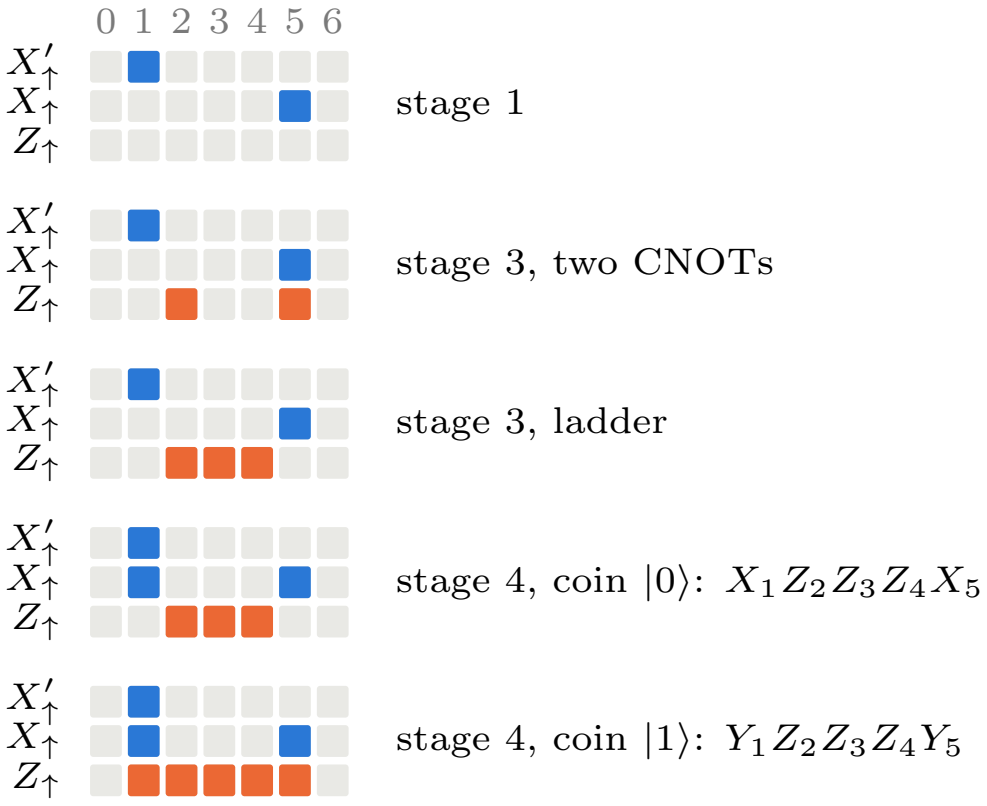
\Cref{fig:longrange} in \cref{app:longrange} shows the full circuit for couplings $t_{ij}$ that differ from pair to pair, together with its decision tree
and an illustrative example of each stage.
For the pair $(1,5)$ and spin $\up$, the registers evolve as follows; stage 2
leaves this branch unchanged and is not shown:
\begin{align}
\begin{tikzpicture}[x=1cm, y=1cm, baseline={([yshift=-0.6ex]current bounding box.center)}]
  \def\s{0.25}\def\b{0.21}
  \foreach \k in {0,...,6} \node[font=\scriptsize, text=ink!60] at ({\k*\s+\b/2},0.3) {$\k$};
  \foreach \snap/\xp/\xx/\zz/\lab [count=\q from 0] in {%
      1/{1}/{5}/{-1}/{stage 1},
      2/{1}/{5}/{2,5}/{stage 3, two CNOTs},
      3/{1}/{5}/{2,3,4}/{stage 3, ladder},
      4/{1}/{1,5}/{2,3,4}/{stage 4, coin $\ket{0}$: $X_1Z_2Z_3Z_4X_5$},
      5/{1}/{1,5}/{1,2,3,4,5}/{stage 4, coin $\ket{1}$: $Y_1Z_2Z_3Z_4Y_5$}} {
    \begin{scope}[yshift={-\q*1.05cm}]
      \foreach \y/\l/\mk/\col in {0/{X'_\up}/\xp/cX, -0.26/{X_\up}/\xx/cX, -0.52/{Z_\up}/\zz/cZ} {
        \foreach \k in {0,...,6} \fill[cellE, rounded corners=0.6pt] ({\k*\s},\y-0.105) rectangle ++(\b,\b);
        \edef\tmpl{\mk}\foreach \k in \tmpl {\ifnum\k>-1 \fill[\col, rounded corners=0.6pt] ({\k*\s},\y-0.105) rectangle ++(\b,\b);\fi}
        \node[font=\scriptsize, anchor=east] at (-0.06,\y) {$\l$};
      }
      \node[font=\scriptsize, anchor=west] at (1.9,-0.26) {\lab};
    \end{scope}
  }
\end{tikzpicture}
\label{eq:stagerun}
\end{align}

Notably, when the hopping strengths $t_{ij}=t(\Delta_{ij})$ depend only on the relative displacement $\Delta_{ij}$ between the sites $i$ and $j$, Stage 1 can factor the pair selection into independent site and displacement selections, as we detail in \cref{subsec:transinv}. $\PR$ selects the endpoint $i$ uniformly, and assigns each of the $N_\Delta$ displacements $\Delta$ with $t(\Delta) \neq 0$ an amplitude proportional to $\sqrt{\lvert t(\Delta)\rvert}$. Together, these choices specify the hopping pair $(i,i+\Delta)$. We introduce Fredkin gates, \emph{i.e.}, controlled SWAPs, to coherently generate the second endpoint at $j=i+\Delta$, with $\nu$ ancillas encoding the displacement in binary. On a chain, $\nu=\lceil\log_2\Delta_{\max}\rceil$, while on a lattice, both row and column shifts contribute to $\nu$. With all-to-all connectivity, the $\PR$ circuit attains CNOT depth $O(\nu\log \N)$. The depth is $O(\log \N)$ for fixed-range hopping and $O(\log^2 \N)$ for unrestricted hopping. 
Compared to the nearest-neighbor hopping evaluated within \cref{sec:resources}, which require only $8$ inexact rotations, the weighted choice of $\Delta$ raises this number to $4N_\Delta+4$, and the roughly $\nu \N$ Fredkin gates increase the exact T count from $O(\N)$ to $O(\nu \N)$. \Cref{subsec:transinv} explains each step of this construction.

\subsection{Extended Hubbard models}\label{subsec:extended}

Extended Hubbard models augment on-site interaction with nonlocal Coulomb repulsion, capturing the competition between spin and charge order~\cite{Hirsch1984,Nakamura2000}. A standard nearest-neighbor term is $W n_i n_j$ on every bond $(i,j)$, with $i<j$ and density $n_i = n_{i,\up} + n_{i,\dn}$. Each of its four spin components maps to
\begin{align}
    n_{i,\sigma}n_{j,\sigma'} =\frac{1-Z_{i,\sigma}-Z_{j,\sigma'}+Z_{i,\sigma}Z_{j,\sigma'}}{4}
\end{align}
upon the Jordan--Wigner transformation. Every bond and spin pair $(\sigma,\sigma')$ thus contributes three stencils, $Z_{i,\sigma}$, $Z_{j,\sigma'}$ and $Z_{i,\sigma}Z_{j,\sigma'}$, each of weight $\lvert W \rvert/4$, and the normalization grows by $3N_b\lvert W\rvert$. These stencils contain only $Z$-marks and no $Z$-string.

\begin{figure}
\centering
\begin{tikzpicture}[x=1cm,y=1cm]
  \foreach \y/\l in {0/{S_{\rm e}}, -0.5/{S_{\rm o}}, -2.3/{Z_{\up}}, -2.8/{Z_{\dn}}, -3.4/{X_{\sigma}}} {
    \draw[wire] (0,\y) -- (11.6,\y);
    \node[font=\footnotesize, text=ink!80, anchor=east] at (-0.05,\y) {$\l$};}
  \foreach \y/\r/\l in {-1.1/-1.36/{B}, -1.7/-1.96/{B'}} {
    \draw[wire] (0,\y) -- (11.6,\y);
    \draw[wire, ink!35] (0,\r) -- (3.95,\r) to[out=0,in=180] (4.25,\y);
    \node[font=\footnotesize, text=ink!80, anchor=east] at (-0.12,\y-0.11) {$\l$};
    \draw[ink!45, line width=0.4pt] (-0.04,\y+0.05) -- (-0.09,\y+0.05) -- (-0.09,\r-0.05) -- (-0.04,\r-0.05);
    \draw[wire, ink!35] (0.15,\r-0.07) -- (0.27,\r+0.07); \node[font=\tiny, text=ink!50, anchor=south west, inner sep=0.5pt] at (0.27,\r+0.0) {$N_b{-}1$};}
  \foreach \y/\b in {-2.3/{\N}, -2.8/{\N}, -3.4/{2\N}} {
    \draw[wire] (0.15,\y-0.08) -- (0.27,\y+0.08); \node[font=\tiny, text=ink!80, anchor=south west, inner sep=0.5pt] at (0.27,\y+0.02) {$\b$};}
  \foreach \x in {1.55,2.85,4.1,5.4,8.1} \draw[sep] (\x,0.5) -- (\x,-3.65);
  \foreach \x/\s in {0.95/1, 2.2/2, 3.48/3, 4.75/4, 6.75/5, 9.85/6} \node[font=\footnotesize, text=ink!55] at (\x,0.75) {\s};
  \fill[ink] (0.95,-1.1) circle (1.6pt); \node[font=\tiny, text=ink!70, anchor=south] at (0.95,-1.05) {$B_0$};
  \cbox{1.95}{-1.1}{0}{$\rm H$}
  \cbox{2.45}{-1.1}{-0.5}{$\rm H$}
  \glink{3.48}{-1.1}{-1.7} \node[small, anchor=west] at (3.53,-1.52) {$\theta_Z$};
  \node[gbox, minimum width=0.9cm] at (4.75,-1.1) {$D^{N_b}_1$};
  \node[gbox, minimum width=0.9cm] at (4.75,-1.7) {$D^{N_b}_1$};
  \draw[ink!45, line width=0.45pt, dash pattern=on 1.6pt off 1.2pt, rounded corners=2pt] (5.6,-0.45) rectangle (7.95,-2.55);
  \cnot{5.95}{-1.1}{-2.3}
  \node[font=\tiny, text=ink!70] at (5.95,-0.62) {$i$};
  \cnot{6.6}{-1.7}{-2.3}
  \node[font=\tiny, text=ink!70] at (6.6,-0.62) {$j$};
  \cbox{7.4}{-1.1}{-2.3}{$R_y^{-}$}
  \node[font=\tiny, text=ink!70] at (7.4,-0.62) {$j$};
  \node[font=\scriptsize, text=ink!70, fill=white, inner sep=1pt] at (6.77,-2.55) {$\times N_b$};
  \cnot{8.45}{0}{-3.4}   \node[font=\tiny, text=ink!70, anchor=north] at (8.45,-3.5) {$\N/2$};
  \cnot{8.95}{-0.5}{-3.4} \node[font=\tiny, text=ink!70, anchor=north] at (8.95,-3.5) {$\N/2$};
  \foreach \x/\t in {9.6/even, 10.1/odd} {
    \draw[ink, line width=0.55pt] (\x,-2.3) -- (\x,-3.4); \fill[ink] (\x,-3.4) circle (1.6pt);
    \foreach \y in {-2.3,-2.8} {\draw[ink, line width=0.6pt] (\x-0.07,\y-0.07) -- (\x+0.07,\y+0.07); \draw[ink, line width=0.6pt] (\x-0.07,\y+0.07) -- (\x+0.07,\y-0.07);}
    \node[font=\tiny, text=ink!70] at (\x,-2.0) {\t};}
  \cnot{10.75}{-0.5}{-3.4}
  \cnot{11.25}{0}{-3.4}
\end{tikzpicture}
\caption{Repulsion branch of $\PR$ for the extended Hubbard model. (1)~The initial split places the branch on the first bond label $B_0$. (2)~Controlled Hadamards from $B_0$ prepare the spin selectors. (3)~A $\Gamma(\theta_Z)$ splits the weight $2{:}1$ between the bond registers $B$ and $B'$. Steps 1--3 act only on the first qubit of $B$ and $B'$; the other $N_b-1$ qubits join at Step~4. (4)~Uniform, padded Dicke trees choose the bond $(i,j)$. (5)~For every bond, the label $B_{(i,j)}$ writes a $Z$-mark on its left endpoint $i$, $B'_{(i,j)}$ on its right endpoint $j$, and a $\CRy(-\pi/2)$ from $B_{(i,j)}$ adds the right endpoint to half of the $B$ branch. (6)~$S_{\rm e}$ and $S_{\rm o}$ are copied into $\N/2$ qubits each of the $X_\sigma$ registers, which are empty on this branch; each copy controls the Fredkin gate of one even or odd site, which moves its mark to $Z_\dn$, and the copies are then erased. Each multi-target CNOT is implemented as a logarithmic-depth CNOT tree, as in Step~8 in \cref{eq:sched10b}.}
\label{fig:extended}
\end{figure}
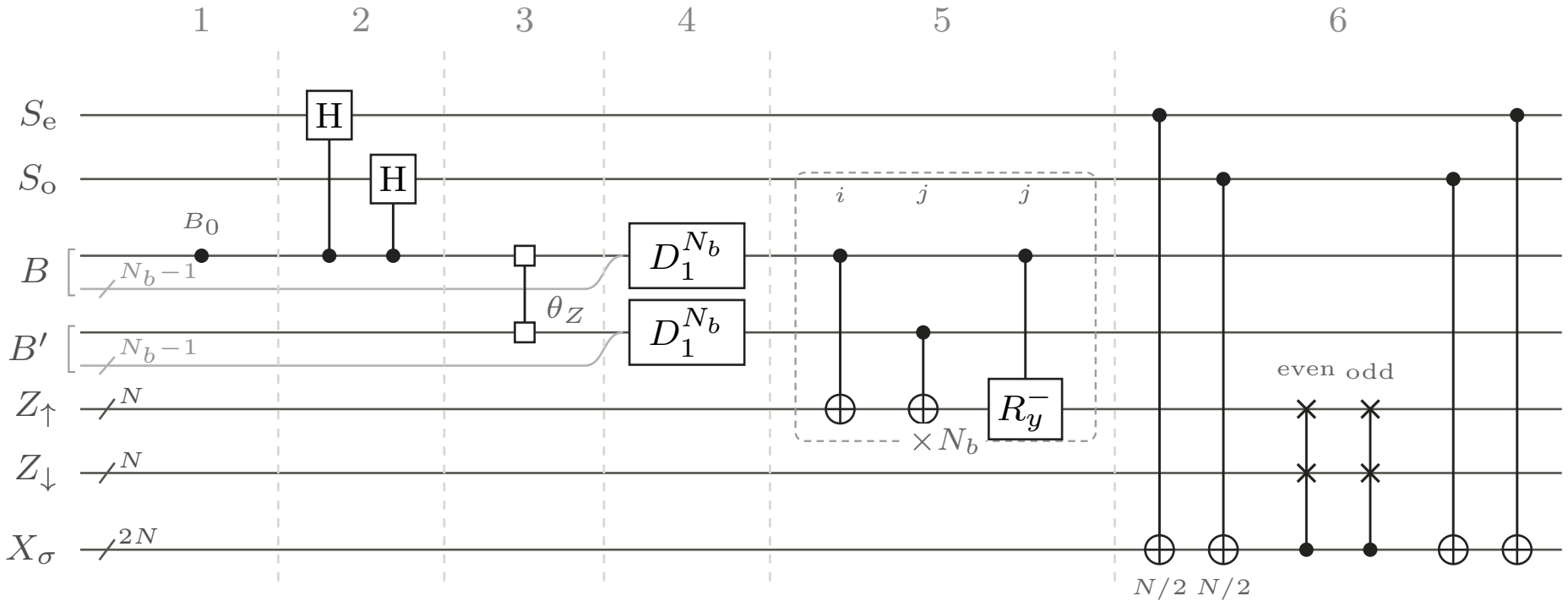

$\PR$ builds them on a third branch, next to the hopping and on-site branches, as shown in \cref{fig:extended}. The branch cannot share the registers of the other two: the Dicke trees of the $X_\sigma$ and $Z_\sigma$ registers already distribute the hopping and on-site marks, and a second tree on the same qubits would act on all branches at once. The repulsion branch therefore uses two bond registers, $B$ and $B'$, each with one ancilla per bond, and two selector qubits $S_{\rm e}$ and $S_{\rm o}$ for the spins. It proceeds as follows.

\begin{enumerate}
\item The initial split of Step~1 gains a third outcome, which places a mark on $B_0$ with weight $3N_b\lvert W\rvert/\Nrm$ and the sign of $-W$.
\item Controlled Hadamards from $B_0$ prepare the selectors in $\ket{+}_{S_{\rm e}}\ket{+}_{S_{\rm o}}$ on this branch, and leave them in $\ket{0}$ on all others.
\item A $\Gamma(\theta_Z)$ from $B_0$ to $B'_0$ splits the weight $2{:}1$, as Step~2 does for the on-site terms. $B$ will carry the two stencils that contain $Z_{i,\sigma}$, and $B'$ the stencil $Z_{j,\sigma'}$.
\item Uniform Dicke trees spread the marks of $B$ and $B'$ over the $N_b$ bonds.
\item CNOTs from every bond label $B_{(i,j)}$ to $Z_{i,\up}$ and from every $B'_{(i,j)}$ to $Z_{j,\up}$ write the first $Z$-mark. A $\CRy(-\pi/2)$ from every $B_{(i,j)}$ to $Z_{j,\up}$ then divides the weight of $B$ equally between $Z_{i,\up}$ and $Z_{i,\up}Z_{j,\up}$, as Step~4 does for the on-site terms; in $\PL$ the angle is reversed. A site is the left or the right endpoint of at most two bonds, so each of these three groups of gates takes two layers.
\item The selectors choose the spins. $S_{\rm e}$ controls Fredkin gates that swap $Z_{k,\up}$ and $Z_{k,\dn}$ on all sites $k$ of one bipartite class, which we call even, and $S_{\rm o}$ the same swaps on the odd sites.
\end{enumerate}
The last step relies on the chain and the square lattice being bipartite: every bond joins an even and an odd site, so each endpoint has a fixed role, whichever bond the branch carries. A single pair of global swaps thus assigns the spins of all bonds at once. For the bond $(2,3)$, the four selector values give
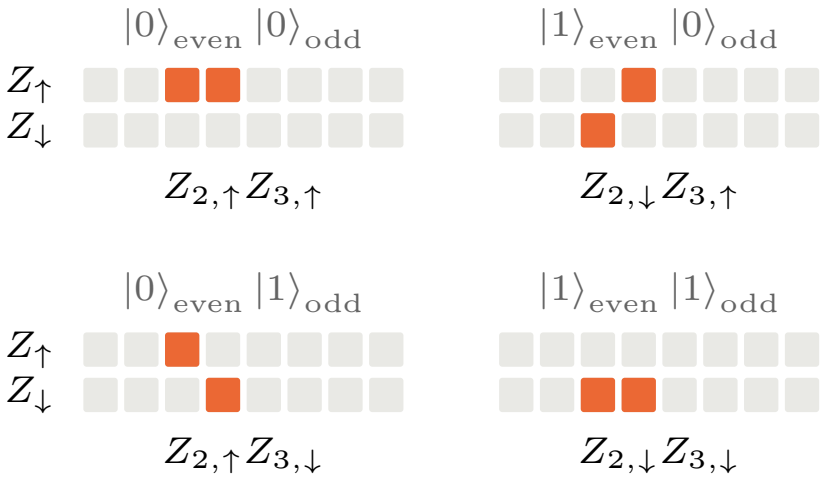
\begin{align}
\begin{tikzpicture}[x=1cm, y=1cm, baseline={([yshift=-0.6ex]current bounding box.center)}]
  \def\s{0.27}\def\b{0.227}
  \foreach \px/\py/\se/\so/\mu/\md/\r in {0/0/0/0/{2,3}/{-1}/{Z_{2,\up}Z_{3,\up}}, 2.75/0/1/0/{3}/{2}/{Z_{2,\dn}Z_{3,\up}}, 0/-1.75/0/1/{2}/{3}/{Z_{2,\up}Z_{3,\dn}}, 2.75/-1.75/1/1/{-1}/{2,3}/{Z_{2,\dn}Z_{3,\dn}}} {
    \begin{scope}[shift={(\px,\py)}]
      \node[font=\scriptsize, text=ink!70] at ({4*\s-0.02},0.38) {$\ket{\se}_{\rm even}\ket{\so}_{\rm odd}$};
      \foreach \y in {0,-0.3} \foreach \k in {0,...,7} \fill[cellE, rounded corners=0.6pt] ({\k*\s},\y-0.113) rectangle ++(\b,\b);
      \foreach \k in \mu {\ifnum\k>-1 \fill[cZ, rounded corners=0.6pt] ({\k*\s},-0.113) rectangle ++(\b,\b);\fi}
      \foreach \k in \md {\ifnum\k>-1 \fill[cZ, rounded corners=0.6pt] ({\k*\s},-0.413) rectangle ++(\b,\b);\fi}
      \node[font=\scriptsize] at ({4*\s-0.02},-0.70) {$\r$};
    \end{scope}
  }
  \foreach \py in {0,-1.75} {
    \node[font=\scriptsize, anchor=east] at (-0.06,\py) {$Z_\up$};
    \node[font=\scriptsize, anchor=east] at (-0.06,\py-0.3) {$Z_\dn$};
  }
\end{tikzpicture}
\label{eq:wspins}
\end{align}
On the other branches the bond registers are empty and the selectors are in $\ket{0}$, so none of these gates acts. To run the Fredkin gates in parallel, the selectors are first copied into the $X_\sigma$ registers, which are empty on the repulsion branch, and the copies are erased afterward. The bond labels stay in $B$ and $B'$; SELECT does not act on them, and $\PL^\dagger$ returns them to $\ket{0}$, as for the padding ancillas.

We write the repulsion stencils right after the on-site stencils, as in \cref{subsec:step4,subsec:bonds}, and before the hopping stencils occupy the $Z_\sigma$ registers. The later hopping steps leave them unchanged. In 1D, the final CNOT ladder undoes the preceding one, as shown in \cref{subsec:shield}. In 2D, Step~6 acts trivially because the $X_\sigma$ registers are empty on the repulsion branch, $R$ in Step~7 undoes $R^\dagger$ of Step~5, see \cref{subsec:sitebond,subsec:ropes}, and the coin Toffolis of Step~8 do not fire.

The trees of $B$ and $B'$ are padded as in \cref{subsec:costmodel}, each with $\Apad(N_b)$ padding ancillas that stand for the $2^{\lceil\log_2 N_b\rceil}-N_b$ missing bonds. On their branches no $Z$-mark is written, so the block encoding applies the identity, and the extended Hubbard Hamiltonian is shifted by $\Tilde{\lambda}_{\rm ext} I$, where
\begin{equation}
    \Tilde{\lambda}_{\rm ext} = -3\bigl(2^{\lceil\log_2 N_b\rceil}-N_b\bigr)W.
    \label{eq:Hext}
\end{equation}
The repulsion terms keep the depth logarithmic: the trees take $\lceil\log_2 N_b\rceil$ layers, the CNOTs and controlled rotations of step~5 a constant number, and the copies of the selectors $O(\log\N)$. The new branch and its $2{:}1$ split add four synthesized rotations to $\PR$, so that $\Tl_{\rm inexact}$ grows from $8$ to $16$. The bond registers and the selectors add $2[N_b+\Apad(N_b)]+2$ ancillas. With every Fredkin gate implemented through a Margolus gate, the trees, the controlled rotations, the controlled Hadamards and the $\N$ Fredkin gates add $12N_b+8\Apad(N_b)+8\N$ exact T gates per query, so that $\Tl_{\rm exact}$ remains $O(\N)$.


\section{Discussion and outlook}\label{sec:discussion}

In this paper, we have developed explicit FOQCS-LCU block encodings of the Fermi--Hubbard model on open chains and rectangular lattices. Rather than encoding and decoding individual Hamiltonian term indices, our construction exploits the recurring structure of the Pauli strings to generate all hopping and interaction stencils collectively. By combining Dicke state preparation with structured Clifford circuits, we achieve logarithmic circuit depth and linear gate complexity under all-to-all connectivity and parallel execution of disjoint gates.

A key feature of our construction is that the nonlocal Jordan--Wigner strings do not introduce additional asymptotic circuit complexity. On chains, hopping stencils are generated collectively from their bond endpoints. On rectangular lattices, the same circuit primitives are extended to distinguish horizontal and vertical bonds and generate the corresponding strings simultaneously. Consequently, the transition from one to two dimensions preserves both the logarithmic depth and the leading-order qubit count. Furthermore, padding the Dicke trees with a logarithmic number of ancillas allows their rotations to be implemented exactly in Clifford + T, leaving only 8 arbitrary single-qubit rotations per query requiring synthesis, independent of the system size.

For an $\N$-site model, our block encodings require $6\N+O(\log\N)$ qubits in both geometries, with $28\N+O(\log\N)$ exact T gates on a chain and fewer than $60\N$ on a rectangular lattice, excluding the synthesis cost of the 8 arbitrary rotations. In comparison, unary iteration requires $2\N+O(\log\N)$ qubits, $40\N+O(\log\N)$ exact T gates, and $O(1)$ arbitrary rotations in both geometries. Our constructions thus trade a constant-factor increase in circuit width for an asymptotic reduction in circuit depth, while retaining linear T-gate complexity. This reduces the space-time volume per query from $\Theta(\N^2)$ to $O(\N\log\N)$ without increasing the normalization factor relative to unary iteration.

The modularity of our construction provides a systematic route to block encodings of more general Hamiltonians. By separating the encoding of Hamiltonian coefficients through state preparation from the encoding of Pauli patterns through Clifford circuits, individual circuit components can be optimized independently. This separation facilitates extensions beyond the uniform nearest-neighbor Fermi--Hubbard model: inhomogeneous couplings modify the state preparation angles, long-range hopping can be accommodated via extra ancilla registers, and nearest-neighbor density interactions can be incorporated without increasing the asymptotic circuit depth.

Beyond individual block-encoding queries, the circuit structure offers further advantages for higher-level quantum algorithms. Our block encodings fit within the framework of Ref.~\cite{foqcs_lcu_poly} for controlled queries and polynomial transformations. This enables a controlled block encoding of the Fermi--Hubbard Hamiltonian with only two additional CNOTs. The same framework enables a block
encoding of a degree-$d$ polynomial in the Hamiltonian with additive depth $O(\log\N+d)$, compared with $O(d\log\N)$ for $d$ sequential block-encoding queries.
These properties make our constructions particularly attractive for quantum algorithms involving controlled queries and polynomial transformations of Hamiltonians.

More broadly, our results illustrate a general design principle: when Hamiltonian terms exhibit recurring Pauli patterns, their collective generation can replace term-by-term index decoding, shifting the complexity of block encoding toward structured state preparation. Several directions remain open. Extending the construction to periodic boundary conditions requires adapting the circuits to accommodate wrap-around strings, while alternative fermion-to-qubit mappings may balance the Pauli string structure against state preparation complexity differently. A more ambitious goal is to achieve optimal state preparation depth for broader classes of fermionic Hamiltonians, including the molecular Hamiltonians.

Finally, the transition toward early fault-tolerant quantum computing motivates a more comprehensive investigation of the trade-offs between logical qubit count, circuit depth, non-Clifford resources, and hardware connectivity. On architectures supporting long-range connectivity and parallel gate execution, our constructions offer the opportunity to exchange additional logical qubits for substantially shorter block-encoding queries. Assessing these trade-offs at the level of complete quantum algorithms and hardware-specific fault-tolerant resource estimates is a natural direction for future work.

\begin{acknowledgments}
This research is supported by the U.S. Department of Energy, Advanced Research Projects Agency – Energy (ARPA-E), Quantum Computing for Computational Chemistry (QC$^3$) Program, under Contract No.~DE-AC02-05CH11231.
FDC acknowledges support from the Research Foundation -- Flanders (FWO) through a PhD fellowship (grant No.~11B5D27N).
MN acknowledges funding by the Munich Quantum Valley, section K5 Q-DESSI. The research is part of the Munich Quantum Valley, which is supported by the Bavarian state government with funds from the Hightech Agenda Bayern Plus.
The authors also thank Archisman Ghosh, Michael Gullans, and Diyi Liu for insightful discussions.
\end{acknowledgments}

\bibliography{references}

\clearpage
\onecolumngrid
\appendix

\crefalias{section}{appendix}
\section{Gate-level description for linear-depth circuits}\label{app:circuits}
On hardware with local qubit connectivity, such as a 2D grid, the long-range gates of the logarithmic-depth compilations must be routed, and the depth is bounded below by the diameter of the device layout. Linear-depth circuits are then an alternative. Almost all of their gates act on qubits of the same or of neighboring sites; the only exception is the coin $A$ of the lattice, which controls one gate on every site in Step 8 and must be moved across the layout. They also use fewer CNOTs, as discussed at the end of this appendix. We list the gates of $\PR$ for the chain and the lattice. The corresponding $\PL$ follows from \cref{thm:1d,thm:2d}.

The lists below use the unpadded Dicke states. Padding does not reduce the number of synthesized rotations here: a linear cascade over $k$ qubits needs the angles of \cref{eq:cascade} below, which differ from $\pi/2$ even when all weights are equal. Fredkin and Toffoli gates can be implemented with Margolus gates, as in the logarithmic-depth circuits shown in \cref{eq:margolus}.

\subsection{Chain construction from \cref{sec:1d}}
The stencil registers $X_\up,X_\dn,Z_\up,Z_\dn$ each contain qubits $0,1,\ldots,n-1$. In order, $\PRchain$ applies
\begin{enumerate}\setlength{\itemsep}{0pt}\setlength{\parsep}{0pt}
\item $X$ on $X_{0,\up}$; $\Gamma(\theta)$ from $X_{0,\up}$ to $Z_{0,\up}$ for $\theta$ in \cref{eq:theta1}; $s_t$ on $X_{0,\up}$ and $s_V$ on $Z_{0,\up}$

\item $\Gamma(\pi/2)$ from $X_{0,\up}$ to $X_{0,\dn}$ and $\Gamma(2\arccos\sqrt{2/3})$ from $Z_{0,\up}$ to $Z_{0,\dn}$

\item uniform Dicke state on qubits $0,\ldots,n-2$ of $X_\up$ and $X_\dn$, and uniform Dicke state on qubits $0,\ldots,n-1$ of $Z_\up$ and $Z_\dn$, each seeded at qubit $0$

\item $\CRy(-\pi/2)$ from $Z_{i,\up}$ to $Z_{i,\dn}$, $i=0,\ldots,n-1$

\item $CL_1^\dagger$ on $Z_\up$ and $Z_\dn$

\item $\CRy(-\pi/2)$ from $X_{i,\sigma}$ to $Z_{i,\sigma}$, $i=0,\ldots,n-2$ and $\sigma=\up,\dn$

\item $CL_1$ on all four registers
\end{enumerate}

\subsection{Lattice construction from \cref{sec:2d}}
The stencil registers $X_\up,X_\dn,Z_\up,Z_\dn$ each contain qubits $0,\ldots,mn-1$, and the coin register contains a single $XX/YY$ selector qubit $A$. In order, $\PRlat$ applies the following gates, all with $\sigma=\up,\dn$ where $\sigma$ appears:
\begin{enumerate}\setlength{\itemsep}{1pt}\setlength{\parsep}{0pt}
\item $X$ on $X_{0,\up}$; $\Gamma(\theta)$ from $X_{0,\up}$ to $Z_{0,\up}$ for $\theta$ in \cref{eq:theta2}; $\CRy(-\pi/2)$ from $X_{0,\up}$ to $A$; $s_t$ on $X_{0,\up}$ and $s_V$ on $Z_{0,\up}$

\item $\Gamma(\pi/2)$ from $X_{0,\up}$ to $X_{0,\dn}$ and $\Gamma(2\arccos\sqrt{2/3})$ from $Z_{0,\up}$ to $Z_{0,\dn}$

\item nonuniform Dicke state on qubits $0,n,\ldots,(m-1)n$ of $X_\up$ and $X_\dn$, with weights $\sqrt{2n-1}$ for the first $(m-1)$ rows and $\sqrt{n-1}$ for the last, followed by nonuniform Dicke states on qubits $rn,\ldots,rn+n-1$ for rows $r<m-1$, with weights $(\sqrt2,\ldots,\sqrt2,1)$, and a uniform Dicke state on qubits $(m-1)n,\ldots,mn-2$ for the last row; in parallel, uniform Dicke state on qubits $0,\ldots,mn-1$ of $Z_\up$ and $Z_\dn$

\item $\CRy(-\pi/2)$ from $Z_{i,\up}$ to $Z_{i,\dn}$ for $i=0,\ldots,mn-1$

\item CNOT from $Z_{i,\sigma}$ to $Z_{i+1,\sigma}$ for $i=mn-3,\ldots,1$, followed by CNOT from $Z_{i,\sigma}$ to $Z_{i+n-1,\sigma}$ for $i=1,\ldots,mn-n-1$

\item three layers:
\begin{enumerate}\setlength{\itemsep}{0pt}
\item controlled Hadamard from $X_{i,\sigma}$ to $Z_{i+1,\sigma}$ for every interior site $i$, and CNOT from $X_{i,\sigma}$ to $Z_{i+1,\sigma}$ for every site $i$ of the last column except the corner
\item $CL_1$ on $X_\sigma$, \emph{i.e.}, CNOT from $X_{i,\sigma}$ to $X_{i+1,\sigma}$ for $i=mn-2,\ldots,0$
\item Fredkin gate controlled by $Z_{i+1,\sigma}$ that swaps $X_{i+1,\sigma}$ and $X_{i+n,\sigma}$, for $i=0,\ldots,mn-n-1$
\end{enumerate}

\item CNOT from $Z_{i,\sigma}$ to $Z_{i+n-1,\sigma}$ for $i=mn-n-1,\ldots,1$, followed by CNOT from $Z_{i,\sigma}$ to $Z_{i+1,\sigma}$ for $i=1,\ldots,mn-3$

\item Toffoli from $A$ and $X_{i,\sigma}$ to $Z_{i,\sigma}$ for $i=0,\ldots,mn-1$
\end{enumerate}

\subsection{Dicke cascades and gate counts}
A Dicke state on $k$ qubits with amplitudes proportional to $w_0,\ldots,w_{k-1}$, seeded at qubit $0$, is prepared by a linear cascade of $\Gamma(\theta_j)$ gates from qubit $j$ to qubit $j+1$, for $j=0,\ldots,k-2$, with
\begin{align}
    \theta_j = 2\arccos \! \Bigg[ \frac{w_j}{\sqrt{\sum_{\ell=j}^{k-1}w_\ell^2}} \Bigg].
    \label{eq:cascade}
\end{align}
For a uniform Dicke state, $w_j=1$ and $\theta_j=2\arccos(1/\sqrt{k-j})$.

A cascade over $k$ qubits has the same $k-1$ gates as the Dicke tree from \cref{lem:tree}. The two circuits differ only in the CNOT ladders and in the coin gates. A linear ladder on $k$ qubits costs $k-1$ CNOTs instead of $2k-2-\Dl(k)$ of \cref{lem:ladder}, and the Toffolis of Step 8 share the control $A$ directly, without the fan-out of \cref{eq:sched10b}. For the chain, $\PRchain$ thus uses $17n-14$ CNOTs instead of $23n-20-6\Dl(n)$ reported in \cref{tab:res1d}. Since the T gates come from the same rotations, Fredkin and Toffoli gates, the T counts do not change.

\section{Proofs of Theorem 1 and Theorem 2}\label{app:proofs}  
\subsection{Theorem 1} 

We follow $\PRchain\ket{0^{4n}}$ step by step, leaving the sign gates aside until the end.
\begin{enumerate}\setlength{\itemsep}{0pt}\setlength{\parsep}{0pt}
\item Step 1 creates $\cos(\theta/2)\ket{1}_{X_{0,\up}}+\sin(\theta/2)\ket{1}_{Z_{0,\up}}$ for $\cos^2(\theta/2)=2(n-1)\lvert t \rvert/\Nrm_1$ and $\sin^2(\theta/2)=\frac34 n \lvert V \rvert/\Nrm_1$. Step 2 divides the hopping weight equally between two spin sectors, and splits the interaction weight in the ratio $\frac23:\frac13$. Step 3 resolves the hopping branches over bonds and the interaction branches over sites, giving \cref{eq:Phi3}.

\item Step 4 acts only on the $Z_\up$ branch, since the $Z_\dn$ branch has an empty $Z_\up$ register:
\begin{align}
\ket{e_i}_{Z_\up} \mapsto \frac{1}{\sqrt2}(\ket{e_i}_{Z_\up}-\ket{e_i}_{Z_\up}\ket{e_i}_{Z_\dn}).
\end{align}

\item Step 5 maps every interaction pattern $\ket{e_i}$ to $\ket{t_i}$ in both $Z$ registers and acts trivially on the hopping branches. Step 6 acts only on the hopping branches, since the interaction branches have empty $X_\sigma$ registers:
\begin{align}
\ket{e_i}_{X_\sigma} \mapsto \frac{1}{\sqrt2}(\ket{e_i}_{X_\sigma}-\ket{e_i}_{X_\sigma}\ket{e_i}_{Z_\sigma}).
\end{align}

\item Step 7 applies $CL_1$ to every register, so $\ket{e_i}\mapsto\ket{p_i}$ and $\ket{t_i}\mapsto\ket{e_i}$. This yields \cref{eq:final1d}.
\end{enumerate}
$\PLchain\ket{0^{4n}}$ mirrors $\PRchain|0^{4n}\rangle$, but all amplitudes are positive with the controlled-rotation angles from Steps 4 and 6 reversed and the gates $s_t$ and $s_V$ omitted.

Because the stencils label distinct ancilla basis states, the encoded block decomposes term by term as
\begin{align}
    \bra{0^{4n}}(\PLchain^\dagger \otimes I) \, {\rm SELECT}_{\rm FOQCS} \, (\PRchain \otimes I) \ket{0^{4n}} = \sum_{s \in \{0,1\}^{4n}} \braket{0^{4n}|\PLchain^\dagger|s} \,\braket{s|\PRchain|0^{4n}}\,X^{x(s)}Z^{z(s)}.
\end{align}
Including the factors from $s_t$ and $s_V$, the three stencil classes contribute
\begin{align}
X\text{ hopping stencil on bond }(i,i+1):&\quad -\frac{t}{2\Nrm_1} X_{i\sigma}X_{i+1,\sigma},\\
Y\text{ hopping stencil on bond }(i,i+1):&\quad -\frac{t}{2\Nrm_1} (-1)(X_{i\sigma}Z_{i\sigma})(X_{i+1,\sigma}Z_{i+1,\sigma})=-\frac{t}{2\Nrm_1} Y_{i\sigma}Y_{i+1,\sigma},\\
\text{interaction stencils at site }i:&\quad -\frac{V}{4\Nrm_1}(Z_{i\up}-Z_{i\up}Z_{i\dn}+Z_{i\dn}).
\end{align}
Summing these contributions confirms $(H_{\rm 1D}-\frac{nV}{4}I)/\Nrm_1$ as in \cref{eq:H1d}. $\square$

\subsection{Theorem 2}
We follow $\PRlat\ket{0^{4mn+1}}$ step by step, leaving the sign gates aside until the end.
\begin{enumerate}\setlength{\itemsep}{0pt}\setlength{\parsep}{0pt}
\item  Step 1 creates $\cos(\theta/2)\ket{1}_{X_{0,\up}}\ket{-}_A
+\sin(\theta/2)\ket{1}_{Z_{0,\up}}\ket{0}_A$
with $\cos^2(\theta/2)=2 N_b\lvert t \rvert/\Nrm_2$ and $\sin^2(\theta/2)=\frac34 mn\lvert V \rvert/\Nrm_2$. Step 2 divides the hopping weight equally between the spins and splits the interaction weight into the ratio $\frac23:\frac13$. Steps 3 resolves the hopping branches according to the bond counts $b_i$ in \cref{eq:bondcount} and the interaction branches over sites, giving \cref{eq:Phi4_2d}.

\item Step 4 acts only on the $Z_\uparrow$ interaction branch:
\begin{align}
\ket{e_i}_{Z_\up} \mapsto \frac{1}{\sqrt2}(\ket{e_i}_{Z_\up}-\ket{e_i}_{Z_\up}\ket{e_i}_{Z_\dn}).
\end{align}

\item Step 5 maps every interaction pattern from $\ket{e_i}$ to $R^\dagger\ket{e_i} = CL_{n-1}^\dagger\ket{p_i}$ in both $Z$ registers and acts trivially on the hopping branches, whose $Z$ registers are empty.

\item Step 6 converts each site mark into the bond stencils starting at that site and places a flag on the site after the first endpoint of each vertical bond, which later becomes the seed of its Jordan--Wigner string. Up to a common factor,
\begin{align}
\sqrt{\frac{b_i}{2}}\ket{e_i}_{X_\sigma}\ket{0^{mn}}_{Z_\sigma}
\mapsto
\frac{1}{\sqrt2}
\sum_{\beta\text{ from }i}
\ket{s_\beta}_{X_\sigma}\ket{f_\beta}_{Z_\sigma},
\end{align}
where $\ket{f_\beta}=\ket{e_{i+1}}$ for a vertical bond $\beta=(i,i+n)$ and $\ket{f_\beta}=\ket{0^{mn}}$ for a horizontal bond. For an interior site, $b_i=2$ and the controlled Hadamard creates the two branches with amplitude $1/\sqrt2$ each. A site with a single bond has $b_i=1$, so the factor $1/\sqrt2$ is already present: in the last column the bond is vertical and a CNOT sets the flag, while in the last row it is horizontal and no flag is needed. The ladder $CL_1$ maps $\ket{e_i}$ to $\ket{e_i\oplus e_{i+1}}$, and the Fredkin gate controlled by the flag moves the second mark of a vertical bond to $i+n$. No other Fredkin gate acts on this branch, since its only flag is $Z_{i+1,\sigma}$. Thus every bond stencil has the same amplitude. On the interaction branches the $X$ registers are empty, so all gates of Step 6 act trivially.

\item Step 7 maps the seed $\ket{e_{i+1}}$ of every vertical bond to the $Z$-parity string $\ket{r_\beta}$ by \cref{lem:rope}, while $R$ restores the interaction patterns. Horizontal bonds have $\ket{r_\beta}=\ket{0^{mn}}$.

\item Step 8 acts trivially on the $\ket{0}_A$ hopping branch and adds the endpoint pattern $s_\beta$ to $Z_\sigma$ on the $\ket{1}_A$ branch:
\begin{align}
\ket{s_\beta}_{X_\sigma}\ket{r_\beta}_{Z_\sigma}\ket{0}_A
&\mapsto
\ket{s_\beta}_{X_\sigma}\ket{r_\beta}_{Z_\sigma}\ket{0}_A,\\
\ket{s_\beta}_{X_\sigma}\ket{r_\beta}_{Z_\sigma}\ket{1}_A
&\mapsto
\ket{s_\beta}_{X_\sigma}\ket{r_\beta \oplus s_\beta}_{Z_\sigma}\ket{1}_A.
\end{align}
It also acts trivially on the interaction branches, where $A$ is in $\ket{0}$. This yields \cref{eq:final2d}.
\end{enumerate}
With the choice of controls in \cref{subsec:counts2d}, the Margolus gates of Steps 6 and 8 act as exact Toffolis on all branches. The block encoding would remain exact as explained in detail in~\cite{FOQCS2025}.

$\PLlat\ket{0^{4mn+1}}$ mirrors $\PRlat\ket{0^{4mn+1}}$, but all its amplitudes are positive, with the $\CRy$ angles from Steps 1 and 4 reversed and the sign gates omitted.

Because the stencils label distinct ancilla basis states, the encoded block can again be evaluated term by term. For a bond $\beta=(i,j)$, the $X$ hopping stencil contributes
\begin{align}
A=0:\qquad
-\frac{t}{2\Nrm_2}\,
X_{i\sigma}Z_\sigma^{(i,j)}X_{j\sigma},
\end{align}
whereas the $Y$ hopping stencil contributes
\begin{align}
A=1:\qquad
\frac{t}{2\Nrm_2} (X_{i\sigma}Z_{i\sigma})
Z_\sigma^{(i,j)} (X_{j\sigma}Z_{j\sigma})
= -\frac{t}{2\Nrm_2} Y_{i\sigma}Z_\sigma^{(i,j)}Y_{j\sigma}.
\end{align}
The relative minus sign of the $\ket{1}_A$ branch in $\PRlat$ is canceled by the two factors $XZ=-iY$. The interaction stencils contribute
\begin{align}
-\frac{V}{4\Nrm_2} (Z_{i\up} - Z_{i\up}Z_{i\dn} + Z_{i\dn}).
\end{align}
Summing these contributions confirms $H_{\rm 2D}/\Nrm_2$ as in \cref{eq:H2d}, where, unlike in \cref{eq:H1d}, the constant $\frac{mnV}{4}I$ is already omitted. With padded Dicke trees, the branches of the padding ancillas carry no mark, so they only shift the encoded Hamiltonian by a multiple of the identity, as discussed in \cref{subsec:costmodel}. $\square$

\section{Logarithmic-depth CNOT ladders}\label{app:ladders}

We detail the explicit recursion underlying the logarithmic-depth CNOT ladder of \cref{subsec:ladders}. Let $\mathcal{X} =(X_{0,\sigma},\ldots,X_{m-1,\sigma})$ be an ordered list of qubits holding bits $(X_{0,\sigma},\ldots,X_{m-1,\sigma})$. In particular, the stride-1 ladder $CL_1(\mathcal{X})$ implements
\begin{align}
(X_{0,\sigma},X_{1,\sigma},\ldots,X_{m-1,\sigma})
\mapsto
(X_{0,\sigma},X_{0,\sigma}\oplus X_{1,\sigma},\ldots,X_{m-2,\sigma}\oplus X_{m-1,\sigma}).
\end{align}
For $m \ge 3$, $CL_1(\mathcal{X})$ can be cast in the three-layer recursive form following reference~\cite{Remaud2025}:
\begin{itemize}\setlength{\itemsep}{0pt}\setlength{\parsep}{0pt}
\item The first layer $C_L$ applies CNOT$(X_{m-2,\sigma} \to X_{m-1,\sigma})$ and CNOT$(X_{2i-1,\sigma} \to X_{2i,\sigma})$ for $1\le i\le\lceil m/2\rceil-2$.
\item The middle layer applies inner ladder $CL_1(\mathcal{X}')$ to the $\lfloor m/2\rfloor$-qubit list,
\begin{align}
\mathcal{X}'=
\begin{cases}
(X_{1,\sigma},X_{3,\sigma},\ldots,X_{m-2,\sigma}) & m \text{ odd},\\
(X_{1,\sigma},X_{3,\sigma},\ldots,X_{m-3,\sigma},X_{m-2,\sigma}) & m \text{ even}.
\end{cases}
\end{align}
\item The last layer $\CR$ applies CNOT$(X_{0,\sigma}\to X_{1,\sigma})$ and CNOT$(X_{2i,\sigma}\to X_{2i+1,\sigma})$ for $1\le i\le\lceil m/2\rceil-2$.
\end{itemize}

For example, consider $m=5$ and suppress the spin label for notational clarity. The first layer computes
\begin{align}
    (x_0, x_1, x_1 \oplus x_2, x_3, x_3 \oplus x_4).
\end{align}
Here $\mathcal{X}'=(X_1,X_3)$, so the middle layer $CL_1(\mathcal{X}')$ is simply a CNOT$(X_1\to X_3)$ gate, which maps the bits to
\begin{align}
    (x_0, x_1, x_1 \oplus x_2, x_1 \oplus x_3, x_3 \oplus x_4).
\end{align}
The last layer then returns the desired output
\begin{align}
    (x_0, x_0 \oplus x_1, x_1 \oplus x_2, x_2 \oplus x_3, x_3 \oplus x_4),
\end{align}
in depth 3 instead of 4.

The recursion works since the outputs completed by $C_L$ are excluded from $\mathcal{X}'$ and consequently left untouched. On the remaining odd-indexed qubits $X_{k,\sigma}$ with $k\ge 3$, the recursive ladder computes $X_{k,\sigma} \mapsto X_{k-2,\sigma}\oplus X_{k,\sigma}$. Meanwhile, $X_{k-1,\sigma}$ already stores $X_{k-2,\sigma}\oplus X_{k-1,\sigma}$. The corresponding gate in $\CR$ produces
\begin{align}
 (X_{k-2,\sigma}\oplus X_{k,\sigma}) \oplus (X_{k-2,\sigma}\oplus X_{k-1,\sigma}) = X_{k-1,\sigma}\oplus X_{k,\sigma}.
\end{align}
The gate CNOT$(X_{0,\sigma}\to X_{1,\sigma})$ similarly completes the output on $X_{1,\sigma}$. For even $m$, the terminal qubit $X_{m-2,\sigma}$ of $\mathcal{X}'$ takes the correct bit value $X_{m-3,\sigma} \oplus X_{m-2,\sigma}$ from the recursion and thus requires no gate in $\CR$.

\section{Optimization of the lattice circuit}\label{subsec:depth2d}

The primitives of \cref{subsec:primitives} also give shallow circuits for most steps of $\PR$ for the two-dimensional Hubbard model of \cref{sec:2d}. The Dicke trees of Step~3, described in \cref{subsec:bonds}, combine into a single beam-splitter tree. The CNOT circuits $R^\dagger$ and $R$ of Steps~5 and~7, described in \cref{subsec:sitebond,subsec:ropes}, compile into logarithmic-depth ladders, as shown in \cref{eq:sweeps}: the stopper ladder $CL_{n-1}$ splits into $n-1$ independent chains, each a ladder of the form $CL_1$, and the fill is the inverse ladder $CL_1^\dagger$. The remaining Steps~6 and~8 are scheduled as follows.

\begin{itemize}
\item Step 6. The controlled Hadamards from $X_{i,\sigma}$ to $Z_{i+1,\sigma}$, together with the CNOTs on the last column, act on disjoint pairs of qubits and form a single layer, and the ladder $CL_1$ on $X_\sigma$ is compiled recursively. The Fredkin gate of site $k$ acts on $Z_{k+1,\sigma}$, $X_{k+1,\sigma}$ and $X_{k+n,\sigma}$. Its control $Z_{k+1,\sigma}$ belongs to no other Fredkin gate, and its two targets are shared only with the Fredkin gates of sites $k-(n-1)$ and $k+(n-1)$. The Fredkin gates therefore conflict only along chains $k, k+(n-1), k+2(n-1),\ldots$ in the row-major order. We place the gate of site $k$ in the first layer when $\lfloor k/(n-1)\rfloor$ is even and in the second layer otherwise. Two consecutive sites of a chain differ by $n-1$ and land in different layers, so each layer consists of disjoint gates. For a $4\times4$ lattice, the $12$ Fredkin gates are scheduled as
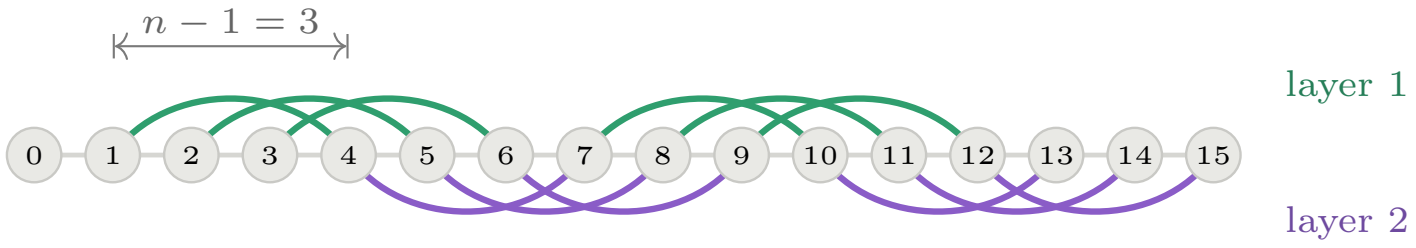
\begin{align}
\begin{tikzpicture}[x=1cm, y=1cm, baseline={([yshift=-0.6ex]current bounding box.center)}]
  \draw[faint, line width=0.9pt] (0,0) -- (7.80,0);
  \draw[cG, line width=1.2pt] (0.52,0) to[bend left=55] (2.08,0);
  \draw[cG, line width=1.2pt] (1.04,0) to[bend left=55] (2.60,0);
  \draw[cG, line width=1.2pt] (1.56,0) to[bend left=55] (3.12,0);
  \draw[cP, line width=1.2pt] (2.08,0) to[bend right=55] (3.64,0);
  \draw[cP, line width=1.2pt] (2.60,0) to[bend right=55] (4.16,0);
  \draw[cP, line width=1.2pt] (3.12,0) to[bend right=55] (4.68,0);
  \draw[cG, line width=1.2pt] (3.64,0) to[bend left=55] (5.20,0);
  \draw[cG, line width=1.2pt] (4.16,0) to[bend left=55] (5.72,0);
  \draw[cG, line width=1.2pt] (4.68,0) to[bend left=55] (6.24,0);
  \draw[cP, line width=1.2pt] (5.20,0) to[bend right=55] (6.76,0);
  \draw[cP, line width=1.2pt] (5.72,0) to[bend right=55] (7.28,0);
  \draw[cP, line width=1.2pt] (6.24,0) to[bend right=55] (7.80,0);
  \node[node0, minimum size=0.36cm, font=\tiny] at (0.00,0) {0};
  \node[node0, minimum size=0.36cm, font=\tiny] at (0.52,0) {1};
  \node[node0, minimum size=0.36cm, font=\tiny] at (1.04,0) {2};
  \node[node0, minimum size=0.36cm, font=\tiny] at (1.56,0) {3};
  \node[node0, minimum size=0.36cm, font=\tiny] at (2.08,0) {4};
  \node[node0, minimum size=0.36cm, font=\tiny] at (2.60,0) {5};
  \node[node0, minimum size=0.36cm, font=\tiny] at (3.12,0) {6};
  \node[node0, minimum size=0.36cm, font=\tiny] at (3.64,0) {7};
  \node[node0, minimum size=0.36cm, font=\tiny] at (4.16,0) {8};
  \node[node0, minimum size=0.36cm, font=\tiny] at (4.68,0) {9};
  \node[node0, minimum size=0.36cm, font=\tiny] at (5.20,0) {10};
  \node[node0, minimum size=0.36cm, font=\tiny] at (5.72,0) {11};
  \node[node0, minimum size=0.36cm, font=\tiny] at (6.24,0) {12};
  \node[node0, minimum size=0.36cm, font=\tiny] at (6.76,0) {13};
  \node[node0, minimum size=0.36cm, font=\tiny] at (7.28,0) {14};
  \node[node0, minimum size=0.36cm, font=\tiny] at (7.80,0) {15};
  \node[font=\scriptsize, text=cG!80!black, anchor=west] at (8.15,0.45) {layer 1};
  \node[font=\scriptsize, text=cP!80!black, anchor=west] at (8.15,-0.45) {layer 2};
  \draw[ink!60, line width=0.4pt, |<->|] (0.52,0.72) -- (2.08,0.72);
  \node[font=\scriptsize, text=ink!70, anchor=south, inner sep=1.5pt] at (1.30,0.72) {$n-1=3$};
\end{tikzpicture}
\label{eq:sched7}
\end{align}
where the qubits of $X_\sigma$ are drawn in row-major order and each arc joins the two qubits $X_{k+1,\sigma}$ and $X_{k+n,\sigma}$ that the Fredkin gate of site $k$ swaps, $n-1=3$ positions apart. An arc shares a qubit only with the arcs that end where it starts and start where it ends, that is, with the gates of sites $k\mp(n-1)$. Along each such chain, for instance $1$--$4$--$7$--$10$--$13$, the arcs alternate between layer 1 (above) and layer 2 (below), so no two gates of the same layer share a qubit. On a given branch at most one Fredkin gate acts non-trivially, so the two layers may also be interchanged. Each Fredkin gate consists of a CNOT, a Margolus gate and a CNOT, so the two layers have CNOT depth 10.

\item Step 8. The coin turns $XX$ hopping into $YY$ hopping, as described in \cref{subsec:coin}, through $2mn$ Toffolis with controls $A$ and $X_{i,\sigma}$ and target $Z_{i,\sigma}$. Since all of them are controlled by the same coin qubit $A$, they must act one after another, in depth linear in $mn$. We reduce the depth to logarithmic by giving each Toffoli its own copy of $A$.

When the spin-$\sigma$ Toffolis can fire, a hopping branch carries marks only within the $X_\sigma$ register, leaving the opposite-spin $X_{\bar\sigma}$ register available as temporary storage. We therefore fan out $A$ into the $mn$ qubits of $X_{\bar\sigma}$ via a CNOT tree. These qubits provide controls for the spin-$\sigma$ Toffolis, which can then act in parallel. Reversing the tree uncomputes $X_{\bar\sigma}$. On a minimal $4$-site patch, the compilation reads
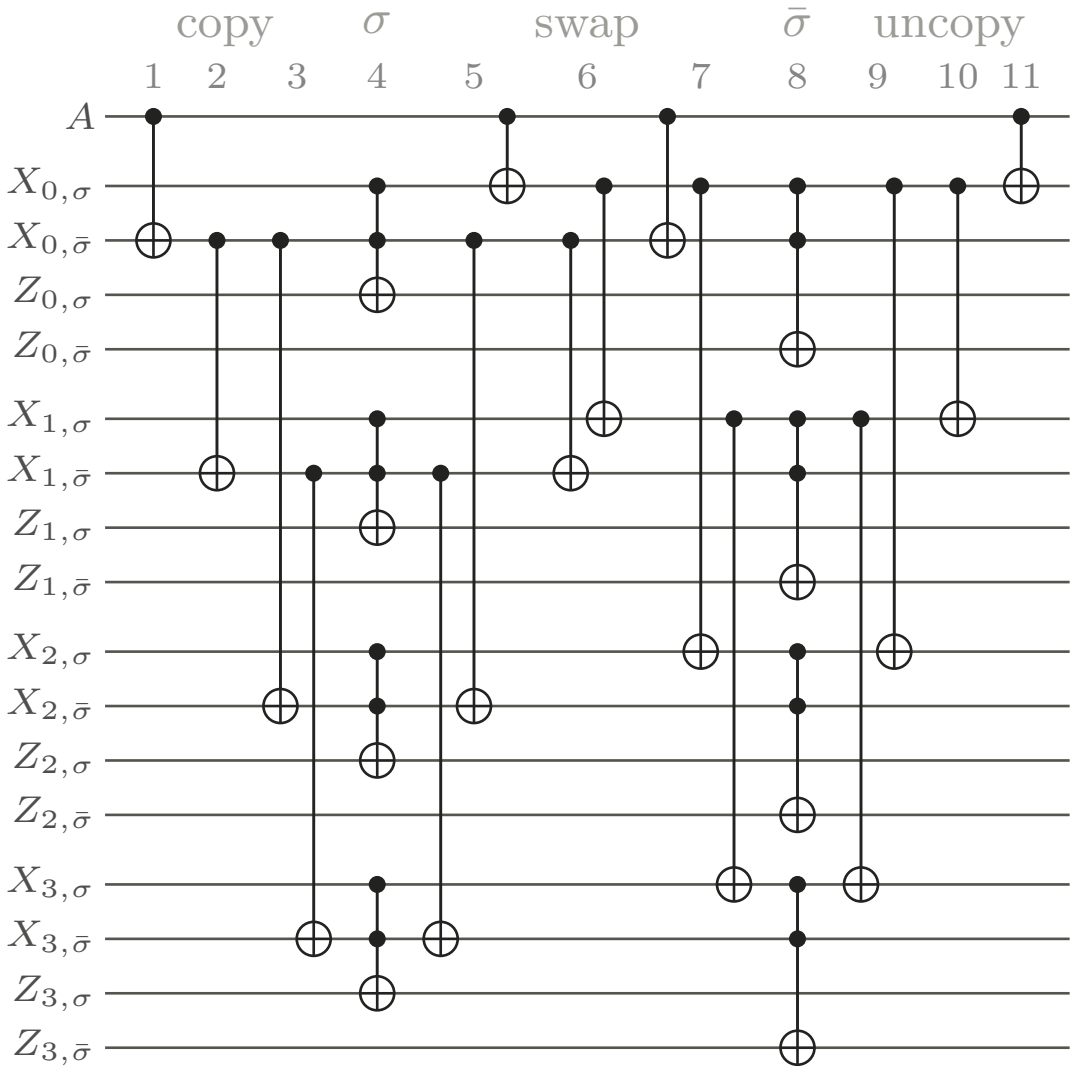
\begin{align}
\begin{tikzpicture}[x=1cm, y=1cm, baseline={([yshift=-0.6ex]current bounding box.center)}]
  \draw[wire] (0,0) -- (6.38,0); \node[font=\scriptsize, text=ink!80, anchor=east, inner sep=1.5pt] at (0,0) {$A$};
  \draw[wire] (0,-0.46) -- (6.38,-0.46); \node[font=\scriptsize, text=ink!80, anchor=east, inner sep=1.5pt] at (0,-0.46) {$X_{0,\sigma}$};
  \draw[wire] (0,-0.82) -- (6.38,-0.82); \node[font=\scriptsize, text=ink!80, anchor=east, inner sep=1.5pt] at (0,-0.82) {$X_{0,\bar\sigma}$};
  \draw[wire] (0,-1.18) -- (6.38,-1.18); \node[font=\scriptsize, text=ink!80, anchor=east, inner sep=1.5pt] at (0,-1.18) {$Z_{0,\sigma}$};
  \draw[wire] (0,-1.54) -- (6.38,-1.54); \node[font=\scriptsize, text=ink!80, anchor=east, inner sep=1.5pt] at (0,-1.54) {$Z_{0,\bar\sigma}$};
  \draw[wire] (0,-2) -- (6.38,-2); \node[font=\scriptsize, text=ink!80, anchor=east, inner sep=1.5pt] at (0,-2) {$X_{1,\sigma}$};
  \draw[wire] (0,-2.36) -- (6.38,-2.36); \node[font=\scriptsize, text=ink!80, anchor=east, inner sep=1.5pt] at (0,-2.36) {$X_{1,\bar\sigma}$};
  \draw[wire] (0,-2.72) -- (6.38,-2.72); \node[font=\scriptsize, text=ink!80, anchor=east, inner sep=1.5pt] at (0,-2.72) {$Z_{1,\sigma}$};
  \draw[wire] (0,-3.08) -- (6.38,-3.08); \node[font=\scriptsize, text=ink!80, anchor=east, inner sep=1.5pt] at (0,-3.08) {$Z_{1,\bar\sigma}$};
  \draw[wire] (0,-3.54) -- (6.38,-3.54); \node[font=\scriptsize, text=ink!80, anchor=east, inner sep=1.5pt] at (0,-3.54) {$X_{2,\sigma}$};
  \draw[wire] (0,-3.9) -- (6.38,-3.9); \node[font=\scriptsize, text=ink!80, anchor=east, inner sep=1.5pt] at (0,-3.9) {$X_{2,\bar\sigma}$};
  \draw[wire] (0,-4.26) -- (6.38,-4.26); \node[font=\scriptsize, text=ink!80, anchor=east, inner sep=1.5pt] at (0,-4.26) {$Z_{2,\sigma}$};
  \draw[wire] (0,-4.62) -- (6.38,-4.62); \node[font=\scriptsize, text=ink!80, anchor=east, inner sep=1.5pt] at (0,-4.62) {$Z_{2,\bar\sigma}$};
  \draw[wire] (0,-5.08) -- (6.38,-5.08); \node[font=\scriptsize, text=ink!80, anchor=east, inner sep=1.5pt] at (0,-5.08) {$X_{3,\sigma}$};
  \draw[wire] (0,-5.44) -- (6.38,-5.44); \node[font=\scriptsize, text=ink!80, anchor=east, inner sep=1.5pt] at (0,-5.44) {$X_{3,\bar\sigma}$};
  \draw[wire] (0,-5.8) -- (6.38,-5.8); \node[font=\scriptsize, text=ink!80, anchor=east, inner sep=1.5pt] at (0,-5.8) {$Z_{3,\sigma}$};
  \draw[wire] (0,-6.16) -- (6.38,-6.16); \node[font=\scriptsize, text=ink!80, anchor=east, inner sep=1.5pt] at (0,-6.16) {$Z_{3,\bar\sigma}$};
  \cnot{0.32}{0}{-0.82}
  \cnot{0.74}{-0.82}{-2.36}
  \cnot{1.16}{-0.82}{-3.9}
  \cnot{1.38}{-2.36}{-5.44}
  \cnot{1.8}{-0.46}{-1.18} \fill[ink] (1.8,-0.82) circle (1.6pt);
  \cnot{1.8}{-2}{-2.72} \fill[ink] (1.8,-2.36) circle (1.6pt);
  \cnot{1.8}{-3.54}{-4.26} \fill[ink] (1.8,-3.9) circle (1.6pt);
  \cnot{1.8}{-5.08}{-5.8} \fill[ink] (1.8,-5.44) circle (1.6pt);
  \cnot{2.22}{-2.36}{-5.44}
  \cnot{2.44}{-0.82}{-3.9}
  \cnot{2.66}{0}{-0.46}
  \cnot{3.08}{-0.82}{-2.36}
  \cnot{3.3}{-0.46}{-2}
  \cnot{3.72}{0}{-0.82}
  \cnot{3.94}{-0.46}{-3.54}
  \cnot{4.16}{-2}{-5.08}
  \cnot{4.58}{-0.46}{-1.54} \fill[ink] (4.58,-0.82) circle (1.6pt);
  \cnot{4.58}{-2}{-3.08} \fill[ink] (4.58,-2.36) circle (1.6pt);
  \cnot{4.58}{-3.54}{-4.62} \fill[ink] (4.58,-3.9) circle (1.6pt);
  \cnot{4.58}{-5.08}{-6.16} \fill[ink] (4.58,-5.44) circle (1.6pt);
  \cnot{5}{-2}{-5.08}
  \cnot{5.22}{-0.46}{-3.54}
  \cnot{5.64}{-0.46}{-2}
  \cnot{6.06}{0}{-0.46}
  \node[font=\scriptsize, text=ink!55] at (0.32,0.27) {1};
  \node[font=\scriptsize, text=ink!55] at (0.74,0.27) {2};
  \node[font=\scriptsize, text=ink!55] at (1.27,0.27) {3};
  \node[font=\scriptsize, text=ink!55] at (1.8,0.27) {4};
  \node[font=\scriptsize, text=ink!55] at (2.44,0.27) {5};
  \node[font=\scriptsize, text=ink!55] at (3.19,0.27) {6};
  \node[font=\scriptsize, text=ink!55] at (3.94,0.27) {7};
  \node[font=\scriptsize, text=ink!55] at (4.58,0.27) {8};
  \node[font=\scriptsize, text=ink!55] at (5.11,0.27) {9};
  \node[font=\scriptsize, text=ink!55] at (5.64,0.27) {10};
  \node[font=\scriptsize, text=ink!55] at (6.06,0.27) {11};
  \node[font=\small, text=soft] at (0.795,0.56) {copy};
  \node[font=\small, text=soft] at (1.8,0.62) { $\sigma$};
  \node[font=\small, text=soft] at (3.19,0.56) {swap};
  \node[font=\small, text=soft] at (4.58,0.62) { $\bar\sigma$};
  \node[font=\small, text=soft] at (5.585,0.56) {uncopy};
  \path ([yshift=-0.3cm]current bounding box.south);
\end{tikzpicture}
\label{eq:sched10b}
\end{align}
where this reuse is valid on every branch. For spin-$\sigma$ hopping, $X_{\bar\sigma}$ starts unmarked and can serve as temporary storage. For spin-$\bar\sigma$ hopping, $X_\sigma$ is unmarked, so spin-$\sigma$ Toffolis cannot act when $X_{\bar\sigma}$ is temporarily overwritten. Reversing the tree erases the copied coin values from $X_{\bar\sigma}$. On the interaction branches, the fan-out has no effect as $\ket{A}=\ket{0}$. We then swap the spin roles, $\sigma \leftrightarrow \bar \sigma$, and repeat the same procedure. Conveniently, the two CNOT trees associated with uncopying $X_{\bar\sigma}$ and copying $A$ into $X_\sigma$ can run in parallel. Step 8 thus uses $4mn$ CNOTs in $3\zeta(mn)+3$ layers around two layers of Toffolis, with no ancilla beyond the $4mn+1$ of the circuit.

\end{itemize}

As a consequence, every step of the lattice circuit has constant or logarithmic depth with $4mn+1$ ancillas, as stated in \cref{cor:depth2d}.

\section{Unpadded compilations}\label{app:unpadded}

\begin{figure}[tbh!]
\centering
\definecolor{cOdd}{HTML}{D23C3C}
\begin{tikzpicture}[x=1cm, y=1cm,
    tex/.style={rounded corners=1.5pt, fill=cG!18, draw=cG!75!black, line width=0.5pt, inner sep=1.2pt, minimum width=0.3cm, font=\tiny},
    tin/.style={rounded corners=1.5pt, fill=cOdd!16, draw=cOdd!85!black, line width=0.5pt, inner sep=1.2pt, minimum width=0.3cm, font=\tiny},
    leaf/.style={circle, fill=cX!45, draw=cX!75!black, line width=0.45pt, inner sep=0pt, minimum size=0.27cm, font=\fontsize{4.5}{5}\selectfont}]
  \draw[faint, line width=0.8pt] (1.500,0.000) -- (0.750,-0.550);
  \draw[faint, line width=0.8pt] (0.750,-0.550) -- (0.300,-1.100);
  \draw[faint, line width=0.8pt] (0.300,-1.100) -- (0.150,-1.650);
  \draw[faint, line width=0.8pt] (0.150,-1.650) -- (0.000,-2.100);
  \draw[faint, line width=0.8pt] (0.150,-1.650) -- (0.300,-2.100);
  \draw[faint, line width=0.8pt] (0.300,-1.100) -- (0.600,-2.100);
  \draw[faint, line width=0.8pt] (0.750,-0.550) -- (1.200,-1.100);
  \draw[faint, line width=0.8pt] (1.200,-1.100) -- (1.050,-1.650);
  \draw[faint, line width=0.8pt] (1.050,-1.650) -- (0.900,-2.100);
  \draw[faint, line width=0.8pt] (1.050,-1.650) -- (1.200,-2.100);
  \draw[faint, line width=0.8pt] (1.200,-1.100) -- (1.500,-2.100);
  \draw[faint, line width=0.8pt] (1.500,0.000) -- (2.400,-0.550);
  \draw[faint, line width=0.8pt] (2.400,-0.550) -- (2.100,-1.100);
  \draw[faint, line width=0.8pt] (2.100,-1.100) -- (1.950,-1.650);
  \draw[faint, line width=0.8pt] (1.950,-1.650) -- (1.800,-2.100);
  \draw[faint, line width=0.8pt] (1.950,-1.650) -- (2.100,-2.100);
  \draw[faint, line width=0.8pt] (2.100,-1.100) -- (2.400,-2.100);
  \draw[faint, line width=0.8pt] (2.400,-0.550) -- (2.850,-1.100);
  \draw[faint, line width=0.8pt] (2.850,-1.100) -- (2.700,-2.100);
  \draw[faint, line width=0.8pt] (2.850,-1.100) -- (3.000,-2.100);
  \node[tin] at (1.500,0.000) {11};
  \node[tex] at (0.750,-0.550) {6};
  \node[tin] at (0.300,-1.100) {3};
  \node[tex] at (0.150,-1.650) {2};
  \node[tin] at (1.200,-1.100) {3};
  \node[tex] at (1.050,-1.650) {2};
  \node[tin] at (2.400,-0.550) {5};
  \node[tin] at (2.100,-1.100) {3};
  \node[tex] at (1.950,-1.650) {2};
  \node[tex] at (2.850,-1.100) {2};
  \node[leaf] at (0.000,-2.200) {0};
  \node[leaf] at (0.300,-2.200) {1};
  \node[leaf] at (0.600,-2.200) {2};
  \node[leaf] at (0.900,-2.200) {3};
  \node[leaf] at (1.200,-2.200) {4};
  \node[leaf] at (1.500,-2.200) {5};
  \node[leaf] at (1.800,-2.200) {6};
  \node[leaf] at (2.100,-2.200) {7};
  \node[leaf] at (2.400,-2.200) {8};
  \node[leaf] at (2.700,-2.200) {9};
  \node[leaf] at (3.000,-2.200) {10};
  \node[small, anchor=east] at (-0.3,0) {layer 1};
  \node[small, anchor=east] at (-0.3,-0.55) {layer 2};
  \node[small, anchor=east] at (-0.3,-1.1) {layer 3};
  \node[small, anchor=east] at (-0.3,-1.65) {layer 4};
  \node[lbl, anchor=south] at (1.5,0.25) {$k=11$, $\Boddk(11)=5$};
  \node[tex] at (3.9,-0.2) {\phantom{0}}; \node[small, anchor=west] at (4.07,-0.2) {even block: equal split, exact};
  \node[tin] at (3.9,-0.55) {\phantom{0}}; \node[small, anchor=west] at (4.07,-0.55) {odd block: uneven split, inexact};
  \node[leaf] at (3.9,-0.9) {}; \node[small, anchor=west] at (4.07,-0.9) {ancilla qubit};
\end{tikzpicture}
\caption{Unpadded Dicke tree over $k=11$ ancillas. Each box is a block of ancillas, labeled by its size, that one $\Gamma$ gate splits into blocks of $\lceil k/2\rceil$ and $\lfloor k/2\rfloor$ ancillas; the circles are the ancilla qubits. An even block (green) splits equally with an exact $\Gamma(\pm\pi/2)$; an odd block (red) splits unevenly and needs synthesized rotations. $\Boddk(k)$ counts the odd blocks, here $\Boddk(11)=5$.}
\label{fig:oddblocks}
\end{figure}
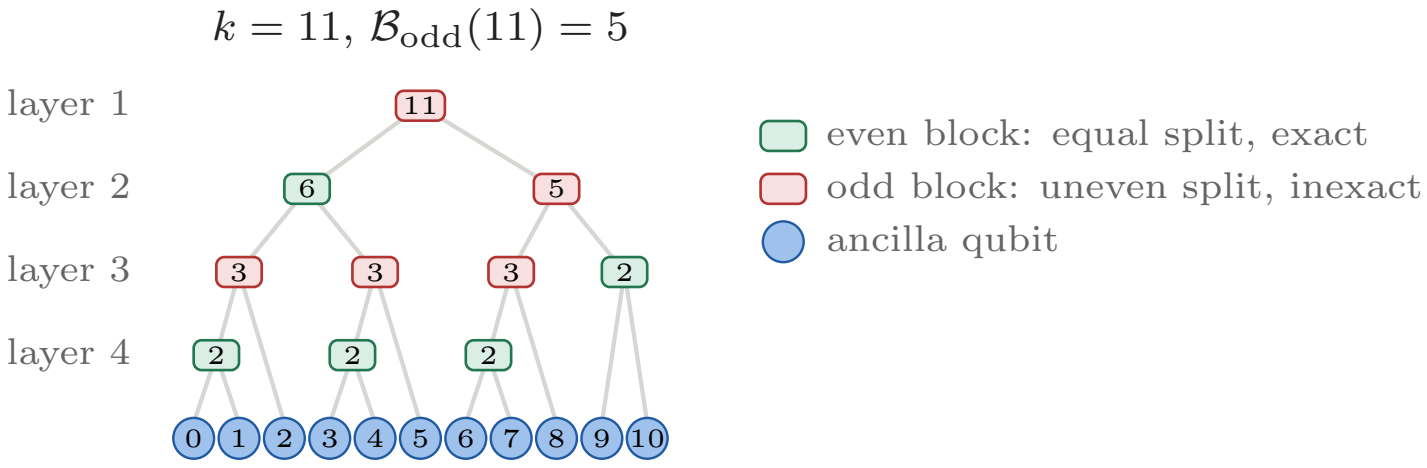

Without padding, a Dicke tree over $k$ ancillas splits unevenly at every block of odd size, and each uneven split is a gate $\Gamma(\theta)$ with two synthesized rotations, as illustrated in \cref{fig:oddblocks}. This appendix counts these uneven splits, gives the costs of the chain and lattice circuits with unpadded trees, and compares them with the padded circuits of \cref{sec:resources}. \Cref{tab:countunpad} defines the counts of uneven splits.

\begin{table}[h]
\centering\footnotesize\setlength{\tabcolsep}{4pt}
\renewcommand{\arraystretch}{1.25}
\begin{tabular}{@{}lll@{}}
\toprule
Notation & Meaning & Formula\\
\midrule
$\Boddk(k)$ & odd blocks in a tree over $k$ ancillas & \begin{tabular}[t]{@{}l@{}}$(k\bmod 2)+\Boddk(\lceil k/2\rceil)+\Boddk(\lfloor k/2\rfloor)$,\\$\Boddk(1)=0$\end{tabular}\\
$\Bodd$ & odd blocks in the trees of $\PRchain$ & $2[\Boddk(n-1)+\Boddk(n)]$\\
$\BoddLat$ & odd blocks in the trees of $\PRlat$ & $\le 2[mn-1+(m+n-1)\lceil\log_2(mn)\rceil]$\\
\bottomrule
\end{tabular}
\caption{Counts of uneven splits in the unpadded Dicke trees. The bound on $\BoddLat$ is derived in \cref{app:weighted}.}
\label{tab:countunpad}
\end{table}

\subsection{Chain}

Each of the chain $\PR$ and $\PL$ contains two trees over $n-1$ ancillas and two over $n$ ancillas, so that its uneven splits number $\Bodd=2[\Boddk(n-1)+\Boddk(n)]$. The unpadded chain circuit differs from \cref{tab:steps1d} only in Step~3. Its four trees contain $4n-6$ gates $\Gamma$, of which $\Bodd$ are uneven, so Step~3 uses $8n-12$ CNOTs, $8n-12-2\Bodd$ exact T gates and $2\Bodd$ inexact rotations, in the same depth. The number of exact T gates and inexact rotations per query add up to
\begin{align}
    (28n-28-4\Bodd)+(8+4\Bodd)=28n-20,
\end{align}
independent of the tree structure; only the split between the two depends on $\Bodd$. We have $0\le\Boddk(k)\le\lfloor(k-1)/2\rfloor$, where $\Boddk(k)=0$ if and only if $k$ is a power of two. Since $n-1$ and $n$ cannot both be powers of two for $n\ge3$,
\begin{align}
     2 \le \Bodd \le 2n-4 ,
\end{align}
and the unpadded block encoding uses between $16$ and $8n-8$ inexact rotations. \Cref{tab:res1d} compares both compilations.

\begin{table}[t]
\centering\footnotesize\setlength{\tabcolsep}{6pt}
\renewcommand{\arraystretch}{1.35}\setlength{\aboverulesep}{0pt}\setlength{\belowrulesep}{0pt}
\begin{tabular}{lcc}
\toprule
 & Unpadded & Padded\\
 \midrule
Ancillas & $4n$ & $4n+2\ApadChain$\\
CNOTs & \begin{tabular}[t]{@{}c@{}}$50n-40-12\lfloor\log_2 n\rfloor-12\lfloor\log_2(2n/3)\rfloor$\end{tabular} & \begin{tabular}[t]{@{}c@{}}$50n-40+8\ApadChain-12\lfloor\log_2 n\rfloor-12\lfloor\log_2(2n/3)\rfloor$\end{tabular}\\
CNOT depth & \begin{tabular}[t]{@{}c@{}}$4\lceil\log_2 n\rceil+4\lfloor\log_2 n\rfloor+4\lfloor\log_2(2n/3)\rfloor+14$\end{tabular} & \begin{tabular}[t]{@{}c@{}}$4\lceil\log_2 n\rceil+4\lfloor\log_2 n\rfloor+4\lfloor\log_2(2n/3)\rfloor+14$\end{tabular}\\
Exact T gates & $28n-28-4\Bodd$ & $28n-28+8\ApadChain$\\
Inexact rotations & $8+4\Bodd$ & $8$\\
Normalization & $\Nrm_1$ & $\Tilde{\Nrm}_1$\\
\bottomrule
\end{tabular}
\caption{Block encoding of an $n$-site Hubbard chain Hamiltonian for $n\ge3$, without and with padding. Here $2\le \Bodd\le 2n-4$ counts the number of uneven Dicke-tree splits (\cref{tab:countunpad}). Padding adds $\ApadChain$ more ancillas per spin $\sigma \in \{\up,\dn\}$ and rescales the block-encoding normalization $\Tilde{\Nrm}_1<2\Nrm_1$ [see \cref{eq:padded}]. All relevant functions are defined in \cref{tab:counting}.}
\label{tab:res1d}
\end{table}

\subsection{Lattice}\label{app:weighted}

The unpadded lattice circuit uses the $X_\sigma$ trees of \cref{sec:2d}, which give each site a squared amplitude proportional to its bond count $b_i\in\{0,1,2\}$, see \cref{eq:bondcount}, without grouping the sites into units. A tree node then requires an inexact rotation whenever its two children receive unequal, nonzero shares of the amplitude. Let $\omega(m,n)$ count such nodes in one $X_\sigma$ tree. Odd-size blocks contribute at most $\Boddk(mn)$ of them. Any further imbalance in an even-size block must involve one of the $m+n-1$ sites with fewer than two bonds, that is, a site in the last row or the last column, and each such site lies in at most $\lceil\log_2(mn)\rceil$ levels of the tree. Hence
\begin{align}
    \omega(m,n)\le \Boddk(mn) + (m+n-1)\lceil\log_2(mn)\rceil.
\end{align}
Each of $\PR$ and $\PL$ contains two such $X_\sigma$ trees and two uniform $Z_\sigma$ trees, so that
\begin{align}
    \BoddLat=2[\omega(m,n)+\Boddk(mn)] \le 2[mn-1+(m+n-1)\lceil\log_2(mn)\rceil],
\end{align}
where we used $\Boddk(mn)\le(mn-1)/2$. Step~3 contains $4mn-6$ gates $\Gamma$, of which $\BoddLat$ are uneven, and uses $8mn-12$ CNOTs, $8mn-12-2\BoddLat$ exact T gates and $2\BoddLat$ inexact rotations. The other steps are those of \cref{tab:steps2dsite}. \Cref{tab:res2dform} compares both compilations.

\begin{table}[t]
\centering\footnotesize\setlength{\tabcolsep}{6pt}
\renewcommand{\arraystretch}{1.25}
\begin{tabular}{@{}lcc@{}}
\toprule
 & Unpadded & Padded\\
\midrule
Ancillas & $4mn+1$ & $4mn+1+2\ApadLat$\\
CNOTs & \makecell{$74mn-24n-18-4\Dl(mn)+8\CR$} & \makecell{$74mn-24n-18+8\ApadLat-4\Dl(mn)+8\CR$}\\
CNOT depth & $54+10\lceil\log_2(mn)\rceil+2\Dl(mn)+4\DR$ & $54+10\lceil\log_2(mn)\rceil+2\Dl(mn)+4\DR$\\
Exact T gates & $60mn-24n-8m-8-4\BoddLat$ & $60mn-24n-8m-8+8\ApadLat$\\
Inexact rotations & $8+4\BoddLat$ & $8$\\
Normalization & $\Nrm_2$ & $\Tilde{\Nrm}_2$\\
\bottomrule
\end{tabular}
\caption{Block encoding of an $m\times n$ Hubbard lattice Hamiltonian for $m,n\ge2$, without and with padding.
Every Toffoli is implemented as a Margolus gate. The number of uneven Dicke-tree splits satisfies
$0\le\BoddLat\le 2[mn-1+(m+n-1)\lceil\log_2(mn)\rceil]$. Padding adds $\ApadLat\le2\lceil\log_2(mn)\rceil-1$ more ancillas per spin $\sigma \in \{\up,\dn\}$ and rescales the block-encoding normalization
$\Tilde{\Nrm}_2<2\Nrm_2$ [see \cref{eq:padded2d}]. All relevant functions are
defined in \cref{tab:counting}. The padded column reports the totals of \cref{tab:steps2dsite}.}
\label{tab:res2dform}
\end{table}

\section{Circuit for long-range hopping}\label{app:longrange} 
\begin{figure*}[t]
\centering

\begin{tikzpicture}[x=1cm,y=1cm,
  nodeXp/.style={circle, fill=cX!22, draw=cX, line width=0.45pt, inner sep=0pt, text=cX!70!black},
  ghost/.style={circle, fill=cX!8, draw=cX!70, line width=0.45pt, dash pattern=on 1pt off 0.8pt, inner sep=0pt}]
  \newcommand{\swapx}[2]{\draw[ink, line width=0.55pt] (#1-0.07,#2-0.07) -- (#1+0.07,#2+0.07); \draw[ink, line width=0.55pt] (#1-0.07,#2+0.07) -- (#1+0.07,#2-0.07);}
  \newcommand{\dbox}[5]{\draw[ink!45, line width=0.45pt, dash pattern=on 1.6pt off 1.2pt, rounded corners=2pt] (#1,#2) rectangle (#3,#4); \node[font=\scriptsize, text=ink!70, fill=white, inner sep=1pt] at ({(#1+#3)/2},#2) {#5};}
  \foreach \x in {3.4,6.22,7.97,11.42} \draw[sep] (\x,0.42) -- (\x,-7.4);
  \node[font=\footnotesize, text=ink!55] at (4.81,0.6) {1};
  \node[font=\footnotesize, text=ink!55] at (7.095,0.6) {2};
  \node[font=\footnotesize, text=ink!55] at (9.695,0.6) {3};
  \node[font=\footnotesize, text=ink!55] at (12.685,0.6) {4};
  \fill[cP!13, rounded corners=2pt] (2.43,0.26) rectangle (2.97,-1.38);
  \foreach \y/\mn/\f in {0/A/\scriptsize,-0.58/A'/\scriptsize,-1.74/X'_{\dn}/\scriptsize,-2.32/X_{\up}/\scriptsize,-2.9/X_{\dn}/\scriptsize} {
    \draw[wire] (0.08,\y) -- (13.95,\y);
    \node[font=\footnotesize, text=ink!80, anchor=east] at (-0.5,\y) {$\mn$};
    \node[font=\f, anchor=east] at (0.04,\y) {$|0\rangle$};}
  \foreach \y/\b in {-1.74/\N{-}1,-2.32/\N,-2.9/\N} {
    \draw[wire] (0.16,\y-0.07) -- (0.28,\y+0.07); \node[font=\tiny, text=ink!50, anchor=south west, inner sep=0.5pt] at (0.27,\y) {$\b$};}
  \foreach \y/\r/\mn/\b/\xa/\xb in {-1.16/-1.42/X'_{\up}/\N{-}2/3.15/3.48, -3.48/-3.74/Z_{\up}/\N{-}1/3.83/4.08, -4.06/-4.32/Z_{\dn}/\N{-}1/3.83/4.08} {
    \draw[wire] (0.08,\y) -- (13.95,\y);
    \draw[wire, ink!35] (0.08,\r) -- (\xa,\r) to[out=0,in=180] (\xb,\y);
    \node[font=\footnotesize, text=ink!80, anchor=east] at (-0.5,\y-0.12) {$\mn$};
    \draw[ink!45, line width=0.4pt] (-0.42,\y+0.05) -- (-0.47,\y+0.05) -- (-0.47,\r-0.05) -- (-0.42,\r-0.05);
    \node[font=\scriptsize, anchor=east] at (0.04,\y) {$|0\rangle$};
    \node[font=\scriptsize, text=ink!45, anchor=east] at (0.04,\r) {$|0\rangle$};
    \draw[wire, ink!35] (0.26,\r-0.07) -- (0.38,\r+0.07); \node[font=\tiny, text=ink!50, anchor=south west, inner sep=0.5pt] at (0.38,\r) {$\b$};}
  \node[gbox] at (1.45,-1.16) {$X$};
  \glink{1.86}{-1.16}{-3.48} \node[small, anchor=east] at (1.81,-2.6) {$\theta_\mathcal{E}$};
  \node[gbox] at (2.27,-3.48) {$s_V$};
  \cbox{2.7}{-1.16}{0}{$R_y^{-}$}
  \cbox{3.15}{-1.16}{-0.58}{$H$}
  \node[gbox, minimum width=0.62cm] at (3.82,-1.16) {$D_\tau$};
  \dbox{4.79}{-0.94}{5.25}{-2.54}{$\times(\N{-}1)$}
  \cnot{5.02}{-1.16}{-2.32}
  \draw[ink, line width=0.55pt] (5.9,-1.16) -- (5.9,-2.1); \fill[ink] (5.9,-1.16) circle (1.6pt);
  \node[gbox, minimum height=0.98cm, minimum width=0.5cm] at (5.9,-2.61) {$G$};
  \glink{3.78}{-3.48}{-4.06} \node[small, anchor=east, inner sep=1pt] at (3.72,-3.92) {$\theta_Z$};
  \node[gbox, minimum width=0.62cm] at (4.42,-3.48) {$D_1^{\N}$};
  \node[gbox, minimum width=0.62cm] at (4.42,-4.06) {$D_1^{\N}$};
  \dbox{4.95}{-3.26}{5.45}{-4.3}{$\times \N$}
  \cbox{5.2}{-3.48}{-4.06}{$R_y^{-}$}
  \dbox{6.43}{-0.36}{6.93}{-1.96}{$\times(\N{-}1)$}
  \draw[ink, line width=0.55pt] (6.68,-0.58) -- (6.68,-1.74); \fill[ink] (6.68,-0.58) circle (1.6pt); \swapx{6.68}{-1.16} \swapx{6.68}{-1.74}
  \dbox{7.37}{-0.36}{7.87}{-3.12}{$\times \N$}
  \draw[ink, line width=0.55pt] (7.62,-0.58) -- (7.62,-2.9); \fill[ink] (7.62,-0.58) circle (1.6pt); \swapx{7.62}{-2.32} \swapx{7.62}{-2.9}
  \node[gbox, minimum width=0.62cm] at (8.4,-3.48) {$CL_1$};
  \node[gbox, minimum width=0.62cm] at (8.4,-4.06) {$CL_1$};
  \dbox{8.75}{-0.94}{9.61}{-4.3}{$\times(\N{-}1)$}
  \cnot{8.95}{-1.16}{-3.48} \cnot{9.41}{-1.74}{-4.06}
  \dbox{9.73}{-2.1}{10.59}{-4.3}{$\times \N$}
  \cnot{9.93}{-2.32}{-3.48} \cnot{10.39}{-2.9}{-4.06}
  \node[gbox, minimum width=0.62cm] at (11.02,-3.48) {$CL_1^\dagger$};
  \node[gbox, minimum width=0.62cm] at (11.02,-4.06) {$CL_1^\dagger$};
  \dbox{11.64}{-0.94}{12.5}{-3.12}{$\times(\N{-}1)$}
  \cnot{11.84}{-1.16}{-2.32} \cnot{12.3}{-1.74}{-2.9}
  \dbox{12.7}{0.26}{13.7}{-4.3}{$\times \N$}
  \cnot{12.95}{0}{-3.48} \fill[ink] (12.95,-2.32) circle (1.6pt);
  \cnot{13.45}{0}{-4.06} \fill[ink] (13.45,-2.9) circle (1.6pt);
  \fill[cG!14, rounded corners=2pt] (3.48,-4.77) rectangle (6.14,-4.47);
  \node[font=\footnotesize, text=cG!62!black, inner sep=0pt] at (4.81,-4.62) {pair};
  \fill[cX!14, rounded corners=2pt] (6.3,-4.77) rectangle (7.89,-4.47);
  \node[font=\footnotesize, text=cX!62!black, inner sep=0pt] at (7.095,-4.62) {spin};
  \fill[cZ!14, rounded corners=2pt] (8.05,-4.77) rectangle (11.34,-4.47);
  \node[font=\footnotesize, text=cZ!62!black, inner sep=0pt] at (9.695,-4.62) {string};
  \fill[cP!14, rounded corners=2pt] (11.5,-4.77) rectangle (13.88,-4.47);
  \node[font=\footnotesize, text=cP!62!black, inner sep=0pt] at (12.69,-4.62) {coin};
  \draw[ink, line width=0.9pt] (0.62,-5.1) -- (1.86,-5.1); \fill[ink] (0.62,-5.1) circle (1.3pt);
  \draw[draw=cX, line width=0.9pt] (1.86,-5.1) -- (13.95,-5.1);
  \draw[draw=cZ, line width=0.9pt] (1.86,-5.1) -- (1.86,-6.14) -- (13.95,-6.14);
  \fill[ink] (1.86,-5.1) circle (1.3pt);
  \node[gbox] at (2.27,-6.14) {$s_V$};
  \draw[draw=cP, line width=0.9pt] (2.7,-5.1) -- (2.7,-5.62) -- (13.95,-5.62);
  \fill[cX] (2.7,-5.1) circle (1.3pt);
  \node[font=\tiny, text=ink!75, inner sep=1pt, anchor=south west] at (2.75,-5.09) {$\tfrac12$};
  \node[font=\tiny, text=ink!75, inner sep=1pt, anchor=south west] at (2.75,-5.61) {$\tfrac12$};
  \node[circle, draw=ink, fill=white, line width=0.45pt, inner sep=0pt, minimum size=6.2pt, font=\tiny] at (3.12,-5.62) {$-$};
  \node[gbox] at (4.35,-5.1) {$s_t$};
  \node[gbox] at (4.35,-5.62) {$s_t$};
  \draw[draw=cZ, line width=0.9pt] (3.78,-6.14) -- (3.78,-7.18) -- (13.95,-7.18);
  \fill[cZ] (3.78,-6.14) circle (1.3pt);
  \node[font=\tiny, text=ink!75, inner sep=1pt, anchor=south west] at (3.83,-6.13) {$\tfrac23$};
  \node[font=\tiny, text=ink!75, inner sep=1pt, anchor=south west] at (3.83,-7.17) {$\tfrac13$};
  \draw[draw=cZ, line width=0.9pt] (5.2,-6.14) -- (5.2,-6.66) -- (13.95,-6.66);
  \fill[cZ] (5.2,-6.14) circle (1.3pt);
  \node[font=\tiny, text=ink!75, inner sep=1pt, anchor=south west] at (5.25,-6.13) {$\tfrac12$};
  \node[font=\tiny, text=ink!75, inner sep=1pt, anchor=south west] at (5.25,-6.65) {$\tfrac12$};
  \node[circle, draw=ink, fill=white, line width=0.45pt, inner sep=0pt, minimum size=6.2pt, font=\tiny] at (5.6,-6.66) {$-$};
  \foreach \y/\marks/\lab in {-5.1/{0/gX,1/gZ,2/gZ,3/gX}/{$X_iZ\cdots ZX_j$},-5.62/{0/gY,1/gZ,2/gZ,3/gY}/{$Y_iZ\cdots ZY_j$},-6.14/{1/gZ}/{$Z_{i,\up}$},-6.66/{1/gZZ}/{$Z_{i,\up}Z_{i,\dn}$},-7.18/{1/gZ}/{$Z_{i,\dn}$}} {
    \begin{scope}[shift={(14.08,\y)}, x=0.15cm]
      \draw[faint, line width=0.9pt] (-0.5,0) -- (4.5,0);
      \foreach \i in {0,...,4} \node[g0] at (\i,0) {};
      \foreach \i/\s in \marks \node[\s] at (\i,0) {};
    \end{scope}
    \node[font=\scriptsize, anchor=west, inner sep=1pt] at (14.82,\y) {\lab};}
  \draw[faint, line width=0.5pt] (-1.35,-7.55) -- (16.1,-7.55);
  \begin{scope}[shift={(0,-8.6)}]
  \def\d{0.31}
  \newcommand{\chn}{%
    \draw[faint, line width=0.9pt] (0,0) -- (6*\d,0);
    \foreach \i in {0,...,6} \node[node0, minimum size=0.26cm, font=\tiny, text=ink!60] at (\i*\d,0) {\i};}
  \newcommand{\mk}[3]{\node[#1, minimum size=0.26cm, font=\tiny\bfseries] at (#2*\d,0) {#3};}
  \begin{scope}[shift={(1.0,0)}]
    \chn \node[ghost, minimum size=0.26cm] at (2*\d,0) {};
    \draw[-{Stealth[length=3pt]}, cX, line width=0.5pt] (2*\d,0.15) to[bend left=45] node[font=\tiny, above, inner sep=1.5pt, yshift=1.5pt] {$G$} (5*\d,0.15);
    \mk{nodeXp}{1}{1} \mk{nodeX}{5}{5}
  \end{scope}
  \node[font=\scriptsize, text=ink!80, inner sep=1pt] at (1.93,0.8) {\stepbox{cG}{1}\,\,pair};
  \node[font=\scriptsize] at (1.93,-0.45) {$(i,j)=(1,5)$};
  \draw[-{Stealth[length=4pt]}, soft, line width=0.6pt] (3.06,0) -- (3.49,0);
  \begin{scope}[shift={(3.75,0)}]
    \chn \mk{nodeXp}{1}{1} \mk{nodeZ}{2}{2} \mk{nodeXZ}{5}{5}
  \end{scope}
  \node[font=\scriptsize, text=ink!80, inner sep=1pt] at (4.68,0.8) {\stepbox{cZ}{3}\,\,seed + stopper};
  \draw[-{Stealth[length=4pt]}, soft, line width=0.6pt] (5.81,0) -- (6.24,0);
  \begin{scope}[shift={(6.5,0)}]
    \chn \mk{nodeXp}{1}{1} \mk{nodeZ}{2}{2} \mk{nodeZ}{3}{3} \mk{nodeZ}{4}{4} \mk{nodeX}{5}{5}
  \end{scope}
  \node[font=\scriptsize, text=ink!80, inner sep=1pt] at (7.43,0.8) {\stepbox{cZ}{3}\,\,fill};
  \draw[-{Stealth[length=4pt]}, soft, line width=0.6pt] (8.56,0) -- (8.99,0);
  \begin{scope}[shift={(9.25,0)}]
    \chn \mk{nodeX}{1}{1} \mk{nodeZ}{2}{2} \mk{nodeZ}{3}{3} \mk{nodeZ}{4}{4} \mk{nodeX}{5}{5}
  \end{scope}
  \node[font=\scriptsize, text=ink!80, inner sep=1pt] at (10.18,0.8) {\stepbox{cP}{4}\,\,merge};
  \node[font=\scriptsize] at (10.18,-0.45) {$\textcolor{cX}{X_1}\textcolor{cZ!85!black}{Z_2Z_3Z_4}\textcolor{cX}{X_5}$};
  \draw[-{Stealth[length=4pt]}, soft, line width=0.6pt] (11.31,0) -- (11.74,0);
  \begin{scope}[shift={(12.0,0)}]
    \chn \mk{nodeXZ}{1}{1} \mk{nodeZ}{2}{2} \mk{nodeZ}{3}{3} \mk{nodeZ}{4}{4} \mk{nodeXZ}{5}{5}
  \end{scope}
  \node[font=\scriptsize, text=ink!80, inner sep=1pt] at (12.93,0.8) {\stepbox{cP}{4}\,\,coin $A=\ket{1}$};
  \node[font=\scriptsize] at (12.93,-0.45) {$\textcolor{cP!85!black}{Y_1}\textcolor{cZ!85!black}{Z_2Z_3Z_4}\textcolor{cP!85!black}{Y_5}$};
  \node[nodeXp, minimum size=0.24cm] at (-1.15,0.2) {}; \node[small, anchor=west] at (-0.95,0.2) {$X'$ mark};
  \node[nodeX, minimum size=0.24cm] at (-1.15,-0.15) {}; \node[small, anchor=west] at (-0.95,-0.15) {$X$ mark};
  \node[nodeZ, minimum size=0.24cm] at (-1.15,-0.5) {}; \node[small, anchor=west] at (-0.95,-0.5) {$Z$ mark};
  \node[nodeXZ, minimum size=0.24cm] at (-1.15,-0.85) {}; \node[small, anchor=west] at (-0.95,-0.85) {both};
  \end{scope}
  \node[lbl, anchor=west] at (-1.35,0.6) {\subfiglabel{1}{fig:longrange_a}(a)};
  \node[lbl, anchor=west] at (-1.35,-4.62) {\subfiglabel{2}{fig:longrange_b}(b)};
  \node[lbl, anchor=west] at (-1.35,-7.85) {\subfiglabel{3}{fig:longrange_c}(c)};
\end{tikzpicture}
\caption{Long-range hopping in \cref{sec:general} with arbitrary couplings $t_{ij}$. (a)~Circuit, with the four stages numbered on top; the padding ancillas of the $Z_\sigma$ trees are not shown. The first column splits hopping and interaction weights and prepares the coin $A$ (shaded) and the spin qubit $A'$ on the hopping branch. It acts only on the first qubit of $X'_\up$ and $Z_\up$, and $\Gamma(\theta_Z)$ only on the first qubits of $Z_\up$ and $Z_\dn$; the other qubits join at the Dicke trees. In Stage~1, the weighted Dicke tree $D_\tau$ chooses the left endpoint, and the controlled-Givens cascade $G$ the right one; the interaction stencils are prepared on $Z_\sigma$ in parallel. In Stage~2, each crossed pair moves a mark from $\up$ to $\dn$ on the $A'=\ket{1}$ branch. Stage~3 writes the $Z$-string between $CL_1$ and $CL_1^\dagger$, and Stage~4 merges the endpoints and applies the coin. (b)~Decision tree, with pair and spin splits omitted. Each leaf carries weight $\lvert t_{ij} \rvert /(2\Nrm)$ for hopping ($A=\ket{0}$ blue, $A=\ket{1}$ purple) or $\lvert V \rvert/(4\Nrm)$ for interaction (orange). (c)~Stencil of the pair $(1,5)$ on a $7$-site chain through the four stages. $\PL$ follows the same circuit without the sign gates and with the coin rotation reversed, so that its decision tree contains no minus signs \sgnmark.}
\label{fig:longrange}
\end{figure*}
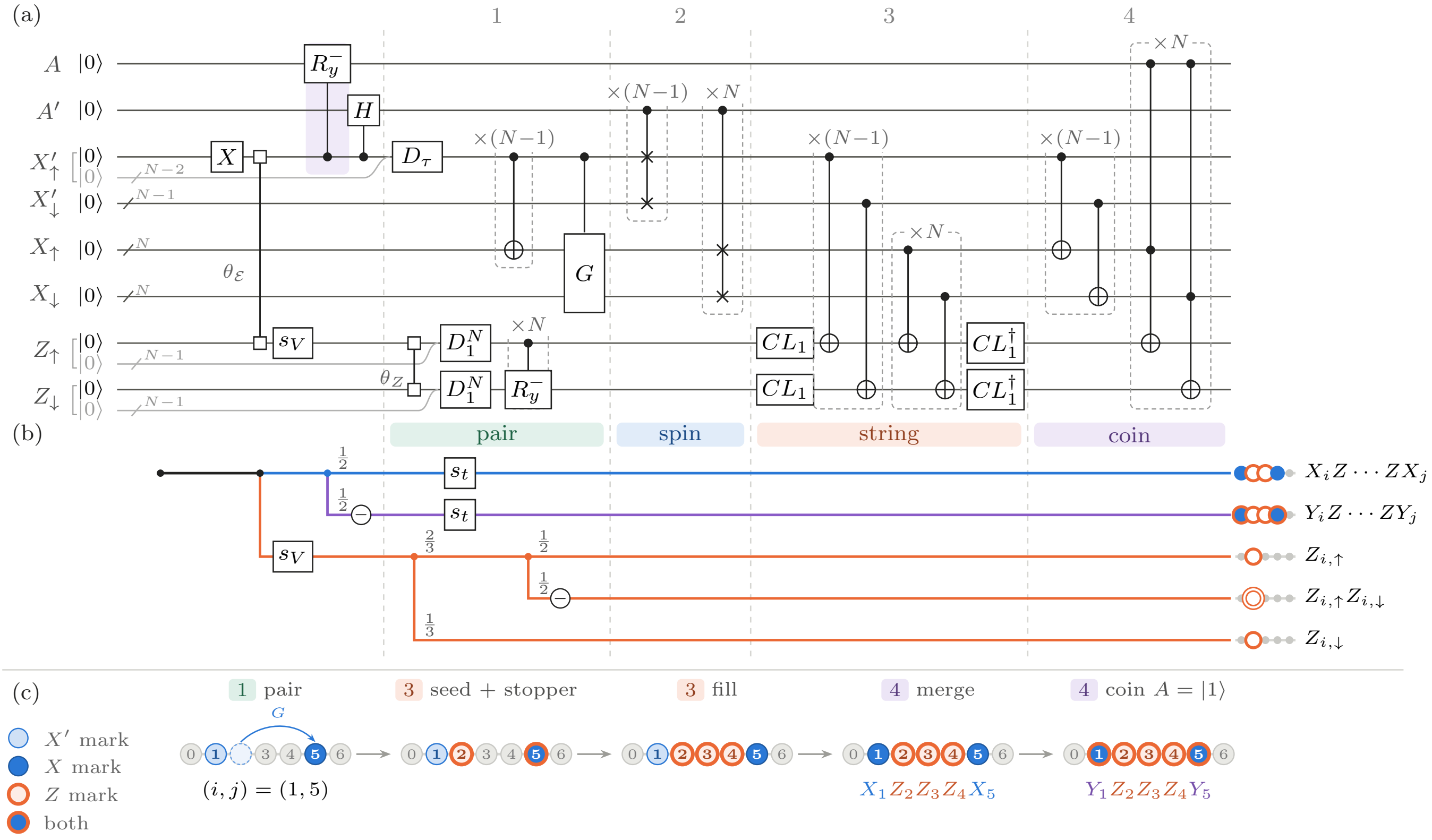

\Cref{fig:longrange} illustrates the long-range construction within \cref{sec:general}. Here each hopping pair $(i,j) \in \mathcal{E}$ can span an arbitrary distance and carry its own strength $t_{ij}$. The hopping stencil for $(i,j)$ has $X$ marks at the endpoints $i$ and $j$, joined via a $Z$-string on the sites between them. As in the nearest-neighbor case, $\PR$ branches through a decision tree, shown in \cref{fig:longrange_b}: a branch ends at one class of Pauli stencils, with Stage~1 choosing the pair, Stage~2 the spin, Stage~3 the $Z$-string, and Stage~4 between $XZ\cdots ZX$ and $YZ\cdots ZY$. 
For example, \cref{fig:longrange_c} traces the pair $(i,j) = (1,5)$ of \cref{subsec:longrange} across the four stages.

Each spin $\sigma \in \{\up,\dn\}$ employs three mark registers: the $(\N - 1)$-qubit $X'_{\sigma}$ stores the left endpoint $i$, the $\N$-qubit $X_\sigma$ register the right endpoint $j$, and the $\N$-qubit $Z_\sigma$ the interaction marks and $Z$-strings. The Dicke trees on $Z_\sigma$ are padded with $\Apad(\N)$ ancillas each. The coin $A$ resolves the $XX$ or $YY$ branch as for the nearest-neighbor lattice, see \cref{subsec:coin}, whereas $A'$ resolves the spin. SELECT acts only on $X_\sigma$ and $Z_\sigma$. $X'_{\sigma}$ serves only as bond label and is uncomputed by $\PL^\dagger$.

Before Stage 1, an $X$ gate marks $X'_{0,\up}$ and the rotation $\Gamma(\theta_\mathcal{E})$, with
\begin{align}
    \theta_\mathcal{E} = 2\arccos\sqrt{\frac{2\sum_{(i,j) \in \mathcal{E}} \lvert t_{ij} \rvert}{\Nrm}},\qquad \Nrm = 2\sum_{(i,j)}\lvert t_{ij} \rvert + \frac34\bar N_s \lvert V \rvert,
\end{align}
splits the weight between a mark on $X'_{0,\up}$, representing hopping, and a mark on $Z_{0,\up}$, representing on-site interaction. Here $\bar N_s=2^{\lceil\log_2\N\rceil}$ counts the leaves of the padded site trees, as in \cref{eq:padded2d}, and the padding shifts the encoded Hamiltonian by $-\frac34(\bar N_s-\N)V\,I$. The diagonal gate $s_V$ records the sign of $V$. Conditioned on the hopping branch $X'_{0,\up}$, $R_y^-$ prepares $\ket{-}_{A} = (\ket{0}_{A} -\ket{1}_{A})/\sqrt2$ and a Hadamard prepares $\ket{+}_{A'} = (\ket{0}_{A'}+\ket{1}_{A'})/\sqrt2$. The coin qubit $A$ is used in Stage~4 while the spin qubit $A'$ is used in Stage~2.

Stage 1 chooses the pair. The Dicke tree $D_\tau$ moves the mark in $X'_\up$ to a left endpoint $i$ with amplitude proportional to
\begin{align}
\tau_i = \sum_{j: j>i,(i,j)\in\mathcal{E}} \lvert t_{ij} \rvert,
\end{align}
the total hopping strength from $i$ to sites on its right. A CNOT from $X'_{i,\up}$ then marks $X_{i+1,\up}$ as the first candidate for the right endpoint. The cascade $G$ of Givens rotations subsequently distributes this mark along $X_\up$, with the rotation angles fixed so that the final amplitude on a hopping partner $j$ is ${\rm sgn}(-t_{ij})\sqrt{\lvert t_{ij} \rvert/\tau_i}$. Conditioned on the left endpoint $i$, the Givens cascade thus prepares the right-end superposition
\begin{align}
    \sum_{j: j>i, (i,j) \in \mathcal{E}} {\rm sgn}(-t_{ij}) \sqrt{\frac{\lvert t_{ij} \rvert}{\tau_i}} \ket{e_j}_{X_\up}.
\end{align}
The cascade associated with $i$ is controlled by $X'_{i,\up}$, since branches with other left endpoints place their own marks in $X_\up$. For every Givens rotation, the conjunction $X'_{i,\up} \wedge X_{k,\up}$ of the left endpoint and the current mark is computed into the empty qubit $X_{k,\dn}$ and uncomputed afterward. Including normalization and signs, the hopping branch is therefore
\begin{align*}
\sum_{(i,j)\in \mathcal{E}} {\rm sgn}(-t_{ij}) \sqrt{\frac{\lvert t_{ij} \rvert}{\sum_{\ell} \tau_\ell}} \ket{e_i}_{X'_\up} \ket{e_j}_{X_\up},
\end{align*}
with $A$ and $A'$ unchanged. In \cref{fig:longrange_c}, $G$ carries the right-end mark from site $i+1=2$ to $j=5$.

In parallel, the $Z_\sigma$ registers prepare the interaction stencils as in \cref{subsec:steps123,subsec:step4}. The gate $\Gamma(\theta_Z)$ splits the weight $2:1$ between $Z_\up$ and $Z_\dn$, padded Dicke trees $D_1^{\N}$ distribute it over the sites, and $R_y^-$ produces the three stencils $Z_{i,\up}$, $Z_{i,\up}Z_{i,\dn}$, and $Z_{i,\dn}$.

Stage 2 chooses the spin. On the branch $A' = \ket{1}$, both endpoint marks are transferred from spin $\up$ to spin $\dn$. Each crossed pair in \cref{fig:longrange_a} is implementable via two elementary gates. First, a Toffoli with controls on $A'$ and the spin-$\up$ qubit writes the mark into the corresponding spin-$\dn$ qubit. Second, a CNOT from the spin-$\dn$ qubit clears the original spin-$\up$ mark. As the spin-$\dn$ target is empty, this saves one CNOT relative to a Fredkin gate. To execute all moves at once, a CNOT tree fans out $A'$ through the empty $Z_\dn$ register and is uncomputed afterward. The branch $A'=\ket{0}$ is unaffected.

Stage 3 writes the string. For a given hopping pair $(i,j)$, the $Z$-string marks sites $i+1,\ldots,j-1$ in $Z_\sigma$. Because the same registers already contain the interaction stencils on other branches, $CL_1$ acts first and $CL_1^\dagger$ acts last, so they cancel on the interaction branches.

Between the $CL_1$ and $CL_1^\dagger$ ladders, additional CNOTs mark the seed and stopper. CNOTs from $X_{k,\sigma}$ to $Z_{k+1,\sigma}$ deposit a seed immediately after the left endpoint, and CNOTs from $X_{k,\sigma}$ to $Z_{k,\sigma}$ deposit a stopper at the right endpoint. The fill $CL_1^\dagger$ then marks the sites from the seed up to, but not including, the stopper. This covers the intervening $Z$-string, as in \cref{eq:seedrun}. For $j=i+1$, the seed and stopper coincide and therefore leave no $Z$-string. In \cref{fig:longrange_c}, the seed at site $i+1=2$ and the stopper at site $j=5$ generate marks on sites $2$, $3$ and $4$.

Stage 4 chooses between $XX$ and $YY$. CNOTs from $X'_{k,\sigma}$ to $X_{k,\sigma}$ copy the left endpoint to $X_\sigma$, after which $X_\sigma$ and $Z_\sigma$ give the $XX$ stencils $X_i Z\cdots Z X_j$. The coin then acts exactly as on the nearest-neighbor lattice, see \cref{subsec:coin}. Toffolis controlled by $A$ and $X_{k,\sigma}$ flip $Z_{k,\sigma}$, inserting $Z$-marks at both endpoints on the $A = \ket{1}$ branch and thus producing the $YY$ stencils $Y_i Z\cdots Z Y_j$. The negative sign of the coin in $\PR$, absent from $\PL$, cancels the sign from
\begin{align}
(X_i Z_i)(X_j Z_j) = -Y_i Y_j,
\end{align}
so both hopping strings acquire the coefficient $-t_{ij}/(2\Nrm)$. As in \cref{sec:2d}, all Toffolis are implemented as the Margolus gates of \cref{eq:margolus}. In Stages 1 and 2 their targets are empty. In Stage 4 we take $c_1$ to be the endpoint qubit $X_{k,\sigma}$, so the state $\ket{101}$ would need a $Z$-mark on an endpoint, which is absent before the coin acts.

We finally note that when $t_{ij}$ depends only on the site displacement between $i$ and $j$, the bond endpoint construction can be naturally simplified, as detailed in \cref{subsec:transinv}.

\section{Translation-invariant hopping}\label{subsec:transinv}
The long-range construction simplifies further if the hopping strengths $t_{ij}=t(\Delta_{ij})$ are a function of the displacement $\Delta_{ij}$ between sites $i$ and $j$. For example, $\Delta_{ij} = j - i$ on a chain and $\Delta_{ij} = (\Delta_{r,ij}, \Delta_{c,ij})$ on a lattice, where $\Delta_{r,ij} = r_j - r_i$ and $\Delta_{c,ij} = c_j - c_i$ are the row and column shifts. With real and symmetric hopping, $t_{ij} = t_{ji}$ and $t(\Delta_{ij}) = t(-\Delta_{ij})$. For notational convenience, let $N_\Delta = \lvert \{\Delta: t(\Delta )\neq 0\} \rvert$ and bound the lattice displacements by $0 \leq \Delta_{r,ij} \leq \Delta_{r,\max}$ and $\lvert \Delta_{c,ij} \rvert \leq \Delta_{c,\max}$.

Translation invariance lets $\PR$ choose a pair in two independent steps.
It first picks the left endpoint $i$ uniformly, then the displacement $\Delta$
with amplitude $\sqrt{|t(\Delta)|/\tau}$, where
\begin{align}
 \tau=\sum_{\Delta} \lvert t(\Delta) \rvert,
\end{align}
and the right endpoint follows as $j=i+\Delta$. Only the second step depends
on the couplings, and it involves $N_\Delta$ displacements instead of all
pairs. With open boundaries some choices place $j$ outside the system; we
discard these branches at the end.

Each of $\PR$ and $\PL$ builds the two choices in three steps. First come the spin and the
left endpoint. After the initial split, the hopping branch is a single mark
on $X'_{0,\up}$. A $\Gamma(\pi/2)$ gate splits it equally between $X'_{0,\up}$
and $X'_{0,\dn}$, which chooses the spin, and a CNOT from $X'_{0,\dn}$ to $A'$
stores this choice in a flag used later. Padded Dicke trees on $X'_\up$ and
$X'_\dn$ then spread the mark uniformly over the possible left endpoints.
All their splits are equal, so these trees need no synthesized rotations.

Second comes the displacement. A new register $D$ holds one qubit for each of
the $N_\Delta$ displacements. A Dicke tree with unequal weights places a
single mark on $D_\Delta$ with amplitude $\sqrt{|t(\Delta)|/\tau}$, and in
$\PR$ the sign of $-t(\Delta)$ on its leaf. The couplings enter only through
this tree, which is the only one that needs synthesized rotations.

Third, the displacement is written in binary, because the circuit that moves
the mark reads it one binary digit at a time. On a chain the mark is first
copied $\Delta_{\min}$ sites to the right of $i$, where $\Delta_{\min}$ is the
smallest displacement, so the remaining shift is
$\Delta-\Delta_{\min}\in\{0,\ldots,\Delta_{\max}-\Delta_{\min}\}$, which takes
$\lceil\log_2(\Delta_{\max}-\Delta_{\min}+1)\rceil$ binary digits. Only displacements with
$t(\Delta)\neq0$ have a qubit in $D$, so gaps between them cost nothing. We
take $\Delta_{\min}=1$ below, as for any hopping that includes nearest
neighbors; the shift is then $\Delta-1$ and takes $\nu=\lceil\log_2\Delta_{\max}\rceil$
digits. On a lattice the row and the column
are shifted separately, by $\Delta_r$ and by $\Delta_c+\Delta_{c,\max}$, where
the offset makes the column shift nonnegative; these take
$\nu_r=\lceil\log_2(\Delta_{r,\max}+1)\rceil$ and $\nu_c=\lceil\log_2(2\Delta_{c,\max}+1)\rceil$ digits.
The conversion uses only CNOTs. Since $D$ holds a single mark, a CNOT from
$D_\Delta$ to a binary qubit $b_\ell$ flips $b_\ell$ only on the branch with
displacement $\Delta$. One such CNOT for every $\Delta$ whose shift has digit
$\ell$ equal to one therefore sets $b_\ell$ to digit $\ell$ of the shift on
every branch. For $\Delta\in\{1,2,3,4\}$ on a chain, with shifts $0$ to $3$,
digit $0$ is one for $\Delta=2,4$ and digit $1$ for $\Delta=3,4$, so the
conversion uses the four CNOTs
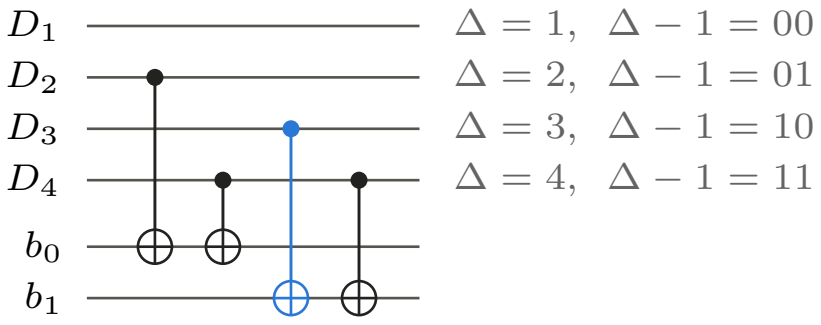
\begin{align}
\begin{tikzpicture}[baseline={([yshift=-0.6ex]current bounding box.center)}]
  \foreach \y/\l/\d/\sh in {0/D_1/1/00,-0.34/D_2/2/01,-0.68/D_3/3/10,-1.02/D_4/4/11} {
    \draw[wire] (0,\y) -- (2.2,\y);
    \node[font=\scriptsize, anchor=east] at (-0.05,\y) {$\l$};
    \node[font=\scriptsize, text=ink!70, anchor=west] at (2.3,\y) {$\Delta=\d$, \ $\Delta-1=\sh$};}
  \foreach \y/\l in {-1.46/b_0,-1.8/b_1} {
    \draw[wire] (0,\y) -- (2.2,\y);
    \node[font=\scriptsize, anchor=east] at (-0.03,\y) {$\l$};}
  \cnot{0.45}{-0.34}{-1.46}
  \cnot{0.9}{-1.02}{-1.46}
  \cnot[cX]{1.35}{-0.68}{-1.8}
  \cnot{1.8}{-1.02}{-1.8}
\end{tikzpicture}
\label{eq:onehot2bin}
\end{align}
Each $D_\Delta$ controls one CNOT onto every digit that is one in $\Delta-1$.
On the branch $\Delta=3$, for instance, only the highlighted CNOT fires and
writes $b_1b_0=10$; on every branch the digits written in $b$ are those of
$\Delta-1$. No Toffoli is needed: every CNOT has a single
control, and on each branch only one control is marked. Each $b_\ell$ is thus the parity of the qubits $D_\Delta$ whose shift has digit $\ell$ equal to one. For many displacements, a CNOT tree computes this parity in depth $\lceil\log_2 N_\Delta\rceil$ instead of applying the CNOTs one after another.

On a chain, the right mark is obtained from the left one in two moves.
CNOTs from $X'_{i,\up}$ and $X'_{i,\dn}$ to $X_{i+1,\up}$ first place a copy of
the left mark one site to the right. The copy must then move by
$\Delta-1=\sum_\ell b_\ell 2^\ell$ sites, which we do one binary digit at a
time: for every $\ell$ with $b_\ell=1$, the copy moves by $2^\ell$ sites.

The copy sits on a different site on each branch, so this move must
translate the whole register by $2^\ell$. We build the translation from two
reflections. Let $\Pi_u$ reverse the sites $1,\ldots,u$, exchanging
$X_{k,\up}$ and $X_{u+1-k,\up}$ for $k=1,\ldots,\lfloor u/2\rfloor$. For a mark
on a site $k\le u$,
\begin{align}
\Pi_{u+2^\ell}\circ\Pi_u:\quad k\;\mapsto\;u+1-k\;\mapsto\;k+2^\ell ,
\end{align}
so the two reflections shift the mark by $2^\ell$. A reflection exchanges
disjoint pairs of qubits, so all its exchanges fit in a single layer.
Controlled by $b_\ell$, each exchange becomes a Fredkin gate (a controlled
swap), and nothing moves when $b_\ell=0$. Each Fredkin gate of a layer needs
its own copy of $b_\ell$, which is fanned out into empty qubits of $X_\dn$,
and of $Z_\dn$ if needed. The digits written by the conversion therefore
control the shift, digit $\ell$ controlling the two reflections that move the
mark by $2^\ell$. For the pair $i=1$, $j=5$ on a chain of $n=8$ sites, where
$\Delta-1=3=(11)_2$,
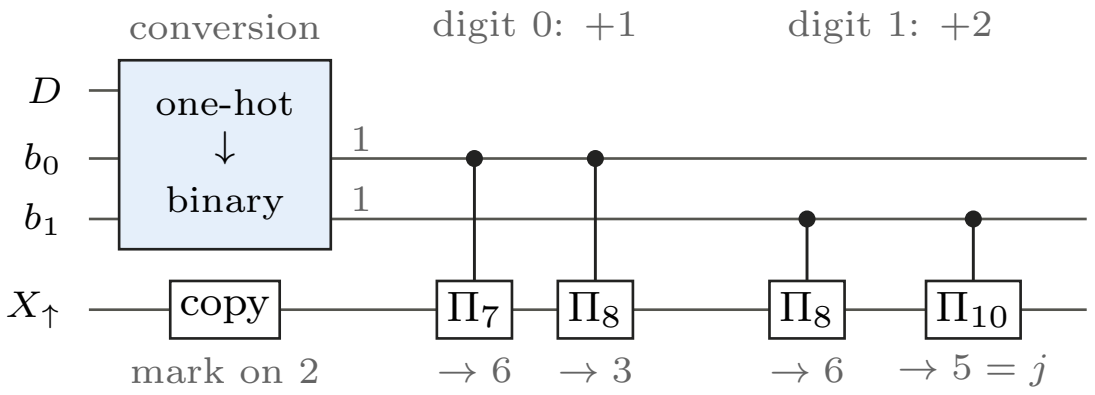
\begin{align}
\begin{tikzpicture}[baseline={([yshift=-0.6ex]current bounding box.center)}]
  \foreach \y/\l in {0/D,-0.45/b_0,-0.85/b_1,-1.45/X_\up}
    \node[font=\scriptsize, anchor=east] at (-0.05,\y) {$\l$};
  \draw[wire] (0,0) -- (0.2,0);
  \foreach \y in {-0.45,-0.85} \draw[wire] (0,\y) -- (6.6,\y);
  \draw[wire] (0,-1.45) -- (6.6,-1.45);
  \draw[ink, line width=0.5pt, fill=cX!12] (0.2,0.2) rectangle (1.6,-1.05);
  \node[font=\scriptsize, align=center] at (0.9,-0.42) {one-hot\\$\downarrow$\\binary};
  \node[font=\scriptsize, text=ink!70] at (1.8,-0.32) {$1$};
  \node[font=\scriptsize, text=ink!70] at (1.8,-0.72) {$1$};
  \node[gbox] at (0.9,-1.45) {copy};
  \cbox{2.55}{-0.45}{-1.45}{$\Pi_7$}
  \cbox{3.35}{-0.45}{-1.45}{$\Pi_8$}
  \cbox{4.75}{-0.85}{-1.45}{$\Pi_8$}
  \cbox{5.85}{-0.85}{-1.45}{$\Pi_{10}$}
  \foreach \x/\t in {0.9/{mark on $2$},2.55/{$\to6$},3.35/{$\to3$},4.75/{$\to6$},5.85/{$\to5=j$}}
    \node[font=\scriptsize, text=ink!70] at (\x,-1.85) {\t};
  \node[font=\scriptsize, text=ink!70] at (0.9,0.42) {conversion};
  \node[font=\scriptsize, text=ink!70] at (2.95,0.42) {digit $0$: $+1$};
  \node[font=\scriptsize, text=ink!70] at (5.3,0.42) {digit $1$: $+2$};
\end{tikzpicture}
\label{eq:digitlink}
\end{align}
Each reflection is a layer of Fredkin gates controlled by its digit; when a
digit is zero, its two reflections leave the mark in place.

The shift holds only for marks inside the reversed sites, so $u$ must be the
last site that the copy can occupy. Before the first digit the copy lies on
sites $1,\ldots,n-1$, so $u=n-1$. Digit $\ell$ can move it $2^\ell$ sites
further, so after each digit $u$ grows by $2^\ell$. With open boundaries the
copy moves past the last site whenever $i+\Delta\ge n$. We append $2^\nu-1$
dummy qubits at sites $n,\ldots,n+2^\nu-2$ to catch these marks, and discard
the corresponding branches at the end. For the same pair, the copy moves through
$X_\up$ as follows:
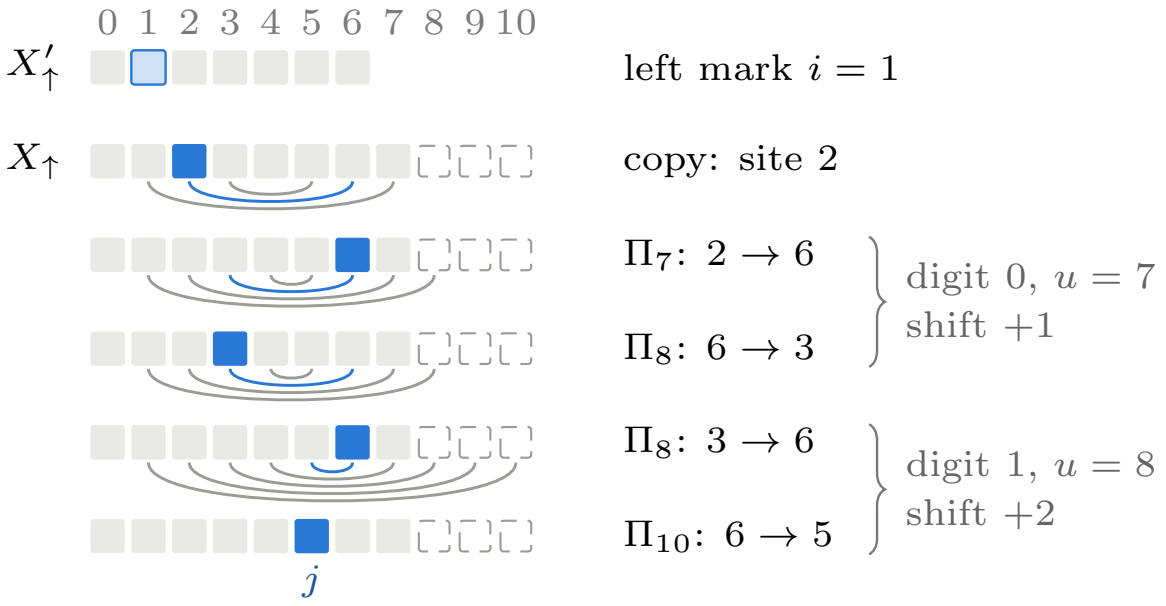
\begin{align}
\begin{tikzpicture}[x=1cm, y=1cm, baseline={([yshift=-0.6ex]current bounding box.center)}]
  \def\s{0.27}\def\b{0.227}
  \foreach \k in {0,...,10} \node[font=\scriptsize, text=ink!60] at ({\k*\s+\b/2},0.3) {$\k$};
  \foreach \k in {0,...,6} \fill[cellE, rounded corners=0.6pt] ({\k*\s},-0.113) rectangle ++(\b,\b);
  \filldraw[fill=cX!22, draw=cX, line width=0.45pt, rounded corners=0.6pt] ({\s},-0.113) rectangle ++(\b,\b);
  \node[font=\scriptsize, anchor=east] at (-0.06,0) {$X'_\up$};
  \node[font=\scriptsize, anchor=west] at (3.4,0) {left mark $i=1$};
  \foreach \y/\m/\lab in {-0.62/2/{copy: site $2$}, -1.24/6/{$\Pi_7$: $2\to6$}, -1.86/3/{$\Pi_8$: $6\to3$}, -2.48/6/{$\Pi_8$: $3\to6$}, -3.1/5/{$\Pi_{10}$: $6\to5$}} {
    \foreach \k in {0,...,7} \fill[cellE, rounded corners=0.6pt] ({\k*\s},\y-0.113) rectangle ++(\b,\b);
    \foreach \k in {8,9,10} \draw[soft, densely dashed, line width=0.4pt, rounded corners=0.6pt] ({\k*\s+0.012},\y-0.101) rectangle ++(\b-0.024,\b-0.024);
    \fill[cX, rounded corners=0.6pt] ({\m*\s},\y-0.113) rectangle ++(\b,\b);
    \node[font=\scriptsize, anchor=west] at (3.4,\y) {\lab};
  }
  \node[font=\scriptsize, anchor=east] at (-0.06,-0.62) {$X_\up$};
  \node[font=\scriptsize, text=cX!70!black] at ({5*\s+\b/2},-3.4) {$j$};
  \foreach \y/\u/\mk in {-0.62/7/2, -1.24/8/3, -1.86/8/3, -2.48/10/5} {
    \pgfmathtruncatemacro{\half}{\u/2}
    \foreach \k in {1,...,\half} {
      \pgfmathtruncatemacro{\l}{\u+1-\k}
      \pgfmathsetmacro{\h}{0.05+0.032*(\l-\k)}
      \ifnum\k=\mk \def\col{cX}\else\def\col{soft}\fi
      \draw[\col, line width=0.55pt] ({\k*\s+\b/2},\y-0.133) .. controls ({\k*\s+\b/2},\y-0.133-\h) and ({\l*\s+\b/2},\y-0.133-\h) .. ({\l*\s+\b/2},\y-0.133);
    }
  }
  \draw[decorate, decoration={brace, amplitude=3pt}, ink!60, line width=0.45pt] (5.15,-1.12) -- (5.15,-1.98);
  \node[font=\scriptsize, text=ink!70, anchor=west] at (5.27,-1.55) {\shortstack[l]{digit $0$, $u=7$\\shift $+1$}};
  \draw[decorate, decoration={brace, amplitude=3pt}, ink!60, line width=0.45pt] (5.15,-2.36) -- (5.15,-3.22);
  \node[font=\scriptsize, text=ink!70, anchor=west] at (5.27,-2.79) {\shortstack[l]{digit $1$, $u=8$\\shift $+2$}};
\end{tikzpicture}
\label{eq:shiftrun}
\end{align}
Each row shows $X_\up$ after the operation on its right, and the arcs below a
row are the exchanges of the next reflection; the highlighted arc moves the
mark. The dashed cells are the dummy qubits. Since the reflections act on all
sites at once, the same gates move the copy correctly on every branch. For
$i=0$, for instance, the copy starts on site $1$, and $\Pi_7$ followed by
$\Pi_8$ brings it to site $2$.

Let $L$ be the number of sites on which the copy can start, $L=n-1$ on the chain. Digit $\ell$ uses $\lfloor u/2\rfloor+\lfloor(u+2^\ell)/2\rfloor$ Fredkin
gates, with $u=L-1+2^\ell$, so the $\nu$ digits require
\begin{align}
F(L,\nu)&=\sum_{\ell=0}^{\nu-1} \Bigl\lfloor\frac{L+2^\ell-1}{2}\Bigr\rfloor+\sum_{\ell=0}^{\nu-1} \Bigl\lfloor\frac{L+2^{\ell+1}-1}{2}\Bigr\rfloor \nonumber \\
&=\nu(L-1)+3\cdot2^{\nu-1}-2-(\nu-1)\,\mathbb{1}(L \in 2\mathbb{Z}),
\label{eq:shifter}
\end{align}
where the closed form holds for $\nu \geq 1$, and the chain needs $F(n-1,\nu)$ of them. Nearest-neighbor hopping has
$\nu=0$ and needs no shift. For a short hopping range $\Delta_{\max}$, the
shift thus takes $O(n\log\Delta_{\max})$ Fredkin gates in $2\nu$ layers, plus
the fan-outs. When the range approaches the system size, adding $\Delta$ to a
binary copy of $i$ and decoding the sum into the right mark can reduce
$O(n\log n)$ Fredkin gates to $O(n)$ Toffoli gates~\cite{Cuccaro2004,Sanders2020}.

On a lattice, the shift splits into row and column components. CNOT parities convert the left mark into one-hot row and column labels on $m$- and $n$-qubit registers, extended by dummy qubits as on the chain to catch the labels that move past the last row or column. The row label is shifted by $\Delta_r$, and the column label by $(\Delta_c+\Delta_{c,\max})$, making the latter nonnegative. These require
\begin{align}
\nu_r=\lceil\log_2(\Delta_{r,\max}+1)\rceil, \qquad
\nu_c=\lceil\log_2(2\Delta_{c,\max}+1)\rceil,
\end{align}
binary digits and $F(m,\nu_r)+F(n,\nu_c)$ Fredkin gates. A Toffoli for each site then recombines the shifted labels into the matching right mark in the $X_\up$ register. For a site $i = (r,c)$, it fires when the row label marks $r$ and the column label marks $(c+\Delta_{c,\max})$. Copies of the labels in the $X_\dn$ and $Z_\dn$ registers allow all $mn$ Toffolis to run in parallel. A concrete site pair $i=(0,3)$ and $j=(1,1)$ illustrates the independent row and column shifts followed by their recombination at the intersection:
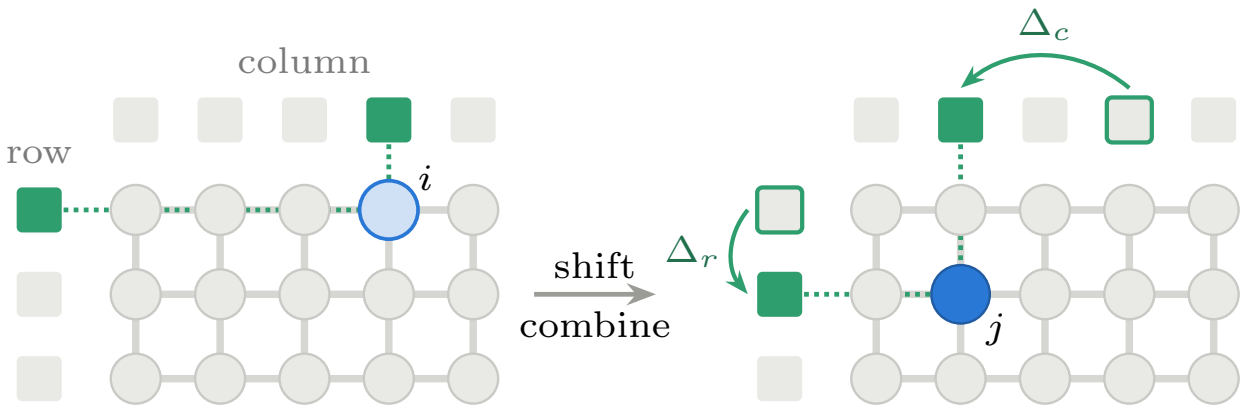
\begin{align}
\begin{tikzpicture}[x=0.62cm, y=0.62cm, baseline={([yshift=-0.6ex]current bounding box.center)}]
  \def\d{0.9}\def\b{0.48}\def\ox{7.9}\def\cy{0.72}\def\rx{-1.27}
  \foreach \px/\lr/\lc in {0/0/3, \ox/1/1} {
    \begin{scope}[shift={(\px,0)}]
      \draw[faint, line width=1.4pt] (0,0) grid[step=\d] ({4*\d},{-2*\d});
      \foreach \r in {0,1,2} \fill[cellE, rounded corners=1pt] (\rx,{-\r*\d-\b/2}) rectangle ++(\b,\b);
      \foreach \c in {0,...,4} \fill[cellE, rounded corners=1pt] ({\c*\d-\b/2},\cy) rectangle ++(\b,\b);
      \fill[cG, rounded corners=1pt] (\rx,{-\lr*\d-\b/2}) rectangle ++(\b,\b);
      \fill[cG, rounded corners=1pt] ({\lc*\d-\b/2},\cy) rectangle ++(\b,\b);
      \draw[cG, densely dotted, line width=0.9pt] ({\rx+\b+0.02},{-\lr*\d}) -- ({\lc*\d},{-\lr*\d});
      \draw[cG, densely dotted, line width=0.9pt] ({\lc*\d},{\cy-0.02}) -- ({\lc*\d},{-\lr*\d});
      \foreach \r in {0,1,2} \foreach \c in {0,...,4} \node[node0, minimum size=9.4pt] at ({\c*\d},{-\r*\d}) {};
    \end{scope}
  }
  \node[circle, fill=cX!22, draw=cX, line width=0.7pt, inner sep=0pt, minimum size=11pt] at ({3*\d},0) {};
  \node[font=\scriptsize, anchor=south west, inner sep=1pt] at ({3*\d+0.24},0.14) {$i$};
  \node[nodeX, minimum size=11pt] at ({\ox+1*\d},{-1*\d}) {};
  \node[font=\scriptsize, anchor=north west, inner sep=1pt] at ({\ox+1*\d+0.20},{-1*\d-0.14}) {$j$};
  \node[font=\scriptsize, text=ink!60, anchor=south] at ({\rx+\b/2},{\b/2+0.06}) {row};
  \node[font=\scriptsize, text=ink!60, anchor=south] at ({2*\d},{\cy+\b+0.06}) {column};
  \draw[-{Stealth[length=5.5pt]}, soft, line width=0.9pt] (4.25,{-1*\d}) -- (5.55,{-1*\d});
  \node[font=\scriptsize, anchor=south, inner sep=2pt] at (4.9,{-1*\d+0.05}) {shift};
  \node[font=\scriptsize, anchor=north, inner sep=2pt] at (4.9,{-1*\d-0.05}) {combine};
  \draw[cG, line width=0.8pt, rounded corners=1pt] ({\ox+3*\d-\b/2},\cy) rectangle ++(\b,\b);
  \draw[cG, line width=0.8pt, rounded corners=1pt] (\ox+\rx,{-\b/2}) rectangle ++(\b,\b);
  \draw[-{Stealth[length=4.5pt]}, cG, line width=0.8pt] ({\ox+3*\d},{\cy+\b+0.1}) to[bend right=40] ({\ox+1*\d},{\cy+\b+0.1});
  \node[font=\scriptsize, text=cG!70!black, anchor=south, inner sep=1pt] at ({\ox+2*\d},{\cy+\b+0.1+0.44}) {$\Delta_c$};
  \draw[-{Stealth[length=4.5pt]}, cG, line width=0.8pt] ({\ox+\rx-0.1},0) to[bend right=40] ({\ox+\rx-0.1},{-1*\d});
  \node[font=\scriptsize, text=cG!70!black, anchor=east, inner sep=1pt] at ({\ox+\rx-0.32},{-0.5*\d}) {$\Delta_r$};
\end{tikzpicture}
\label{eq:latshift}\\[-1.0em]
\end{align}
where outlined cells show the labels before the shift.

Some branches have no partner because the right endpoint lies outside the chain or lattice, or because the left mark lands on a padded ancilla and not a physical site. These branches keep the $X_\up$ register empty. A validity ancilla $\bar{A}$ detects whether a partner was present: before the right mark is moved to the spin-$\dn$ register, a CNOT tree computes the parity of $X_\up$ onto $\bar A$, which is then $\ket{1}_{\bar{A}}$ if $X_\up$ is marked. A Toffoli controlled by $\bar{A}$ and the coin $A$ then sets a second coin qubit $A''$, and all coin Toffolis take $A''$ instead of $A$ as control. On the $\ket{0}_{\bar{A}}$ branch, the two coin values thereby generate identical Pauli strings with opposite signs and cancel. Such cases affect only the normalization,
\begin{align}
    \Tilde{\Nrm} = 2\bar N'_s\tau+\frac{3}{4} \bar N_s \lvert V \rvert,
\label{eq:normTI}
\end{align}
where $\bar N'_s=2^{\lceil\log_2(\N-1)\rceil}$ and $\bar N_s=2^{\lceil\log_2\N\rceil}$ count the leaves of the padded trees over the $\N-1$ left endpoints $0,\ldots,\N-2$ and over the $\N$ sites. The padding of the $Z_\sigma$ trees shifts the encoded Hamiltonian by $-\frac34(\bar N_s-\N)V\,I$, as in \cref{eq:padded2d}, whereas the hopping branches without a partner cancel and add no shift. Every endpoint is assigned hopping weight $\tau$ for $\sigma \in \{\up,\dn\}$. Padding raises the hopping contribution to the block-encoding normalization, from $2\sum_{i<j}\lvert t_{ij} \rvert$ to $2\bar N'_s\tau$. For short-range hopping, the ratio of the two approaches $\bar N'_s/\N<2$; long-range hopping supported predominantly at large separations can increase this padding normalization overhead to $O(\N)$.

Compared with \cref{sec:1d,sec:2d,sec:resources}, translation-invariant hopping modifies the block-encoding costs as follows. Under the padded compilation, the weighted displacement tree increases the inexact-rotation count $\Tl_{\rm inexact}$ from $8$ to $(4N_\Delta+4)$. This count relies on the number of admissible displacements, unlike the $O(\N)$ rotations required for generic inhomogeneous couplings. The spin transfer, displacement shifters, and coins also incur Toffolis absent from the nearest-neighbor constructions. The displacement shifters dominate, using roughly $\nu \N$ Fredkin gates, each equivalent to one Toffoli and two CNOTs~\cite{Smolin1996}. As in \cref{sec:2d}, every Toffoli is a Margolus gate, see \cref{eq:margolus}: for a Fredkin gate we take $c_1$ to be the copy of $b_\ell$, so the state $\ket{101}$ would require two marks in $X_\up$, which never occurs. So the exact T count $\Tl_{\rm exact}$ grows from $O(\N)$ to $O(\N\log\Delta_{\max})$, with $O(\N)$ extra ancillas. As discussed above, each displacement bit brings in two Fredkin layers and a logarithmic-depth fan-out, yielding CNOT depth $O(\nu\log \N)$, which remains $O(\log \N)$ for a fixed hopping range.

\end{document}